\documentclass[MSc,english]{dfaunictthesis}
\usepackage{lipsum}
\usepackage[Lenny]{fncychap}

\usepackage{titlesec}
\titleformat{\chapter}[display]
  {\normalfont\huge\bfseries}{\chaptertitlename\ \thechapter}{20pt}{\Huge}

\RequirePackage{geometry}
\usepackage[toc,page]{appendix}
\usepackage{tocbibind}
\usepackage{titlesec}

\usepackage{
    amsmath,			% Math Environments
    amssymb,			% Extended Symbols
    amsthm,
    amsfonts,
    babel,
    bbold,
    bm,
    braket,
    caption,
    comment,
    dsfont,
    enumerate,		    % Enumerate Environments
    enumitem,
    epsfig,
    fancyhdr,
    float,
    graphics,
    graphicx,			% Include Images
    lastpage,			% Reference Lastpage
    multicol,			% Use Multi-columns
    multirow,			% Use Multi-rows
    natbib,
    slashed,
    subcaption,
    tabularx,
    tikz
}
\usepackage[mathscr]{euscript}
\usepackage[labelfont=bf]{caption}
\usepackage[export]{adjustbox} 
\numberwithin{equation}{section} 
\newcommand{\mylabel}{(\textit{\roman*})}

\usepackage{fancyvrb}
\usepackage{listings}
\usepackage{float}
\usepackage{xcolor} % more colors
\definecolor{mygreen}{RGB}{15, 112, 3} % Forest Green
\definecolor{myviolet}{RGB}{154, 0, 255} % Violet 
\definecolor{mygray}{RGB}{245, 245, 245} % gray
\definecolor{greennumbers}{RGB}{16, 120, 1} % gray

\lstdefinestyle{mystyle}{
    language=Python,
    basicstyle=\ttfamily\small,
    keywordstyle=\color{mygreen},
    numberstyle=\tiny\color{black},
    commentstyle=\color{darkgray},
    stringstyle=\color{red},
    numbers=left,
    stepnumber=1,
    numbersep=5pt,
    backgroundcolor=\color{mygray},
    frame=single,
    breaklines=true,
    breakatwhitespace=true,
    showspaces=false,
    showstringspaces=false,
    showtabs=false,
    tabsize=4,
    captionpos=b,
    escapeinside={\%*}{*)},
    literate=
        *{+}{{{\color{myviolet}+}}}1
        {*}{{{\color{myviolet}*}}}1
        {-}{{{\color{myviolet}-}}}1
        {/}{{{\color{myviolet}/}}}1
        {\%}{{{\color{myviolet}\%}}}1
        {=}{{{\color{myviolet}=}}}1
        {<}{{{\color{myviolet}<}}}1
        {>}{{{\color{myviolet}>}}}1
        {?}{{{\color{myviolet}?}}}1
        {!}{{{\color{myviolet}!}}}1
        {0}{{{\color{greennumbers}0}}}1
        {1}{{{\color{greennumbers}1}}}1
        {2}{{{\color{greennumbers}2}}}1
        {3}{{{\color{greennumbers}3}}}1
        {4}{{{\color{greennumbers}4}}}1
        {5}{{{\color{greennumbers}5}}}1
        {6}{{{\color{greennumbers}6}}}1
        {7}{{{\color{greennumbers}7}}}1
        {8}{{{\color{greennumbers}8}}}1
        {9}{{{\color{greennumbers}9}}}1
        {\\}{{{\color{myviolet}\textbackslash}}}1,
    morekeywords=[2]{}, % to clear any previously defined keyword class
    morekeywords=[2]{def},
    keywordstyle=[2]\color{blue},
    moredelim=[s][\color{blue}\ttfamily]{\{}{\}},
    emph={cube, gaussian, poly_gaussian, psi_ham_psi, compute_energy, compute_gradient, gradient_descent}, % Add your function names here
    emphstyle=\color{blue},
    morekeywords={range, len} % Add range and len as keywords
}

\usepackage{pgfplots}
\pgfplotsset{
    compat       = newest,
    width        = 10cm,    % width
    height       =  7cm,    % height
    samples      = 10,
}

\usepackage{tikz}
\usepackage{tikz-3dplot}
\usepackage{ifthen}
\usepackage{tikz-feynman}
\usetikzlibrary{shapes.geometric, arrows}
\tikzstyle{startstop} = [rectangle, rounded corners, minimum width=3cm, minimum height=1cm,text centered, draw=black, fill=red!30]
\tikzstyle{process} = [rectangle, minimum width=3cm, minimum height=1cm, text centered, draw=black, fill=orange!30]
\tikzstyle{decision} = [diamond, minimum width=3cm, minimum height=1cm, text centered, draw=black, fill=green!30]
\tikzstyle{answer} = [rectangle, rounded corners, minimum width=3cm, minimum height=1cm,text centered, draw=black, fill=blue!30]
\tikzstyle{arrow} = [thick,->,>=stealth]
\definecolor{fillcolorblue}{RGB}{122,203,251} % light blue
\definecolor{bordercolorblue}{RGB}{46,132,253} % dark blue
\definecolor{fillcolorpurple}{RGB}{171,141,246} % light purple
\definecolor{bordercolorpurple}{RGB}{103,38,173} % dark purple
\definecolor{fillcolororange}{RGB}{246,166,119} % light orange
\definecolor{bordercolororange}{RGB}{245,104,48} % dark orange

\let\oldtableofcontents\tableofcontents
\renewcommand{\tableofcontents}{%
  \begingroup
  \renewcommand{\addcontentsline}[3]{} % Disable adding the "Contents" entry
  \oldtableofcontents
  \endgroup
}

\begin{document}

\author{Martí Rovira}
\title{\textbf{\LARGE A Variational Approach to Quantum Field Theory}}
%\title{A Variational Approach to Quantum Field Theory}
\aayear{2023/2024}

\begin{supervisors}
   \supervisor{}{Prof.}{Vincenzo Greco}
\end{supervisors}

\begin{cosupervisors}
   \cosupervisor{}{Dr.}{Robert Perry}
   \cosupervisor{}{Prof.}{Assumpta Parreño}
\end{cosupervisors}

%\phdname{physics} % default
%\phdname{science of materials}
%\phdname{complex systems}

\maketitlepage

\tableofcontents
%----------------------------------------------------------------------------------------
% INTRODUCTION
%\cleardoublepage
%\thispagestyle{intropage} % Apply custom header for this page
%\chapter*{Introduction}
\phantomsection
\addcontentsline{toc}{chapter}{Introduction}
\chapter*{\iflanguage{italian}{Introduzione}{Introduction}}\label{sec:introduction}
%\thispagestyle{fancy} % Ensure the page style is fancy with headers
% Redefine \chaptermark locally for the unnumbered chapter page
%\clearpage
\thispagestyle{fancy} % Ensure the page style is fancy with headers
\markboth{\iflanguage{italian}{INTRODUZIONE}{INTRODUCTION}}{} % Set the header content
\markright{\iflanguage{italian}{INTRODUZIONE}{INTRODUCTION}} % Set the header content for \rightmark

The theory of the strong nuclear force is known as quantum chromodynamics (QCD) \cite{peskins}. QCD is a non-Abelian gauge field theory which describes the interactions of quarks and gluons. There are six different flavours of quarks: up, down, strange, charm, top and bottom and they have different masses and electric charges. They also posses a color charge: red, green or blue. Quark interactions are mediated by gluons, the gauge bosons of this theory. Gluons also carry colour charge, allowing them to interact with each other. The QCD Lagrangian is \cite{greiner_qcd}
%On the other hand, Quantum Electrodynamics (QED) is the theory that describes the interaction of light with matter, and has U(1) as its symmetric group. In this representation, photons are the spinless bosons (or spin 0 bosons) that mediate the lepton-lepton interactions. Electron, muons and taus are three different types of leptons.\\
\begin{equation*}\tag{I.1}\label{INTRO-L-QCD}
    \begin{split}
        \mathscr{L}_{\text{QCD}} &= \bar{\psi}(i\gamma^\mu D_\mu - m)\psi - \frac{1}{4} G^{\mu\nu}_a G_{\mu\nu}^a,
    \end{split}
\end{equation*}
in natural units. In \eqref{INTRO-L-QCD} $\gamma^\mu$ are the Dirac matrices; $\psi$ is the quark field; $\bar{\psi}=\psi^\dagger \gamma^0$ is the Dirac adjoint of $\psi$; $D_\mu$ is the gauge covariant derivative. It is equal to the regular derivative with an extra term $D_\mu = \partial_\mu + igT_aA_{\mu}^a$, where $A_{\mu}^a$ ($a=1,...,8$) is the covariant four-potential of the gluon field and $T_a$ are the so-called Gell-Mann matrices, which are representations of the SU(3) generators. And $g$ is the bare coupling constant of QCD. $m$ is the mass of the quark; $G^a_{\mu\nu}=\partial _{\mu }A_{\nu}^a-\partial _{\nu }A_{\mu }^a+gf^{abc}A_{\mu}^{b}A_{\nu}^{c}$ is the gluon field strength tensor, $a,b,c$ are indexes that run 1 to 8 and $f^{abc}$ are the structure constants of SU(3).
If we expand \eqref{INTRO-L-QCD} with the definition of the covariant derivative, a different version of the Lagrangian is revealed 
\begin{equation*}\tag{I.2}\label{INTRO-L-QCD-expanded}
    \mathscr{L}_{\text{QCD}} = \bar{\psi}(i\gamma^\mu \partial_\mu - m)\psi -g(\bar{\psi}\gamma^\mu T_a) A_\mu^a- \frac{1}{4} G_a^{\mu\nu} G^a_{\mu\nu},
\end{equation*}
where the first term corresponds to the description of a free field, the second one to the gluon-quark interaction, and the latter corresponds to the gluon-gluon interaction.\\
\begin{comment}
Noether's theorem guarantees that, given a symmetry group, there are some magnitudes or currents that are conserved under transformations from this group. In QCD, the are four conserved currents:
\begin{enumerate}[label=(\roman*)]
    \item The baryon current:
    \begin{equation}
        J^\mu_B = \sum_i\bar{\psi}_i\gamma^\mu\psi_i,
    \end{equation}
    where $i=u,d,c,s,t,b$ is the quark flavour. 
    \item The isospin current:
    \begin{equation}
        J^{\mu a}_I = \sum_{j=u,d}\bar{\psi}_j\gamma^\mu\frac{\tau^a}{2}\psi_j,
    \end{equation}
    where $\tau^a$ ($a=1,2,3$) are the Pauli matrices.
    \item The chiral current:
    \begin{equation}
        J^{\mu}_5 = \sum_k\bar{\psi}_k\gamma^\mu\gamma_5\psi_k,
    \end{equation}
    which is an axial-vector current and $k=$red, green, blue is the color charge.
    \item The color current:
    \begin{equation}
        J^{a\mu}_c = \sum_k\left(\bar{\psi}_k\gamma^\mu T^a\psi_k +f^{abc}A_b^\nu G^{\mu}_{c\nu}\right).
    \end{equation}
\end{enumerate}
They all yield to different conserved quantities, e.g. baryon number, isospin, color charge, etc. Therefore quarks and gluons are characterised by them. Specifically, the color charge indicate us how they interact with the strong force (the analog of electric charge in quantum electrodynamics).\\
\end{comment}

The Yang-Mills theory \cite{yang-mills} is a gauge theory based on a SU(N) symmetry group. Yang-Mills is only the $G_a^{\mu\nu} G^a_{\mu\nu}$ piece of the Lagrangian \eqref{INTRO-L-QCD-expanded}(there are no fermions). 
While a valid theory by the standards of rigor of physicists, a rigorous mathematical proof of the existence of such a theory is one of the \textit{The Millennium Prize} problems \cite{millennium-prize}.\\

\begin{figure}[h!]
    \centering
    \includegraphics[width=\textwidth]{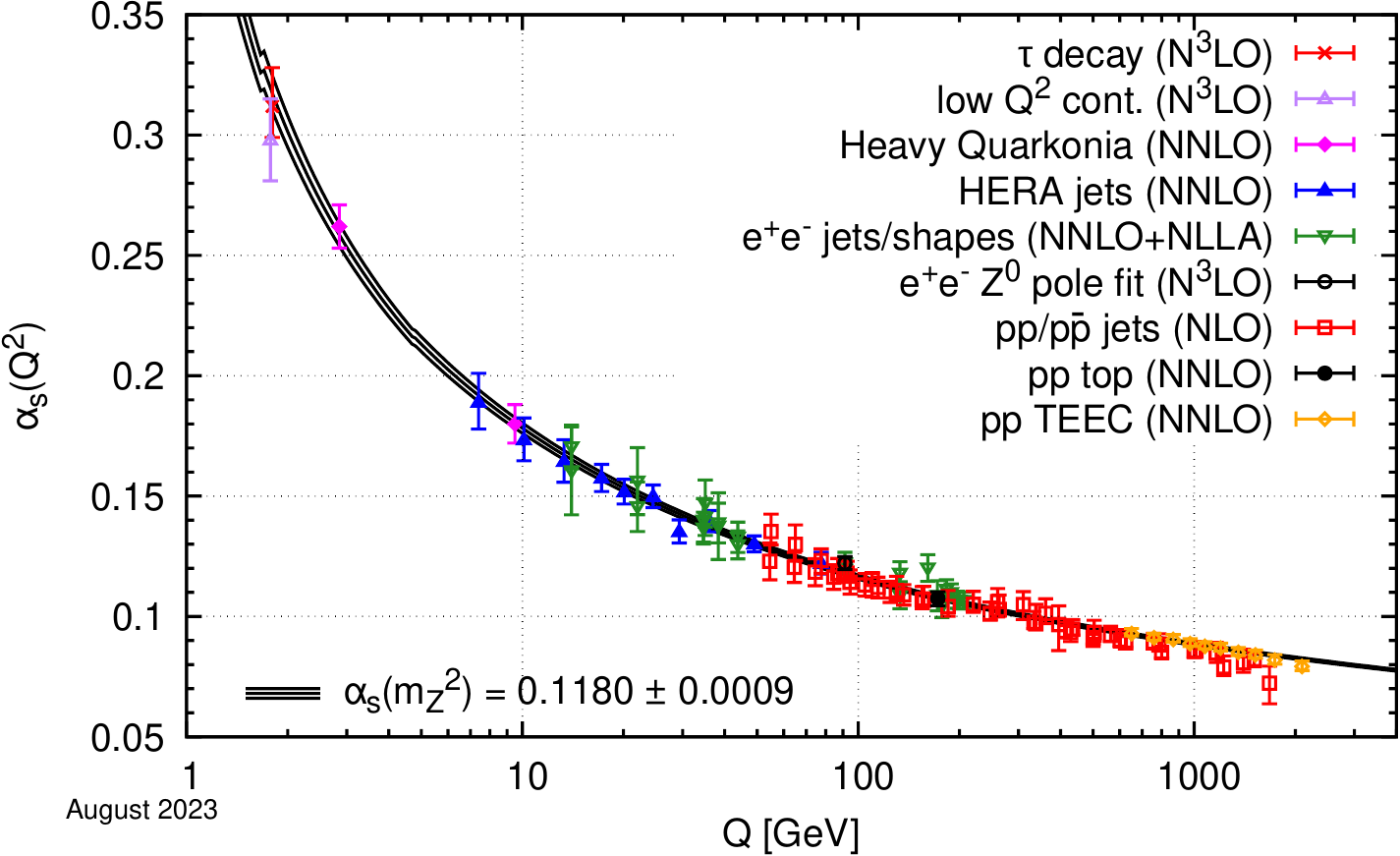}
    \caption{Summary of determinations of $\alpha_S$ as a function of the energy scale $Q$ provided in \cite{pdg-alpha-s}.}
    \label{fig:INTRO-alpha-strong}
\end{figure}

One of the important features of QCD, is that the running coupling constant
\begin{equation*}\tag{I.3}
    \alpha_S = \frac{g^2}{4\pi},
\end{equation*}
depends on the energy scale as shown in Figure \ref{fig:INTRO-alpha-strong}. 
Asymptotic freedom takes place when $\alpha_S\ll 1$, i.e., looking at Figure \ref{fig:INTRO-alpha-strong}, at large energy scales. It concerns a reduction in the strength of interactions between quarks and gluons. In this regime, we can obtain increasingly accurate approximations of the theory
by employing perturbation theory \cite{principles-qm}. It consists on approximating any interaction by an infinite series where each term consists of different Feynman diagrams \cite{peskins}. Each term in this series is proportional to $\alpha_S^\nu$ (for the leading order $\nu=0$, for the next to leading order $\nu=1$, etc.). The fact that $\alpha_S\ll 1$ is what guarantees that the series does not diverge for small values of $\alpha_S$, meaning that each contribution is smaller than the previous one. That is why the infinite series is truncated at some point, depending on the accuracy desired.
On the contrary, at low energy scales, $\alpha_S\sim 1$. This is known as color confinement. It states that, due to the force between two color charges remaining constant as they are separated, the energy increases until a quark–antiquark pair is spontaneously created, turning the initial hadron into a pair of quarks instead of isolating a color charge. This means that is impossible for quarks to exist freely in nature, we always find them confined in hadrons (e.g. proton, neutron, etc.). As $\alpha_S \sim 1$, the regime is non-perturbative. We therefore need other approaches in order to solve it. In this work, the aim is to study this regime with a lattice regularized Hamiltonian with a variational approach. Variational in the sense that, instead of computing an approximate value of the energy from the perturbation theory, we compute an estimate of the energy given by the variational method. This estimate provides a rigorous upper bound on the energy. Nevertheless, the variational method has disadvantages too, as previous information of the system that is studied is needed in order to propose a trial wavefunction that contains the physics of the system and that provides a useful upper bound of the energy. Because of that, neural networks are going to be used as trial wavefunctions, given that they have the capability of learning and reproducing complex patterns. 

\begin{table}[h!]
    \centering
    \begin{tabular}{| m{0.47\textwidth} | m{0.43\textwidth} |} 
    \hline
    \multicolumn{1}{|c|}{\textbf{non-Abelian Gauge theory}} & \multicolumn{1}{c|}{\textbf{$\Phi^4$ theory}} \\
    \hline
    \begin{adjustbox}{trim={2.225cm 2cm 3.25cm 16cm}, clip, scale=0.75}
    \includegraphics{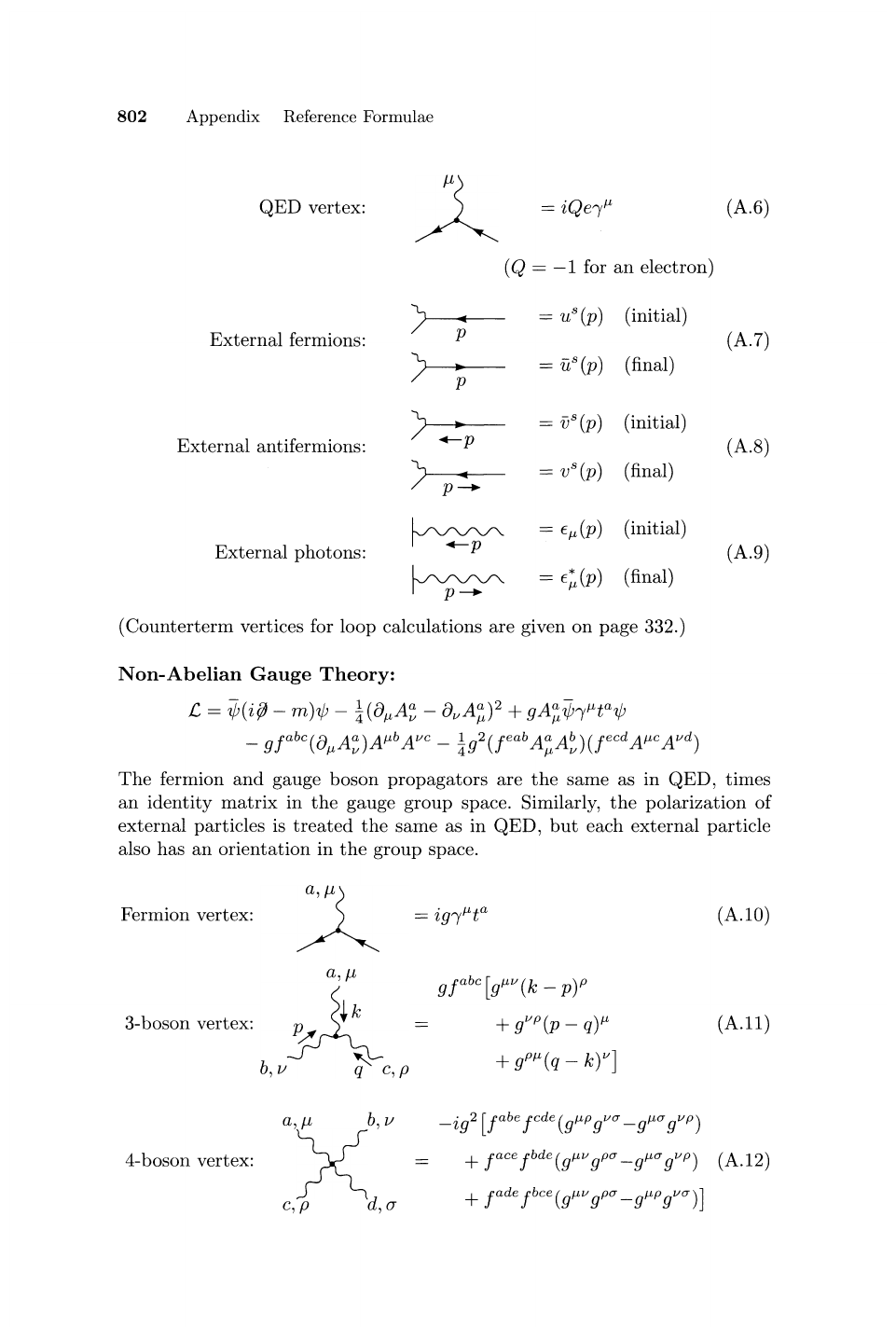}
    \end{adjustbox}
    & 
    \begin{adjustbox}{trim={3.5cm 10cm 3.3cm 13cm}, clip, scale=0.75}
    \includegraphics{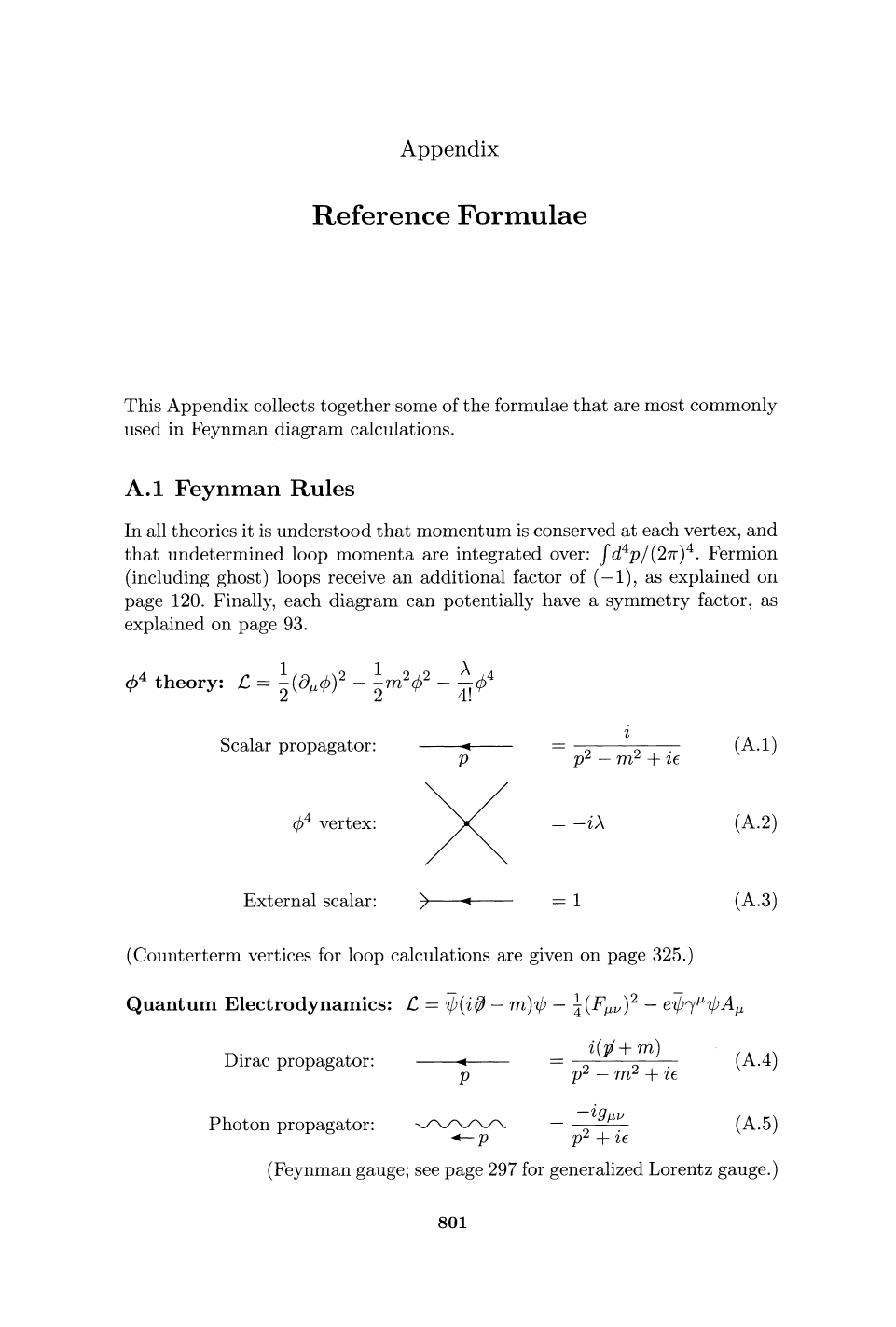}
    \end{adjustbox}
    \begin{adjustbox}{trim={3.5cm 7cm 3.3cm 16cm}, clip, scale=0.75}
    \includegraphics{scalar_diagrams.pdf}
    \end{adjustbox}
    \begin{adjustbox}{trim={3.5cm 8cm 3.3cm 14cm}, clip, scale=0.75}
    \includegraphics{scalar_diagrams.pdf}
    \end{adjustbox}
    \\
    \hline
    \end{tabular}
    \caption{Feynman diagrams for a non-Abelian Gauge theory and for a $\Phi^4$ theory with Lagrangian \eqref{INTRO-L-phi-4}. Obtained from \cite{peskins}.}
    \label{tab:INTRO-diagrams}
\end{table}
In Table \ref{tab:INTRO-diagrams} propagators are shown for a non-Abelian Gauge theory, like Yang-Mills theory, with Lagrangian \eqref{INTRO-L-QCD} and for a  $\Phi^4$ theory, which is a scalar field theory with Lagrangian
\begin{equation*}\tag{I.4}\label{INTRO-L-phi-4}
    \mathscr{L}_{\Phi^4} = \frac{1}{2}(\partial_\mu \Phi)^2 -\frac{1}{2}m^2\Phi^2- \lambda \Phi^4.
\end{equation*}
By comparing the Feynman rules of the non-Abelian gauge theory with the $\Phi^4$ theory shown in Table \ref{tab:INTRO-diagrams}, we can see similar topologies. So, in this work we construct a 'toy model' for the Yang-Mills theory. \\

Quantum mechanics can be viewed as a 0+1 dimensional quantum field theory. In the path integral approach, the expectation value of an observable $\hat{O}$ is
\begin{equation*}\tag{I.5}
    \braket{\hat{O}} = \frac{1}{\mathcal{Z}}\int D\Phi\hspace{1mm} O[\Phi] e^{iS[\phi]},
\end{equation*}
where $\mathcal{Z}$ is the partition function and $S[\Phi]$ is the action
\begin{equation*}\tag{I.6}\label{INTRO-QFT-action}
    S[\Phi] = \int d^{d}x \mathscr{L},
\end{equation*}
$d$ is the number of dimensions and $\mathscr{L}$ is the Lagrangian \eqref{INTRO-L-phi-4}. 
So, if we set $d=1$ (one time dimension and zero spatial dimensions), the action \eqref{INTRO-QFT-action} is
\begin{equation*}\tag{I.7}
    S(\Phi) = \int dt \mathscr{L} = \int dt \left( \frac{1}{2}\dot{\Phi}^2 -\frac{1}{2}m^2\Phi^2- \lambda \Phi^4\right),
\end{equation*} %\tag{I.8}
where $\dot{\Phi}$ is the time derivative of $\Phi$. The Hamiltonian is obtained by doing the Legendre transformation $\mathcal{H}=\dot{\Phi}\Pi-\mathscr{L}$
\begin{equation*}\tag{I.8}
   \mathcal{H} =\frac{1}{2}\hat{\Pi}^2 +\frac{1}{2}m^2\hat{\Phi}^2+ \lambda \hat{\Phi}^4.
\end{equation*}
where $\Pi=\dot{\Phi}$ is the canonical momenta. As we are in one dimension, there is only one field variable and one momentum variable, if we make the analogy of $\hat{\Phi} \to \hat{x}$ and $\hat{\Pi} \to \hat{p}$ we see that this Hamiltonian is the one of the anharmonic oscillator. This is why, in this this project, we start studying the quantum mechanics, and then we extrapolate it to a 3+1 quantum field theory.\\

%----------------------------------------------------------------------------------------
% STATE OF THE ART
%\chapter{\iflanguage{italian}{Stato dell'arte}{State of the art}}
%\section{\iflanguage{italian}{Titolo della sezione}{Section title}}

%\subsection{\iflanguage{italian}{Titolo del paragrafo}{Subsection title}}

%\lipsum[20] \cite{Resnick:03} \lipsum[5]

%\lipsum[40]
%Inline equation $\nabla\cdot{\bf B} = 0$.
%\lipsum[20]

%\begin{figure}[t]
%\centering
%\includegraphics[width=0.8\columnwidth]{esempio.pdf}
%\caption{Caption}
%\label{fig:esempio}
%\end{figure}

%Cf.\ Fig.~\ref{fig:esempio}.
%\lipsum[30]
%\begin{equation}
%f(z) = \oint \frac{f(\zeta)}{\zeta - z} d\zeta .
%\end{equation}
%\lipsum[10]
%-----------------------------------------------------------------------------------------
% CHAPTER 1
\chapter{Quantum Mechanics of One Particle}
\label{chap:I}
This chapter studies the harmonic and anharmonic oscillator systems. These systems are fundamental in quantum mechanics. We start by providing the solution of the harmonic oscillator using a power series solution. Afterwards, the variational method is introduced, along with its proof, procedure and some examples. Its importance relies on its capability of providing upper bounds on the energy of a system, which are of high utility when dealing with systems that do not have an exact solution. Furthermore, the chapter provides machinery for numerical differentiation and integration along with the gradient descent algorithm. This algorithm is a numerical technique used to obtain optimal parameters for trial wavefunctions, by performing numerical integration and differentiation, in order to produce an optimal variational energy of the system.

\section{One-dimensional Systems}
\subsection{Harmonic Oscillator}
The quantum harmonic oscillator mirrors its classical counterpart in quantum mechanics. Given that many smooth potentials can be effectively modeled as harmonic potentials near stable equilibrium points, it holds significant relevance in quantum mechanics. Notably, it stands out as one of the few quantum systems with an analytical solution. The Hamiltonian of a one-dimensional harmonic oscillator is
\begin{equation}\label{CH1-HO-hamiltonian}
    \begin{split}
        &\hat{H}=\frac{\hat{p}^2}{2m}+V(\hat{x}),\\
        &V(\hat{x})=\frac{1}{2}k\hat{x}^2 =\frac{1}{2}m\omega^2\hat{x}^2 = \frac{1}{2}\mu^2\hat{x}^2,
    \end{split}
\end{equation}
where $\hat{x}$ and $\hat{p}$ are the position and momentum operators respectively, $m$ is the mass of the particle,  and $k$ is the force constant. From the latter, we can define the angular frequency
\begin{equation}\label{CH1-HO-hamiltonian-angular-frec-def}
    \omega = \sqrt{\frac{k}{m}},
\end{equation}
and the characteristic stiffness
\begin{equation}\label{CH1-HO-hamiltonian-stiffness-def}
    \mu = \sqrt{k} =\omega\sqrt{m}.
\end{equation}
Aspects of quantum mechanics are determined by solutions of the Schrödinger equation. In one dimension, the time-dependent Schrödinger equation for this system is
\begin{equation}\label{CH1-HO-time-Schrodinger-eq}
    i\hbar \frac{\partial\Psi(x,t)}{\partial t} = \hat{H}\Psi(x,t),
\end{equation}
where $\Psi(x,t)$ is the wavefunction of the physical system. To separate the degrees of freedom in Eq. \eqref{CH1-HO-time-Schrodinger-eq}, it is often used the method of separation of variables. This involves assuming that the wavefunction 
$\Psi(x,t)$ can be written as a product of functions, one depending on the spatial coordinate and the other on the time variable
\begin{equation}\label{CH1-HO-psi-splitted}
    \Psi(x,t) = \Psi(x)\Phi(t).
\end{equation}
With that, now \eqref{CH1-HO-time-Schrodinger-eq} reads:
\begin{equation}\label{CH1-HO-time-Schrodinger-eq-splitted}
    i\hbar\Psi(x) \frac{d\Phi(t)}{d t} = \Phi(t)\left(-\frac{\hbar^2}{2m}\frac{d^2}{dx^2}+V(x)\right)\Psi(x),
\end{equation}
where the expression of the hamiltonian \eqref{CH1-HO-hamiltonian} has been used and also the fact that the operator $\hat{p}$ has the representation $-i\hbar \frac{d}{dx}$ in the position space. \\

In order to show that this representation is correct, we start by considering the commutation relation between the position and momentum operators and their actions on a test function $f(x)$:
\begin{equation}\label{CH1-HO-x-p-operators}
    \begin{split}
        \hat{x}f(x) &= xf(x),\\
        \hat{p}f(x) & = -i\hbar\frac{d f(x)}{dx},
    \end{split}
\end{equation}
so that the commutator of the two operators is
\begin{equation}\label{CH1-HO-x-p-f-commutator}
    \begin{split}
        [\hat{x},\hat{p}]f(x) &= \hat{x}\hat{p}f(x) - \hat{p}\hat{x}f(x) = x\left( -i\hbar\frac{d }{dx}\right)f(x) - \left(-i\hbar\frac{d}{dx}\right)xf(x)\\
        &=-i\hbar x\frac{d f(x)}{dx} + i\hbar f(x)+ i\hbar x\frac{d f(x)}{dx} = i\hbar f(x),
    \end{split}
\end{equation}
and we recover the commutation relation
\begin{equation}\label{CH1-HO-commutation-relations}
    [\hat{x},\hat{p}] = i\hbar.
\end{equation}
%This confirms that the momentum operator $\hat{p}$ can be represented as $-i\hbar \frac{d}{dx}$.\\

Now, dividing Eq. \eqref{CH1-HO-time-Schrodinger-eq-splitted} by $\Psi(x)\Phi(t)$, we obtain:
%that we have proved this, we are sure that \eqref{CH1-HO-time-Schrodinger-eq-splitted} is correct. Plus, it can be rewritten as
\begin{equation}\label{CH1-HO-time-Schrodinger-eq-splitted-separeated}
    i\hbar\frac{1}{\Phi(t)} \frac{d\Phi(t)}{d t} = \frac{1}{\Psi(x)}\left(-\frac{\hbar^2}{2m}\frac{d^2\Psi(x)}{dx^2}+V(x)\Psi(x)\right).
\end{equation}
Since the left side of this equation depends only on $t$ and the right side depends only on $x$, both sides must be equal to a constant, which we denote as $E$ (the energy eigenvalue). Thus, we are left with the time equation and the position equation
\begin{gather}\label{CH1-HO-time-equation}
    \frac{d\Phi(t)}{d t} = -i\frac{E}{\hbar}\Phi(t),\\\label{CH1-HO-positiom-equation}
    %i\hbar\frac{1}{\Phi(t)} \frac{d\Phi(t)}{d t} = E ,\\
    %\frac{1}{\Psi(x)}\left(-\frac{\hbar^2}{2m}\frac{d^2\Psi(x)}{dx^2}+V(x)\Psi(x)\right) = E.
    -\frac{\hbar^2}{2m}\frac{d^2\Psi(x)}{dx^2}+V(x)\Psi(x)=E\Psi(x).
\end{gather}
%For the time one, we can rewrite it as
%\begin{equation}
%    \frac{d\Phi(t)}{d t} = -i\frac{E}{\hbar}\Phi(t),
%\end{equation}
%where we know its solution is 
The solution of Eq. \eqref{CH1-HO-time-equation} is $\Phi(t)=e^{-i\frac{E}{\hbar}t}$. Consequently, the full solution of the time-dependent Schrödinger equation is the product of the spatial and time parts
\begin{equation}\label{CH1-HO-time-dependent-solution}
    \Psi(x,t) = \Psi(x)e^{-i\frac{E}{\hbar}t}.
\end{equation}
Therefore, in order to study the system, we can study the time-independent Schrödinger equation \eqref{CH1-HO-positiom-equation}
\begin{equation}\label{CH1-HO-Schrodinger-eq}
    \hat{H} \Psi(x) = E \Psi(x),
\end{equation}
%given by \eqref{CH1-HO-time-position-equations} and \eqref{CH1-HO-hamiltonian}
%\begin{equation}\label{CH1-HO-Schrodinger-eq-position-space}
    %-\frac{\hbar^2}{2m}\frac{d^2\Psi(x)}{dx^2}+\frac{1}{2}m
    %\omega^2x^2\Psi(x)=E\Psi(x),
%\end{equation}
and study its evolution in time by performing \eqref{CH1-HO-time-dependent-solution}.\\

Hence, we are interested now in solving \eqref{CH1-HO-positiom-equation} for $V(x) = \frac{1}{2}m\omega^2x^2$, which we can rewrite as
\begin{equation}\label{CH1-HO-Schrodinger-eq-position-space-rewritten}
    \frac{d^2\Psi(x)}{dx^2}+\left(\frac{2mE}{\hbar^2}-\frac{m^2w^2}{h^2}x^2\right)\Psi(x)=0.
\end{equation}
We do the following change of variables
\begin{equation}\label{CH1-HO-change-variables}
    y=\sqrt{\frac{mw}{\hbar}}x,
\end{equation}
so \eqref{CH1-HO-Schrodinger-eq-position-space-rewritten} translates to
\begin{equation}\label{CH1-HO-Schrodinger-eq-position-space-y}
    \frac{d^2\Psi(y)}{dy^2}+\left(\frac{2E}{\hbar w}-y^2\right)\Psi(y)=0.
\end{equation}
For very large values of $y$ (which can happen  if we have large values of $x$, $m$ or $w$), the term $\frac{2E}{\hbar\omega }$ is negligible in comparison to the $y^2$ term. Then Eq. \eqref{CH1-HO-Schrodinger-eq-position-space-y} transforms into
\begin{equation}\label{CH1-HO-Schrodinger-eq-position-space-y-negligible}
    \frac{d^2\Psi(y)}{dy^2}=y^2\Psi(y).
\end{equation}
Therefore, asymptotically ($y\to \infty$), $\Psi(y)\sim e^{-y^2/2}$, and we can write the general solution of the differential equation as:
%With this fact we can guess that $\Psi(y)$ will behave as $e^{-y^2/2}$. 
\begin{equation}\label{CH1-HO-solution}
    \Psi(y) = u(y)e^{-y^2/2},
\end{equation}
with second derivative:
\begin{equation}\label{CH1-HO-solution-second-derivative}
    \begin{split}
        \frac{d^2\Psi(y)}{dy^2}=\frac{d^2u(y)}{dy^2}e^{-y^2/2}-2y\frac{du(y)}{dy}e^{-y^2/2}+u(y)(-1+y^2)e^{-y^2/2}.
        %&=\frac{d}{dy}\left[\frac{du(y)}{dy}e^{-y^2/2}+u(y)(-y)e^{-y^2/2}\right]\\
        %&=\frac{d^2u(y)}{dy^2}e^{-y^2/2}+\frac{du(y)}{dy}(-y)e^{-y^2/2}+\frac{du(y)}{dy}(-y)e^{-y^2/2}+u(y)(-1+y^2)e^{-y^2/2} \\
    \end{split}
\end{equation}
If we make use of Eqs. \eqref{CH1-HO-solution} and \eqref{CH1-HO-solution-second-derivative} in \eqref{CH1-HO-Schrodinger-eq-position-space-y} we end up with
\begin{equation}\label{CH1-HO-solution-substitued}
    \begin{split}
        0&=\frac{d^2u(y)}{dy^2}e^{-y^2/2}-2y\frac{du(y)}{dy}e^{-y^2/2}+u(y)(-1+y^2)e^{-y^2/2}+\left(\frac{2E}{\hbar w}-y^2\right) u(y)e^{-y^2/2}\\
        %&=\frac{d^2u(y)}{dy^2}e^{-y^2/2}-2y\frac{du(y)}{dy}e^{-y^2/2}-u(y)e^{-y^2/2}+\frac{2E}{\hbar w}u(y)e^{-y^2/2}\\
        %&=\frac{d^2u(y)}{dy^2}e^{-y^2/2}-2y\frac{du(y)}{dy}e^{-y^2/2}+\left(\frac{2E}{\hbar w}-1\right)u(y)e^{-y^2/2}\\
        &=e^{-y^2/2}\left[\frac{d^2u(y)}{dy^2}-2y\frac{du(y)}{dy}+\left(\frac{2E}{\hbar w}-1\right)u(y)\right],
    \end{split}
\end{equation}
where the factor $e^{-y^2/2} \neq 0$, so the term in brackets in \eqref{CH1-HO-solution-substitued} must be zero and we are left with a differential equation of second order in $u(y)$
\begin{equation}\label{CH1-HO-diff-eq-u}
    \frac{d^2u(y)}{dy^2}-2y\frac{du(y)}{dy}+\left(\frac{2E}{\hbar w}-1\right)u(y)=0.
\end{equation}
This type of differential equation can be solved with a power series as a solution. We are going to consider on one hand the even power series and on the other hand, the odd one \cite{ho-solutionary}. This separation of the even and odd solutions can be done as long as the Hamiltonian and the parity operator commute and, recalling the spectral theorem of quantum mechanics \cite{principles-qm}, this means that they both share the same basis. Therefore, each term of the basis can be labeled by their energy and parity.\\

So, we want to prove that the parity operator and the Hamiltonian commute for a general function $f(x)$:
\begin{equation}\label{CH1-HO-hamiltonian-parity-general}
    \begin{split}
        \hat{H}\hat{P}f(x) &= \hat{H}f(-x) = \left( -\frac{\hbar^2}{2m}\frac{d^2}{dx^2}+V(x)\right)f(-x) = -\frac{\hbar^2}{2m}\frac{d^2f(-x)}{dx^2}+V(x)f(-x), \\
        \hat{P}\hat{H}f(x) & = \hat{P}\left( -\frac{\hbar^2}{2m}\frac{d^2}{dx^2}+V(x)\right)f(x) =\hat{P}\left(-\frac{\hbar^2}{2m}\frac{d^2f(x)}{dx^2}+V(x)f(x)\right) \\ &= -\frac{\hbar^2}{2m}\frac{d^2f(-x)}{dx^2}+V(-x)f(-x).
    \end{split}
\end{equation}
As long as $V(x)$ is symmetric (i.e $V(x)=V(-x)$), which holds in the case of the harmonic oscillator \eqref{CH1-HO-hamiltonian} (the potential has only even powers of $x$), both expressions in \eqref{CH1-HO-hamiltonian-parity-general} are equal. Thus, both operators commute
\begin{equation}\label{CH1-HO-commutation-hamiltonian-parity-general}
    \left[ \hat{H}, \hat{P}\right] = \hat{H}\hat{P} - \hat{P}\hat{H} = 0,
\end{equation}
and we can split the solution of \eqref{CH1-HO-diff-eq-u} into even and odd power series, allowing us to study both sets independently. 
% ----------------------------------------
\subsubsection{Even Solutions}
%Starting with the even solutions:
Eq. \eqref{CH1-HO-diff-eq-u} for the even solutions, $u_+(y)=\sum_{n=0}^\infty c_{2n}y^{2n}$, reads:
\begin{comment}
\begin{equation}\label{CH1-HO-solution-u-even-powers}
    %u_+(y)=\sum_{n=0}^\infty c_{2n}y^{2n},
\end{equation}
with their first and second derivatives being 
\begin{equation}\label{CH1-HO-solution-u-even-powers}
    \begin{split}
        \frac{du_+(y)}{dy}&=\sum_{n=0}^\infty (2n)c_{2n}y^{2n-1},\\
        \frac{d^2u_+(y)}{dy^2}&=\sum_{n=0}^\infty (2n)(2n-1)c_{2n}y^{2n-2},
    \end{split}
\end{equation}
and replacing them in \eqref{CH1-HO-diff-eq-u} we get 
\end{comment}
\begin{equation}\label{CH1-HO-eq-even-series-no-renamed}
    \begin{split}
        0&=\sum_{n=0}^\infty (2n)(2n-1)c_{2n}y^{2n-2}-2\sum_{n=0}^\infty (2n) c_{2n}ny^{2n}+\left(\frac{2E}{\hbar w}-1\right)\sum_{n=0}^\infty c_{2n}y^{2n}\\
        &=\sum_{n=0}^\infty (2n)(2n-1)c_{2n}y^{2n-2}+\sum_{n=0}^\infty\left(\frac{2E}{\hbar w}-1-4n\right) c_{2n}y^{2n}.
    \end{split}
\end{equation}
If we rename the dummy index $n$ in the first term as $n+1$ (i.e., $0 \longrightarrow 1$, $\infty \longrightarrow \infty$)
\begin{comment}
\begin{equation}\label{CH1-HO-eq-even-series-renaming}
    \begin{split}
        &n \longrightarrow n+1,\\
        &0 \longrightarrow 1,\\
        & \infty \longrightarrow \infty,
    \end{split}
\end{equation}
\end{comment}
we obtain
\begin{equation}\label{CH1-HO-eq-even-series-renamed}
    \begin{split}
        0&=\sum_{n=1}^\infty (2n+1)(2n+2)c_{2n+2}y^{2n}+\sum_{n=0}^\infty\left(\frac{2E}{\hbar w}-1-4n\right) c_{2n}y^{2n}\\
        &=\sum_{n=1}^\infty (2n+1)(2n+2)c_{2n+2}y^{2n}+\left(\frac{2E}{\hbar w}-1\right)c_0+\sum_{n=1}^\infty\left(\frac{2E}{\hbar w}-1-4n\right) c_{2n}y^{2n}\\
        &=\sum_{n=1}^\infty \left[(2n+1)(2n+2)c_{2n+2}+ \left(\frac{2E}{\hbar w}-1-4n\right)c_{2n}\right]y^{2n}+\left(\frac{2E}{\hbar w}-1\right)c_0,
    \end{split}
\end{equation}
where we are left with two terms, that both need to be zero separately so that the equation is satisfied.
%\begin{itemize}
%The left term, in order to be zero, the summation terms need to be zero for all values of $y$, consequently, the coefficient needs to be zero
\begin{equation}\label{CH1-HO-eq-even-series-pre-recursion}
    (2n+1)(2n+2)c_{2n+2}+ \left(\frac{2E}{\hbar w}-1-4n\right)c_{2n} =0 \hspace{0.5cm} \forall n,
\end{equation}
which lead us to the recursion relation for even states
\begin{equation}\label{CH1-HO-eq-even-series-recursion}
    c_{2n+2}=\frac{1+4n-\frac{2E}{\hbar w}}{(2n+1)(2n+2)}c_{2n},
\end{equation}
%On the other hand, we need the right term in \eqref{CH1-HO-eq-even-series-renamed} to be zero, which comes from
and extracting the term of $n=0$ from one of the summations and allow us to find the energy 
\begin{equation}\label{gs1}
    \frac{2E}{\hbar w}-1 = 0 \longrightarrow E_{2n}\big|_{n=0} = \frac{1}{2}\hbar w,
\end{equation}
%\end{itemize}
which corresponds to the lowest energetic state for the even solution, which corresponds to the ground state. Actually, if we set this energy into the recursion relation \eqref{CH1-HO-eq-even-series-recursion} and make $n=0$, we see that all coefficients $c_{2n}$ will be zero apart from the ground state one, $c_0$, which is consistent with the fact the energy introduced is the ground state one.
% ----------------------------------------
\subsubsection{Odd Solutions}
For the odd powers, $u_-(y)=\sum_{n=0}^\infty c_{2n+1}y^{2n+1}$, we can do an analog derivation, leading to
\begin{comment}
\begin{gather}
    u_-(y)=\sum_{n=0}^\infty c_{2n+1}y^{2n+1},\\
    \frac{du_-(y)}{dy}=\sum_{n=0}^\infty (2n+1)c_{2n+1}y^{2n},\\
    \frac{d^2u_-(y)}{dy^2}=\sum_{n=0}^\infty (2n)(2n+1)c_{2n+1}y^{2n-1}.
\end{gather}
\end{comment}
%and the equation \eqref{CH1-HO-diff-eq-u} reads as
\begin{equation}
    \sum_{n=0}^\infty (2n)(2n+1)c_{2n+1}y^{2n-1}+\sum_{n=0}^\infty\left(\frac{2E}{\hbar w}-1-2(2n+1)\right) c_{2n+1}y^{2n+1}=0.
\end{equation}
We do the same renaming of dummy indices $n \longrightarrow n+1$ ($0 \longrightarrow 1$ and $\infty \longrightarrow \infty$),
\begin{comment}
\begin{equation}
    \begin{split}
        &n \longrightarrow n+1,\\
        &0 \longrightarrow 1,\\
        & \infty \longrightarrow \infty,
    \end{split}
\end{equation}
\end{comment}
we achieve to:
\begin{equation}\label{CH1-HO-eq-odd-series-renamed}
    \sum_{n=1}^\infty \left[(2n+2)(2n+3)c_{2n+3}+ \left(\frac{2E}{\hbar w}-3-4n\right)c_{2n+1}\right]y^{2n+1}+\left(\frac{2E}{\hbar w}-3\right)=0,
\end{equation}
where, as before, we are left with two terms that need to be equal to zero.
%\begin{itemize}
    %\item When we require the left term to be zero for all values of $y$ we obtain the recursion relation for the odd powers
\begin{equation}\label{CH1-HO-eq-odd-series-recursion}
    \begin{split}
        (2n+2)(2n+3)&c_{2n+3}+ \left(\frac{2E}{\hbar w}-3-4n\right)c_{2n+1}=0,\\
        c_{2n+3}&=\frac{3+4n-\frac{2E}{\hbar w}}{(2n+2)(2n+3)}c_{2n+1}.
    \end{split}
\end{equation}
%\item Whereas, while setting the right term in \eqref{CH1-HO-eq-odd-series-renamed} to zero, we obtain the lowest energetic level for the odd solutions, which corresponds to the first excited state
and
\begin{equation}\label{gs1}
    \frac{2E}{\hbar w}-3 = 0 \longrightarrow E_{2n+1}\big|_{n=0} = \frac{3}{2}\hbar w.
\end{equation}
%\end{itemize}
Analogously as for the even solution, if we set this energy into the recursion relation \eqref{CH1-HO-eq-odd-series-recursion} and set $n=0$, we see that all coefficients $c_{2n+1}$ will be zero apart from the first one, $c_1$, which is consistent with the fact the energy introduced is the first excited state one.
% ----------------------------------------
\subsubsection{General Solution}
Gathering both solutions we obtain the wavefunction of the harmonic oscillator \eqref{CH1-HO-solution} 
\begin{equation}\label{CH1-H0-gen-sol-u}
    \begin{split}
        \Psi(x) = u(x)e^{-\frac{mw}{2\hbar}x^2} = e^{-\frac{mw}{2\hbar}x^2}\sum_{n=0}^\infty c_n y^n,
    \end{split}
\end{equation}
where the even and odd coefficients $c_n$ are generated recursively and independently
\begin{equation}\label{CH1-HO-gen-sol-recursion-relations}
    \begin{split}
        c_{2n+2}&=\frac{1+4n-\frac{2E}{\hbar w}}{(2n+1)(2n+2)}c_{2n},\\
        c_{2n+3}&=\frac{3+4n-\frac{2E}{\hbar w}}{(2n+2)(2n+3)}c_{2n+1}.
    \end{split}
\end{equation}
Regarding the spectrum, the energies for the even and the odd solutions merge as
\begin{equation}\label{CH1-HO-gen-sol-energy}
    E_n = \hbar\omega\left(n+\frac{1}{2}\right).
\end{equation}
\begin{comment}
\begin{equation}\label{CH1-HO-gen-sol-energy-spectrum}
\begin{split}
   E_{2n} &= \hbar\omega \left( 2n +\frac{1}{2}\right),\\
   E_{2n+1} &= \hbar\omega \left( 2n +1 +\frac{1}{2}\right) = \hbar\omega \left( 2n +\frac{3}{2}\right).   
\end{split}
\end{equation}
\end{comment}
Depending on the state that the system is found, it will have a particular energy \eqref{CH1-HO-gen-sol-energy} which, putting in \eqref{CH1-HO-gen-sol-recursion-relations}, there will be a point that one coefficient will be zero and, as they are generated iteratively, the following ones too, cutting the infinite series  \eqref{CH1-H0-gen-sol-u}. Specifically, if the system is found in the state $n$, the series is truncated at the point where contributions from higher excited states of $n$ become zero.\\

Finally, we rewrite the solution in terms of the Hermite polynomials \cite{principles-qm} 
\begin{equation}\label{CH1-HO-gen-sol-w-hermite-polynomials}
    \Psi_n(x)=\frac{1}{\sqrt{2^n \hspace{1mm}n!}}\left( \frac{mw}{\pi\hbar}\right)^{1/4}e^{-\frac{mw}{2\hbar}x^2}H_n\left( \sqrt{\frac{mw}{\hbar}}x\right),
\end{equation}
where the two first factors are due to the normalisation of the wavefunction and
\begin{equation}\label{CH1-HO-hermite-polynomials}
    H_n(z)=(-1)^n e^{z^2}\frac{d^n}{dz^n}(e^{-z^2}),
\end{equation}
so that 
\begin{equation}\label{CH1-HO-hermite-polynomials-examples}
    \begin{split}
        H_0(z)&=1,\\
        H_1(z)&=2z, \\
        H_2(z)&=-2+4z^2,\\
        H_3(z)&=-12z+8z^3,\\
        &...
    \end{split}
\end{equation}
%The wavefunction can be rewritten in terms of these polynomials
\begin{comment}
Meanwhile, if we merge both energy spectrum in \eqref{CH1-HO-gen-sol-energy-spectrum} we obtain
\begin{equation}\label{CH1-HO-gen-sol-energy}
    \boxed{E_n = \hbar\omega\left(n+\frac{1}{2}\right)}.
\end{equation} 
\end{comment}
%With the first four Hermite polynomials \eqref{CH1-HO-hermite-polynomials-examples} we can construct the below table:
\begin{table}[h]
    \centering
    \renewcommand{\arraystretch}{1.5}
    \begin{tabular}{|c|c|c|c|}\hline
         $n$ & $\pi$ & $\Psi_n(x)$ & $E_n$\\ \hline\hline
         0 & $+1$& $\left( \frac{mw}{\pi\hbar}\right)^{1/4}e^{-\frac{mw}{2\hbar}x^2}$ & $\frac{1}{2}\hbar\omega$ \\ 
         1 & $-1$& $\frac{\sqrt{2}}{\pi^{1/4}}\left( \frac{mw}{\hbar}\right)^{3/4}xe^{-\frac{mw}{2\hbar}x^2}$ & $\frac{3}{2}\hbar\omega$ \\ 
         2 & $+1$& $\left( \frac{mw}{\pi\hbar}\right)^{1/4} \frac{1}{\sqrt{2}}\left(\frac{2m\omega}{\hbar}x^2-1\right)e^{-\frac{mw}{2\hbar}x^2}$ & $\frac{5}{2}\hbar\omega$ \\ 
         3 & $-1$& $\frac{1}{\pi^{1/4}}\left( \frac{mw}{\hbar}\right)^{3/4} \frac{1}{\sqrt{3}}\left(\frac{2m\omega}{\hbar}x^3-3x\right)e^{-\frac{mw}{2\hbar}x^2}$ & $\frac{7}{2}\hbar\omega $ \\ \hline
         \multicolumn{4}{|c|}{$\vdots$} \\\hline
    \end{tabular}
    \caption{Parities ($\pi$), wavefunctions and energies for the ground state and three first excited states. }
    \label{tab:CH1-HO-gen-sol-wf-energy-examples}
\end{table}
% ------------------------------------------------
\subsection{Anharmonic Oscillator}
\label{subsec:AHO}
In quantum mechanics, an anharmonic oscillator refers to a system where the potential energy is not just a simple quadratic function of the position from equilibrium, as it is in a harmonic oscillator. Instead, it includes additional terms like cubic or quartic powers of this variable. These additional terms alters the behavior of the oscillator significantly.\\

The system can be studied as a perturbation in the harmonic oscillator potential \eqref{CH1-HO-hamiltonian}:
\begin{equation}\label{CH1-AHO-hamiltonian}
    \begin{split}
        \hat{H}&=\frac{\hat{p}^2}{2m}+\frac{1}{2}\mu^2\hat{x}^2 +\lambda W(\hat{x}),\\
        W&(\hat{x}) = \hat{x}^4,
    \end{split}
\end{equation}
where $W(\hat{x})$ is the anharmonic contribution to the potential, which we choose to be quartic in order to keep the total potential symmetric, and $\lambda$ represents the magnitude of the anharmonic term in the potential whose units are $[\lambda] = [E][l]^{-4}$. By varying it, we can examine how the system behaves under different levels of perturbation, from the unperturbed (harmonic) case when $\lambda = 0$ to the perturbed (anharmonic) case when $\lambda > 0$.\\

The Schrödinger equation for an anharmonic oscillator written in the position space is
\begin{equation}\label{CH1-AHO-Schrodinger-eq-position-space}
    -\frac{\hbar^2}{2m}\frac{d^2\Psi(x)}{dx^2}+\left(\frac{1}{2}\mu^2x^2+\lambda x^4\right)\Psi(x)=E\Psi(x).
\end{equation}
%in contrast to the harmonic oscillator one \eqref{CH1-HO-Schrodinger-eq-position-space}.\\
Unlike harmonic oscillators, where energy levels are evenly spaced, those of an anharmonic oscillator are not uniformly distributed. This uneven spacing leads to more complex spectra and diverse spacing between energy levels, making the system more intricate to analyze. \\

As a consequence, understanding anharmonic oscillators often involves perturbation theory, particularly when the additional terms are relatively small compared to the dominant quadratic term. Perturbative results of the anharmonic oscillator have been obtained in Ref. \cite{Bender}, where the ground state energy of this system is given:
\begin{equation}\label{CH1-AHO-PT-benderwu-GSE}
    E_0(\lambda) = \frac{1}{2} +\sum_{n=1}^\infty  A_n \lambda^n,
\end{equation}
with $A_n$ tabulated up to $n=75$. The first nine terms are
\begin{equation}\label{CH1-AHO-PT-benderwu-GSE-A}
    \begin{split}
        A_1 &= 3/4, \\
        A_2 &= -21/8, \\
        A_3 &= 333/16, \\
        A_4 &= -30885/128, \\
        A_5 &= 916731/256, \\
        A_6 &= -65518401/1024, \\
        A_7 &= 2723294673/2048, \\
        A_8 &= -1030495099053/32768, \\
        A_9 &= 54626982511455/65536.
    \end{split}
\end{equation}
This is an asymptotic series: for a fixed value of lambda, there is one order in which the correction is bigger than the previous one and so on, making the series to diverge. Therefore, we need to cut this series such that we exclude all these divergent terms. \\

In order to find at which order of perturbation theory we should cut, we impose that each upper order contribution should be smaller than the previous one:
\begin{equation}\label{CH1-AHO-PT-benderwu-convergence}
    |\lambda^{n+1} E_0^{(n+1)}| < |\lambda^n E_0 ^{(n)}| \rightarrow \lambda < \left|\frac{E_0 ^{(n)}}{E_0 ^{(n+1)}}\right| = \left|\frac{A_n}{A_{n+1}}\right|,
\end{equation}
giving us a constraint which determines the maximum value of $\lambda$:
\begin{equation}\label{CH1-AHO-PT-benderwu-lambda-max}
    \lambda_{\text{max}} =  \left|\frac{A_n}{A_{n+1}}\right|,
\end{equation}
so that adding the $n+1$ term would not diverge.\\

In Table \ref{tab:CH1-AHO-pert_upper_lambda} we show the maximum value that $\lambda$ may take so that the perturbation series up to order $n+1$ (included) is convergent.
\begin{table}[h!]
    \centering
    \begin{tabular}{|c|c|} \hline
        $n+1$ & $\lambda_{\text{max}}$ \\ \hline \hline
         1 & 0.6667 \\ 
         2 & 0.2857 \\ 
         3 & 0.1261 \\ 
         4 & 0.0863 \\ 
         5 & 0.0674 \\ 
         6 & 0.0560 \\ 
         7 & 0.0481 \\ 
         8 & 0.0423 \\ 
         9 & 0.0377 \\ \hline
    \end{tabular}
    \caption{Values $\lambda_{\text{max}}$ for adding the $n+1$ order to the perturbative series.}
    \label{tab:CH1-AHO-pert_upper_lambda}
\end{table}
These are the results for perturbation theory, which is an approximate theory, as you have to truncate the series at tome point. However, that is not the case for the variational method, which is the approach that is going to be studied in this work.
%---------------------------------------------------------
\section{Variational Method}
The variational method is a non-perturbative technique in quantum mechanics used to estimate the ground state energy of a quantum system. 
Formally, if $\Psi_\alpha$ is any normalizable wavefunction parameterized by $\alpha$, then:
\begin{equation}\label{CH1-VM-theorem}
    E[\Psi_\alpha] = \frac{\braket{\Psi_\alpha | \hat{H} | \Psi_\alpha}}{\braket{\Psi_\alpha | \Psi_\alpha}} \geq E_0.
\end{equation}
%---------------------------
\subsection{Proof of the Variational Method}
The proof of this method can be found in Ref. \cite{principles-qm}, which goes as following:
\begin{itemize}
    \item Let $\Psi_\alpha$ be a trial wavefunction. Assume $\Psi_\alpha$ is normalized, i.e., $\langle \Psi_\alpha | \Psi_\alpha \rangle = 1$ (if $\Psi_\alpha$ is not normalized, we can normalize it without loss of generality).

    \item Let $\Psi_0$ be the true ground state wavefunction of the Hamiltonian $\hat{H}$ with the corresponding ground state energy $E_0$. The Hamiltonian $\hat{H}$ has eigenstates $\Psi_n$ with corresponding eigenvalues $E_n$ such that
    \begin{equation}
    \hat{H} \Psi_n = E_n \Psi_n,
    \end{equation}
    with $E_0 \leq E_1 \leq E_2 \leq \ldots$

    \item We can expand the trial wavefunction $\Psi_\alpha$ in terms of the complete set of eigenstates $\{\Psi_n\}$ of $\hat{H}$
    \begin{equation}
    \Psi_\alpha = \sum_{n} c_n \Psi_n,
    \end{equation}
    where $c_n = \langle \Psi_n | \Psi_\alpha \rangle$. Since $\Psi_\alpha$ is normalized, we have
    \begin{equation}\label{CH2-VM-PROOF-norm-cond}
    \sum_{n} |c_n|^2 = 1.
    \end{equation}

    \item The expectation value of the Hamiltonian $\hat{H}$ with respect to $\Psi_\alpha$ is
    \begin{equation}
    \langle \Psi_\alpha | \hat{H} | \Psi_\alpha \rangle = \left\langle \sum_{n} c_n \Psi_n \bigg| \hat{H} \bigg| \sum_{m} c_m \Psi_m \right\rangle.
    \end{equation}

    \item Using the linearity of the inner product and the fact that the $\Psi_n$ are eigenstates of $\hat{H}$, i.e. they form an orthonormal basis ($\braket{\Psi_n|\Psi_m}=\delta_{nm}$), we get
    \begin{equation}
    \langle \Psi_\alpha | \hat{H} | \Psi_\alpha \rangle = \sum_{n} |c_n|^2 E_n.
    \end{equation}

    \item  Since $E_0 \leq E_n$ for all $n$, we have
    \begin{equation}
    \langle \Psi_\alpha | \hat{H} | \Psi_\alpha \rangle = \sum_{n} |c_n|^2 E_n \geq \sum_{n} |c_n|^2 E_0 = E_0,
    \end{equation}
    where we used the normalization condition \eqref{CH2-VM-PROOF-norm-cond}.

    \item Therefore, it has been shown that for any normalized trial wavefunction $\Psi_{\alpha}$,
    \begin{equation}
        \langle \Psi_{\alpha} | \hat{H} | \Psi_{\alpha} \rangle \geq E_0.
    \end{equation}
    %proving the variational principle, which states that the expectation value of the Hamiltonian with respect to any trial wavefunction is always an upper bound to the true ground state energy $E_0$.
\end{itemize}
This method is based on the variational principle, which states that for any trial wavefunction $\Psi_\alpha$ or \textit{ansatz}, the expectation value of the Hamiltonian $\hat{H}$ is an upper bound to the true ground state energy $E_0$.
% DIAGRAM?
%---------------------------
\subsection{Procedure of the Variational Method}
\begin{enumerate}[label=\mylabel] % Use (i), (ii), (iii), ...
    \item First, we select a trial wavefunction $\Psi_\alpha$ that depends on one or more parameters $\alpha$. The trial wavefunction must be normalizable, i.e., it must satisfy the condition
    \begin{equation}\label{CH1-VM-normalization}
        \braket{\Psi_\alpha | \Psi_\alpha} = \int |\Psi_\alpha(\tau)|^2 \, d\tau < \infty,
    \end{equation}
    where $\tau$ are the variables of the representation (spatial coordinates or momentum coordinates).

    \item Next, we calculate the expectation value of the Hamiltonian with respect to the trial wavefunction
    \begin{equation}\label{CH1-VM-energy}
        E[\Psi_\alpha] = \frac{\braket{\Psi_\alpha | \hat{H} | \Psi_\alpha}}{\braket{\Psi_\alpha | \Psi_\alpha}}.
    \end{equation}
    This involves evaluating the integrals
    \begin{equation}\label{CH1-VM-integrals}
        \braket{\Psi_\alpha | \hat{H} | \Psi_\alpha} = \int \Psi_\alpha^*(\tau) H(\tau) \Psi_\alpha(\tau) \, d\tau \quad \text{and} \quad \braket{\Psi_\alpha | \Psi_\alpha} = \int |\Psi_\alpha(\tau)|^2 \, d\tau.
    \end{equation}

    \item We then vary the parameters $\alpha$ to find the set that minimizes the expectation value of the Hamiltonian $E[\Psi_\alpha]$. Therefore we need to solve
    \begin{equation}\label{CH1-VM-derivative}
        \frac{\partial E[\Psi_\alpha]}{\partial \alpha}\bigg|_{\alpha^*} = 0,
    \end{equation}
    to find the optimal parameters $\alpha^*$.

    \item The minimized expectation value $E[\Psi_{\alpha^*}]$ provides an upper bound to the ground state energy $E_0$. The closer the trial wavefunction $\Psi_\alpha$ is to the true ground state wavefunction, the closer is the upper bound to the true ground state energy $E_0$.
\end{enumerate}
%---------------------------
\subsection{Examples}
\subsubsection{Anharmonic Oscillator}
In Ref. \cite{Barnes} a simple trial wavefunction is suggested for an anharmonic oscillator \eqref{CH1-AHO-hamiltonian} with $\lambda > 0$:
\begin{equation}\label{CH1-VM-AHO-ansatz}
    \Psi_\alpha(x)=\left( \frac{\alpha}{\pi}\right)^{1/4}e^{-\alpha x^2/2},
\end{equation}
where $\alpha$ is the single variational parameter.\\

First of all, we need to compute the norm of the ansatz:
\begin{equation}\label{CH1-VM-AHO-WF-norm}
    \begin{split}
        \braket{\Psi_\alpha|\Psi_\alpha}&=\int_{-\infty}^\infty dx \braket{\Psi_\alpha|x}\braket{x|\Psi_\alpha}=\int_{-\infty}^\infty \Psi_\alpha(x)^*\Psi_\alpha(x)dx \\
        &%=\int_{-\infty}^\infty\left( \frac{\alpha}{\pi}\right)^{1/4}e^{-\alpha x^2/2}\left( \frac{\alpha}{\pi}\right)^{1/4}e^{-\alpha x^2/2}dx 
        =\left( \frac{\alpha}{\pi}\right)^{1/2}\int_{-\infty}^\infty e^{-\alpha x^2}dx=\left( \frac{\alpha}{\pi}\right)^{1/2} \left( \frac{\pi}{\alpha}\right)^{1/2} = 1,
    \end{split}
\end{equation}
which is already normalised. In the first step we have used the completeness relation in the position representation \eqref{A1-identities-completeness-relation-space} and, in the last one we have used \eqref{A1-identities-gaussian-norm} taken from Ref. \cite{Schaum}.\\

In order to compute the variational energy, we need to compute the numerator in \eqref{CH1-VM-energy}:
\begin{equation}\label{CH1-VM-AHO-WF-energy}
    E[\Psi_\alpha] = E (\alpha) =\frac{\braket{\Psi_\alpha | \hat{H} | \Psi_\alpha}}{\braket{\Psi_\alpha | \Psi_\alpha}} = \frac{\braket{\Psi_\alpha | \hat{H} | \Psi_\alpha}}{1} =\frac{1}{4}\left( \alpha + \frac{\mu^2}{\alpha}\right)+\frac{3}{4}\frac{\lambda }{\alpha^2},
\end{equation}
where \eqref{CH1-VM-AHO-WF-norm} has been used and the bracket $\braket{\Psi_\alpha | \hat{H} | \Psi_\alpha}$ is computed in \eqref{A1-aho-braket}, using the fact that all integrands are even, and the properties \eqref{A1-identities-gaussian-norm}- \eqref{A1-identities-gaussian-x-integral}, taken also from Ref. \cite{Schaum}.\\

Now we can compute the derivative of the energy:
\begin{equation}\label{CH1-VM-AHO-WF-energy-derivative}
    \begin{split}
        \frac{dE(\alpha)}{d\alpha}=\frac{1}{4}\left(1 - \frac{\mu^2}{\alpha^2}\right)-\frac{3}{2}\frac{\lambda }{\alpha^3}.
    \end{split}
\end{equation}
and by imposing \eqref{CH1-VM-derivative}, we obtain
\begin{comment}
\begin{equation}\label{CH1-VM-AHO-WF-energy-derivative-zero}
    \begin{split}
         &0=\frac{dE(\alpha)}{d\alpha}\bigg|_{\alpha^*}=\frac{1}{4}\left(1 - \frac{\mu^2}{\alpha^*^2}\right)-\frac{3}{2}\frac{\lambda }{\alpha^*^3},\\
        %&\alpha^3 - \mu^2\alpha-6\lambda  = 0,\\
        %&\alpha^3 - \mu^2\alpha = 6\lambda ,\\
        %&\alpha(\alpha^2 - \mu^2) = 6\lambda ,\\
        %&\alpha^2 - \mu^2 = \frac{6\lambda }{\alpha},\\
        &\alpha^*^2  = \mu^2+ \frac{6\lambda }{\alpha^*} ,
    \end{split}
\end{equation}
\end{comment}
the optimal variational parameters
\begin{equation}\label{CH1-VM-AHO-WF-optimal-alphas}
    \alpha^* = \left( \mu^2+ \frac{6\lambda }{\alpha^*}\right)^{1/2},
\end{equation}
which can be obtained by employing the iterative method. We have chosen the positive solution of $\alpha$. Otherwise, the exponentials involved in the calculation of \eqref{CH1-VM-AHO-WF-energy} would diverge when $x\rightarrow \infty$, and our solution too.\\

If we set $\lambda=0$, we recover the harmonic oscillator solution
\begin{equation}\label{CH1-VM-AHO-WF-ho-recovery}
    \begin{split}
        \alpha^* &= \mu, \\
        \Psi_\alpha(x)&= \left( \frac{\mu}{\pi}\right)^{1/4}e^{-\mu x^2/2}.      
    \end{split}
\end{equation}
\subsection{Proposed Ansatz}
The ansatz for the anharmonic oscillator \eqref{CH1-VM-AHO-ansatz} taken previously is a good one for reproducing the ground state wavefunction and energy. However, it fails when trying to reproduce states that have non-zero contributions from excited states, as can be seen by looking at the harmonic oscillator solutions \eqref{CH1-HO-gen-sol-w-hermite-polynomials}. In Table \ref{tab:CH1-HO-gen-sol-wf-energy-examples} we see that the ground state wavefunction is a Gaussian, as it is the variational ansatz taken for the anharmonic oscillator.\\

Therefore, if we want higher state contributions to be taken into account, we must propose a more flexible ansatz. We propose the product between a polynomial of degree $n=3$ with a Gaussian with some normalization constant $N$:
\begin{equation}\label{CH1-PA-def}
    \begin{split}
        \Psi_{\alpha}(x)&=NP(x)e^{-\alpha_0x^2/2},\\
        P(x) &= 1+\alpha_1x+\alpha_2x^2+\alpha_3x^3,
    \end{split}
\end{equation}
where now we have a set of variational parameters $\alpha = \{\alpha_0, \alpha_1, \alpha_2, \alpha_3 \}$. \\

Moreover, the coefficient of the constant term in $P(x)$ is set to one because the normalization requirement of the ansatz imposes a constraint on the variational parameters. This can be seen by computing the norm in \eqref{A1-PA-norm}:
\begin{equation}\label{CH1-PA-norm}
    \braket{\Psi_{\alpha}|\Psi_{\alpha}}= N^2\left( \frac{\pi}{\alpha_0}\right)^{1/2}\Bigg\{ 1+ \frac{1}{2}\frac{\alpha_1^2+2\alpha_2}{\alpha_0}+ \frac{3}{4}\frac{2\alpha_1\alpha_3+\alpha_2^2}{\alpha_0^2}+\frac{15}{8}\frac{\alpha_3^2}{\alpha_0^3}\Bigg\},
\end{equation}
and, requiring that the wavefunction is normalized to unity, we obtain
\begin{equation}\label{CH1-PA-N}
    N^2(\alpha) = \left( \frac{\alpha_0}{\pi_{}}\right)^{1/2} \Bigg\{1+ \frac{1}{2}\frac{\alpha_1^2+2\alpha_2}{\alpha_0}+ \frac{3}{4}\frac{2\alpha_1\alpha_3+\alpha_2^2}{\alpha_0^2}+\frac{15}{8}\frac{\alpha_3^2}{\alpha_0^3} \Bigg\}^{-1},
\end{equation}
which shows that $N$ is dependent on the set of variational parameters.\\

Next, we compute the variational energy 
\begin{equation}\label{CH1-PA-E-int}
    \begin{split}
        E(\alpha) &= \braket{\Psi_{\alpha}|\hat{H}|\Psi_{\alpha}} = \int_{-\infty}^{\infty}dx \Psi^*_{\alpha}(x)\left[ -\frac{1}{2}\frac{d^2}{dx^2}+\frac{1}{2}\mu^2x^2+\lambda_0x^4 \right]\Psi_{\alpha}(x)\\
        &= -\frac{1}{2}\int_{-\infty}^{\infty}dx \Psi^*_{\alpha}(x)\frac{d^2\Psi_{\alpha}(x)}{dx^2}+\frac{1}{2}\mu^2\int_{-\infty}^{\infty}dx x^2 |\Psi_{\alpha}(x)|^2+\lambda_0\int_{-\infty}^{\infty}dx x^4 |\Psi_{\alpha}(x)|^2,
    \end{split}
\end{equation}
and, using \eqref{A1-PA-int-x2-phi2}, \eqref{A1-PA-int-x4-phi2} and \eqref{A1-PA-int-d2phi-phi2} we obtain:
\begin{equation*}
    \begin{split}
        E(\alpha) &= N^2(\alpha) \left( \frac{\pi_{}}{\alpha_0}\right)^{1/2}\Bigg\{\frac{\alpha_0}{2}-\alpha_2 +\frac{1}{4}\frac{3\alpha_0\alpha_1^2+6\alpha_0\alpha_2-6\alpha_1\alpha_3-\alpha_0^2-2\alpha_2^2}{\alpha_0} \\
        &-\frac{3}{8}\frac{\alpha_0^2\alpha_1^2-10\alpha_0\alpha_1\alpha_3+2\alpha_0^2\alpha_2-5\alpha_0\alpha_2^2+6\alpha_3^2}{\alpha_0^2}-\frac{15}{16}\frac{2\alpha_0^2\alpha_1\alpha_3 +\alpha_0^2\alpha_2^2 -7\alpha_0\alpha_3^2}{\alpha_0^3}-\frac{105}{32}\frac{\alpha_0^2\alpha_3^2}{\alpha_0^4} \\
        &+\mu^2\frac{1}{4\alpha_0}+\mu^2\frac{3}{8}\frac{2\alpha_2+\alpha_1^2}{\alpha_0^2} + \mu^2\frac{15}{16}\frac{\alpha_2^2+2\alpha_1\alpha_3}{\alpha_0^3} + \mu^2\frac{105}{32}\frac{\alpha_3^2}{\alpha_0^4} +\lambda_0\frac{3}{4}\frac{1}{\alpha_0^2}+\lambda_0\frac{15}{8}\frac{2\alpha_2+\alpha_1^2}{\alpha_0^3} \\
        &+ \lambda_0\frac{105}{16}\frac{\alpha_2^2+2\alpha_1\alpha_3}{\alpha_0^4} + \lambda_0\frac{945}{32}\frac{\alpha_3^2}{\alpha_0^5}\bigg\},
    \end{split}
\end{equation*}
\begin{equation}\label{CH1-PA-E}
    \begin{split}
        &= N^2(\alpha) \left( \frac{\pi_{}}{\alpha_0}\right)^{1/2}\Bigg\{\frac{\alpha_0}{2}-\alpha_2 +\frac{\mu^2+3\alpha_0\alpha_1^2+6\alpha_0\alpha_2-6\alpha_1\alpha_3-\alpha_0^2-2\alpha_2^2}{4\alpha_0} \\
        &+ \frac{3}{8\alpha_0^2}\left[2\lambda_0+\mu^2(2\alpha_2+\alpha_1^2) -\alpha_0^2\alpha_1^2+10\alpha_0\alpha_1\alpha_3-2\alpha_0^2\alpha_2+5\alpha_0\alpha_2^2-6\alpha_3^2\right]\\
        & + \frac{15}{16\alpha_0^3}\left[2\lambda_0(2\alpha_2+\alpha_1^2)+\mu^2(\alpha_2^2+2\alpha_1\alpha_3)- 2\alpha_0^2\alpha_1\alpha_3 -\alpha_0^2\alpha_2^2 +7\alpha_0\alpha_3^2 \right]\\
        &+\frac{105}{32\alpha_0^4}\left[2\lambda_0(\alpha_2^2+2\alpha_1\alpha_3)+\mu^2\alpha_3^2-\alpha_0^2\alpha_3^2 \right]+ \lambda_0\frac{945}{32}\frac{\alpha_3^2}{\alpha_0^5}\Bigg\}.
    \end{split}
\end{equation}

It is already noticeable how these calculations are becoming complicated as a more flexible ansatz typically involves a greater number of free parameters. Now, we would need to calculate the gradient of the energy \eqref{CH1-PA-E} with respect to the $\alpha$ and then find the optimal parameters $\alpha^*$. Nevertheless, in order not to do it analytically, let us move to the next section where we introduce numerical approaches to this method.
%---------------------------------------------------------
\section{Numerical Methods}
Until now, we have been working with analytical ansatzes, which provide us with analytical expressions for their derivatives and for the energy, derived from computing the expectation value of the Hamiltonian through integration over spatial coordinates. As we have just seen, computing these derivatives and integrals for anstazes like \eqref{CH1-PA-def} becomes complex. That is why the idea to do the variational method numerically is introduced. That involves doing numerical differentiation and integration with expressions that involve our ansatz. 
%---------------------------
\subsection{Numerical Differentiation}
\subsubsection{Definition I}
One way to define the numerical derivative of a function is by Taylor expanding the function around a point $x_0$
\begin{comment}
\begin{equation}\label{CH1-NUM-DER-DEF-taylor}
    f(x) = f(x_0) +f'(x_0)(x-x_0)+\frac{1}{2}f''(x_0)(x-x_0)^2+\frac{1}{3!}f'''(x_0)(x-x_0)^3 + \mathcal{O}\left((x-x_0)^4\right),
\end{equation}
\end{comment}
\begin{equation}\label{CH1-NUM-DER-DEF-taylor-h}
    f(x_0+h) = f(x_0) +f'(x_0)h+\frac{1}{2}f''(x_0)h^2+\frac{1}{6}f'''(x_0)h^3 + \mathcal{O}\left(h^4\right),
\end{equation}
where $h\equiv x-x_0$. Rearranging the terms, we obtain the numerical derivative
\begin{equation}\label{CH1-NUM-DER-DEF-num-1}
    f'_{num}(x_0) = \frac{f(x_0+h)-f(x_0)}{h}=f'(x_0)+\frac{h}{2}f''(x_0)+\frac{h^2}{6}f'''(x_0) + \mathcal{O}\left(h^3\right).
\end{equation}
If we were in the limit $h\longrightarrow0$ the order $\mathcal{O}\left(h\right)$ would be negligible and the numerical derivative \eqref{CH1-NUM-DER-DEF-num-1} would coincide with the usual definition of derivative
\begin{equation}\label{CH1-NUM-DER-DEF-exact-1}
    f'(x_0)=\lim_{h\to0} \frac{f(x_0+h)-f(x_0)}{h}.
\end{equation}
Starting from Eq. \eqref{CH1-NUM-DER-DEF-num-1}, we can write the second numerical derivative
\begin{equation}\label{CH1-NUM-DER-DEF-num-2}
    \begin{split}
        f''_{num}(x_0)&= \frac{f'_{num}(x_0+h)-f'_{num}(x_0)}{h}  \\
        &=\frac{1}{h}\left[ \frac{f(x_0+2h)-f(x_0+h)}{h}-\frac{f(x_0+h)-f(x_0)}{h}\right]+ \mathcal{O}\left(h\right)\\
        &= \frac{f(x_0+2h)-2f(x_0+h)+f(x_0)}{h^2}+\mathcal{O}\left(h\right),
    \end{split}
\end{equation}
where, again, in the limit $h\longrightarrow0$ it will coincide with the analytical expression of the second derivative
\begin{equation}\label{CH1-NUM-DER-DEF-exact-2}
    f''(x_0)= \lim_{h\to0}\frac{f'(x_0+h)-f'(x_0)}{h}=\lim_{h\to0}\frac{f(x_0+2h)-2f(x_0+h)+f(x_0)}{h^2}.
\end{equation}
%-------
\subsubsection{Definition II}
The center differentiation or symmetric derivative is an operation different from the ordinary or forward derivative \eqref{CH1-NUM-DER-DEF-exact-1} that also provides information on the slope change of a function \cite{calculus-single-variable}. It is defined as 
\begin{equation}\label{CH1-NUM-DER-DEF-sym-def-ex-1}
    f'_{sym}(x_0)=\lim_{h\to0} \frac{f(x_0+h)-f(x_0-h)}{2h}.
\end{equation}
A function is said to be symmetrically differentiable at a point $x_0$ if its symmetric derivative exists at that point. In other words, if a function is differentiable (in the usual sense) at a point, then it is also symmetrically differentiable, however, the reverse is not true.\\

We can get the numerical version by doing two Taylor expansions as the one in \eqref{CH1-NUM-DER-DEF-taylor-h} 
\begin{equation}\label{CH1-NUM-DER-DEF-sym-taylor-2}
    \begin{split}
        &f(x_0+h) = f(x_0) +f'(x_0)h+\mathcal{O}\left(h^2\right)\hspace{0.5cm} \text{for } x>x_0,\\
        &f(x_0-h) = f(x_0) -f'(x_0)h+\mathcal{O}\left(h^2\right)\hspace{0.5cm} \text{for } x<x_0,\\
    \end{split}
\end{equation}a
where $h\equiv|x-x_0|$.\\

If we subtract both expressions in \eqref{CH1-NUM-DER-DEF-sym-taylor-2} and isolate $f'(x_0)$ we get
\begin{equation}\label{CH1-NUM-DER-DEF-sym-def-num-1}
    f'_{sym, num}(x_0)=\frac{f(x_0+h)-f(x_0-h)}{2h}+\mathcal{O}\left(h\right),
\end{equation}
where, as before, if we take the limit $h\longrightarrow0$, the order $\mathcal{O}\left(h\right)$ would be negligible and \eqref{CH1-NUM-DER-DEF-sym-def-num-1} will coincide with the exact one \eqref{CH1-NUM-DER-DEF-sym-def-ex-1}.\\

Given \eqref{CH1-NUM-DER-DEF-sym-def-num-1}, the second symmetric derivative reads
\begin{equation}\label{CH1-NUM-DER-DEF-sym-def-num-2}
    \begin{split}
        f''_{sym,num}(x_0)&= \frac{f'_{sym,num}(x_0+h)-f'_{sym,num}(x_0-h)}{2h}\\
        &= 
        \frac{1}{2h}\bigg[\frac{f(x_0+2h)-f(x_0)}{2h}-\frac{f(x_0)-f(x_0-2h)}{2h} \bigg]+\mathcal{O}\left(h\right)\\
        &=\frac{f(x_0+2h)-2f(x_0)+f(x_0-2h)}{4h^2}+\mathcal{O}\left(h\right),
    \end{split}
\end{equation}
and by applying the limit $h\longrightarrow0$  we achieve the exact version of it
\begin{equation}\label{CH1-NUM-DER-DEF-sym-ex-num-2}
    \begin{split}
        f''_{sym}(x_0)&=\lim_{h\to0} \frac{f'_{sym}(x_0+h)-f'_{sym}(x_0-h)}{2h}\\
        &= \lim_{h\to0} \frac{1}{2h}\bigg[\frac{f(x_0+2h)-f(x_0)}{2h}-\frac{f(x_0)-f(x_0-2h)}{2h} \bigg]\\
        &=\lim_{h\to0}\frac{f(x_0+2h)-2f(x_0)+f(x_0-2h)}{4h^2}.
    \end{split}
\end{equation}
%-------
\subsubsection{Applications}
As stated, the point of view is that the derivatives are computed computationally using numerical methods. Therefore, the limit $h\longrightarrow0$ is never truly achieved and we will need to calculate the numerical derivatives \eqref{CH1-NUM-DER-DEF-num-1}, \eqref{CH1-NUM-DER-DEF-num-2}, \eqref{CH1-NUM-DER-DEF-sym-def-num-1} and \eqref{CH1-NUM-DER-DEF-sym-def-num-2} where $\mathcal{O}\left(h\right)$ is not negligible, i.e. $h$ will be small but not zero, so these expressions will be approximately similar to \eqref{CH1-NUM-DER-DEF-exact-1}, \eqref{CH1-NUM-DER-DEF-exact-2}, \eqref{CH1-NUM-DER-DEF-sym-def-ex-1} and \eqref{CH1-NUM-DER-DEF-sym-ex-num-2} within an error.\\

But, how much important is this error? Moreover, is it the same for the two definitions? It is intuitive that the error will be proportional to $h$, the smaller this magnitude is, the less error will be. In addition, for differentiable functions, the symmetric difference quotient \eqref{CH1-NUM-DER-DEF-sym-def-num-1} does provide a better numerical approximation of the derivative than the usual one \eqref{CH1-NUM-DER-DEF-num-1} \cite{calculus-single-variable}. That is why this is the definition of derivative that is usually used in context of numerical calculations.\\

Let us try to show that this is obeyed with an example. If we take an example function to be
\begin{equation}\label{CH1-NUM-DER-app-ex}
    f(x)=x^3,
\end{equation}
then, using the chain rule, we know that the exact derivatives are
\begin{equation}\label{CH1-NUM-DER-app-ex-der}
    \begin{split}
        f'_{ex}(x)&=3x^2,\\
        f''_{ex}(x)&=6x,\\
        f'''_{ex}(x)&=6,\\
        f'^{\text{v}}_{ex}(x)&=0,\\
        ...
    \end{split}
\end{equation}

\begin{enumerate}[label=\mylabel]
    \item Using the definition I, the first \eqref{CH1-NUM-DER-DEF-num-1}  and second \eqref{CH1-NUM-DER-DEF-num-2} derivatives of $f(x)$ will be
    \begin{equation}\label{CH1-NUM-DER-app-ex-num-der}
        \begin{split}
            &f'_{num}(x) =3x^2+3xh+h^2 = f'_{ex}(x)+\frac{h}{2}f''_{ex}(x)+\frac{h^2}{6}f'''_{ex}(x),\\
            &f''_{num}(x) =6x+6h= f''_{ex}(x)+hf'''_{ex}(x),
        \end{split}
    \end{equation}
    where the development is made in \eqref{A2-DER-x3-num-1-for}-\eqref{A2-DER-x3-num-2-for}.
    
    \item Using the definition II, the first \eqref{CH1-NUM-DER-DEF-sym-def-num-1}  and second \eqref{CH1-NUM-DER-DEF-sym-def-num-2} derivatives of $f(x)$ will be
    \begin{equation}\label{CH1-NUM-DER-app-ex-sym-num-der}
        \begin{split}
            &f'_{sym,num}(x) =3x^2+h^2= f'_{ex}(x)+\frac{h^2}{6}f'''_{ex}(x),\\
            &f''_{sym,num}(x) =6x = f''_{ex}(x),
        \end{split}
    \end{equation}
    where the development is made in \eqref{A2-DER-x3-num-1-sym}-\eqref{A2-DER-x3-num-2-sym}.
\end{enumerate}

Looking at \eqref{CH1-NUM-DER-app-ex-num-der} and \eqref{CH1-NUM-DER-app-ex-sym-num-der} we can see that the numerical approximations of the derivatives are equal to the exact derivatives plus more terms of higher order derivatives with increasing orders of $h$. As the function is a polynomial of degree $n=3$, the amount of this further terms is finite, as we can reach a derivative of order $n+1$ finite that is zero.\\

For the numerical derivatives for the definition I \eqref{CH1-NUM-DER-app-ex-num-der} we recover its definition \eqref{CH1-NUM-DER-DEF-num-1}. On the other hand, the numerical derivatives for the definition II \eqref{CH1-NUM-DER-app-ex-sym-num-der} we obtain a similar expression as the previous one but without the term $h^1$ in both derivatives, making the second numeric derivative equal to exact one.\\

\begin{figure}[h!]
    \centering
    \begin{subfigure}[c]{\textwidth}
        \centering
        \includegraphics[width=\textwidth,height=0.45\textheight,keepaspectratio,trim={1.6cm 0.25cm 1.8cm 0.25cm}]{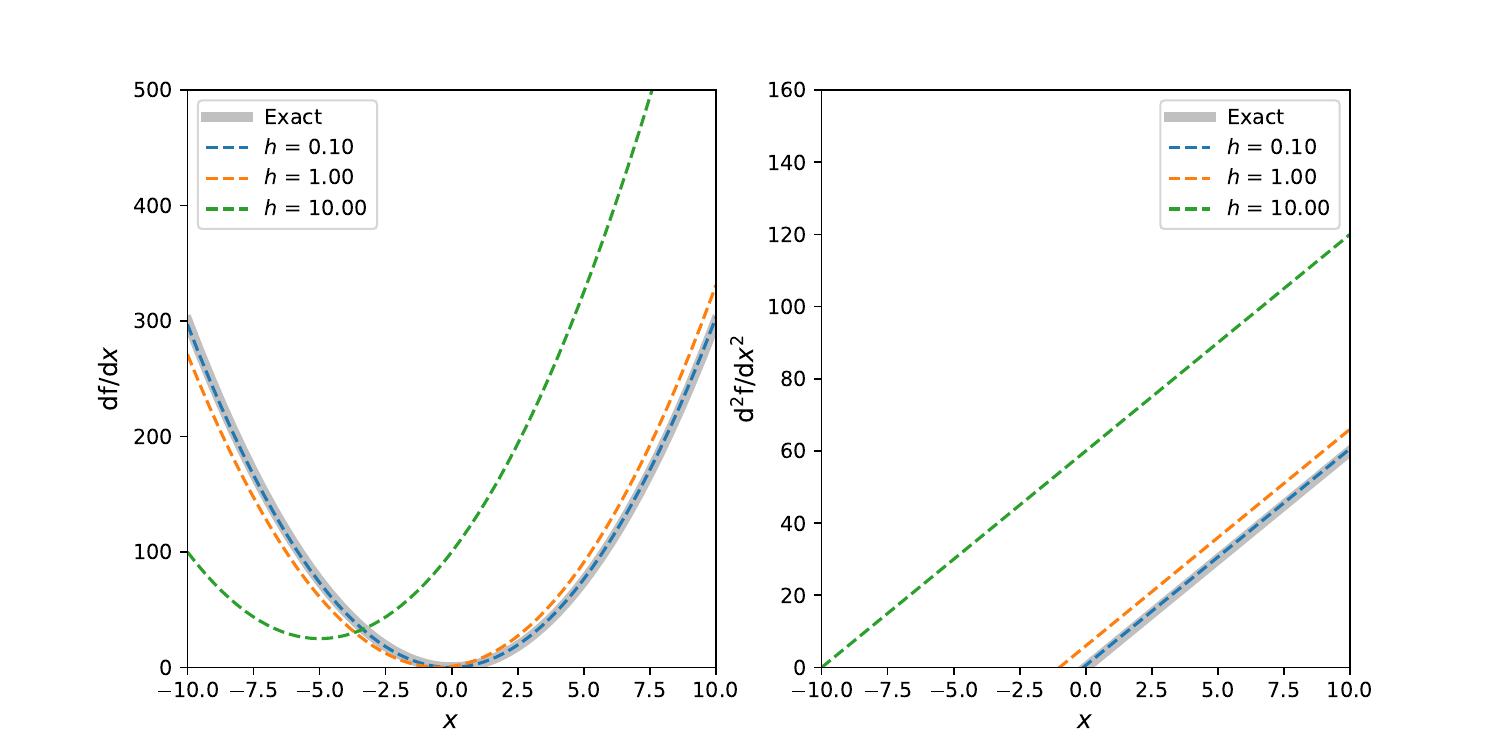}
        \caption{Forward derivative.}
        \label{fig:CH1-NM-for-der}
    \end{subfigure}
    \vspace{0.5cm}
    \begin{subfigure}[c]{\textwidth}
        \centering
        \includegraphics[width=\textwidth,height=0.45\textheight,keepaspectratio]{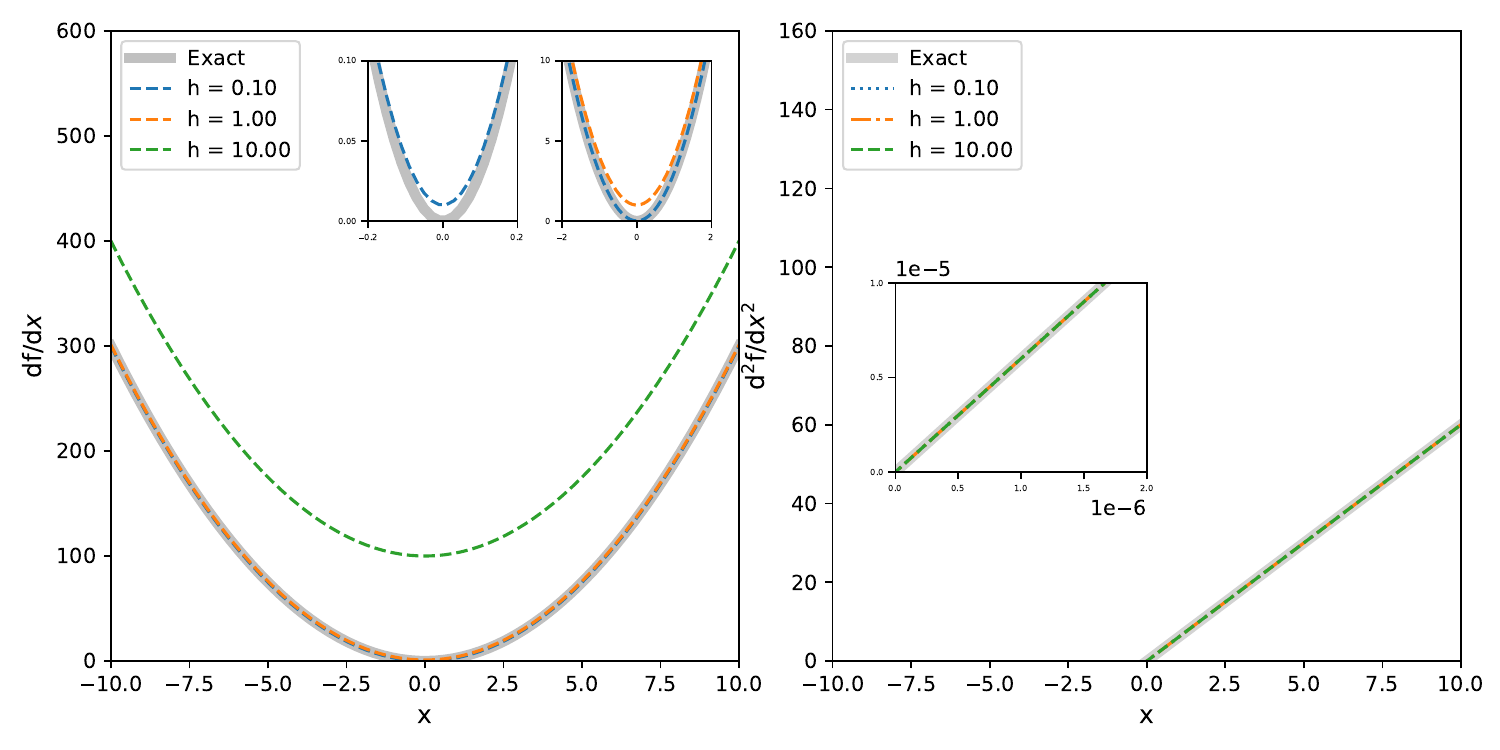}
        \caption{Symmetric derivative.}
        \label{fig:CH1-NM-sym-der}
    \end{subfigure}
    \caption{First and second numerical derivatives using both definitions for different values of $h$. The exact value of the derivative is also plotted.}
    \label{fig:CH1-NM-der}
\end{figure}

\begin{figure}[h!]
    \centering
    \begin{subfigure}[c]{\textwidth}
        \centering
        \includegraphics[width=\textwidth,height=0.45\textheight,keepaspectratio,trim={1.1cm 0.25cm 2cm 0.25cm}]{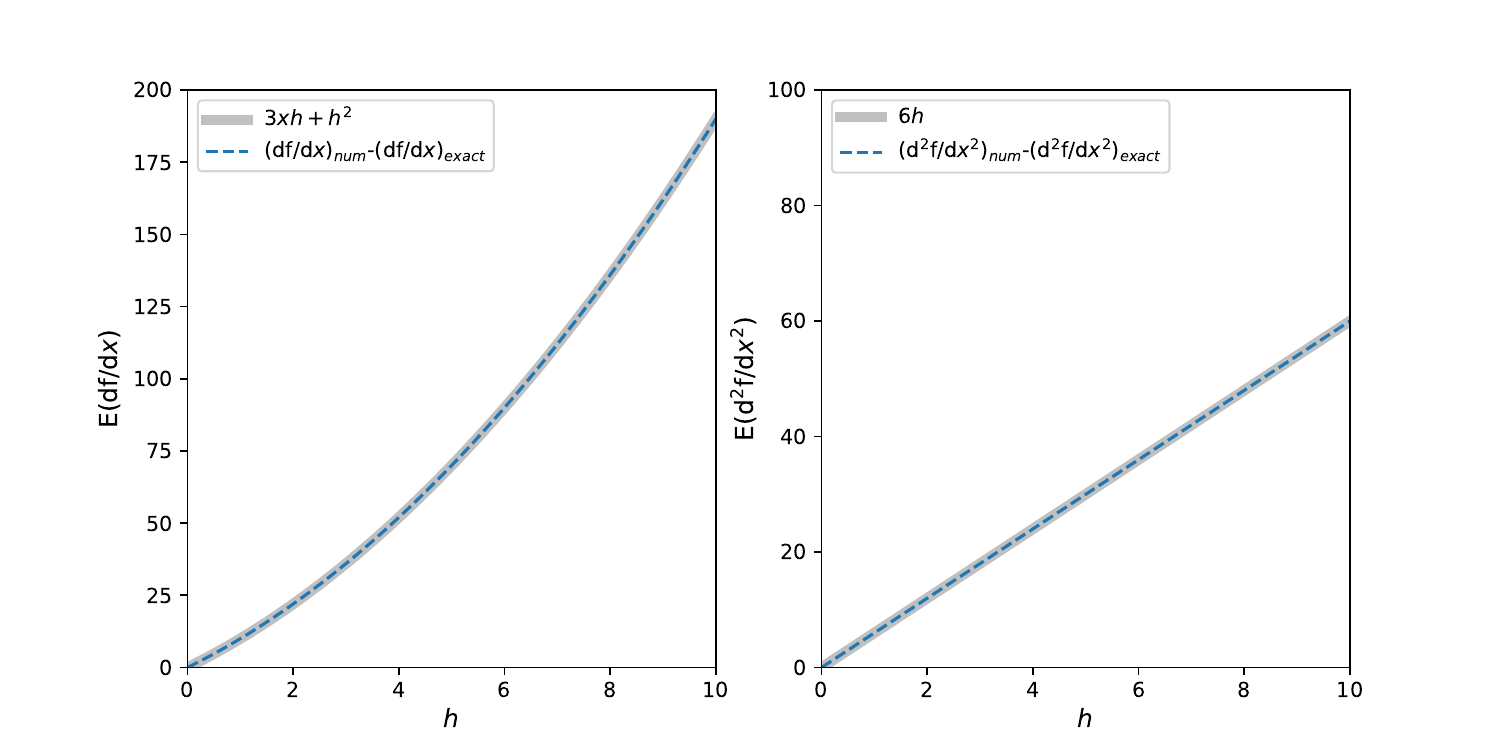}
        \caption{Forward derivative.}
        \label{fig:CH1-NM-for-der-err}
    \end{subfigure}
    \vspace{0.5cm}
    \begin{subfigure}[c]{\textwidth}
        \centering
        \includegraphics[width=1.\textwidth,height=0.45\textheight,keepaspectratio,trim={1.1cm 0.25cm 2cm 0.25cm}]{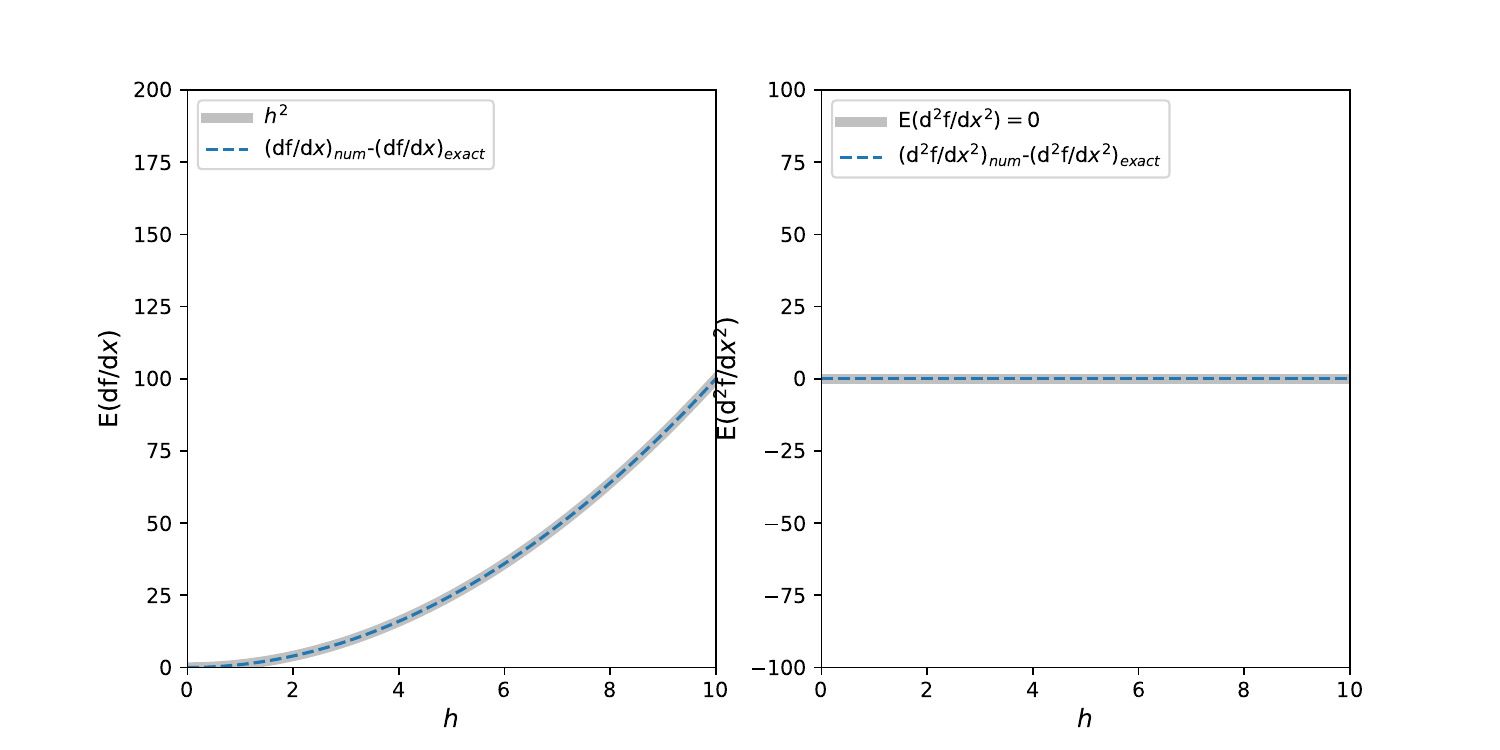}
        \caption{Symmetric derivative.}
        \label{fig:CH1-NM-sym-der-err}
    \end{subfigure}
    \caption{Numerical error for the first and second derivatives as a function of $h$ at $x = 3$ using both definitions. The expected numerical errors \eqref{CH1-NUM-DER-app-ex-num-der}-\eqref{CH1-NUM-DER-app-ex-sym-num-der} are also plotted.}
    \label{fig:CH1-NM-der-err}
\end{figure}

We can also see these behaviours in Figure \ref{fig:CH1-NM-der} where the symmetric derivative is closer to the exact derivative, then the forward one for the different values of $h$. And in Figure \ref{fig:CH1-NM-der-err}, where the numerical error, i.e. the difference between the numerical and the exact derivative, is smaller in all $h$ for the symmetric definition. In particular, the second symmetric derivatives coincides with the exact one, given, as we commented, that the polynomial is of degree $n=3$ and therefore the fourth derivative is already zero.\\

Thus, we can conclude that, while speaking of numerical derivatives, the symmetric definition \eqref{CH1-NUM-DER-DEF-sym-def-num-1} is more accurate than the forward one \eqref{CH1-NUM-DER-DEF-num-1}, as it has a smaller deviation from the exact solution and making it more adequate for numerical purposes.

%---------------------------
\null
\newpage
\null
\newpage
\subsection{Numerical Integration}
The \texttt{vegas} module \cite{vegas} in Python is a Monte Carlo integration package designed to facilitate the calculation of integrals in single and multiple dimensions. It employs an adaptive Monte Carlo method, 
where it transforms the variables of the integrand at each iteration, making the integral easier to compute. In other words, information about the integrand obtained at each iteration is used in the following one in order to improve the estimate. \\

In this chapter we are interested in one-dimensional quantum mechanics and this module gives us the chance to compute one-dimensional integrals numerically (even though is also capable of performing multidimensional integrals) instead of having to do them analytically in those cases where, even with a not very complex ansatz, calculations can become involved. In order to show how this module works, some simple examples are shown in the Appendix \ref{appendix-vegas-integrals-examples}. Furthermore, we also study the energy of the two ansatzes discussed previously.\\
%-----------
\subsubsection{Gaussian-like Ansatz}
\begin{figure}[h!]
    \centering
    \begin{subfigure}[b]{0.45\textwidth}
        \centering
        \includegraphics[width=\textwidth,trim={1cm 0cm 10.5cm 1cm},clip]{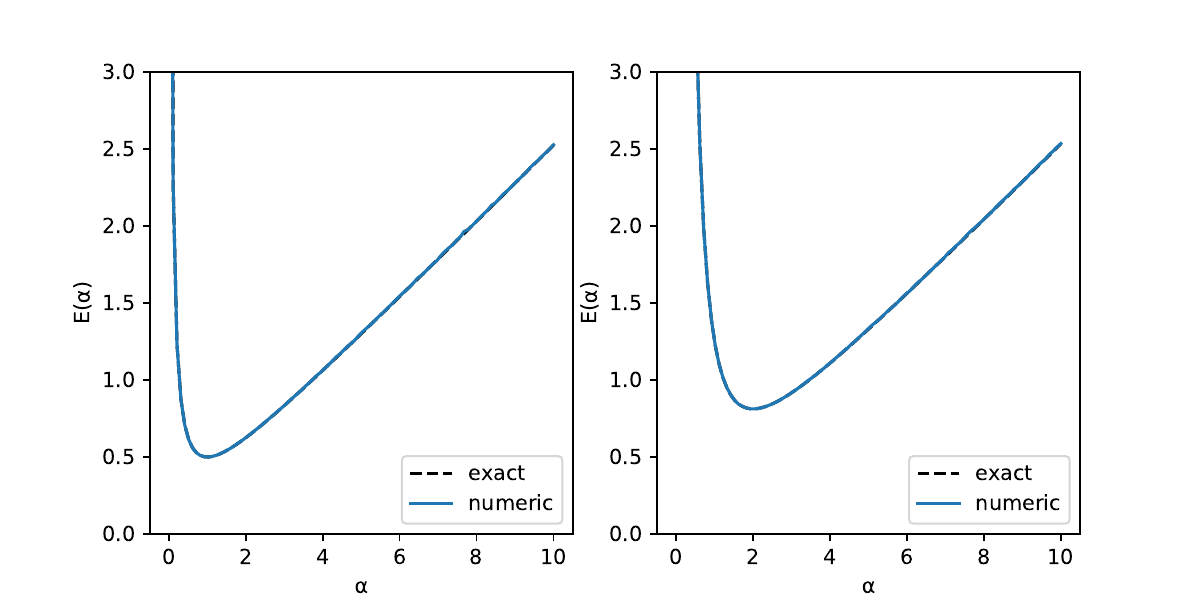} % Replace with your image file name
        \caption{$\lambda = 0$}
        \label{fig:CH1-NM-int-gaussian-E-alpha-ho}
    \end{subfigure}
    \hfill
    \begin{subfigure}[b]{0.45\textwidth}
        \centering
        \includegraphics[width=\textwidth,trim={9.76cm 0cm 1.75cm 1cm},clip]{2._1d_analytical_ansatz_ho/ansatz_gaussian_ho_aho_energy_alpha_smooth.pdf} % Replace with your image file name
        \caption{$\lambda = 1$}
        \label{fig:CH1-NM-int-gaussian-E-alpha-aho}
    \end{subfigure}
    \caption{Representation of the numerical variational energy as function of the variation parameter $\alpha$ for a Gaussian-like ansatz with $\mu = 1$. The exact variational energy \eqref{CH1-VM-AHO-WF-energy} is also plotted.}
    \label{fig:CH1-NM-int-gaussian-E-alpha}
\end{figure}

First, we have computed the integral $\braket{\Psi_\alpha | \hat{H} | \Psi_\alpha}$ numerically for the Gaussian ansatz \eqref{CH1-VM-AHO-ansatz}. The results are shown in Figure \ref{fig:CH1-NM-int-gaussian-E-alpha} for an harmonic oscillator (\ref{fig:CH1-NM-int-gaussian-E-alpha-ho}) and an anharmonic one (\ref{fig:CH1-NM-int-gaussian-E-alpha-aho}), where we can see that the energy obtained through numerical integration reproduces with high accuracy the analytical one. 

Moreover, we can see that for
\begin{itemize}
    \item $\lambda = 0$, the minimum of $E(\alpha)$ is at $\alpha^* = \mu = 1$, as we predicted in \eqref{CH1-VM-AHO-WF-ho-recovery},
    \item and for $\lambda = 1$, note that Eq. \eqref{CH1-VM-AHO-WF-optimal-alphas} is fulfilled when we take  $\alpha^* = 2$ and $\mu = 1$.
\begin{comment}
\begin{equation}
    \begin{split}
        \alpha^*&=\left(\mu^2+\frac{6\lambda}{\alpha^*}\right)^{1/2}=\left(\mu^2+\frac{6\cdot 1}{2}\right)^{1/2}=\left(\mu^2+3\right)^{1/2}=\left(1^2+3\right)^{1/2}= 4^{1/2}= 2.
    \end{split}
\end{equation}   
\end{comment}
\end{itemize}
%-----------
\subsubsection{Polynomial-Gaussian Ansatz}
One example where this is extremely  useful is when dealing with ansatzes like \eqref{CH1-PA-def} where we have already seen that to compute the energy \eqref{CH1-PA-E-int} is not as simple. There, is where we using the \texttt{vegas} module is of high convenience.\\

As commented in the previous section, with this more flexible ansatz, we are taking into account contributions of excited states of the harmonic oscillator system. As the variational approach tries to reproduce the ground state energy, the parameters that will minimize the variational energy will be such that the ansatz \eqref{CH1-PA-def} behaves like the ground state, which we know is Gaussian-like. Therefore, the optimal variational parameters will be
\begin{equation}\label{CH1-NM-num-int-a2-opt-par}
    \alpha^*_i =
    \begin{cases} 
        0 & \text{if   } i = 1,2,3 \\
        1 & \text{if   } i = 0
    \end{cases}
\end{equation}
making this ansatz \eqref{CH1-PA-def} equal to the Gaussian one \eqref{CH1-VM-AHO-ansatz}. \\

If we project the analytical energy \eqref{CH1-PA-E} in one dimension of the variational space, i.e. setting all the parameters to the optimal ones \eqref{CH1-NM-num-int-a2-opt-par} except one, we obtain the following behaviours
\begin{equation}\label{CH1-NM-num-int-a2-opt-par-e1}
    \begin{split}
        &E(\alpha_0; \alpha_i=0) = \frac{1}{4}\left(\alpha_0+\frac{1}{\alpha_0}\right) \xrightarrow{\alpha_0 \rightarrow 1} \frac{1}{2},\\ 
        &E(\alpha_1; \alpha_0 =1, \alpha_i=0) = \frac{2+3\alpha_1^2}{4+2\alpha_1^2}\xrightarrow{\alpha_1 \rightarrow 0} \frac{1}{2},\\
        &E(\alpha_2; \alpha_0 =1, \alpha_i=0) =\frac{4+4\alpha_2+11\alpha_2^2}{8+8\alpha_2+6\alpha_2^2} \xrightarrow{\alpha_2 \rightarrow 0} \frac{1}{2},\\
        &E(\alpha_3; \alpha_0 =1, \alpha_i=0) =\frac{8+69\alpha_3^2}{16+30\alpha_3^2} \xrightarrow{\alpha_3 \rightarrow 0} \frac{1}{2},
    \end{split}
\end{equation}
where the calculus is shown in \eqref{A3-INT-PA-N-E-a0}-\eqref{A3-INT-PA-N-E-a3}. We can see that all of them tend to exact ground state energy when we set all $\alpha$ to \eqref{CH1-NM-num-int-a2-opt-par}.\\

\begin{figure}[h!]
    \centering
    \includegraphics[width=\textwidth,,trim={1.5cm 1cm 1.5cm 2cm},clip]{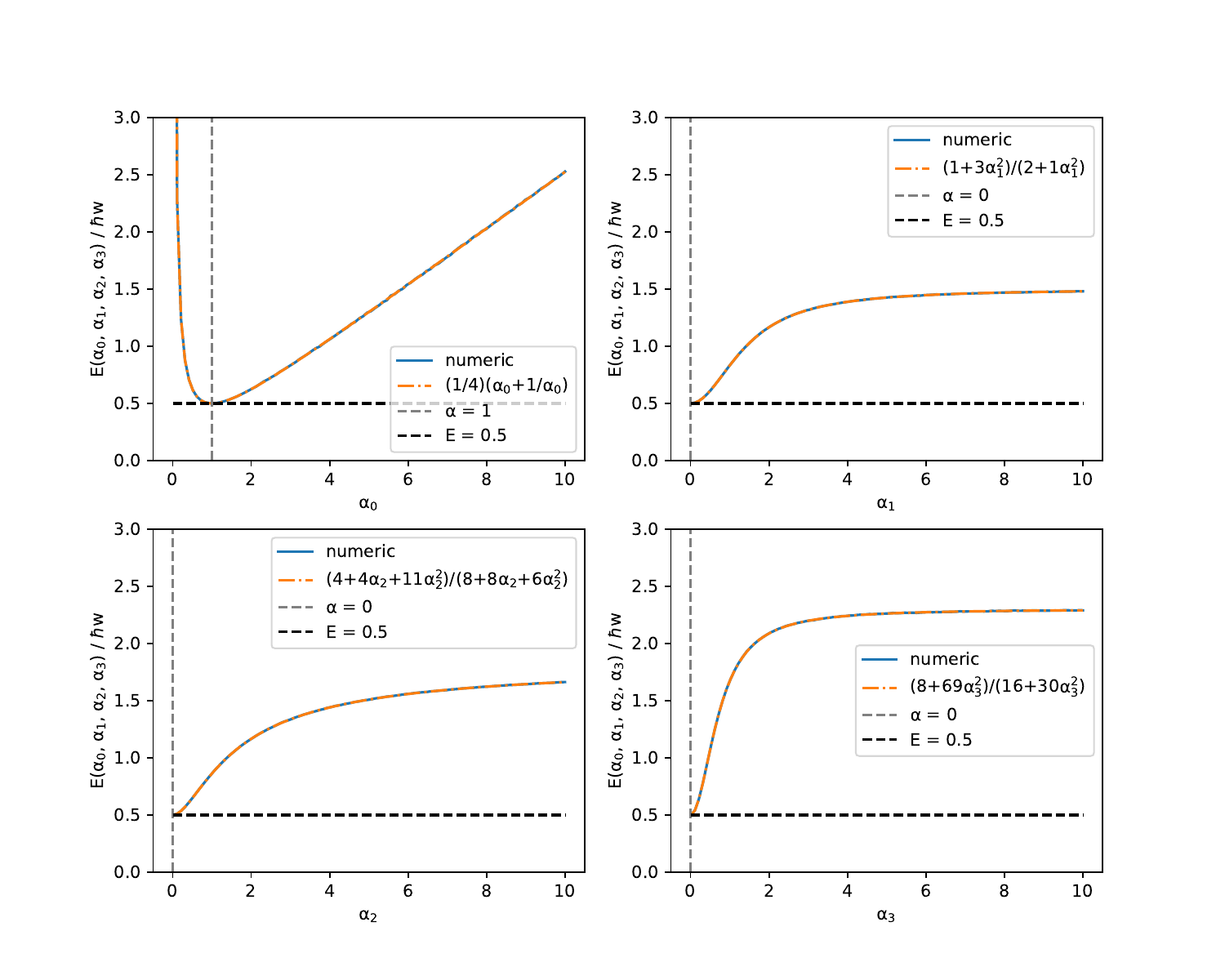}
    \caption{Representation of the numerical variational energy as function of each of the variation parameters $\alpha_i$ for a polynomial-Gaussian ansatz with $\lambda = 0$ and $\mu = 1$. The exact one-dimensional variational behaviours \eqref{CH1-NM-num-int-a2-opt-par-e1} are also plotted among with the optimal parameters \eqref{CH1-NM-num-int-a2-opt-par} and the exact ground state energy.}
    \label{fig:CH1-NM-int-gaussian-poly-E-alpha}
\end{figure}

The variational energy for this ansatz has been computed numerically the same way as in the previous ansatz, and the results are shown in Figure \ref{fig:CH1-NM-int-gaussian-poly-E-alpha} for an harmonic oscillator, where we can see that they largely agree with the analytical ones.\\

Hence, it is verified that \eqref{CH1-NM-num-int-a2-opt-par} are the optimal parameters of this ansatz, as the minimum of the energy in Figure \ref{fig:CH1-NM-int-gaussian-poly-E-alpha} are located at those values.
%---------------------------------------------------------
\null
\newpage
\section{Gradient Descent Algorithm}
\label{sec:CH1-GDA}
The gradient descent algorithm is a fundamental optimization algorithm employed in the context of variational methods. Its purpose is to minimize a \textit{cost function}, or \textit{loss function}, by iteratively moving towards the steepest descent direction, which is indicated by the negative gradient.\\

\begin{figure}[h!]
    \centering
    \includegraphics[width=0.665\textwidth]{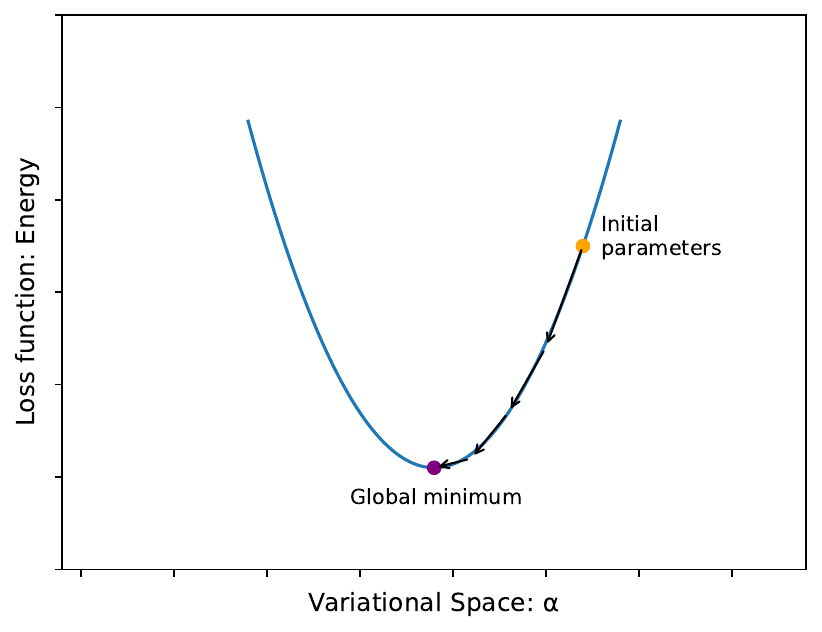}
    \caption{Illustration of the procedure of the gradient descent algorithm in the variational point of view.}
    \label{fig:CH1-GD-rep}
\end{figure}

In the variational context, we have already introduced numerical methods in order to do the step (\textit{ii}) of the variational method and compute the integrals \eqref{CH1-VM-integrals}. Now, this iterative process enables do to the step (\textit{iii}) \eqref{CH1-VM-derivative} numerically. The loss function would be our variational estimate of the energy, which we want to minimize by optimizing the variational parameters of the trial wavefunction. This is done by moving towards the minimum of the energy in the variational space by proposing at each step new parameters that are slightly closer to the optimal ones. A representation of that is shown in Figure \ref{fig:CH1-GD-rep}. \\

Gradient descent is a powerful tool in machine learning as it allows to compute the gradients of the loss function (energy) without knowing its expression.
%---------------------------
\subsection{Stochastic Gradient Descent}
\label{subsec:SGD}
There are different approaches of the gradient descent algorithm. All of them differ basically in the optimization process of the parameters. In this work we are going to use the Stochastic Gradient Descent (SGD), a simple version of the gradient descent. It is also one of the most basic algorithms that can be used for training neural networks, which will be presented in the next chapter.\\

Its updating rule of the parameters is
\begin{equation}\label{CH1-GD-SGD-update-rule}
    \alpha' = \alpha -\gamma \nabla_\alpha\mathcal{L}(\alpha),
\end{equation}
where $\alpha'$ are the optimized version of the variational parameters $\alpha$, $\mathcal{L}$ is the loss function (i.e. the energy) that depends on those parameters and $\gamma$ is the so-called \textit{learning rate} which is a small positive number that controls the size of the step taken towards the minimum.\\

So, the steps of this algorithm are
\begin{enumerate}[label=\mylabel]
    \item \textbf{Initialization}. Begin with an initial guess for the parameters $\alpha$. These initial values can be randomly chosen or based on some intuition.
    \item \textbf{Evaluate the loss function}. Compute the energy $E[\Psi_\alpha]$ by calculating of $\braket{\Psi_\alpha | \hat{H} | \Psi_\alpha}$ which involves numerical integrals and also numerical derivatives (as the Hamiltonian involves the momentum operator $\hat{p}$) on the spatial coordinates.
    \item \textbf{Compute the gradients.} Calculate the gradient of the energy with respect to the parameters $\nabla_\alpha E[\Psi_\alpha]$ using now numerical differentiation but on the variational space. This gradient indicates the direction and ratio of the steepest increase in the loss function.
    \item \textbf{Updating}. Adjust the parameters in the opposite direction of the gradient in order to move towards minimizing the loss function, as indicated in \eqref{CH1-GD-SGD-update-rule}.
    \item \textbf{Iterate}. Go back to step (ii) and repeat the process of evaluating the energy, computing the gradients and the updating the for many iterations or \textit{epochs}. The process continues until convergence is achieved, meaning the parameters no longer change significantly or the gradients are close to zero.
\end{enumerate}
A flowchart of this algorithm is shown in Figure \ref{fig:CH1-SGD-chart}.\\
%-----------
\begin{figure}[p]
    \centering
    \begin{tikzpicture}[node distance=2cm]
        % Nodes
        \node[startstop] (i) {Initial guess of $\alpha$};
        \node[process, align=center, below of= i] (ii) {Compute the energy $E[\Psi_\alpha]$ \\ by performing the integrals\\ $\braket{\Psi_\alpha | \hat{H} | \Psi_\alpha}$ and $\braket{\Psi_\alpha |  \Psi_\alpha}$ numerically};
        \node[decision, below of= ii, yshift=-2cm] (?) {Convergence?};
        \node[answer, right of= ?, xshift = 3cm] (yes) {Yes};
        \node[startstop, below of= yes, xshift = 0cm] (end) {End};
        \node[answer, below of= ?, yshift=-2cm] (no) {No};
        \node[process, below of= no,  align=center] (iii) {Compute the gradients $\nabla_\alpha E[\Psi_\alpha]$ \\ by numerical differentiation};
        \node (iv) [process, below of=iii,  align=center] {Update the parameters  \\ $\alpha' = \alpha -\gamma \nabla_\alpha E[\Psi_\alpha]$};
        \node (v) [process, align=center, below of=iv] {Redefine $\Psi_\alpha$\\  with the new parameters $\alpha'$};

        % Arrows
        \draw[arrow] (i) -- (ii);
        \draw[arrow] (ii) -- (?);
        \draw[arrow] (?) -- (yes);
        \draw[arrow] (yes) -- (end);
        \draw[arrow] (?) -- (no);
        \draw[arrow] (no) -- (iii);
        \draw[arrow] (iii) -- (iv);
        \draw[arrow] (iv) -- (v);
        \draw[arrow] (v.west) -- ++(-3cm,0)  |- (ii.west);
        
        % Text node
        \node[anchor=east, align=right, rotate = 90] at ([yshift=8cm, xshift = -2.5cm] v.west -| ii.west) {+1 epoch};

    \end{tikzpicture}
    \caption{Flowchart of the SGD algorithm.}
    \label{fig:CH1-SGD-chart}
\end{figure}
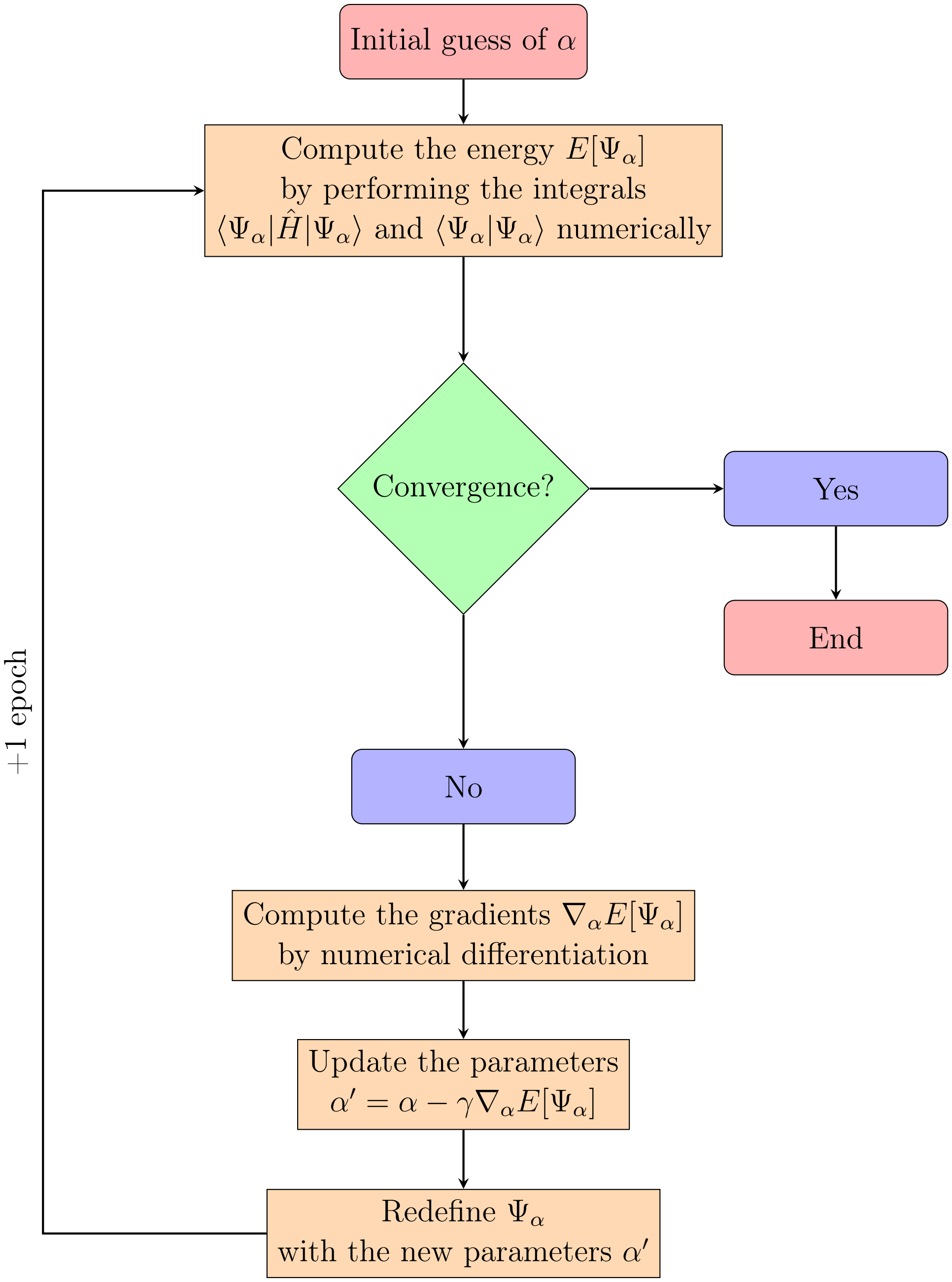\\
%-----------
While SGD is simple and the computational cost for each epoch might be lower than other methods, it comes at the expense that the convergence rate will also be lower, meaning that several iterations of this algorithm are needed in order to achieve convergence. Besides, it might not be as much accurate as other methods given that, when it has converged to an approximation of the optimal parameters, it keeps oscillating around it, where the magnitude of this oscillations depends on the value of $\gamma$.

%---------------------------
\subsection{Results}
\begin{figure}[h!]
    \centering
    \begin{subfigure}[b]{0.45\textwidth}
        \centering
        \includegraphics[width=\textwidth,trim={0.5cm 0 1.5cm 0.25},clip]{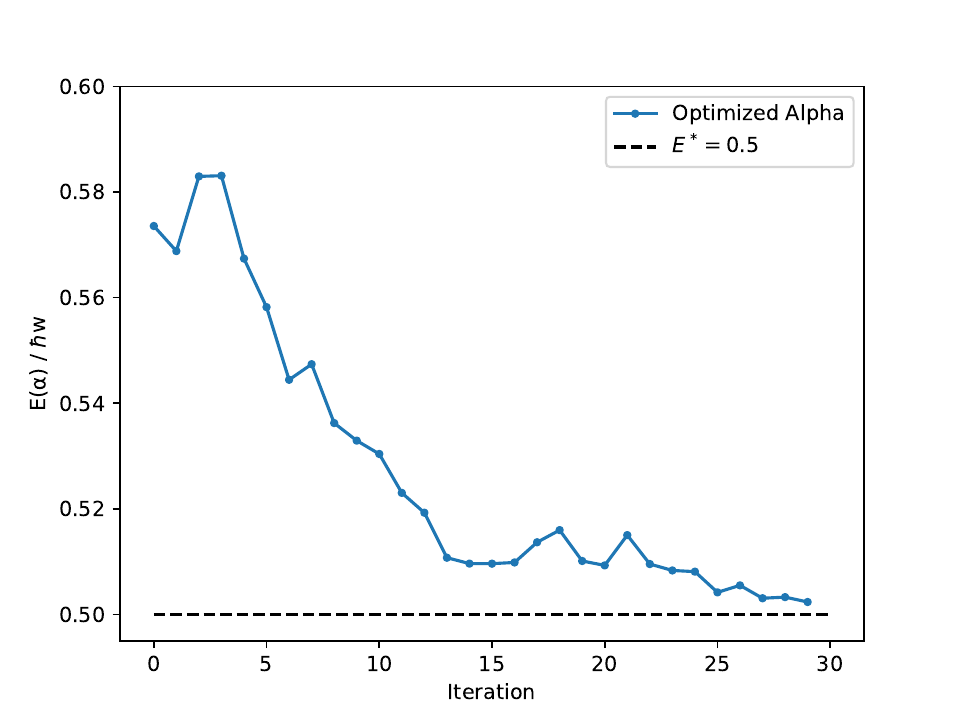}
        \caption{Energy evolution.}
        \label{fig:CH1-SGD-results-A1-E-epoch-30}
    \end{subfigure}
    \hfill
    \begin{subfigure}[b]{0.45\textwidth}
        \centering
        \includegraphics[width=\textwidth,trim={0.5cm 0 1.5cm 0.25},clip]{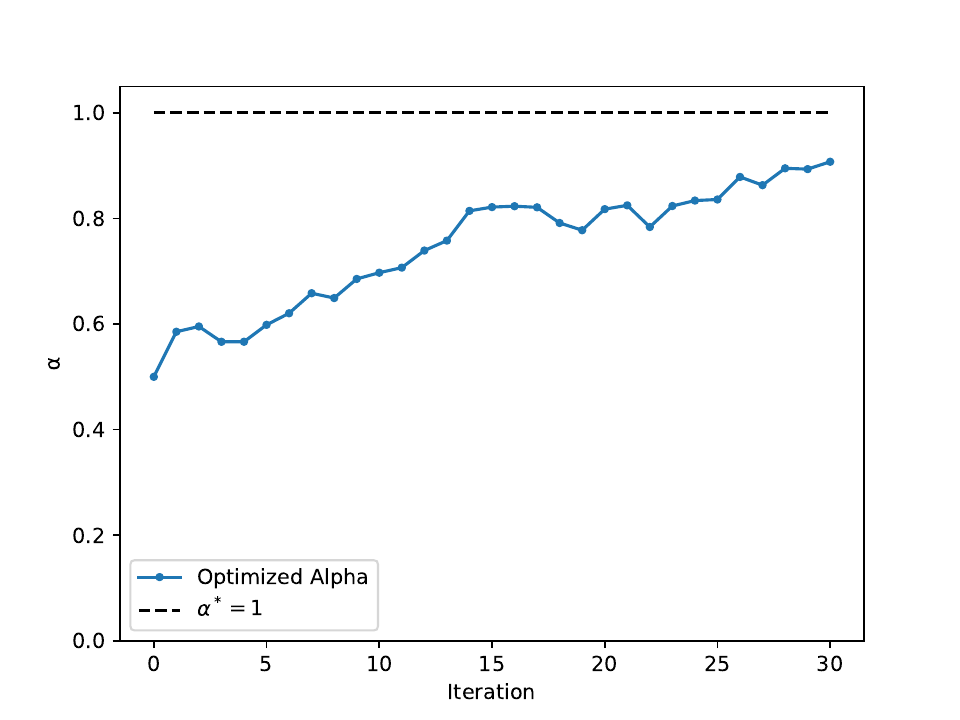}
        \caption{Variational parameter evolution.}
        \label{fig:CH1-SGD-results-A1-alpha-epoch-30}
    \end{subfigure}
    \caption{Evolution of the numerical variational parameter and energy as function of each gradient descent iteration or epoch for the Gaussian-like ansatz with a total of 30 epochs. The exact optimal parameter $\alpha^* = \mu = 1$ \eqref{CH1-VM-AHO-WF-ho-recovery} and the exact ground state energy $E = \frac{1}{2}\hbar\omega$ are also plotted.}
    \label{fig:CH1-SGD-results-A1-E-alpha-epoch-30}
\end{figure}

The SGD algorithm has been employed for the Gaussian ansatz \eqref{CH1-VM-AHO-ansatz} and the polynomial-Gaussian one \eqref{CH1-PA-def}. The results of the gradient descent are shown in Figures \ref{fig:CH1-SGD-results-A1-E-alpha-epoch-30} and \ref{fig:CH1-SGD-results-A2-E-alpha-epoch-100}. All results concern harmonic oscillators ($\lambda = 0$) with stiffness $\mu = 1$, the small increment in the differentiation is set to $h=10^{-4}$ and the learning rate to $\gamma = 0.05$. For the first ansatz, the initial guess of the variational parameter is $\alpha= 0.5$, and for the second ansatz the initial guess is $\alpha = \{ 1.5, 0.5, 0.5, 0.5 \}$. \\

The code for this algorithm takes $\approx 3s$ per epoch for the first ansatz and $\approx 23s$ per epoch for the second one in a typical laptop. This difference is because the polynomial-Gaussian ansatz requires computing the normalization, which involves an additional integral each time, whereas the Gaussian ansatz is already normalized. Moreover, the gradient $\nabla_\alpha$ is a single number for the Gaussian-like ansatz (with only one variational parameter) but a vector for the polynomial-Gaussian ansatz, increasing the computational time for differentiation at each epoch.
\\

\begin{figure}[h!]
    \centering
    \begin{subfigure}[b]{\textwidth}
        \centering
        \includegraphics[width=\textwidth,trim={0.5cm 0 1.5cm 1.5cm}]{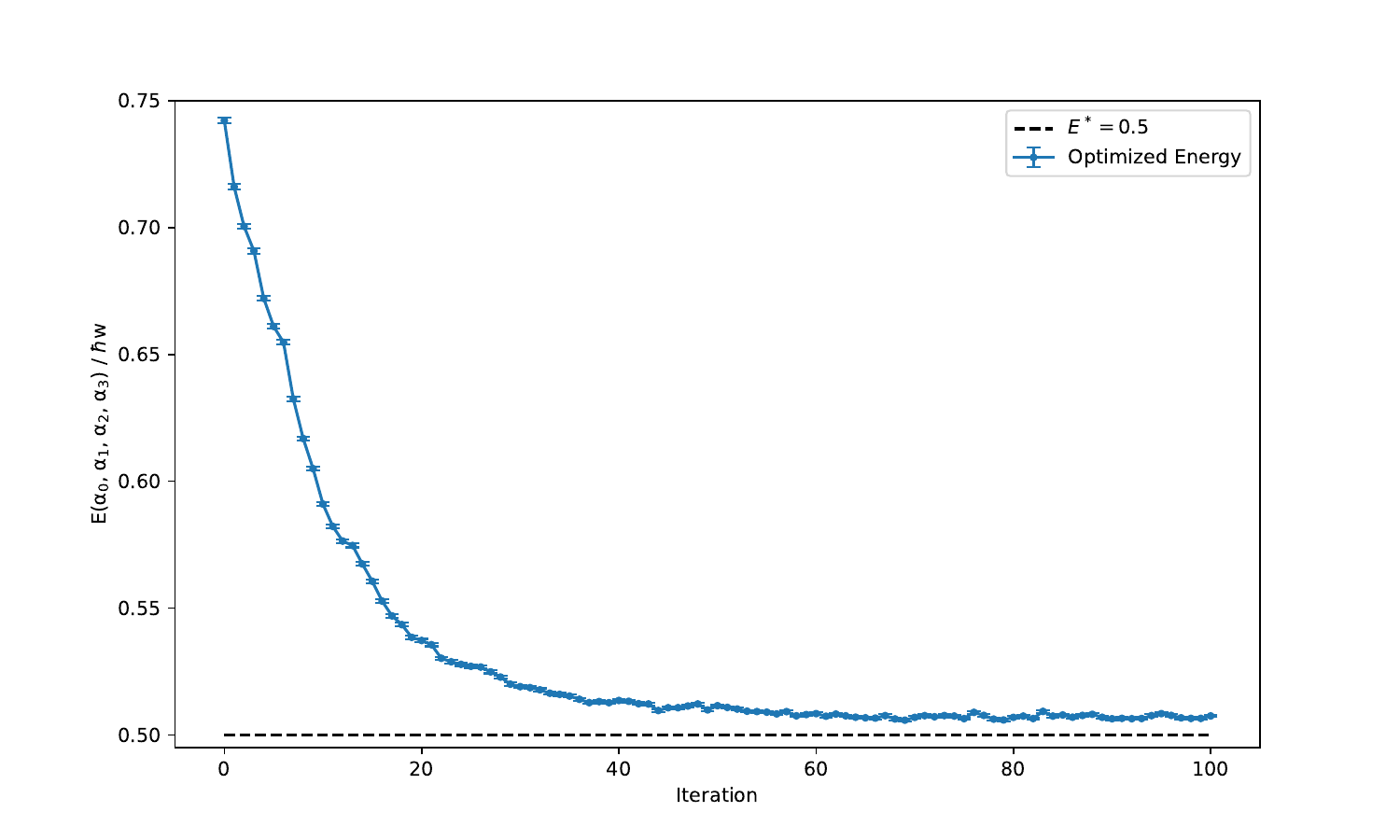}
        \caption{Energy evolution.}
        \label{fig:CH1-SGD-results-A2-E-epoch-100}
    \end{subfigure}
\end{figure}
\newpage
\begin{figure}[h!]\ContinuedFloat
    \centering
    \begin{subfigure}[b]{\textwidth}
        \centering
        \includegraphics[width=\textwidth]{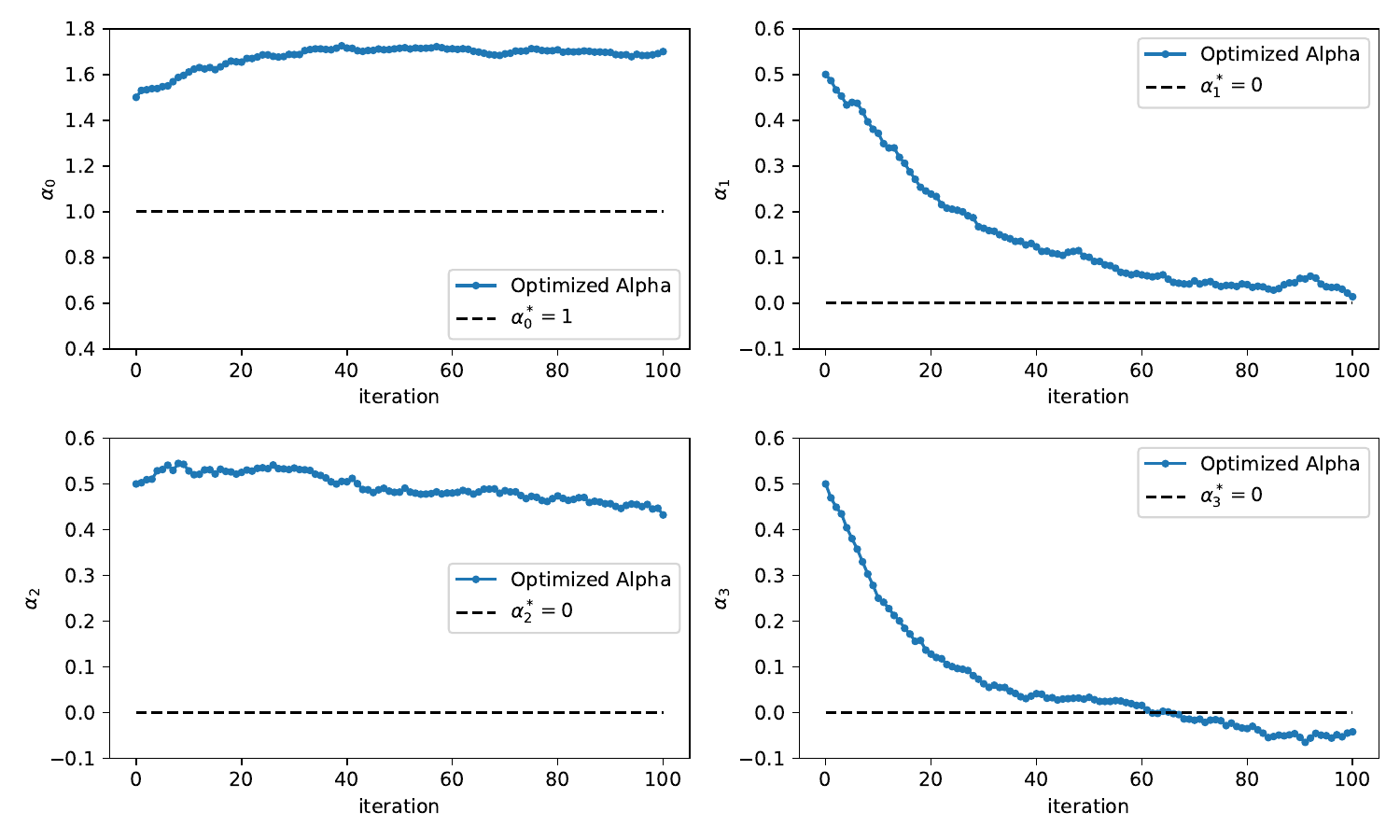}
        \caption{Variational parameters evolution.}
        \label{fig:CH1-SGD-results-A2-alpha-epoch-100}
    \end{subfigure}
    \caption{Evolution of the numerical variational parameters and energy as function of each gradient descent iteration or epoch for the polynomial-Gaussian ansatz with a total of 100 epochs. The exact optimal parameters \eqref{CH1-NM-num-int-a2-opt-par} and the exact ground state energy $E = \frac{1}{2}\hbar\omega$ are also plotted.}
    \label{fig:CH1-SGD-results-A2-E-alpha-epoch-100}
\end{figure}
Based on these results, the convergence of variational parameters and energies towards the exact values is observed for both ansatzes. Specifically, the Gaussian ansatz provides a good variational estimate after just 30 epochs, suggesting the capability of a better approximation if we increase the number of epochs. In contrast, the polynomial-Gaussian ansatz requires, at least, 60 epochs out of the 100 performed to achieve convergence. This difference between both ansatzes is expected, as the Gaussian ansatz explicitly includes the ground state, whereas the polynomial-Gaussian ansatz incorporates additional contributions.\\

Regarding the variational parameters, the Gaussian ansatz does not obtains a high accurate approximation of the optimal value after 30 epochs. However, the variational estimate of the energy is already close to the exact value. For the polynomial-Gaussian ansatz, parameters like $\alpha_1$ and $\alpha_3$ converge to the expected optimal values after 60 epochs approximately, although with some fluctuations. On the contrary, $\alpha_0$ and $\alpha_2$ show small oscillations around their initial values for all the iterations. Moreover, $\alpha_3$ occasionally falls below $\alpha_3^* = 0$, which is permissible, since the variational method provides an upper bound on the energy rather than on the variational parameters. Despite these behaviours, the energy for this ansatz converges to the exact ground state value.\\

These observations indicate that even in a four-dimensional variational space where we know the optimal $\alpha$ values, the algorithm may encounter upper bounds due to the presence of local minima. This consideration is important for future analyses, specially when dealing with unknown optimal values and larger variational spaces.
%-----------------------------------------------------------------------------------------
% CHAPTER 2
\chapter{Neural Network Ansatz for One Dimensional Systems}
In this chapter the concept of a neural network is introduced as a tool for computational physics. They are designed to learn complex patterns from data. Here, neural networks are employed as trial wavefunction in the variational Monte Carlo algorithm, which makes use of the numerical approaches discussed in the previous chapter.  Moreover, the Metropolis-Hastings algorithm is used to generate configurations that are sampled through Monte Carlo integration. From the variational perspective, the variational parameters are now the weights and biases of this neural network. Results show the potential of neural networks in reproducing these systems and obtaining variational estimates of the energy.
%---------------------------------------------------------
\section{Neural Networks}

A neural network (NN) is a computational model which tries to emulate the human brain. It consists of layers of nodes, called neurons, which are connected by links in order to transmit signals. With this structure, they are capable of identifying complex patterns and resolving complicated problems. The architecture of a neural network typically consist on an input layer that receives data, one or more hidden layers that transform the data through various computations, and an output layer that delivers the final results.\\

These links consist of some weights that comprise the amount of influence of one neuron's output to the subsequent neuron's input. When data is fed into the network, each node computes the weighted sum of its inputs, adds a bias term (characteristic of each neuron), and applies an activation function on that, introducing non-linearity. This bias term allows a shifting of the activation function before applying it. Usually, biases are used in all layers except for the last one, the output layer. This process can be formally described as follows: for a neuron $i$ receiving inputs $x_j$ with weights $w_{ij}$ and bias $b_i$, the output $a_i$ is given by:

\begin{equation}\label{CH2-NN-DEF-ouput-neuron}
    a_i = h\left(\sum_j w_{ij} x_j + b_i\right),
\end{equation}
where $h$ is the activation function such as the sigmoid function $h(x) = \frac{1}{1 + e^{-x}}$. In \cite{Hornik}, the scope of activation functions contemplated in the architecture of neural networks is extended beyond traditional sigmoids. Some examples discussed that can be possible activation functions include $h(x) = \tanh(x)$, or the Rectified Linear Unit (ReLU), $h(x) = \max(0, x)$.\\

The network's output is obtained by propagating the inputs through these layers. For a given input vector $\mathbf{x}$, the network computes its output $\mathbf{y}$ by sequentially applying the transformation \eqref{CH2-NN-DEF-ouput-neuron} for each layer.\\

Training a neural network involves adjusting the weights $w_{ij}$ and biases $b_i$ to obtain an optimal value for them that minimize the loss function $\mathcal{L}(\mathbf{y},\mathbf{\tilde{y}})$, where $\mathbf{y}$ is the actual output, and $\mathbf{\tilde{y}}$ is the desired output. This is typically done using an algorithm called \textit{back-propagation}, which allows one to compute the gradient of the loss function with respect to each weight and bias using the chain rule. With these gradients, we can update the weights and biases using gradient descent, as discussed previously.\\
\begin{comment}
The update rule for a weight $w_{ij}$ and a bias $b_i$ at iteration $t$ can be expressed as:

\begin{equation}\label{CH2-NN-update-def}
   \begin{split}
       w_{ij}^{(t+1)} &= w_{ij}^{(t)} - \gamma \frac{\partial \mathcal{L}}{\partial w_{ij}},\\
       b_{i}^{(t+1)} &= w_{ij}^{(t)} - \gamma \frac{\partial \mathcal{L}}{\partial b_{i}},
   \end{split} 
\end{equation}
where $\gamma$ is the learning rate. We can see that this expression is the analog of the update in the stochastic Gradient descent algorithm \eqref{CH1-GD-SGD-update-rule}.\\  
\end{comment}

In this work, the values $\mathbf{y}$ will be the expectation value of the hamiltonian on the wavefunction provided $\braket{\hat{H}}_\alpha$, with some set of parameters $\alpha$. The desired output $\mathbf{\tilde{y}}$ is the actual ground state energy $E_0$. Therefore, the loss function is $\mathcal{L} = \braket{\hat{H}}_\alpha -E_0$, which we want to minimize, as we would like both magnitudes to coincide. Although we do not know $E_0$, as it does not depend on the variational parameters, we are still able to compute the gradients of the loss function with respect to $\alpha$ and, therefore, run the algorithm such that at each iteration $t$, the variational energy value is lower than the previous one and closer to the ground state:  $\mathcal{L}(\mathbf{y}^{(0)},\mathbf{\tilde{y}})>...>\mathcal{L}(\mathbf{y}^{(t)},\mathbf{\tilde{y}}) > \mathcal{L}(\mathbf{y}^{(t+1)},\mathbf{\tilde{y}}) > ... > \mathcal{L}(\mathbf{\tilde{y}},\mathbf{\tilde{y}})$. 
%-------------------------------
\subsection{The Universal Approximation Theorem}
An important mathematical theorem which underpins neural networks is the Universal Approximation Theorem, proved in Ref. \cite{Cybenko}. This theorem states that a feed-forward neural network (FNN) with a single hidden layer containing a finite number of neurons can approximate any continuous function on compact subsets of $\mathbb{R}^n$, given an appropriate activation function. A feed-forward neural network is a neural network within which information flows in one direction, from the input layer through the hidden layers to the output layer, without any loops or feedback connections. Formally, for any continuous function $f: \mathbb{R}^n \to \mathbb{R}$ and any $\epsilon > 0$, there exists a FNN with weights $w_{ij}$, biases $b_i$, and an activation function $h$, such that the network's output $\tilde{f}$ satisfies:
\begin{equation}
\| f(\mathbf{x}) - \tilde{f}(\mathbf{x}) \| < \epsilon,
\end{equation}
for all $\mathbf{x} \in \mathbb{R}^n$. This means that the feed-forward neural network can approximate $f$ arbitrary well.
%to within a degree of accuracy. Furthermore, if the hidden layer were to contain an infinite number of neurons (of course, that is computationally impossible), the approximation would be exact and $\epsilon=0$. 
%-------------------------------
\subsection{PyTorch and Auto-differentiation}
\texttt{PyTorch} \cite{pytorch} is a Python module designed for building and training neural networks. It is popular for its dynamic computation graphs. It involves tensor operations, similar to \texttt{NumPy} arrays but with GPU acceleration, making it powerful for numerical computations. \texttt{PyTorch} also has a tool called \textit{automatic differentiation} or \textit{auto-differentiation}. As a neural network is essentially a series of concatenated functions, when applying the \texttt{torch.autograd} package, knowing the NN architecture, it monitors operations on tensors marked with \texttt{requires\_grad=True}, constructing a graph. Upon invoking invoking \texttt{.backward()}, \texttt{PyTorch} navigates this graph, and computes exact gradients numerically by applying the chain rule. Finally, it stores them in the \texttt{.grad} attribute of respective tensors. This automation greatly simplifies the process of computing derivatives for the loss function with respect to the parameters. As a result, it facilitates the computation of the updated parameters \eqref{CH1-GD-SGD-update-rule} at each epoch, thus enhancing the efficiency of training neural networks. Furthermore, \texttt{PyTorch}'s auto-differentiation feature is not limited to parameter gradients, it is also able to compute gradients of tensors with respect to inputs. This is crucial, especially in quantum machine learning, where neural networks are used as wavefunctions, and understanding input-output derivatives is key for computing observables, such as the energy.
%-------------------------------
\subsection{Proposed Neural Network Ansatz}
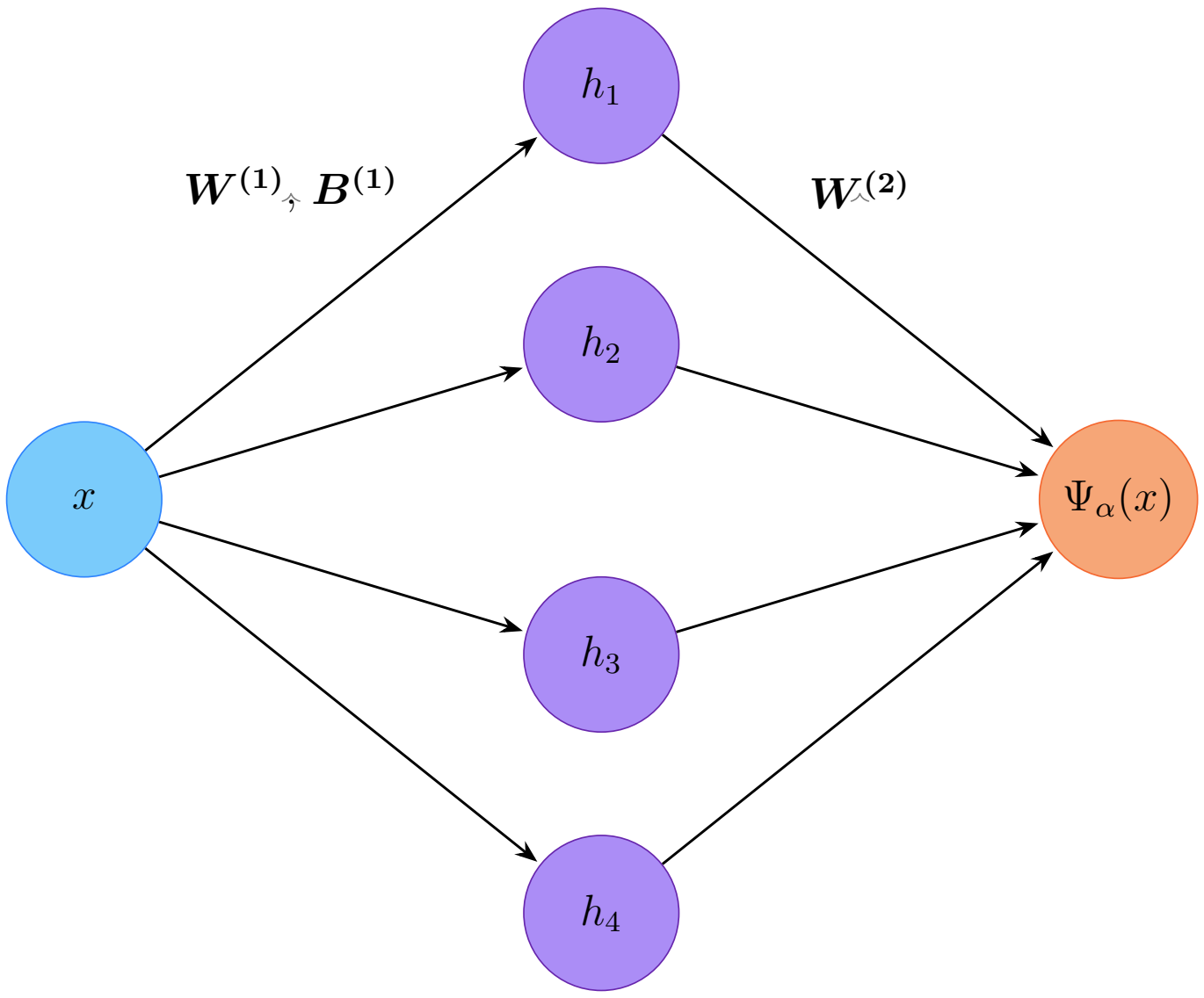
\begin{figure}[htbp]
    \centering
    \resizebox{0.55\linewidth}{!}{ % Resize to 8
    \begin{tikzpicture}[shorten >=1pt,->,draw=black!50, node distance=2.5cm, scale = 1]
    
    % Nodes
    \node[draw=bordercolorblue, circle, fill=fillcolorblue, minimum size=1.5cm, xshift=2cm] (input) {$x$};
    \node[draw=bordercolorpurple, circle, fill=fillcolorpurple, right of=input, xshift=2.5cm, yshift=4cm, minimum size=1.5cm] (h1) {$h_1$};
    \node[draw=bordercolorpurple, circle, fill=fillcolorpurple, right of=input, xshift=2.5cm, yshift=1.5cm, minimum size=1.5cm] (h2) {$h_2$};
    \node[draw=bordercolorpurple, circle, fill=fillcolorpurple, right of=input, xshift=2.5cm, yshift=-1.5cm, minimum size=1.5cm] (h3) {$h_3$};
    \node[draw=bordercolorpurple, circle, fill=fillcolorpurple, right of=input, xshift=2.5cm, yshift=-4cm, minimum size=1.5cm] (h4) {$h_4$};
    \node[draw=bordercolororange, circle, fill=fillcolororange,  right of=input, xshift=7.5cm, minimum size=1.5cm] (output) {$\Psi_\alpha(x)$};
    
    % Edges
    \draw[->, line width=0.25mm, draw=black, >={Stealth}] (input) -- (h1);
    \draw[->, line width=0.25mm, draw=black, >={Stealth}] (input) -- (h2);
    \draw[->, line width=0.25mm, draw=black, >={Stealth}] (input) -- (h3);
    \draw[->, line width=0.25mm, draw=black, >={Stealth}] (input) -- (h4);
    \draw[->, line width=0.25mm, draw=black, >={Stealth}] (h1) -- (output);
    \draw[->, line width=0.25mm, draw=black, >={Stealth}] (h2) -- (output);
    \draw[->, line width=0.25mm, draw=black, >={Stealth}] (h3) -- (output);
    \draw[->, line width=0.25mm, draw=black, >={Stealth}] (h4) -- (output);

    % Write text
    \draw (4,3) node {$\bm{W^{(1)}}$, $\bm{B^{(1)}}$};
    \draw (9.5,3) node {$\bm{W^{(2)}}$};
    \end{tikzpicture}}
    \caption{Neural network architecture serving as the ansatz for a one-dimensional system, where the wavefunction is assumed to be real.}
    \label{fig:CH2-NN-1-output}
\end{figure}

\begin{figure}[h!]
    \centering
    \resizebox{0.55\linewidth}{!}{ % Resize to 8
    \begin{tikzpicture}[shorten >=1pt,->,draw=black!50, node distance=2.5cm, scale = 1]
    
    \definecolor{fillcolorblue}{RGB}{122,203,251} % light blue
    \definecolor{bordercolorblue}{RGB}{46,132,253} % dark blue
    \definecolor{fillcolorpurple}{RGB}{171,141,246} % light purple
    \definecolor{bordercolorpurple}{RGB}{103,38,173} % dark purple
    \definecolor{fillcolororange}{RGB}{246,166,119} % light orange
    \definecolor{bordercolororange}{RGB}{245,104,48} % dark orange
    
    % Nodes
    \node[draw=bordercolorblue, circle, fill=fillcolorblue, minimum size=2cm, xshift=2cm] (input) {$x$};
    \node[draw=bordercolorpurple, circle, fill=fillcolorpurple, right of=input, xshift=2.5cm, yshift=4cm, minimum size=1.5cm] (h1) {$h_1$};
    \node[draw=bordercolorpurple, circle, fill=fillcolorpurple, right of=input, xshift=2.5cm, yshift=1.5cm, minimum size=1.5cm] (h2) {$h_2$};
    \node[draw=bordercolorpurple, circle, fill=fillcolorpurple, right of=input, xshift=2.5cm, yshift=-1.5cm, minimum size=1.5cm] (h3) {$h_3$};
    \node[draw=bordercolorpurple, circle, fill=fillcolorpurple, right of=input, xshift=2.5cm, yshift=-4cm, minimum size=1.5cm] (h4) {$h_4$};
    \node[draw=bordercolororange, circle, fill=fillcolororange,  right of=input, xshift=7.5cm, minimum size=1.5cm, yshift=1.5cm] (output 1) {Re$[\Psi_\alpha(x)]$};
    \node[draw=bordercolororange, circle, fill=fillcolororange,  right of=input, xshift=7.5cm, minimum size=1.5cm, yshift=-1.5cm] (output 2) {Im$[\Psi_\alpha(x)]$};
    
    % Edges
    %\usetikzlibrary{arrows.meta}
    \draw[->, line width=0.25mm, draw=black, >={Stealth}] (input) -- (h1);
    \draw[->, line width=0.25mm, draw=black, >={Stealth}] (input) -- (h2);
    \draw[->, line width=0.25mm, draw=black, >={Stealth}] (input) -- (h3);
    \draw[->, line width=0.25mm, draw=black, >={Stealth}] (input) -- (h4);
    \draw[->, line width=0.25mm, draw=black, >={Stealth}] (h1) -- (output 1);
    \draw[->, line width=0.25mm, draw=black, >={Stealth}] (h2) -- (output 1);
    \draw[->, line width=0.25mm, draw=black, >={Stealth}] (h3) -- (output 1);
    \draw[->, line width=0.25mm, draw=black, >={Stealth}] (h4) -- (output 1);
    \draw[->, line width=0.25mm, draw=black, >={Stealth}] (h1) -- (output 2);
    \draw[->, line width=0.25mm, draw=black, >={Stealth}] (h2) -- (output 2);
    \draw[->, line width=0.25mm, draw=black, >={Stealth}] (h3) -- (output 2);
    \draw[->, line width=0.25mm, draw=black, >={Stealth}] (h4) -- (output 2);

    % Write text
    \draw (4,3.5) node {$\bm{W^{(1)}}$, $\bm{B^{(1)}}$};
    \draw (9.5,3.5) node {$\bm{W^{(2)}}$};
    \end{tikzpicture}}
    \caption{Neural network architecture serving as the ansatz for a one-dimensional system, where the wavefunction is complex.}
    \label{fig:CH2-NN-2-outputs}
\end{figure}
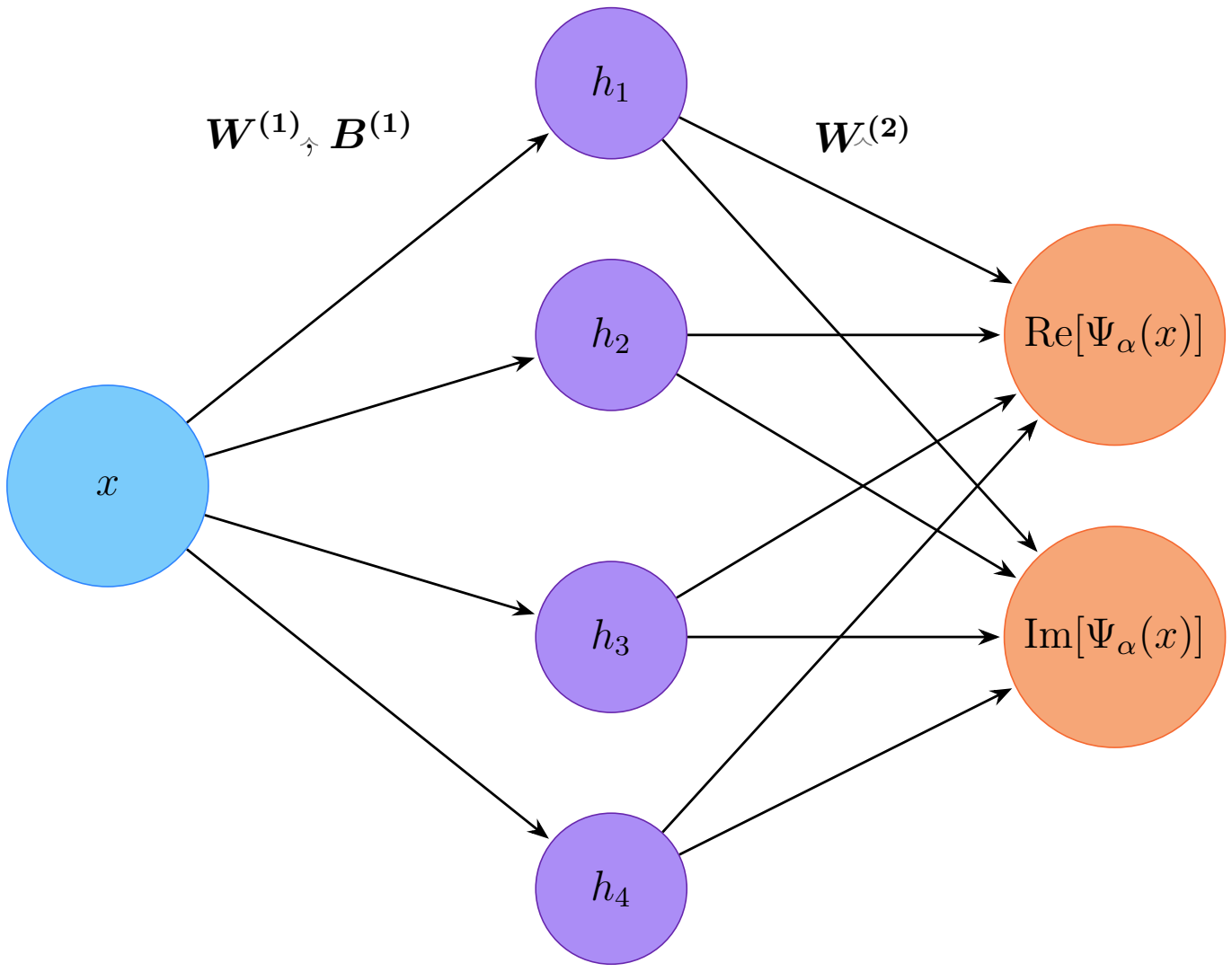

In this chapter, we will continue to work with one-dimensional systems. However, the key difference here is that the ansatz we use will be a neural network. The topology of these neural networks \cite{javi} are shown in Figures \ref{fig:CH2-NN-1-output} and \ref{fig:CH2-NN-2-outputs}.
%will no longer be analytical guesses based on intuition. Instead, we will use two ansatzes that are neural networks \cite{javi}, which are .\\
Both neural networks have a single input corresponding to the value of $x$, which is passed to a hidden layer consisting of four sigmoid activation functions $h_i$ (where $ i=1,2,3,4 $). The main difference between the two networks is that the first has one output, while the second has two outputs. In both architectures, the output represents the value of the wavefunction at $x$. The first network assumes that this value is real (hence, a single output), while the second network accounts for the complex nature of the wavefunction by providing two outputs: the real and the imaginary parts. Both networks share the same sets of weights and biases in the first layer: four weights $ W^{(1)} $ that determine the importance of the input $ x $ to each activation function $ h_i $, and four biases $ B^{(1)} $, each corresponding to a shift in the weighted input of each activation function. The two architectures differ in their output weights $ W^{(2)} $: the first network has four output weights (one for each node in the hidden layer), while the second one has eight output weights (two for each node in the hidden layer, corresponding to each output). The final outputs of both neural networks are given by
\begin{equation}\label{CH2-NN-2-ansatz-outputs}
    \begin{split}
        \Psi_{\alpha}^{(a)}(x) &= \text{NN}_{\alpha}^{(a)}(x) e^{-x^2/2w} =\Psi^{(a)}e^{-x^2/2w} = \sum_{i=1}^4 W^{(2)}_{i}h_i^{(a)}e^{-x^2/2w}, \\
        \Psi_{\alpha}^{(b)}(x) &= \text{NN}_{\alpha}^{(a)}(x) e^{-x^2/2w} =\left(\Psi^{(b)}_1 + i \Psi^{(b)}_2\right)e^{-x^2/2w}=  \sum_{i=1}^4\left( W^{(2)}_{i,1}h_i^{(b)} + i W^{(2)}_{i,2}h_i^{(b)}\right)e^{-x^2/2w},\\
        %\text{where}\\
        %h_i^{(a),(b)} &= \text{sigmoid}\left( W^{(1)}_{i} x + %B^{(1)}_i\right) = \left\{1+\exp\left[-\left(W^{(1)}_{i} x + %B^{(1)}_i\right)\right] \right\}^{-1},
    \end{split}
\end{equation}
where
\begin{equation*}
    h_i^{(a),(b)} = \text{sigmoid}\left( W^{(1)}_{i} x + B^{(1)}_i\right) = \left\{1+\exp\left[-\left(W^{(1)}_{i} x + B^{(1)}_i\right)\right] \right\}^{-1},
\end{equation*}
according to \eqref{CH2-NN-DEF-ouput-neuron}. The term $e^{-x^2/2w}$ with $w=1$ has been manually included in the global wavefunction in order to ensure that at $x\to \pm \infty$, its value decreases exponentially, allowing its normalization. The superscripts (a) and (b) denote the one-output and two-output configurations, respectively. 
%------
%------
%------

These neural network ansatzes can be viewed as black-box functions: given an input, they produce an output. From a variational perspective, the set of variational parameters comprise the weights and biases of the neural network, denoted as $ \alpha = \{W^{(1)}, B^{(1)}, W^{(2)} \} $. Ansatz (a) (Figure \ref{fig:CH2-NN-1-output}) has 12 variational parameters, while ansatz (b) (Figure \ref{fig:CH2-NN-2-outputs}) has 16 parameters (four more, as mentioned). These parameters will be optimized such that the neural network accurately represents the physics of our system.
%---------------------------------------------------------
\section{Variational Monte Carlo}
The Variational Monte Carlo (VMC) method \cite{Battaglia2023} is a computational technique used to estimate the ground state energy of quantum systems. It utilizes three key algorithms :
\begin{itemize}
    \item Monte Carlo integration,
    \item Metropolis-Hastings,
    \item Gradient descent.
\end{itemize}
Building on the principles of the variational method, VMC selects a trial wavefunction, which in this work is represented by a neural network. It computes the energy by computing integrals using Monte Carlo sampling, with numbers generated through the Metropolis-Hastings algorithm, guaranteeing that they follow the wavefunction's norm as the probability distribution. Finally, it optimizes the variational parameters using the gradient descent algorithm to ensure the trial wavefunction provides the best approximation to the system's true ground state.
%-------------------------------
\subsection{Monte Carlo Integration}
Monte Carlo integration is a method of the family of Monte Carlo methods used for estimating integrals. It is particularly used for high-dimensional integrals that are difficult to compute analytically. Suppose that we want to compute a one-dimensional integral of a function $f(x)$ over an interval $[a,b]$
\begin{equation}\label{CH2-VMC-MC-int}
    I =\int^b_a f(x) dx.
\end{equation}
We generate random samples $x^{(1)}, x^{(2)},...,x^{(N_{\text{cf}})}$ distributed uniformly in $[a,b]$. And then, we approximate the integral by the average of the function values at each $x^{(i)}$
\begin{equation}
    I \approx \frac{b-a}{N_{\text{cf}}} \sum_{i=1}^{N_{\text{cf}}} f(x^{(i)}),
\end{equation}
where a scale factor due to the length of the interval appears, $\text{N}_{\text{cf}}$ is the total number of sample points (configurations) and $f(x^{(i)})$ is the value of $f$ at each sampled point $x^{(i)}$.\\

Importance sampling \cite{joseph2019markov} is a variance of this method. Basically, instead of dealing with a uniform distribution that generates the samples, we work with a sampling distribution that puts more weight on regions where the integrand is more relevant, making the method more efficient. The fundamental concept still involves approximating the integral \eqref{CH2-VMC-MC-int} by an average of the function values. This integral can be rewritten
\begin{equation}\label{CH2-VMC-MC-int-rewritten}
    I =\int^b_a \frac{f(x)}{\rho(x)}\rho(x) dx,
\end{equation}
where $\rho(x)$ is the sampling distribution and now the integrand is $\frac{f(x)}{\rho(x)}$. Therefore, the Monte Carlo estimate of an integral \eqref{CH2-VMC-MC-int} in importance sampling is
\begin{equation}\label{CH2-VMC-MC-formula}
   I = \int_a^b f(x) \approx \frac{1}{N_{\text{cf}}} \sum_{i=1}^{N_{\text{cf}}}\frac{f(x^{(i)})}{\rho(x^{(i)})} ,
\end{equation}
where the sampled points $x^{(i)}$ are distributed according to $\rho(x)$. In order to generate them, we make us of the Metropolis-Hastings algorithm.\\

One last note is that the approximation in \eqref{CH2-VMC-MC-formula} would be an equality in the theoretical case in which ${\text{N}_{\text{cf}}} \to \infty$. However, as this is a numerical method, this limit can never be reached.
%----------------------
\subsubsection{Bootstrap}
In Monte Carlo integration, the error on the integral \eqref{CH2-VMC-MC-formula} is given by the Central Limit Theorem \cite{Gattringer2010}
\begin{equation}\label{CH2-VMC-MC-CLT}
    \delta I = \frac{\sigma_I}{\sqrt{N_{\text{cf}}}},
\end{equation}
where $\sigma_I$ is the square root of the variance of the integrands $\frac{f(x^{(i)})}{\rho(x^{(i)})}$. Thus, by increasing the number of samples, we decrease the error.\\

The bootstrap technique, explained in Ref. \cite{Gattringer2010}, gives a better estimation of the errors. Starting from an original sample (obtained from the MH) new ones are generated by choosing randomly data out of the original set ($\text{N}_{\text{cf}}=10^4$). This costs almost nothing, as we are recycling original data for building new sets. Of course some values will enter more than once in the new sets and some will not even enter. We do that $\text{N}_\text{boot}$ times and compute its Monte Carlo estimate of the integral. Then one estimates the variance of the values of the integral $\sigma_I^2$ with respect to the unmodified mean $\bar{I}$, computed with the original sample. As a result, the absolute error in the integral will be the square root of this variance: $I = \bar{I} \pm \sigma_I$.
%-------------------------------
\subsection{Metropolis-Hastings Algorithm}
\label{subsec:CH2-MH}
The Metropolis-Hastings algorithm (MH) is a method \cite{joseph2019markov} used to generate a sequence of random samples from a probability distribution that is difficult to sample directly. It is particularly useful when direct sampling is impractical due to the complexity of the distribution or when only unnormalized probabilities (up to a constant factor) are known.\\

A step-by-step explanation of how this algorithm works is:
\begin{enumerate}[label=\mylabel]
    \item Start with an initial state $x^{(0)}$ that can be chosen from some initial distribution or manually based on prior knowledge.
    \item Generate a candidate state $x'$ from a proposal distribution $g(x'|x^{(t)})$.  This proposal distribution is often chosen to be symmetric, meaning $ g(x'|x^{(t)}) = g(x^{(t)}|x')$, but it can be asymmetric as well.
    \item  The acceptance probability is computed
    \begin{equation}\label{CH2-VMC-MH-ap}
        \alpha (x^{(t)},x') = \text{min} \left(1, \hspace{2mm} \frac{P(x')g(x^{(t)}|x')}{P(x^{(t)})g(x'|x^{(t)})} \right),
    \end{equation}
    where $P(x)$ is the target distribution we want to sample from (up to a normalizing constant) and $g(x'|x^{(t)})$  is the proposal distribution used to generate $x'$ given $x^{(t)}$. \\

    If a symmetric proposal distribution where to be used, the acceptance probability \eqref{CH2-VMC-MH-ap} would be
    \begin{equation}\label{CH2-VMC-MH-ap-sym}
        \alpha (x^{(t)},x') = \text{min} \left(1, \hspace{2mm} \frac{P(x')}{P(x^{(t)})} \right).
    \end{equation}    
    \item A uniform random number is generated: $u \sim \text{Uniform}(0,1)$. If $u \le \alpha (x^{(t)},x') $ the candidate $x'$ is accepted, i.e $x^{(t+1)}=x'$; otherwise, $x'$ is rejected and $x^{(t+1)}=x^{(t)}$.
    \item Finally, steps (\textit{ii}) to (\textit{iv}) are repeated until we have collected $\text{N}_{\text{cf}}$ samples or configurations $x^{(1)},x^{(2)},...,x^{(N_{\text{cf}})}$.
\end{enumerate}
The sequence $x^{(1)},x^{(2)},...,x^{(N_{\text{cf}})}$ forms a Markov chain whose stationary distribution is the target distribution $P(x)$.\\

Some factors to be taken into account in the performance of the Metropolis-Hastings algorithm are
\begin{itemize}
  \item \textbf{Choice of Proposal Distribution.} The efficiency of the algorithm depends significantly on the selection of the proposal distribution $ g(x^{(t)}|x') $. 
  It should be chosen so that it explores sufficiently the target distribution.

  \item \textbf{Burn-in Period and Detailed Balance.} In practice, before starting saving configurations, the initial samples $ x^{(0)} $ to $ x^{(\text{N}_{\text{th}})} $ are often discarded to allow the Markov chain to converge to its stationary distribution, where the configurations produced reflect the equilibrium distribution $P(x)$ . This initial phase is known as the burn-in period or thermalization. Once it is reached, the principle of detailed balance ensures that the Markov chain will maintain the target distribution $P(x)$ as its stationary distribution.

  \item \textbf{Efficiency and Autocorrelation.} Like other Markov Chain Monte Carlo methods, the efficiency of MH depends on the mixing properties of the Markov chain it generates. Efficient mixing implies that the chain explores the state space effectively, minimizing autocorrelation between successive samples and thereby producing a more representative sample from $P(x)$. The presence of efficient mixing will depend on the previous two points: the choice of the proposal distribution and that the thermalisation of the distribution is achieved.
  
  The parameter $ \text{N}_{\text{save}} $ is often used to control the autocorrelation on the samples: it specifies how often configurations are saved, which guarantees that the output configurations are decorrelated and provide a more accurate estimation of $P(x)$. 
\end{itemize}
Proper tuning of $ \text{N}_{\text{save}}$, $ \text{N}_{\text{th}}$ along with the choice of proposal distribution is crucial for optimizing the algorithm's performance.
%----------------------
\subsubsection{Example}
Let us examine an example. We want to sample configurations from the target distribution
\begin{equation}
    P(x) = \frac{1}{\sqrt{\pi}}e^{-x^2},
\end{equation}
that is already normalised. For the proposal distribution we will take the Gaussian
\begin{equation}
    g(x|y) =  \frac{1}{\sqrt{2\pi\sigma^2}} e^{-\frac{(x-y)^2}{2\sigma^2}}.
\end{equation}
To explore the behavior of the algorithm under different conditions, we experimented with various values of the width: $ \sigma =$ 0.01, 0.1, 1, 10, 50, and 100. Each experiment involved initialization at $ x^{(0)}=2 $ and it shows the evolution of the sampled values over iterations. The parameters $ \text{N}_{\text{th}} $ and $ \text{N}_{\text{save}} $ have been omitted (i.e $ \text{N}_{\text{th}} =0 $ and $ \text{N}_{\text{save}} =1$ ) in order to study the burn-in period and the autocorrelation.\\

Looking at Figures \ref{fig:B1-VMC-MH-EX-x}, \ref{fig:B1-VMC-MH-EX-x-hist}, several notable trends emerge:
\begin{itemize}
    \item For small $\sigma$ values, such as 0.01, the proposal distribution generates values of $x$ that are very close to the current one due to the narrow dispersion. This results in high acceptance ratios. However, this comes at a cost: the algorithm progresses slowly as the steps taken are small. Consequently, the distribution of $x$ values thermalizes slowly. This lack of thermalization is evident in the histogram, where values predominantly cluster towards the right, indicating an incomplete exploration of the target distribution's space. Additionally, the small $\sigma$ values lead to high autocorrelation, as consecutive samples are very similar, reflecting the slow movement through the state space.

    \item As $\sigma$ increases from 0.1 to 1, we observe a transitional phase where the behavior shifts gradually towards achieving thermalization. At $\sigma = 1$, we observe a thermalized distribution of $x$ values. Notably, the histogram aligns closely with the analytical expression of the target distribution, indicating a successful exploration and sampling process. The autocorrelation in this intermediate range decreases, as the algorithm makes more significant moves between samples, ensuring a more thorough exploration of the state space.

    \item Conversely, for larger $\sigma$ values such as 10, 50, and 100, the proposal distribution is very narrow and generates significantly disparate values of $x$ compared to the current ones. Consequently, the acceptance ratio diminishes as a substantial portion of proposed steps are rejected. This rejection leads to a proliferation of repeated $x$ values, as the algorithm revisits similar positions due to the large steps performed. Consequently, the resulting histograms deviate from the target probability distribution, exhibiting inflated bins where frequent revisitings occur. The high $\sigma$ values also result in high autocorrelation, as the algorithm tends to reject proposals frequently, causing it to stay in the same state for multiple steps.
\end{itemize}
In brief, the tuning of the width of the standard deviation of the proposal distribution is important to efficiently employ the Metropolis-Hasting algorithm. 
%If it is too low, the acceptance ratio is high while the configuration space is underexplored. Whereas, if it is too large, the acceptance ratio is low leading to a high repetition on the samples, yielding to a non representative distribution of the sates.
%-------------------------------
\subsection{Gradient Descent Algorithm for Variational Monte Carlo}
\label{subsec:GDA-VMC}
The gradient descent algorithm has already been explained in Chapter \ref{chap:I}, Section \ref{sec:CH1-GDA}. In VMC, the flow of the gradient descent algorithm will be the same as 
pictured in Figure \ref{fig:CH1-SGD-chart}. What is new is that the steps of evaluating the energy and computing its gradients (steps (\textit{ii}) and (\textit{iii}) of the SGD \ref{subsec:SGD}), which involves numerical integration and differentiation, are now more complex. %In addition, as we are studying one-dimensional systems, the expressions provided will be applied to the anharmonic oscillator \eqref{CH1-AHO-hamiltonian}.
%----------------------
\subsubsection{Evaluation of the Energy}
Firstly, the computation of the integral of the expectation value of the Hamiltonian (i.e. the energy)
\begin{equation}\label{CH2-VMC-GDA-VMC-int-energy}
    \begin{split}
        E[\Psi_\alpha]=\braket{\Psi_\alpha|\hat{H}|\Psi_\alpha}&=\int dx  \Psi_\alpha^*(x)H\Psi_\alpha(x),
    \end{split}
\end{equation}
is no longer performed using \texttt{vegas}. Instead, the integral is computed using a combination of the Metropolis-Hastings algorithm and Monte Carlo integration with importance sampling.\\

Eq. \eqref{CH2-VMC-GDA-VMC-int-energy} can be rewritten as
\begin{equation}\label{CH2-VMC-MC-exact-int}
    E[\Psi_\alpha]= \int dx \Psi_\alpha^*(x)\Psi_\alpha(x)\Psi_\alpha^{-1}(x)H\Psi_\alpha(x) =\int dx |\Psi_\alpha(x)|^2\Psi_\alpha^{-1}(x)H\Psi_\alpha(x).
\end{equation}
The Monte Carlo estimate for the integral \eqref{CH2-VMC-MC-formula} is then
\begin{equation}\label{CH2-VMC-MC-num-int}
   E[\Psi_\alpha]\approx \frac{1}{N_{\text{cf}}}\sum_{i=1}^{N_{\text{cf}}}\bigg[\Psi_\alpha^{-1}(x)H\Psi_\alpha(x)\bigg]_{x=x^{(i)}} ,
\end{equation}
provided configurations $x^{(i)}$ are sampled according to  $|\Psi_\alpha(x)|^2$.\\

\begin{figure}[H]
    \centering
    \begin{subfigure}[c]{0.45\textwidth}
        \centering
        \includegraphics[width=\linewidth]{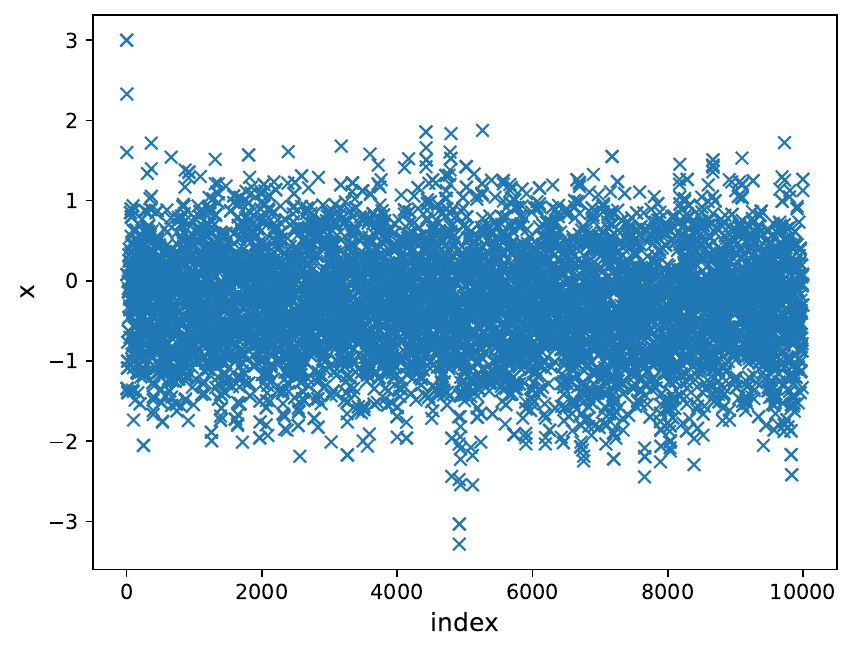}
        \caption{Values of $x$.}
        \label{fig:CH2-VCM-MH-NN-x}
    \end{subfigure}
    \hfill
    \begin{subfigure}[c]{0.45\textwidth}
        \centering
        \includegraphics[width=\linewidth]{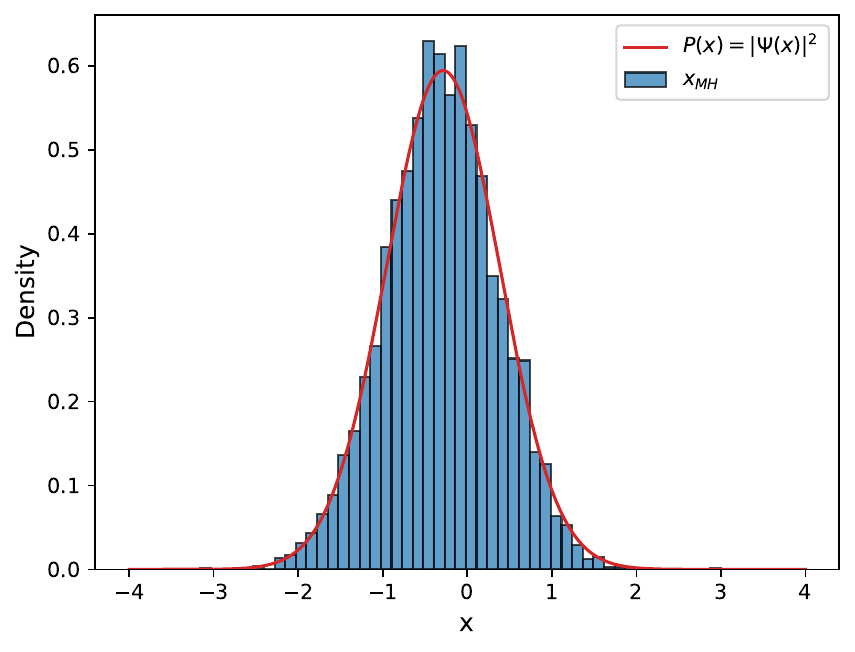}
        \caption{Histogram of values of $x$.}
        \label{fig:CH2-VCM-MH-NN-x-hist}
    \end{subfigure}
    \caption{(a) Values of $x$ visited by the Metropolis-Hastings algorithm at each iteration and (b) histogram of values of $x$ visited by the algorithm along with the exact target distribution. $\text{N}_{\text{cf}}=10^4$.}
    \label{fig:CH2-VCM-MH-NN-x-combined}
\end{figure}

For the anharmonic oscillator system \eqref{CH1-AHO-hamiltonian}, the Monte Carlo estimate of the energy \eqref{CH2-VMC-MC-num-int} is
\begin{equation}\label{CH2-VMC-GD-num-int-aho}
    E[\Psi_\alpha]\approx \frac{1}{N_{\text{cf}}}\sum_{i=1}^{N_{\text{cf}}}\bigg[-\frac{1}{2}\Psi_\alpha^{-1}(x^{(i)})\frac{\partial^2 \Psi_\alpha(x)}{\partial x^2}\bigg|_{x=x^{(i)}} +\frac{1}{2}\mu^2 \left(x^{(i)}\right)^2+\lambda \left(x^{(i)}\right)^4\bigg].
\end{equation}
To generate $x^{(i)}$ according to $|\Psi_\alpha(x)|^2$, the Metropolis-Hastings algorithm is employed. The target distribution is the norm of our wavefunction
\begin{equation}
    P(x) = \left|\Psi_\alpha(x)\right|^2,
\end{equation}
where $\Psi_\alpha(x)$ represents the variational ansatz. The NN has been initialized with random values of weights and biases to approximate the wavefunction of the anharmonic oscillator system, up to a normalization constant. This constant does not affect the acceptance probability \eqref{CH2-VMC-MH-ap} as the target distribution appears in both the numerator and denominator, thus cancelling out. The proposal distribution is chosen to be a Gaussian,
\begin{equation}
    g(x|y) = \frac{1}{\sqrt{2\pi}} e^{-\frac{(x-y)^2}{2\sigma^2}},
\end{equation}
with $\sigma = 1$.
%This choice is motivated by the intuition that the ground state of a harmonic oscillator mimics a normal distribution. Although our system is an anharmonic oscillator, the knowledge from the unperturbed harmonic oscillator guides to our selection of the proposal distribution.\\
Therefore, $\sigma = 1$ represents the point at which the algorithm achieves effective thermalization while maintaining a reasonable acceptance ratio. This efficiency of the choice is illustrated in Figure \ref{fig:CH2-VCM-MH-NN-x-combined}, where using this proposal distribution allows us to sample the wavefunction's norm correctly (i.e., obtaining thermalized configurations that provide a robust exploration of the target's distribution space), regardless of the values of the variational parameters $\alpha$ (i.e., the weights and biases of the neural network).

%----------------------
\subsubsection{Obtaining the Gradients}
Once we have computed the energy using Monte Carlo, to minimize it we need to vary it with respect to the variational parameters:
\begin{equation}
    \frac{\partial E[\Psi_\alpha]}{\partial \alpha} =  \frac{\partial \braket{\Psi_\alpha|\hat{H}|\Psi_\alpha} }{\partial \alpha},
\end{equation}
where employing \eqref{CH2-VMC-GDA-VMC-int-energy} yields to
\begin{equation}\label{CH2-VM-GD-grad-pre-H}
    \frac{\partial E[\Psi_\alpha]}{\partial \alpha} = \int dx  \left( \frac{\partial \Psi_\alpha^*(x)}{\partial \alpha }H\Psi_\alpha(x) + \Psi_\alpha^*(x) \frac{\partial H\Psi_\alpha(x)}{\partial \alpha}\right).
\end{equation}
Considering the expression of the Hamiltonian \eqref{CH1-AHO-hamiltonian}, Eq. \eqref{CH2-VM-GD-grad-pre-H} involves computing four types of derivatives:
\begin{equation}
    \begin{split}
        \frac{\partial \Psi_\alpha}{\partial \alpha}, \hspace{1mm}
        \frac{\partial^2 \Psi_\alpha}{\partial x^2}, \hspace{1mm}
        \frac{\partial^3 \Psi_\alpha}{\partial \alpha \partial x^2}, \hspace{1mm}
        \frac{\partial x}{\partial \alpha }.
    \end{split}
\end{equation}
Instead of the previous approach, a more sophisticated method is suggested in Ref. \cite{Luo2023Gauge}:
\begin{equation}
    \frac{\partial E[\Psi_\alpha] }{\partial \alpha}= \frac{\partial\braket{\Psi_\alpha|\hat{H}|\Psi_\alpha}}{\partial\alpha} =2 \int dx\text{ Re} \left\{|\Psi_\alpha(x)|^2\frac{\partial\log\Psi^*_\alpha(x)}{\partial\alpha} \frac{H\Psi_\alpha(x)}{\Psi_\alpha(x)}\right\},
\end{equation}
as developed in \eqref{B-1D-VMC-GD-smart}.\footnote{After
completion of this thesis, we noticed that the normalization
assumption underlying the identification of this expression with
the energy gradient had not been made explicit. Equation
\eqref{B-1D-VMC-GD-smart} differentiates the matrix element
$\langle\Psi_\alpha|\hat H|\Psi_\alpha\rangle$.
For the unnormalized neural-network ansatz used here, the
variational energy is instead the Rayleigh quotient, whose
derivative also includes the contribution from
$\langle\Psi_\alpha|\Psi_\alpha\rangle$.
Consequently, $E_{\mathrm{loc}}$ in
Eq.~\eqref{CH2-VMC-GD-grad-final} must be replaced by
$E_{\mathrm{loc}}-E[\Psi_\alpha]$.} Using \eqref{CH2-VMC-MC-formula} we obtain
\begin{equation}\label{CH2-VMC-GD-grad-final}
    \frac{\partial E[\Psi_\alpha] }{\partial \alpha}\approx \frac{2}{N_{\text{cf}}}\sum_{i=1}^{N_{\text{cf}}} \text{ Re} \left\{\frac{\partial\log\Psi^*_\alpha(x)}{\partial\alpha}\bigg|_{x=x^{(i)}}E_{\text{loc}}(x^{(i)},\alpha)\right\},
\end{equation}
where $E_{\text{loc}}(x,\alpha) = \frac{H\Psi_\alpha(x)}{\Psi_\alpha(x)}$ and configurations are sampled as desired $x^{(i)} \sim |\Psi_\alpha(x)|^2$.\\

With \eqref{CH2-VMC-GD-grad-final} the gradient of the energy in the variational space can be computed in a cleaner way, involving only first-order derivatives along with the local energy. These derivatives are automatically computed by \texttt{PyTorch}'s auto-differentiation tool, given that  $\Psi_\alpha(x)$ is a neural network.
%---------------------------------------------------------
\section{Thermalisation and Autocorrelation Analysis}
Before running our gradient descent code, we need to study the configurations generated through the Metropolis-Hastings algorithm. This means studying the burn-in period and the autocorrelation \cite{Gattringer2010} between the configurations sampled.
%-------------------------------
\subsection{Thermalization}
In Monte Carlo simulations, a \textit{cold start} refers to initializing the system in a highly ordered, non-equilibrium state. An example of this might be setting all position variables in a uniform configuration. Such starting point will require a long burn-in period, meaning that meaningful data will take time to be collected. In contrast, a \textit{hot start} initializes the system in a highly disordered state, which can sometimes be a state almost representative of a thermalized configuration. Therefore, the burn-in period will take much less time, reducing the computational cost as compared to a cold start.\\
%would be a cold start, as it is far from equilibrium. Conversely, starting at $x^{(0)} = 0$ would be a hot start, since it is close to the equilibrium position, as the ground state of the system is a Gaussian centered at zero.\\

\begin{figure}[h!]
    \centering
    \begin{subfigure}[b]{0.4\textwidth}
        \includegraphics[width=\textwidth]{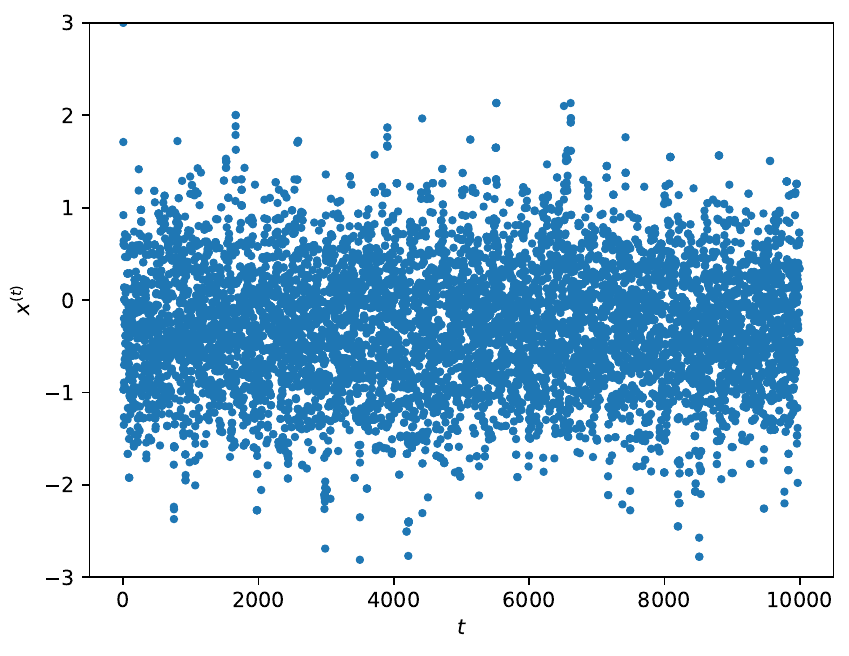}
        \caption{General view.}
        \label{fig:CH2-THERMALISATION-X_0-3-GEN}
    \end{subfigure}
    \hfill
    \begin{subfigure}[b]{0.4\textwidth}
        \includegraphics[width=\textwidth]{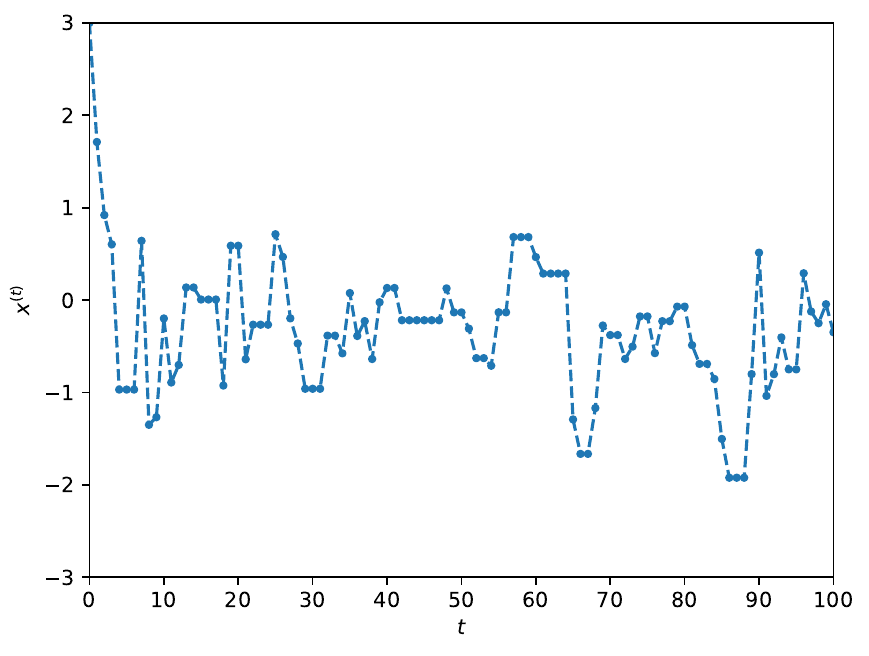}
        \caption{Zoomed view.}
        \label{fig:CH2-THERMALISATION-X_0-3-ZOOM}
    \end{subfigure}
    \caption{Representation of the local value of the observable $\hat{x}$ for the start $x^{(0)} = 3$ as function of Monte Carlo time.}
    \label{fig:CH2-THERMALISATION-X_0-3}
\end{figure}

\begin{figure}[h!]
    \centering
    \begin{subfigure}[b]{0.4\textwidth}
        \includegraphics[width=\textwidth]{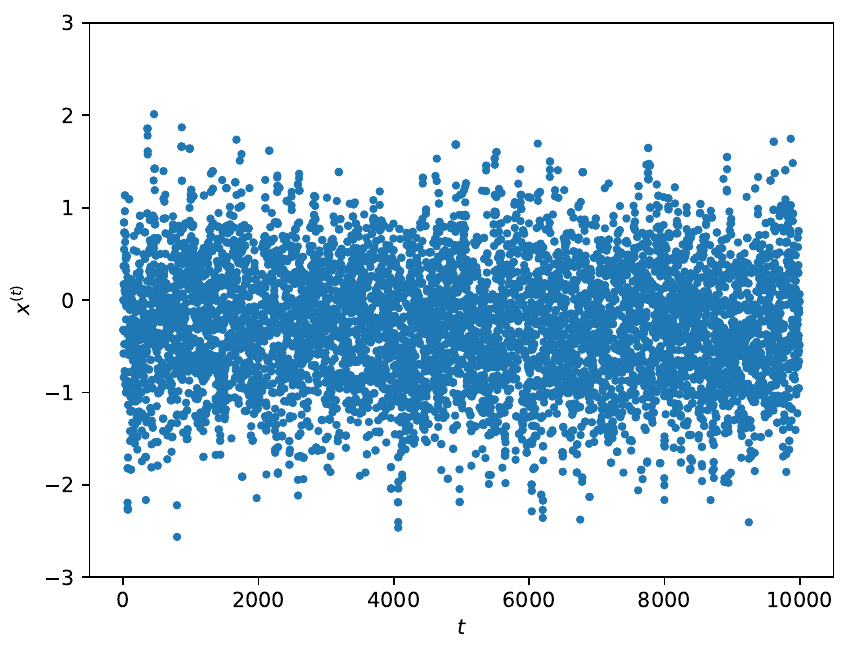}
        \caption{General view.}
        \label{fig:CH2-THERMALISATION-X_0-0-GEN}
    \end{subfigure}
    \hfill
    \begin{subfigure}[b]{0.4\textwidth}
        \includegraphics[width=\textwidth]{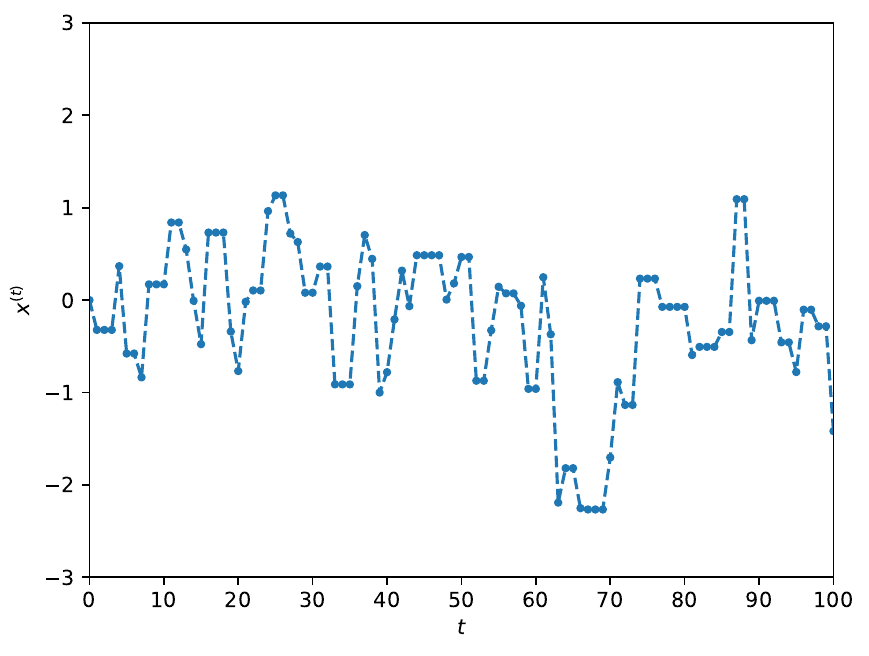}
        \caption{Zoomed view.}
        \label{fig:CH2-THERMALISATION-X_0-0-ZOOM}
    \end{subfigure}
    \caption{Representation of the local value of the observable $\hat{x}$ for the start $x^{(0)} = 0$ as function of Monte Carlo time.}
    \label{fig:CH2-THERMALISATION-X_0-0}
\end{figure}

In the context of the Markov chain algorithm we are working with, which updates the observable $\hat{x}$ by proposing new values and accepting or rejecting these according to the Metropolis-Hastings criterion, the type of initialization is relevant. For example, in a harmonic oscillator where the equilibrium state is centered around zero, starting at $x^{(0)} = 3$ and starting at $x^{(0)} = 0$ is not equally efficient. These two examples are executed for just one epoch, involving Metropolis-Hastings and Monte Carlo sampling methods. Using the obtained configurations, Figures \ref{fig:CH2-THERMALISATION-X_0-3} and \ref{fig:CH2-THERMALISATION-X_0-0} display the observable $\hat{x}$ as a function of Monte Carlo time (i.e., the step in the Markov chain) for these two starts. All results correspond to a harmonic oscillator ($\lambda=0$) with stiffness $\mu = 1$, with a total number of sampled configurations $\text{N}_{\text{cf}} = 10^4$, and the ansatz  shown in Figure \ref{fig:CH2-NN-2-outputs}.\\

We obtain the following results: for both starts, thermalization is achieved as shown in Figures \ref{fig:CH2-THERMALISATION-X_0-3-GEN} and \ref{fig:CH2-THERMALISATION-X_0-0-GEN}, with all values distributed around the equilibrium. However, when examining the zoomed-in Figures \ref{fig:CH2-THERMALISATION-X_0-3-ZOOM} and \ref{fig:CH2-THERMALISATION-X_0-0-ZOOM}, it can be observed that the first start reaches thermalization faster (it basically starts in an equilibrium state), while the second one takes around 10 steps to reach it. Even then, as we are dealing with $\text{N}_{\text{cf}} = 10^4$ configurations, this burn-in process is relatively small.\\

Despite its minimal impact, in the results presented in the following section, the initial $\text{N}_{\text{th}} = 10$ configurations will be disregarded. These configurations do not contribute to the sampled configurations used to obtain a Monte Carlo estimate for the energy.
%-------------------------------
\subsection{Autocorrelation}
Samples generated through the MH algorithm are required to compute the Monte Carlo estimate of an integral. Let us recall the Monte Carlo estimate of the energy \eqref{CH2-VMC-GD-num-int-aho} for the anharmonic oscillator
%, we now delve into studying its autocorrelation and analysing how much much information of a sample is carried onto the next one.\\
\begin{equation}\label{CH2-autocorrelation-H(xi)}
    \braket{\Psi_\alpha|\hat{H}|\Psi_\alpha}\approx \frac{1}{N_{\text{cf}}}\sum_{i=1}^{N_{\text{cf}}}H(x^{(i)}),
\end{equation}
where
\begin{equation}
    H(x^{(i)})=-\frac{1}{2}\Psi_\alpha^{-1}(x^{(i)})\frac{\partial^2 \Psi_\alpha(x)}{\partial x^2}\bigg|_{x=x^{(i)}} +\frac{1}{2}\mu^2 \left(x^{(i)}\right)^2+\lambda \left(x^{(i)}\right)^4.
\end{equation}
The autocorrelation function gives us information about how correlated the samples are, and is defined \cite{Gattringer2010} as:
\begin{equation}\label{CH2-atucorrelation-func-def}
    C_X (X_i, X_{i+t}) = \langle(X_i - \langle X_i \rangle) (X_{i+t} - \langle X_{i+t} \rangle)\rangle = \langle X_i X_{i+t} \rangle - \langle X_i \rangle \langle X_{i+t} \rangle.
\end{equation}
For a Markov chain in equilibrium, the autocorrelation function depends only on the separation $t$, and it is defined as:
\begin{equation}\label{CH2-atucorrelation-func-def-t}
    C_X(t) = C_X(X_i, X_{i+t}).
\end{equation}
Here, the state variable $X_i$ represents the Hamiltonian of the system, so that
\begin{equation}\label{CH2-atucorrelation-func-H-t}
   \begin{split}
        C_H(t) &= C_H\left(H\left(x^{(i)}\right)\right), \left(H\left(x^{(i+t)}\right)\right) = \frac{1}{N_{\text{cf}}-t} \sum_{i=1}^{N_{\text{cf}}-t} \left( H(x^{(i)}) - \braket{\hat{H}} \right) \left( H(x^{(i+t)}) - \braket{\hat{H}} \right) \\
        &=  \frac{1}{N_{\text{cf}}-t} \sum_{i=1}^{N_{\text{cf}}-t} \left(E_{\text{loc}}(x^{(i)},\alpha)-\bar{E} \right) \left(E_{\text{loc}}(x^{(i+t)},\alpha)-\bar{E} \right),
   \end{split}
\end{equation}
where $H(x^{(i)})$ is defined as above in \eqref{CH2-autocorrelation-H(xi)} and $\bar{E}$ is the Monte Carlo average of the energy.
%\begin{enumerate}[label=(\alph*)]
Notably, for $t=0$, \eqref{CH2-atucorrelation-func-H-t} simplifies to
\begin{equation}\label{CH2-atucorrelation-func-H-t=0}
    C_H(0) = \frac{1}{N_{\text{cf}}} \sum_{i=1}^{N_{\text{cf}}} \left( H(x^{(i)}) - \braket{\hat{H}} \right)^2 = \sigma_H^2.
\end{equation}
\begin{comment}
\item If we take the largest $t=\text{N}_{\text{cf}}-1$, the summation in \eqref{CH2-atucorrelation-func-H-t} consists only of one term
\begin{equation}
\begin{split}
    C_H(N_{\text{cf}}-1) &= \left( H(x^{(1)}) - \braket{\hat{H}} \right) \left( H(x^{(N_{\text{cf}})}) - \braket{\hat{H}} \right) \\
    &= \left(E_{\text{loc}}(x^{(1)},\alpha)-\bar{E}\right)\left(E_{\text{loc}}(x^{(N_{\text{cf}})},\alpha)-\bar{E}\right).
\end{split}
\end{equation} 
\end{comment}
%\end{enumerate}

We are going to study the normalized autocorrelation function $\Gamma_H$, defined as
\begin{equation}\label{CH2-AUTOCORRELATION-normalised-func-def}
    \Gamma_H (t)= \frac{C_H(t)}{C_H(0)} = \frac{\frac{1}{N_{\text{cf}}-t} \sum_{i=1}^{N_{\text{cf}}-t} \left(E_{\text{loc}}(x^{(i)},\alpha)-\bar{E} \right) \left(E_{\text{loc}}(x^{(i+t)},\alpha)-\bar{E} \right)}{\sigma_H^2},
\end{equation}
in order to study the autocorrelation of the samples. This function typically exhibits an exponential behavior for large $t$ \cite{Gattringer2010}, described as:
\begin{equation}\label{CH2-AUTOCORRELATION-normalised-func-exp}
    \Gamma_H(t) \sim e^{-t/\tau_{H,exp}},
\end{equation}
where $\tau_{H,\text{exp}}$ denotes the exponential autocorrelation time for $H$.\\

By studying this function, we can extract information about the correlation of the samples. We want this samples to be as decorrelated as possible, so that the Monte Carlo estimator of the energy \eqref{CH2-VMC-MC-num-int} does not depend in which configurations sampled. In addition, by guaranteeing this, we can make us of the square root of the variance as an estimate of the error.
%-------------
\subsubsection{Proposal Distribution}
We analyzed the autocorrelation in Markov chains generated using
a Gaussian proposal distribution with width $\sigma = 0.01, 0.1, 1, 5, 10, 100$.\\

The normalized autocorrelation function \eqref{CH2-AUTOCORRELATION-normalised-func-def} is depicted for each $\sigma$ in Figures \ref{fig:B1-AUTOCORRELATION} and \ref{fig:B1-AUTOCORRELATION-ZOOM}. All plots correspond to the harmonic oscillator ($\lambda=0$) with stiffness $\mu = 1$ using ansatz \ref{fig:CH2-NN-2-outputs}. In all cases, the number of sampled configurations is $\text{N}_{\text{cf}} = 10^4$, with the initial $\text{N}_{\text{th}} = 10$ configurations disregarded due to the burn-in period, as previously discussed. The Markov chain was initialized at $x^{(0)} = 0$.\\

In these plots of the autocorrelation function, we fit an exponential of the form \eqref{CH2-AUTOCORRELATION-normalised-func-exp}. The parameter $\tau_{H,\text{exp}}$ corresponds to the autocorrelation time $\tau_H$, which measures how quickly configurations in the system decorrelate over Monte Carlo time. %In Table \ref{tab:CH2-AUTOCORRELATION-N-save}, we present the values of $\tau_H$ corresponding to different $\sigma$ values, alongside with the acceptance ratios.\\
%, where the argument of the exponential is the inverse of the exponential autocorrelation time $\tau_{H,\text{exp}}$. 
We observe that as we vary $\sigma$, especially when it takes extreme values $\sigma = 0.01$ or $\sigma = 100$, the approximation to an exponential fit of the autocorrelation function worsens. This is because these values are found in  the two limits discussed in the Metropolis-Hastings Section \ref{subsec:CH2-MH}: one with high acceptance ratios and tiny changes in the states, and the other with low acceptance ratios where too many samples are repeated. This explains the high autocorrelation and why the fit \eqref{CH2-AUTOCORRELATION-normalised-func-exp} is of bad quality.\\

\begin{figure}[h!]
    \centering
    \includegraphics[width=0.45\textwidth]{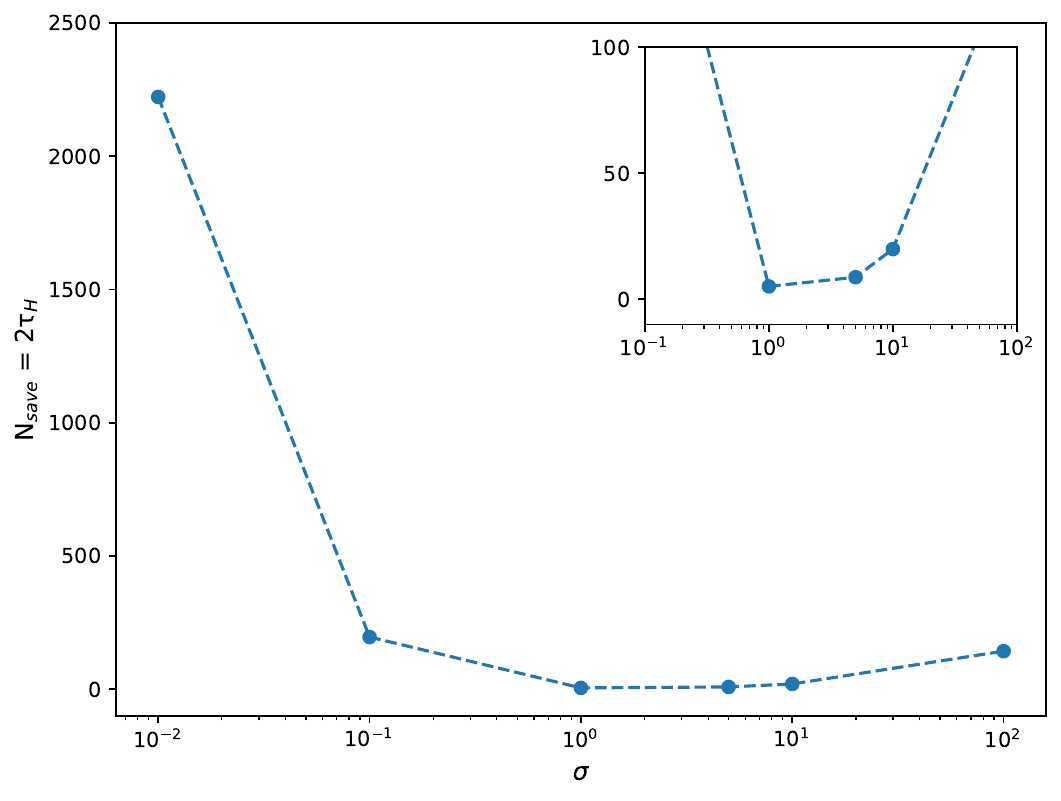}
    \caption{Representation of the values of $\text{N}_{\text{save}}$ in Table \ref{tab:CH2-AUTOCORRELATION-N-save} as a function of the width $\sigma$ of the proposal distribution. }
    \label{fig:CH2-AUTOCORRELATION-N-save}
\end{figure}

In Table \ref{tab:CH2-AUTOCORRELATION-N-save} values of acceptance ratios, autocorrelation time and $\text{N}_{\text{save}}$ are displayed for the different $\sigma$. Here, $\text{N}_{\text{save}} = 2 \tau_H$, as defined in \cite{Gattringer2010}, represents the number of configuration steps in the Markov chain required to generate two decorrelated samples (where the value of the normalized autocorrelation function on the second samples is $e^{-2}$ lower than the first one). These values are plotted in Figure \ref{fig:CH2-AUTOCORRELATION-N-save}, where we observe a 'sweet spot' at $\sigma = 1$ in which the acceptance ratio is moderate (approximately $60\%$) and the autocorrelation time is the lowest. 
%This is not surprising, as in section \ref{subsec:GDA-VMC}, we have already demonstrated that a normal proposal distribution with $\sigma = 1$ effectively reproduces the norm of the wavefunction. Furthermore, in the thermalization section, we assumed $\sigma = 1$ based on this observation. This confirms it.\\

\begin{table}[h]
    \centering
    \begin{tabular}{|c|c|c|c|}
        \hline
         $\sigma $ & AR (\%) & $\tau_H$ & $\text{N}_{\text{save}}=2 \tau_H$\\\hline\hline
         0.01& 95-100 & 1111.11 & 2222-2223  \\   \hline
         0.1 & 90-95 & 98.03& 196-197 \\   \hline
         1   & 55-65 & 2.53 & 5-6 \\   \hline
         5   & 15-20 & 4.35& 8-9 \\   \hline
         10  &  7-12 & 9.94& 19-20 \\    \hline
         100 &  0.5-2& 71.42 & 142-143 \\    \hline
    \end{tabular}
    \caption{Values of $\sigma$ (width) of the proposal distribution, acceptance ratios (ratio of accepted samples to total configurations), autocorrelation time $\tau_H$, and $\text{N}_{\text{save}}$.}
    \label{tab:CH2-AUTOCORRELATION-N-save}
\end{table}

Based on these results, setting $\text{N}_{\text{save}} = 6$ and $\sigma = 1$ is reasonable. However, for coding purposes, we will choose $\text{N}_{\text{save}} = 10$, since all values of $\text{N}_{\text{cf}}$ proportional to 10 (typically $10^3$ - $10^4$) will also be proportional to $\text{N}_{\text{save}}$. This choice simplifies the code, as it means we will generate $10 \cdot \text{N}_{\text{cf}}$ configurations and retain every tenth configuration for Monte Carlo sampling.
%-------------
\subsubsection{Relative Error}
\begin{figure}[h!]
    \centering
    \begin{subfigure}{0.49\textwidth}
        \centering
        \includegraphics[width=\textwidth]{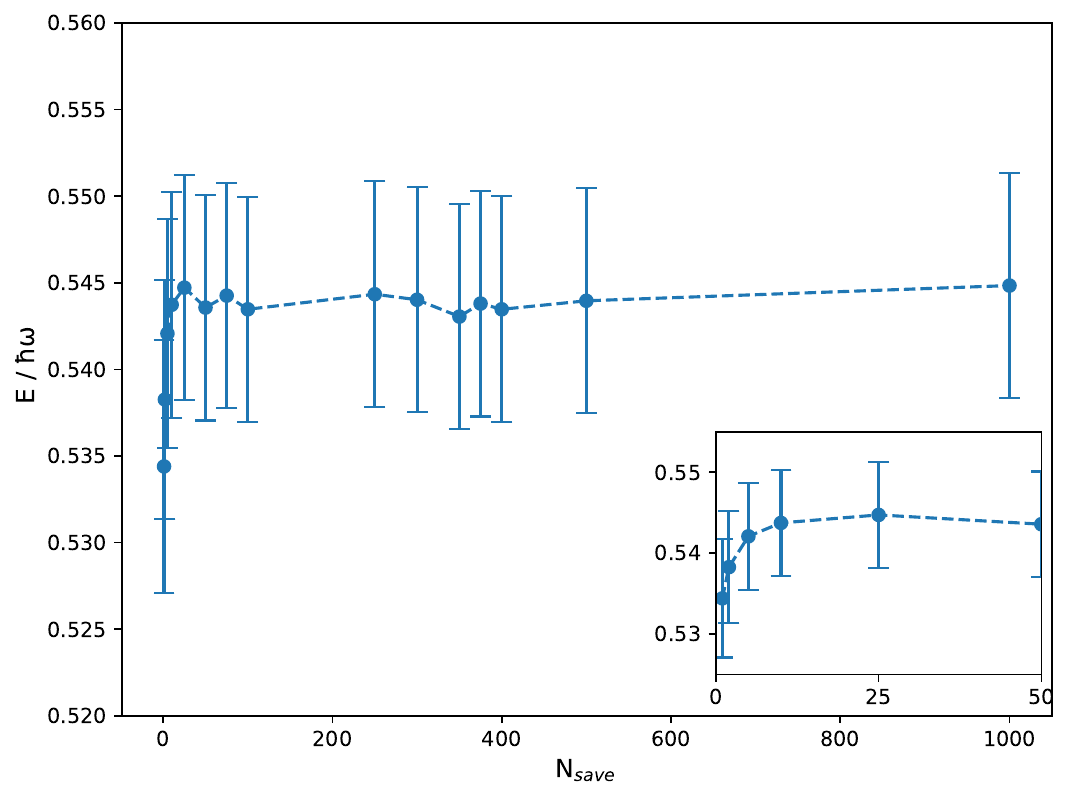}
        \caption{Energy.}
        \label{fig:CH2-AUTOCORRELATION-SATURATION-E}
    \end{subfigure}
    \hfill
    \begin{subfigure}{0.49\textwidth}
        \centering
        \includegraphics[width=\textwidth]{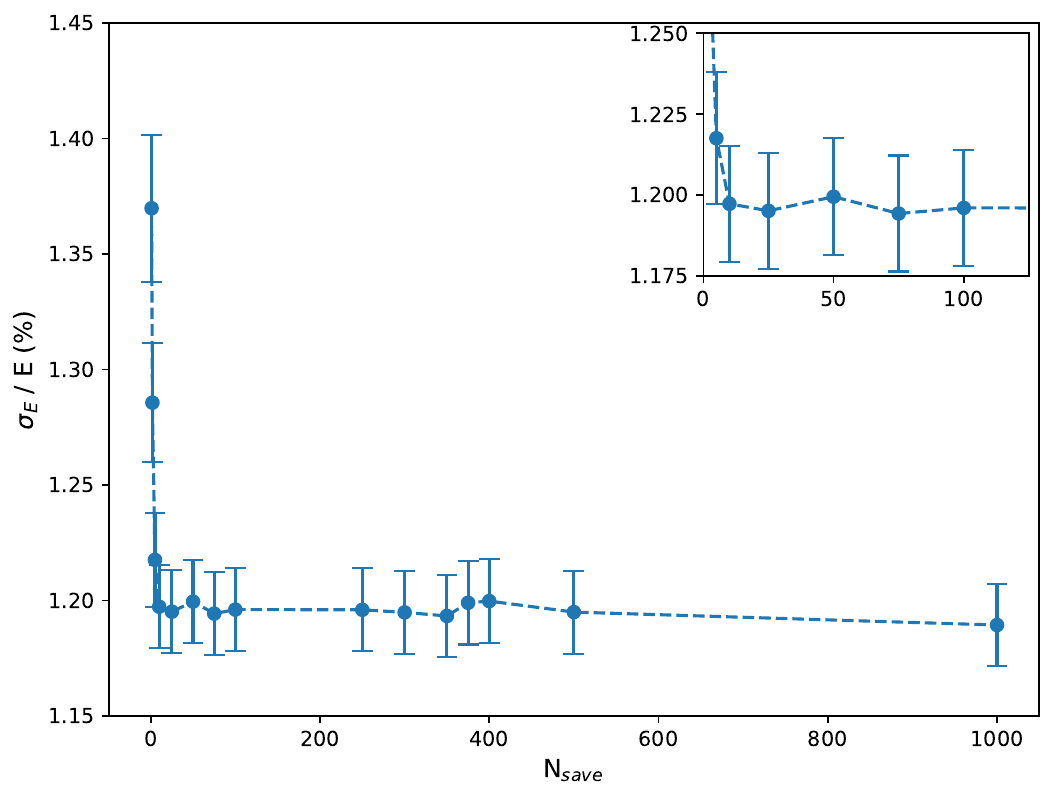} % Replace with your second image file
        \caption{Relative error.}
        \label{fig:CH2-AUTOCORRELATION-SATURATION-SE}
    \end{subfigure}
    \caption{Representation of energy and relative error as a function of N$_{\text{save}}$, indicating the number of configurations required to generate a single uncorrelated configuration. The ansatz used has not been trained, hence the energy does not converge to $\frac{1}{2}\hbar\omega$.}
    \label{fig:CH2-AUTOCORRELATION-SATURATION}
\end{figure}

Another way to determine $\text{N}_{\text{save}}$ is to compute the Monte Carlo estimate of the energy and its error, and repeat this process $N$ times. We have performed this procedure for different values of $\text{N}_{\text{save}}$, computing the energy and its error $N = 100$ times, allowing us to also compute the error of the error. The results are shown in Figure \ref{fig:CH2-AUTOCORRELATION-SATURATION} and in Table \ref{tab:B1-SATURATION}.\\

We can observe that after $\text{N}_{\text{save}}=10$, the values for the energy do not change significantly (all of them agree within $1\sigma$) and the relative error does not diminish further, suggesting saturation. This indicates that using values higher than $\text{N}_{\text{save}}=10$ is unnecessary, as the samples are already decorrelated after 10 steps on the Markov chain. This agrees with the previous study of the proposal distribution, where the $\text{N}_{\text{save}}$ suggested was around 6. It is true that here it is around 10, as can be seem from Figure \ref{fig:CH2-AUTOCORRELATION-SATURATION}, where the relative error for $\text{N}_{\text{save}} = 5$ is larger than that for $\text{N}_{\text{save}} = 10$. However, there could be a point at $\text{N}_{\text{save}} = 6$ where saturation is already achieved. In any case, both studies suggest that $\text{N}_{\text{save}}=10$ is a good value for ensuring decorrelation, and it is also better for coding purposes, being proportional to 10.
%---------------------------------------------------------
\section{Results and Analysis}
Results of the VMC method are presented in this section. These include the evolution of the energy of harmonic and anharmonic oscillator systems with different ansatzes (Figures \ref{fig:CH2-NN-1-output} and \ref{fig:CH2-NN-2-outputs}), different initializations, various values of $\lambda$, different number of nodes in the hidden layer of the neural network, different values of the gradient descent code parameters such as N$_{\text{cf}}$ and epochs, and it also provides comparisons with the perturbation theory.
%-------------------------------
\subsection{Harmonic Oscillator}
In this subsection, we present the study of different features of our algorithm while analyzing the harmonic oscillator ($\lambda=0$), for which we know the exact solution. In all results, the stiffness $\mu = 1$, the learning rate $\gamma = 1$, and the parameters of the Metropolis-Hastings algorithm are $\text{N}_{\text{th}} = 10$ and $\text{N}_{\text{save}} = 10$, using a Gaussian proposal distribution with $\sigma = 1$. In all calculations, we used four settings for the hyperparameters of the gradient descent:
\begin{enumerate}[label=(\alph*)]
    \item $\text{N}_{\text{cf}}=10^3$ and epochs = 50,
    \item $\text{N}_{\text{cf}}=10^3$ and epochs = 100,
    \item $\text{N}_{\text{cf}}=10^4$ and epochs = 25,
    \item $\text{N}_{\text{cf}}=10^4$ and epochs = 50.
\end{enumerate}

\begin{figure}[p]
    \centering
    \begin{minipage}[b]{0.45\textwidth}
        \centering
        \includegraphics[width=\textwidth]{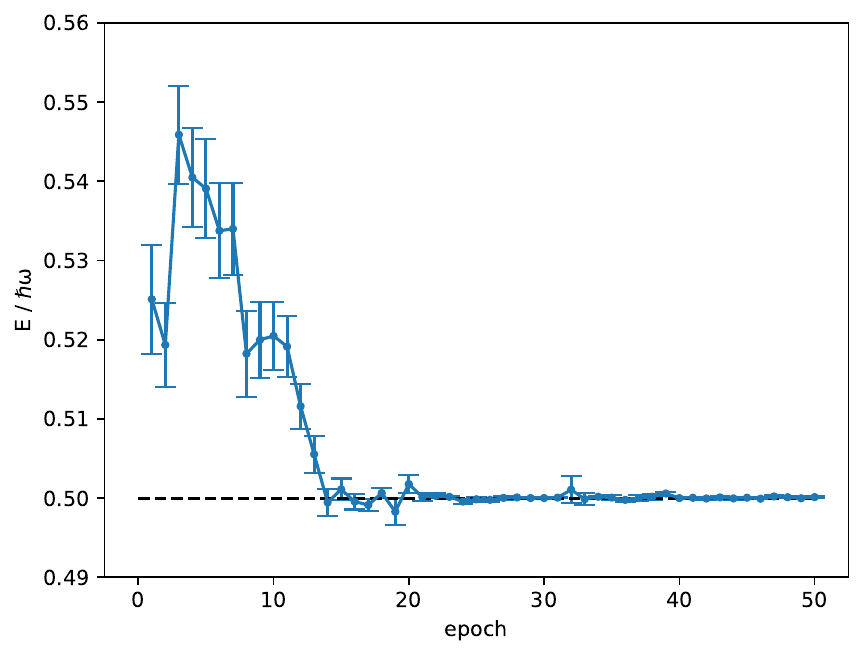}
        \subcaption{$\text{N}_{\text{cf}}=10^3$, epochs = 50}
        \label{fig:B1-GD-R-cold-10-3-50}
    \end{minipage}
    \hfill
    \begin{minipage}[b]{0.45\textwidth}
        \centering
        \includegraphics[width=\textwidth]{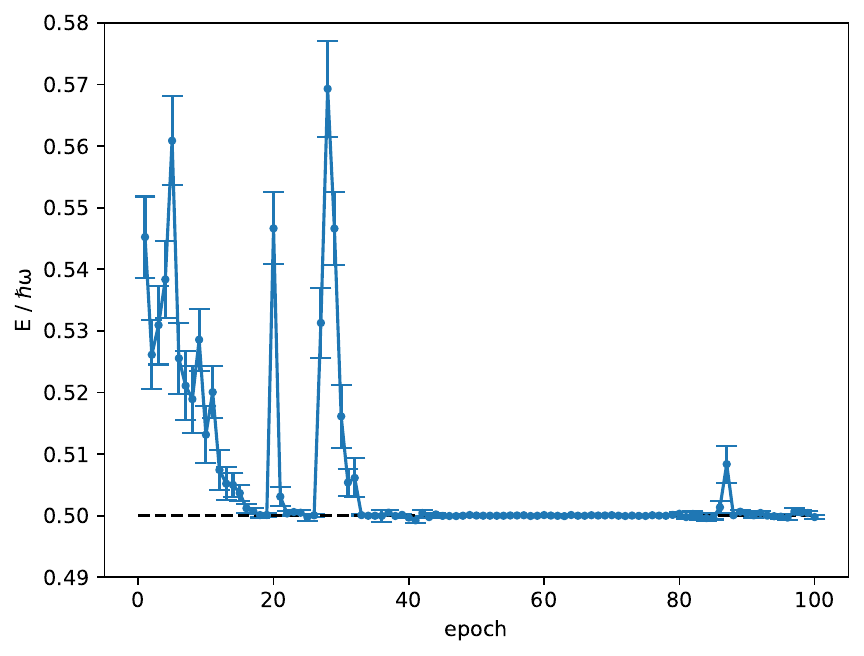}
        \subcaption{$\text{N}_{\text{cf}}=10^3$, epochs = 100}
        \label{fig:B1-GD-R-cold-10-3-100}
    \end{minipage}
    \vfill
    \begin{minipage}[b]{0.45\textwidth}
        \centering
        \includegraphics[width=\textwidth]{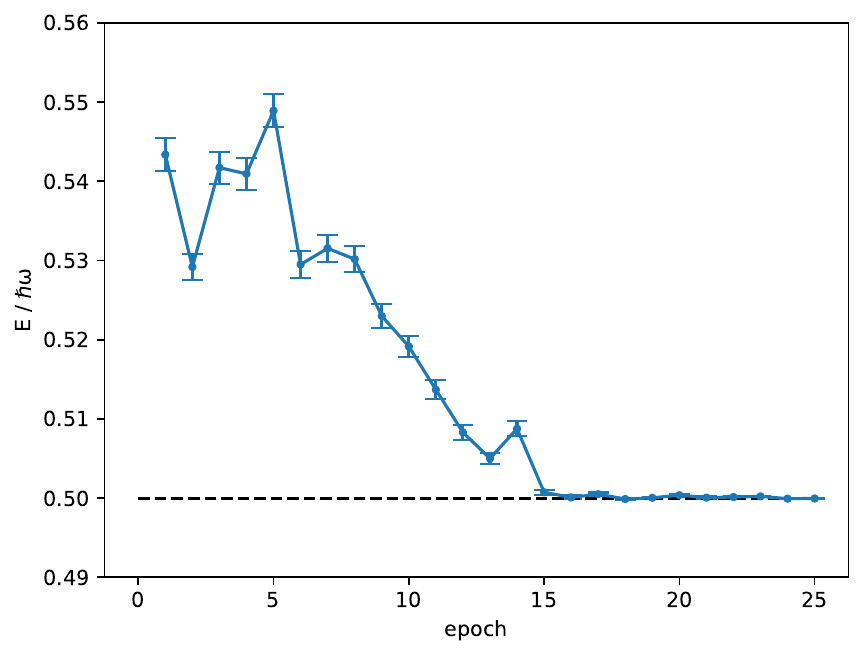}
        \subcaption{$\text{N}_{\text{cf}}=10^4$, epochs = 25}
        \label{fig:B1-GD-R-cold-10-4-25}
    \end{minipage}
    \hfill
    \begin{minipage}[b]{0.45\textwidth}
        \centering
        \includegraphics[width=\textwidth]{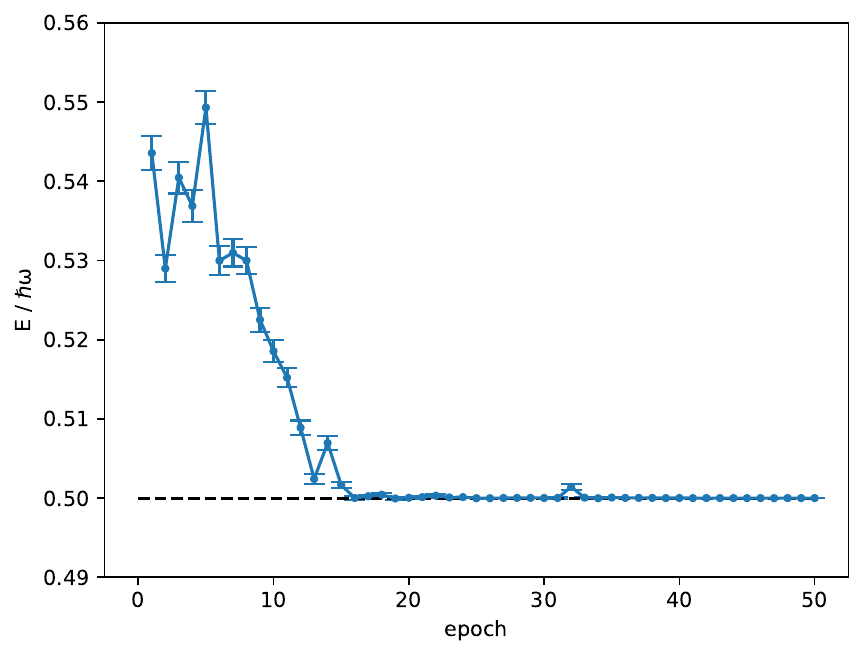}
        \subcaption{$\text{N}_{\text{cf}}=10^4$, epochs = 50}
        \label{fig:B1-GD-R-cold-10-4-50}
    \end{minipage}
    \caption{Evolution of the energy for the gradient descent algorithm as a function of the epoch for the real ansatz (see Figure \ref{fig:CH2-NN-1-output}) with the initialization condition $x^{(0)}=3$. The exact ground state energy $E=\frac{1}{2}\hbar\omega$ is also plotted.}
    \label{fig:B1-GD-R-cold}
\end{figure}

\begin{figure}[p]
    \centering
    \begin{minipage}[b]{0.45\textwidth}
        \centering
        \includegraphics[width=\textwidth]{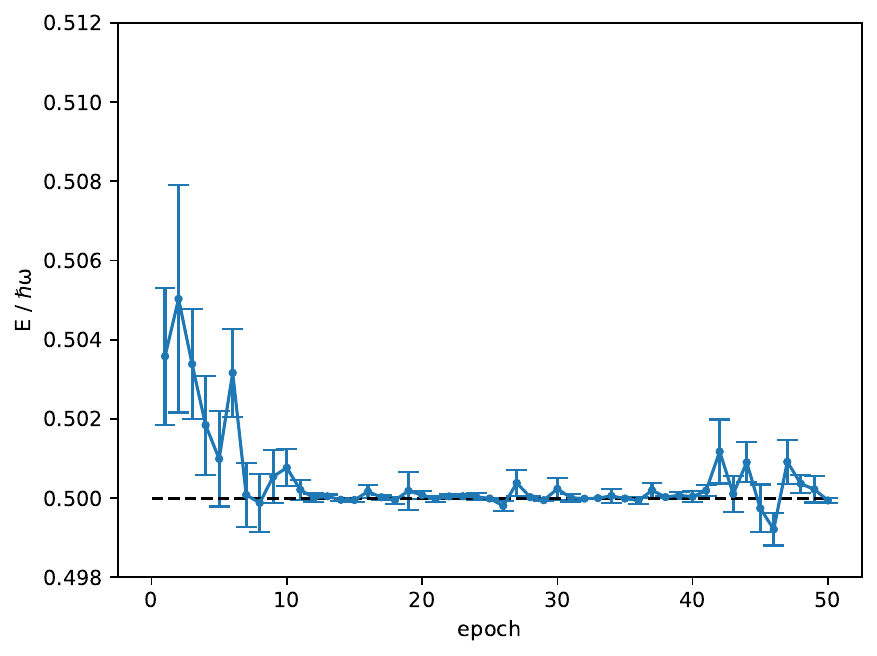}
        \subcaption{$\text{N}_{\text{cf}}=10^3$, epochs = 50}
        \label{fig:B1-GD-R-cold-10-3-50}
    \end{minipage}
    \hfill
    \begin{minipage}[b]{0.45\textwidth}
        \centering
        \includegraphics[width=\textwidth]{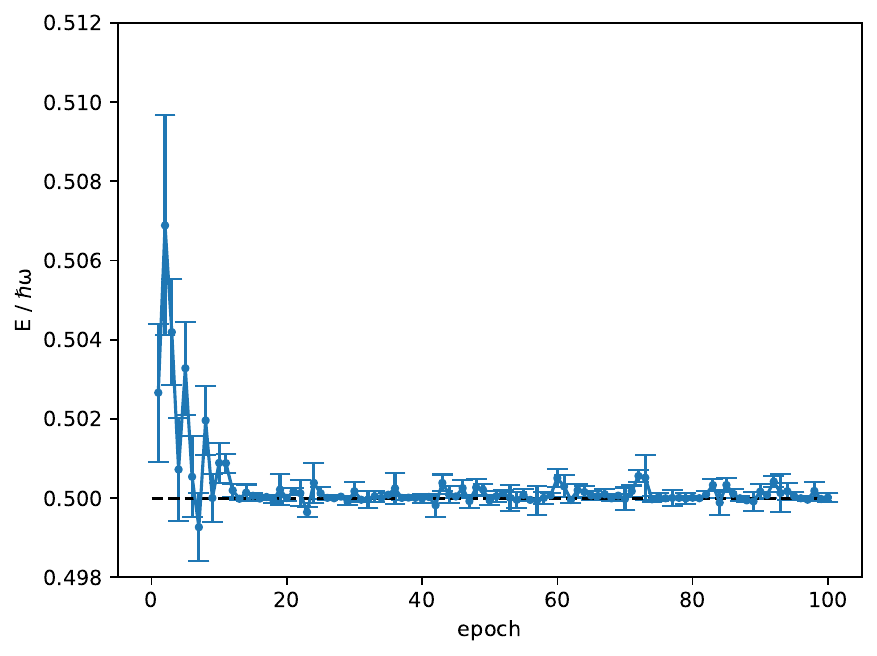}
        \subcaption{$\text{N}_{\text{cf}}=10^3$, epochs = 100}
        \label{fig:B1-GD-R-cold-10-3-100}
    \end{minipage}
    \vfill
    \begin{minipage}[b]{0.45\textwidth}
        \centering
        \includegraphics[width=\textwidth]{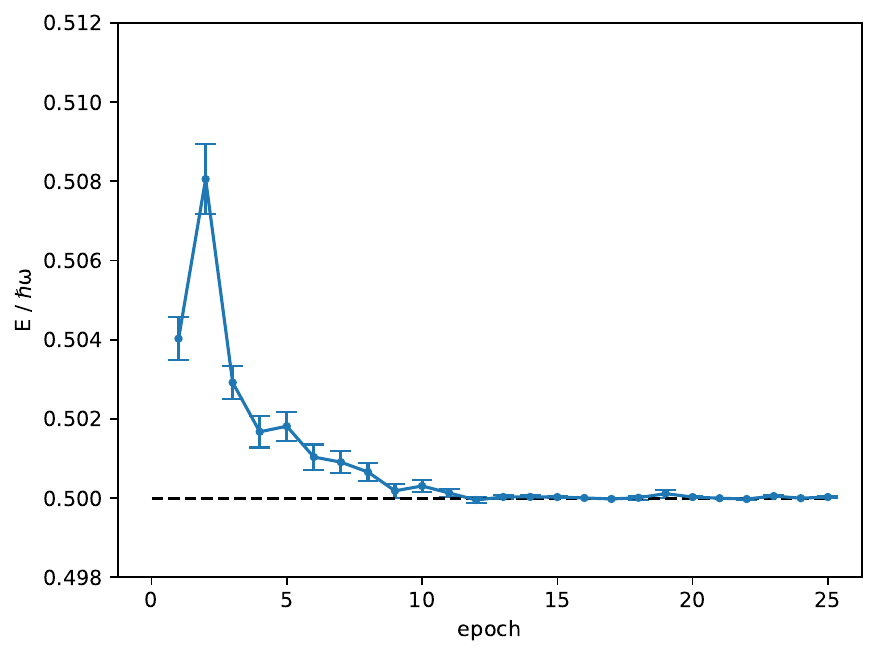}
        \subcaption{$\text{N}_{\text{cf}}=10^4$, epochs = 25}
        \label{fig:B1-GD-R-cold-10-4-25}
    \end{minipage}
    \hfill
    \begin{minipage}[b]{0.45\textwidth}
        \centering
        \includegraphics[width=\textwidth]{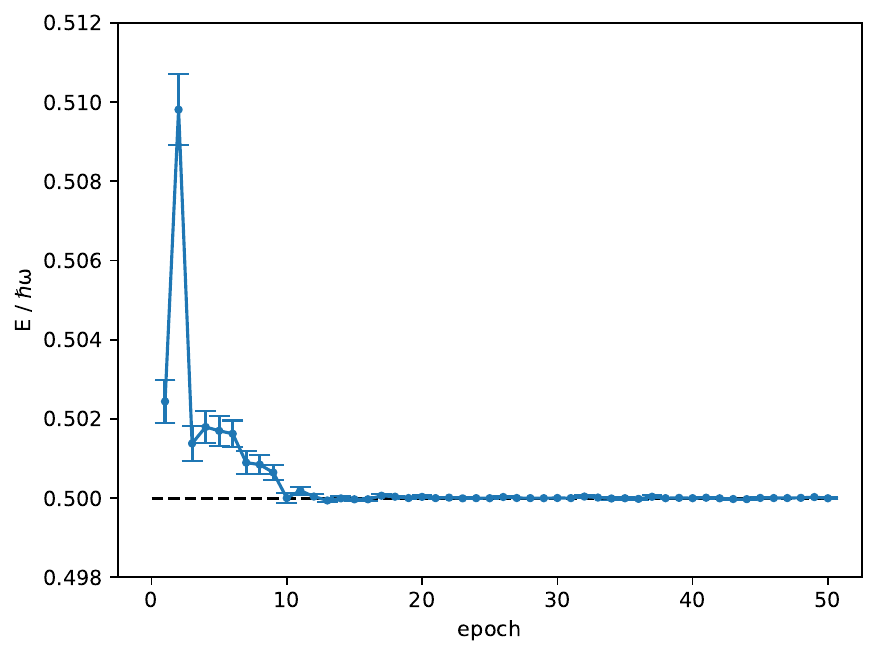}
        \subcaption{$\text{N}_{\text{cf}}=10^4$, epochs = 50}
        \label{fig:B1-GD-R-cold-10-4-50}
    \end{minipage}
    \caption{Evolution of the energy for the gradient descent algorithm as a function of the epoch for the complex ansatz (see Figure \ref{fig:CH2-NN-2-outputs}) with the initialization condition $x^{(0)}=3$. The exact ground state energy $E=\frac{1}{2}\hbar\omega$ is also plotted.}
    \label{fig:B1-GD-C-cold}
\end{figure}

First, we computed the energy for these four settings with the two different proposed ansatzes: \ref{fig:CH2-NN-1-output} and \ref{fig:CH2-NN-2-outputs}, and for the initialization $ x^{(0)} = 0 $. The results are presented in Figures \ref{fig:B1-GD-R-cold} and \ref{fig:B1-GD-C-cold}. The first noticeable observation is that all settings and ansatzes succeed in reproducing the ground state of the harmonic oscillator, demonstrating that with our gradient descent optimization of the parameters, we successfully reproduce the physics of the system. Additionally, we see that the ansatz where the wavefunction is allowed to be complex converges faster to the exact ground state energy in all cases. This is due to the fact that the neural network is more flexible. However, this comes at a cost, as the real ansatz takes approximately $ 2.9 \text{ ms/epoch/config} $ while the complex one takes $ 4.2 \text{ ms/epoch/config} $ (i.e., 29 s/epoch and 42 s/epoch respectively for $ \text{N}_{\text{cf}} = 10^4 $). We can also see that the settings involving $ \text{N}_{\text{cf}} = 10^4 $ have less noise than those with $ \text{N}_{\text{cf}} = 10^3 $. In the latter case, the energy value sometimes increases after learning, which we attribute to statistical noise. This noise in $ \text{N}_{\text{cf}} = 10^3 $ is more significant for the complex ansatz. In the Appendix, these same results are provided for the initialization $x^{(0)} = 3 $ (Figures \ref{fig:B1-GD-R-hot} and \ref{fig:B1-GD-C-hot}). There is no relevant difference between choosing one initialization or the other, as the convergence is reached with the same pace. Moreover, increasing the number of nodes in the hidden layer of \ref{fig:CH2-NN-2-outputs} would expand the variational space, resulting in slower convergence. This can be seen in Figures \ref{fig:B1-GD-C-Nhid-8} and \ref{fig:B1-GD-C-Nhid-16} of the Appendix for $ \text{N}_{\text{hid}} = 8, 16 $ . Essentially, having $ \text{N}_{\text{hid}} = 4 $ nodes is enough. To summarise, employing $ \text{N}_{\text{cf}} = 10^4 $ configurations with the complex ansatz \ref{fig:CH2-NN-2-outputs} and with $ \text{N}_{\text{hid}} = 4 $ nodes in the hidden layer, is more suitable for computing the energy of this system.
%-------------------------------
\newpage
\subsection{Anharmonic Oscillator}
\begin{figure}[htbp]
    \centering
    \begin{minipage}[b]{0.45\textwidth}
        \centering
        \includegraphics[width=\textwidth]{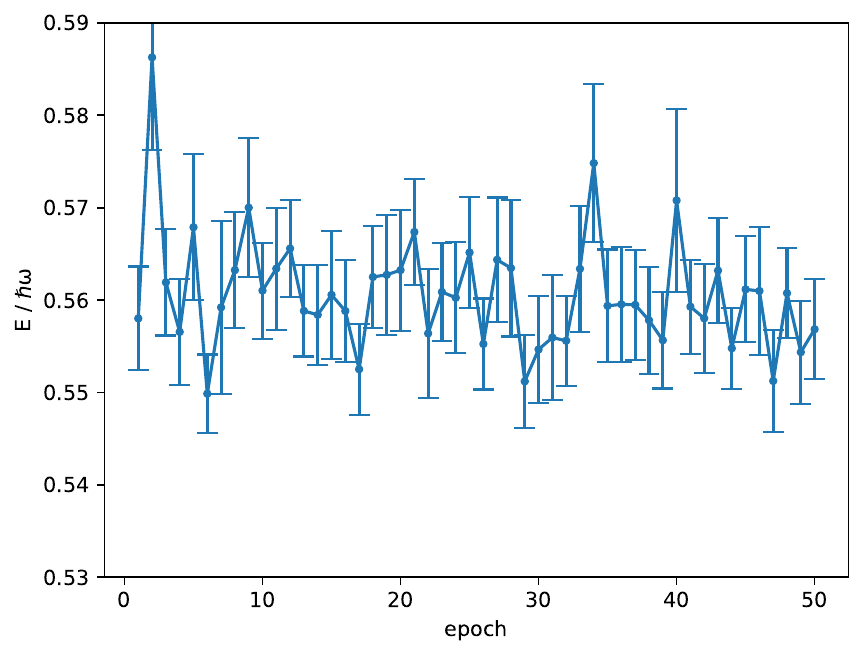}
        \subcaption{$\text{N}_{\text{cf}}=10^3$, epochs = 50}
        \label{fig:B1-GD-AHO-lambda-0.08-10-3-50}
    \end{minipage}
    \hfill
    \begin{minipage}[b]{0.45\textwidth}
        \centering
        \includegraphics[width=\textwidth]{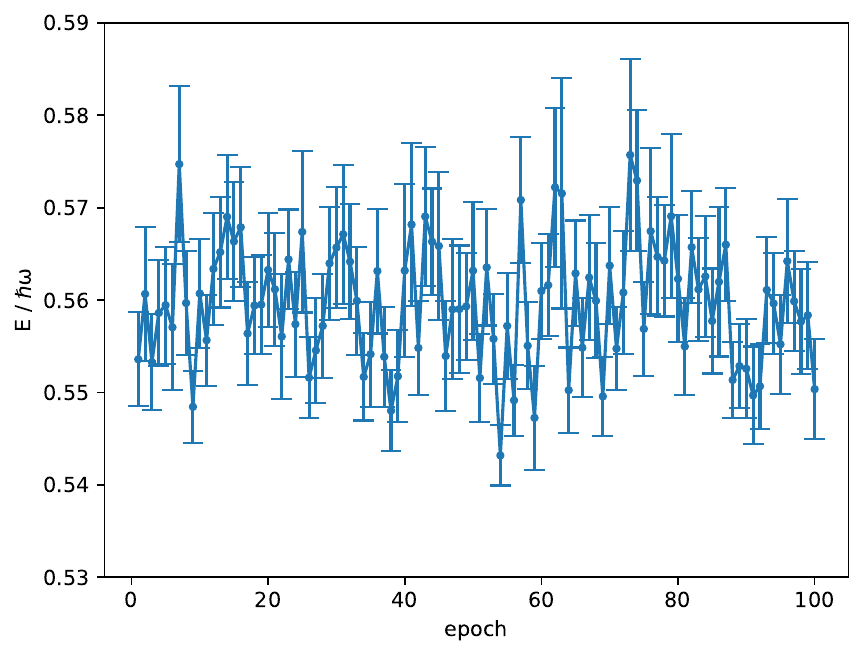}
        \subcaption{$\text{N}_{\text{cf}}=10^3$, epochs = 100}
        \label{fig:B1-GD-AHO-lambda-0.08-10-3-100}
    \end{minipage}
    \vfill
    \begin{minipage}[b]{0.45\textwidth}
        \centering
        \includegraphics[width=\textwidth]{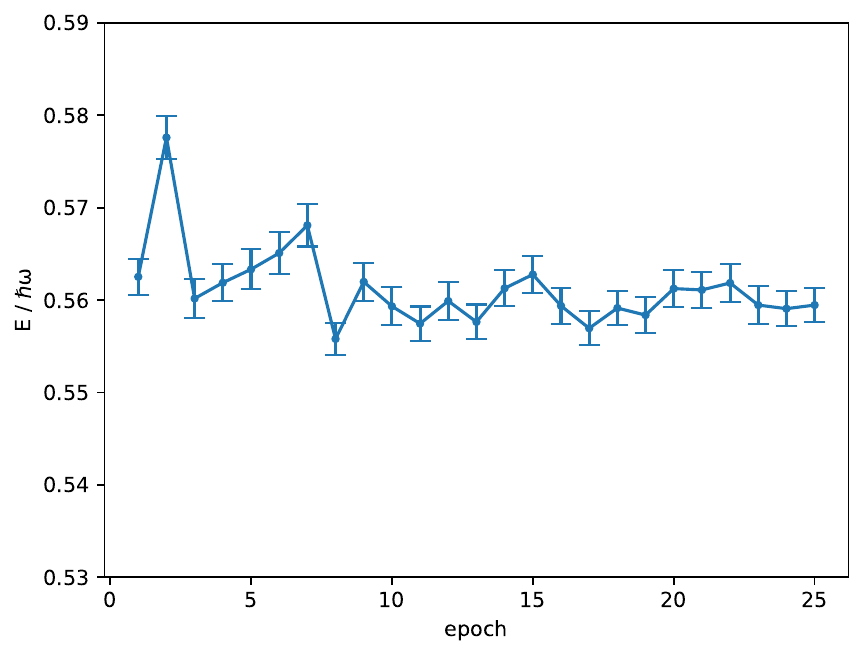}
        \subcaption{$\text{N}_{\text{cf}}=10^4$, epochs = 25}
        \label{fig:B1-GD-AHO-lambda-0.08-10-4-25}
    \end{minipage}
    \hfill
    \begin{minipage}[b]{0.45\textwidth}
        \centering
        \includegraphics[width=\textwidth]{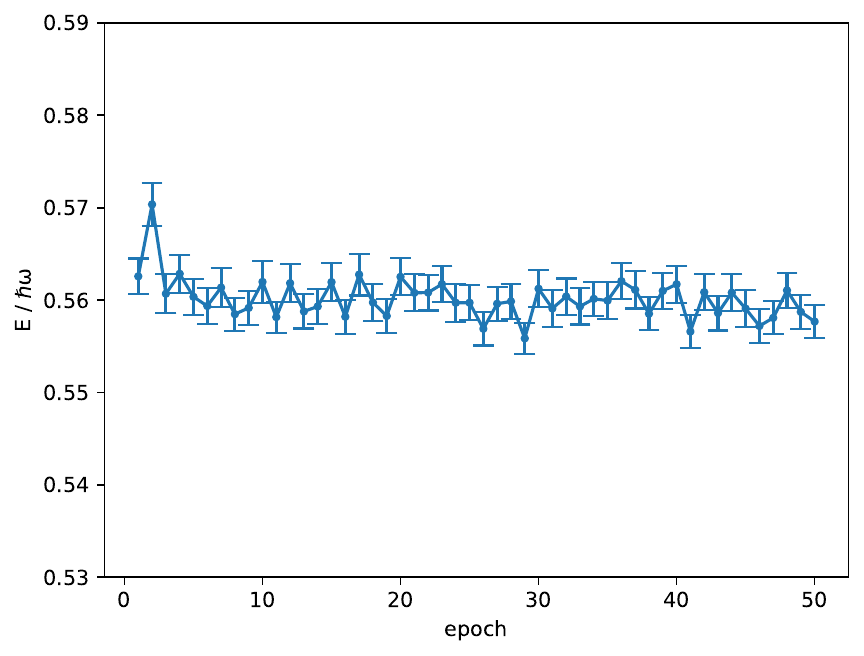}
        \subcaption{$\text{N}_{\text{cf}}=10^4$, epochs = 50}
        \label{fig:B1-GD-AHO-lambda-0.08-10-4-50}
    \end{minipage}
    \caption{Evolution of the energy during the gradient descent algorithm as a function of the epoch for the complex ansatz (see Figure \ref{fig:CH2-NN-2-outputs}) with $\lambda = 0.08$.}
    \label{fig:B1-GD-AHO-lambda-0.08}
\end{figure}

Variational estimates of the energy for anharmonic oscillators are shown in Figure \ref{fig:B1-GD-RESULTS-AHO} for different settings:
\begin{enumerate}[label=(\alph*)]
    \item $\text{N}_{\text{cf}}=10^3$ and epochs = 50,
    \item $\text{N}_{\text{cf}}=10^3$ and epochs = 100,
    \item $\text{N}_{\text{cf}}=10^4$ and epochs = 25,
    \item $\text{N}_{\text{cf}}=10^4$ and epochs = 50.
\end{enumerate}
The calculations were performed for $\lambda = 0.03, 0.05, 0.08, 0.15, 0.20, 0.28$. In all cases, the ansatz used is the complex one \ref{fig:CH2-NN-2-outputs}, with a stiffness parameter of $\mu = 1$, learning rate $\gamma = 1$, and Metropolis-Hastings parameters $\text{N}_{\text{th}} = 10$ and $\text{N}_{\text{save}} = 10$. The calculations employed a Gaussian proposal distribution with $\sigma = 1$, and initiated with $x^{(0)} = 0$. In Figure \ref{fig:B1-GD-AHO-lambda-0.08} the evolution of the energy for $\lambda = 0.08$ is shown. $\text{N}_{\text{cf}} = 10^3$ appears to have more statistical noise than $\text{N}_{\text{cf}} = 10^4$, however, convergence is achieved for all settings. The evolution for the values $\lambda = 0.03, 0.05, 0.15, 0.20, 0.28$ present the same behaviours. Please refer to them in the Figures \ref{fig:B1-GD-AHO-lambda-0.03} to \ref{fig:B1-GD-AHO-lambda-0.28} of the Appendix. \\

First, in Figure \ref{fig:CH2-results-AHO-VAR-PT-energy}, we observe the variational upper bound of the energy obtained using the Variational Monte Carlo algorithm for $\text{N}_{\text{cf}} = 10^3$ and $10^4$, respectively. In both cases, the energy values are largely consistent, although slight deviations ($2\sigma$) are noted at $\text{N}_{\text{cf}} = 10^3$. Notably, the results for $\text{N}_{\text{cf}} = 10^4$ exhibit lower error and higher consistency due to the reduction of the statistical noise. The results for $\text{N}_{\text{cf}} = 10^3$ and $10^4$ are compared, where occasionally there are discrepancies between both in $1\sigma-2\sigma$. $\text{N}_{\text{cf}} = 10^4$ is considered more reliable due to its larger sample size. In addition, the cut in the perturbative series, explained in \ref{subsec:AHO}, defines an uncertainty ban given by:
\begin{equation}\label{CH2-RESULTS-AHO-error-pert}
    \delta E_0^{(n^*)} = \frac{E_0^{(n^*+1)}-E_0^{(n^*)}}{2},
\end{equation}
where $n^*$ is the order at which the series is cut to, stated in Table \ref{tab:CH1-AHO-pert_upper_lambda}. Due to the fact that the series oscillates (one term increases the energy, the following one it decreases it, etc) and the fact that the cut is chosen $n^*$ so we have an optimal value for the energy, we can guarantee that $E_0^{(n^*+1)}>E_0^{(n^*)}$. This implies that the exact ground state should lie between those values. \\
%There are other ways of treating the uncertainty of the truncated perturbative series \eqref{CH2-RESULTS-AHO-error-pert} that might yield to a different conclusion. However, the study of those is not in the scope of this project.\\
\begin{figure}[h!]
    \centering
    \includegraphics[width=
        \textwidth]{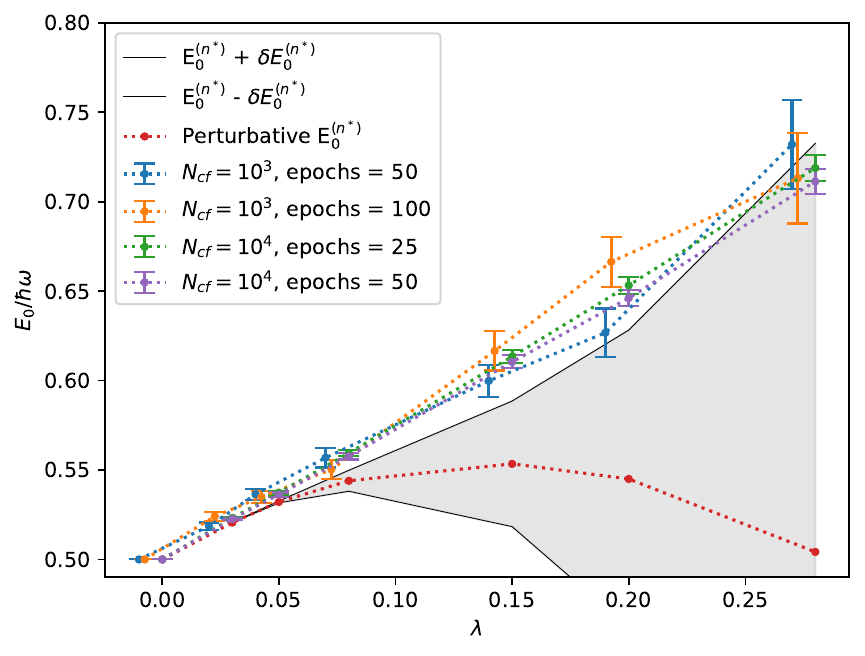}
    \caption{Variational estimate energies shown in Figure \ref{fig:B1-GD-RESULTS-AHO} as a function of $\lambda$. The results concerning $\text{N}_{\text{cf}} = 10^3$ are a little bit offset of the actual values of $\lambda$ so that the figure is clearer. The results from perturbation theory \eqref{CH1-AHO-PT-benderwu-GSE}, truncated to the corresponding power as indicated in Table \ref{tab:CH1-AHO-pert_upper_lambda}, are also shown along with its error band defined in \eqref{CH2-RESULTS-AHO-error-pert}.}
    \label{fig:CH2-results-AHO-VAR-PT-energy}
\end{figure}
\begin{comment}
\begin{figure}[h!]
    \centering
    
    \begin{subfigure}[b]{0.45\textwidth}
%        \includegraphics[width=\textwidth]{Final_Results_NN_for_1D/f_aho_results_lambda/VM_PT_all_lambda_Ncf_10_3.pdf}
        \caption{$\text{N}_{\text{cf}} = 10^3$}
        \label{fig:CH2-results-AHO-VAR-PT-energy-Ncf-10-3}
    \end{subfigure}
    \hfill
    \begin{subfigure}[b]{0.45\textwidth}
%        \includegraphics[width=\textwidth]{Final_Results_NN_for_1D/f_aho_results_lambda/VM_PT_all_lambda_Ncf_10_4.pdf}
        \caption{$\text{N}_{\text{cf}} = 10^4$}
        \label{fig:CH2-results-AHO-VAR-PT-energy-Ncf-10-4}
    \end{subfigure}
    
    \vskip\baselineskip
    
    \begin{subfigure}[b]{\textwidth}
        \centering
        \includegraphics[width=0.7
        \textwidth]{Final_Results_NN_for_1D/f_aho_results_lambda/VM_PT_all_lambda.pdf}
        \caption{General view.}
        \label{fig:CH2-results-AHO-VAR-PT-energy-Ncf-all}
    \end{subfigure}
    
    \caption{Variational estimate energies shown in Figure \ref{fig:B1-GD-RESULTS-AHO} as a function of $\lambda$. The results from perturbation theory \eqref{CH1-AHO-PT-benderwu-GSE}, truncated to the corresponding power as indicated in Table \ref{tab:CH1-AHO-pert_upper_lambda}, are also shown along with its error band defined in \eqref{CH2-RESULTS-AHO-error-pert}. }

    \label{fig:CH2-results-AHO-VAR-PT-energy}
\end{figure}

\end{comment}

Going back to Figure \ref{fig:CH2-results-AHO-VAR-PT-energy}, we observe that the truncated perturbative series falls always inside this band and the variational results fall outside the error band for $\lambda < 0.3$. For small $\lambda < 0.1$ they are within $1\sigma-2\sigma$, and for middle values such $\lambda = 0.15$ and $0.20$, only the setting $\text{N}_{\text{cf}} = 10^3$ with 50 epochs  appears to be inside the band while the others are a little bit further.\\

Of course, the variational results are rigorous upper bounds, so there is no disagreement between both methods. In the harmonic oscillator these bounds saturated, i.e. $E[\Psi_\alpha] = E_0$. However, we can not know if they saturated here.
%Nonetheless,  the variational estimates of the energy, that serves as upper bounds, have demonstrated close proximity to the exact ground state values in the harmonic oscillator, therefore, there is no reason to believe that now they should not be. 
As a result, we have rigorous variational upper bounds for the anharmonic oscillator, although in agreement with the more ambiguous perturbative results, they suggest the presence of the actual ground states at the top of the perturbative band.
%-----------------------------------------------------------------------------------------
% CHAPTER 3
\chapter{Neural Network Ansatz for a $\Phi^4$ Field Theory}
The aim of this work is to compute the energy of a system by using the variational method. In the previous chapters we have employed neural networks as flexible trial wave functions for quantum mechanical systems. In addition we have also seen the Metropolis-Hastings algorithm, Monte Carlo integration and gradient descent. All of them are ingredients of what we call Variational Monte Carlo. In this final chapter, however, we consider higher dimensional quantum mechanical systems. We first study its path integral formalism, and introduce the idea of the lattice, which is a discretization of the space-time. We study the ground state wave functional of the non-interacting scalar field theory, and compute the corresponding energy eigenvalue. Finally, we adapt the variational Monte Carlo algorithm developed in the previous chapter and compute a variational bound on both the free and $\phi^4$ scalar field theories in $d=4$.
%---------------------------------------------------------
\section{Path Integral on the Lattice for a Scalar Field Theory}
In quantum field theory, the action $S$ is defined as the the integral over all the spacetime of the Lagrangian density $\mathscr{L}$:
\begin{equation}\label{CH2-PI-action}
    S[\Phi, \partial_\mu \Phi] = \int d^4x \mathscr{L}[\Phi,\partial_\mu\Phi],
\end{equation}
where $x$ is a  4-vector containing the spacetime coordinates and $\Phi$ is the field of the theory. The Lagrangian density of a scalar field theory depends on the field and its derivatives as \cite{Gattringer2010}
\begin{equation}\label{CH3-PI-lagrangian}
    \begin{split}
        \mathscr{L}[\Phi,\partial_\mu\Phi] &= \frac{1}{2}(\partial_\mu\Phi(\bm{x}))^2-\frac{1}{2}m^2\Phi^2(\bm{x})-V[\Phi, \partial_\mu\Phi]\\
        &=\frac{1}{2}\dot{\Phi}^2(\bm{x})-\frac{1}{2}(\nabla\Phi(\bm{x}))^2-\frac{1}{2}m^2\Phi^2(\bm{x})-V[\Phi, \partial_\mu\Phi],
    \end{split}
\end{equation}
where $m$ is the mass of the field, $\dot{\Phi}(\bm{x})$ is the time derivative of $\Phi(\bm{x})$ and $V[\Phi, \partial_\mu\Phi]$ is the interaction potential. An example of this would be $V[\Phi, \partial_\mu\Phi]=\lambda\Phi^4$, forming the so-called $\Phi^4$ theories. If $V[\Phi, \partial_\mu\Phi]=0$, this Lagrangian reduces to a free field theory. Starting from \eqref{CH3-PI-lagrangian} we can compute the derivatives of the Lagrangian density with respect to its explicit variables
\begin{equation}\label{CH3-PI-lagrangian-derivatives}
    \begin{split}
        &\frac{\partial\mathscr{L}}{\partial\Phi}=-m^2\Phi-\frac{\partial V[\Phi, \partial_\mu\Phi]}{\partial\Phi},\\
        &\frac{\partial\mathscr{L}}{\partial(\partial_\mu\Phi)}=\partial_\mu\Phi -\frac{\partial V[\Phi, \partial_\mu\Phi]}{\partial(\partial_\mu \Phi)},
    \end{split}
\end{equation}
which, introduced into the Euler-Lagrange equations
\begin{equation}\label{CH3-PI-euler-lagrange-eqs}
    \frac{\partial\mathscr{L}}{\partial\Phi}-\partial^\mu\left(\frac{\partial\mathscr{L}}{\partial(\partial_\mu\Phi)}\right)=0,
\end{equation}
lead to
\begin{equation}
    \partial^2\Phi+m^2\Phi+\frac{\partial V[\Phi, \partial_\mu\Phi]}{\partial\Phi}=0.
\end{equation}
If $\frac{\partial V[\Phi, \partial_\mu\Phi]}{\partial\Phi}=0$, we recover the so-called Klein-Gordon equation
\begin{equation}
    (\partial^2+m^2)\Phi=0.
\end{equation}
The momentum density, which is conjugate to $\phi(x)$, is defined as
\begin{equation}
    \Pi(\bm{x})=\frac{\partial\mathscr{L}}{\partial\dot{\Phi}}=\dot{\Phi}(x).
\end{equation}
We obtain the Hamiltonian density ($H=\int d^3x\hspace{1mm}\mathscr{H}$) by performing the following Legendre transformation
\begin{equation}
    \mathscr{H}=\Pi\dot{\Phi}-\mathscr{L},
\end{equation}
which, using \eqref{CH3-PI-lagrangian}, brings us to
\begin{equation}\label{CH3-PI-hamiltonian-density}
    \begin{split}
        \mathscr{H}[\Phi, \partial_\mu\Phi] &= \frac{1}{2}\dot{\Phi}^2(x)+\frac{1}{2}(\nabla\Phi(x))^2+\frac{1}{2}m^2\Phi^2(x)+V[\hat{\Phi},\partial\hat{\Phi}]\\
        & = \frac{1}{2}\Pi^2(x)+\frac{1}{2}(\nabla\Phi(x))^2+\frac{1}{2}m^2\Phi^2(x)V[\hat{\Phi},\partial\hat{\Phi}].
    \end{split}
\end{equation}
Until now we have dealt with classical field theory, we can quantize the system by promoting the observables to operators
\begin{equation}
    \begin{split}
        H \longrightarrow \hat{H}(x) ,\\
         \Phi(x)  \longrightarrow \hat{\Phi}(x),\\
          \Pi(x)  \longrightarrow \hat{\Pi}(x).
    \end{split}
\end{equation}
Now that the system is quantized, the time evolution is generated by the Hamiltonian \cite{peskins} so that
\begin{equation}
    \hat{O}(x)=e^{i\hat{H}t}\hat{O}(\bm{x})e^{-i\hat{H}t},
\end{equation}
where $\hat{O}$ can be any operator. With that, we impose the equal time commutation relations 
%($\hbar=1$)
\begin{equation}\label{CH3-PI-commutation-relations}
    \begin{split}
        \left[\hat{\Phi}(\bm{x}),\hat{\Pi}(\bm{y}) \right]=i\delta^{(3)}(\bm{x}-\bm{y}),\\
        \left[\hat{\Phi}(\bm{x}),\hat{\Phi}(\bm{y}) \right]=\left[\hat{\Pi}(\bm{x}),\hat{\Pi}(\bm{y}) \right]=0.
    \end{split}
\end{equation}
Finally, using \eqref{CH3-PI-hamiltonian-density} we obtain the expression for the quantized Hamiltonian in terms of the field and the conjugate field operators
\begin{equation}\label{CH3-PI-hamiltonian}
    \hat{H} = \int d^3x \left(  \frac{1}{2}\hat{\Pi}^2(\bm{x})+\frac{1}{2}(\nabla\hat{\Phi}(\bm{x})^2+\frac{1}{2}m^2\hat{\Phi}^2(\bm{x})+V[\hat{\Phi},\partial\hat{\Phi}]\right).
\end{equation}
It can be shown that in the case of the $\Phi^4$ theory, the above formulation leads to ultra-violet divergences. Thus before proceeding to calculate variational bounds, we must regularize these divergences to render the resulting variational bounds finite. In this work, we regularize the field theory by working with a lattice-discretized version of the above Hamiltonian. Thus, we replace the continuous space by a finite lattice:
\begin{gather}
    \bm{x} \longrightarrow a\bm{n}, \hspace{1cm} n_x,n_y,n_z=0,1,...,N-1. \hspace{1cm} ,
\end{gather}
where $a$ is the distance between lattice sites and $\bm{n}$ are the lattice sites. We have in total, $N$ lattice sites for each spatial dimension. So, in a 3D lattice, we have $N^3$ lattice sites. As we have a scalar field theory, we have a $N^3$ degrees of freedom, corresponding to the value of the field at each lattice site. We define the following periodic boundary conditions:
\begin{equation}
    \begin{split}
         \Phi(0,n_y,n_z)=\Phi(N,n_y,n_z) \hspace{0.5cm}\forall\hspace{1mm} n_y,n_z,\\
         \Phi(n_x,0,n_z)=\Phi(n_x,N,n_z) \hspace{0.5cm}\forall\hspace{1mm} n_x,n_z, \\
         \Phi(n_x,n_y,0)=\Phi(n_x,n_y,N) \hspace{0.5cm}\forall\hspace{1mm} n_x,n_y.
    \end{split}
\end{equation}
Moreover, the gradient term in \eqref{CH3-PI-hamiltonian} involves the derivatives of the field with respect to the the spatial coordinates. As we are not in the continuum anymore, we define the derivatives as finite differences
\begin{equation}
    \partial_j\hat{\Phi}(\bm{x}) = \frac{\hat{\Phi}(\bm{n}+\hat{j})-\hat{\Phi}(\bm{n}-\hat{j})}{2a} +\mathcal{O}(a^2),
\end{equation}
where $\hat{j}$ denotes the unit vector in the j-direction. This derivative is the central differentiation \eqref{CH1-NUM-DER-DEF-sym-def-num-1} introduced in the first chapter.\\

Finally, the integral involved in \eqref{CH3-PI-hamiltonian} is discretized by replacing $\int d^3x \longrightarrow a^3\sum_{\bm{n}\in\Lambda}$. Thus, we write
\begin{equation}\label{CH3-PI-hamiltonian-pre-lattice}
    \hat{H} = a^3\sum_{\bm{n}\in\Lambda}  \bigg[  \frac{1}{2}\hat{\Pi}(\bm{n})^2+\frac{1}{2}\sum_{j=1}^3\left(\frac{\hat{\Phi}(\bm{n}+\hat{j})-\hat{\Phi}(\bm{n}-\hat{j})}{2a}\right)^2+\frac{1}{2}m^2\hat{\Phi}(\bm{n})^2+V(\hat{\Phi}(\bm{n}),\partial\hat{\Phi}(\bm{n}))\bigg],
\end{equation} 
where the sum is over each lattice site and each term of this sum can be interpreted as a single harmonic oscillator.
%-------------------------------
\subsection{Commutation Relations on the Lattice}
Here, we determine the position-space representation for the abstract operators $\hat{\Phi}$ and $\hat{\Pi}$. In analogy with the quantum mechanical system studied in Chapter \ref{chap:I}, we introduce a vector space defined by the equation
\begin{equation}
    \hat{\Phi}(\bm{x})\ket{\Phi}=\Phi(\bm{x})\ket{\Phi},
\end{equation}
and taking  $-i\frac{\partial}{\partial\Phi(\bm{y})}$ for the representation of $\hat{\Pi}(\bm{y})$ in $\Phi$-space, we get
\begin{equation}
    \braket{\Phi| [\hat{\Phi}(\bm{x}),\hat{\Pi}(\bm{y})]|\Psi}=\braket{\Phi|i\delta^{(3)}(\bm{x}-\bm{y})|\Psi},
\end{equation}
developed in \eqref{B-3D-comm-rel-continuum}. We have just recovered the commutation relations \eqref{CH3-PI-commutation-relations}, verifying that the representation chosen for $\hat{\Pi}(\bm{y})$ is correct. We have also used the fact that $\frac{\partial\Phi(\bm{x})}{\partial\Phi(\bm{y})} = \delta^{(3)}(\bm{x}-\bm{y}) $. Similarly, in the lattice 
\begin{equation}
    \hat{\Phi}(\bm{n})\ket{\Phi}=\Phi(\bm{n})\ket{\Phi},
\end{equation}
and we choose $-\frac{i}{a^3}\frac{\partial}{\partial\Phi(\bm{m})}$ as the representation of $\hat{\Pi}(\bm{m})$, therefore
\begin{equation}
    \braket{\Phi| [\hat{\Phi}(\bm{n}),\hat{\Pi}(\bm{m})]|\Psi}=\braket{\Phi|ia^{-3}\delta_{\bm{n}\bm{m}}|\Psi},
\end{equation}
developed in \eqref{B-3D-comm-rel-lattice}. From that, we obtain the equal time commutation relations on the lattice
\begin{equation}\label{CH3-PI-commutation-relations-lattice}
    [\hat{\Phi}(\bm{n}),\hat{\Pi}(\bm{m})] = \frac{i}{a^3}\delta_{\bm{n}\bm{m}}.
\end{equation}
Again, we have verified that the representation chosen for $\hat{\Pi}(\bm{m})$ is correct. We have used the fact that $\frac{\partial\Phi(\bm{n})}{\partial\Phi(\bm{m})} = \delta_{\bm{n}\bm{m}} $.\\

\begin{figure}[h]
    \centering
\begin{tikzpicture}[scale=2,
                    rotated axis/.style={->,purple,ultra thick},
                    axis/.style={->,black,ultra thick}, % changed color to grey
                    edge/.style={black, line width=1.6pt}, % made edges bolder
                    dashededge/.style={black, dashed}, % added style for dashed edges
                    intedge/.style={orange, line width=1.6pt},
                    intedge2/.style={red, dashed},
                    blackBall/.style={ball color = black!80},
                    greenBall/.style={ball color = green!75!black },
                    redBall/.style={ball color = red!80},
                    borderBall/.style={ball color = white,opacity=.25}, 
                    borderBallred/.style={ball color = red,opacity=.25},
                    borderBallgreen/.style={ball color = green ,opacity=.25},
                    edgeBall/.style={ball color = blue!50,opacity=0.5},
                    thick]

\foreach \x in {0,1,2,3}
   \foreach \y in {0,1,2,3}
      \foreach \z in {0,1,2,3}{
           %#####################################################
           \ifthenelse{  \lengthtest{\x pt < 3pt}  }{
             \shade[rotated axis,blackBall] (\x,\y,\z) circle (0.05cm); 
           }{
             %\draw[edge] (\x,\y,\z) -- (\x+1,\y,\z);
           }
           %#####################################################
           \ifthenelse{  \lengthtest{\y pt < 3pt}  }{
               \shade[rotated axis,blackBall] (\x,\y,\z) circle (0.05cm);
           }{
               %\draw[dashededge] (\x,\y,\z) -- (\x,\y+1,\z);
           }
           %#####################################################
           \ifthenelse{  \lengthtest{\z pt < 3pt}  }{
               \shade[rotated axis,blackBall] (\x,\y,\z) circle (0.05cm);
           }{
               %\draw[dashededge] (\x,\y,\z) -- (\x,\y,\z+1);
           }

}

% Draw the x, y, and z axes
\draw[axis] (0,0,0) -- (4,0,0) node[anchor=north east]{$y$};
\draw[axis] (0,0,0) -- (0,4,0) node[anchor=north west]{$z$};
\draw[axis] (0,0,0) -- (0,0,4) node[anchor=south]{$x$};

% Draw neighbour lines
\draw[intedge2] (2,1,2) -- (2,3,2);
\draw[intedge2] (1,2,2) -- (3,2,2);
\draw[intedge2] (2,2,1) -- (2,2,3);

\shade[rotated axis,greenBall] (0,0,0) circle (0.05cm); 
\shade[rotated axis,greenBall] (0,0,1) circle (0.05cm); 
\shade[rotated axis,greenBall] (0,0,2) circle (0.05cm); 
\shade[rotated axis,greenBall] (0,0,3) circle (0.05cm); 
\shade[rotated axis,greenBall] (0,1,3) circle (0.05cm); 
\shade[rotated axis,greenBall] (0,2,3) circle (0.05cm); 
\shade[rotated axis,greenBall] (0,3,3) circle (0.05cm); 
\shade[rotated axis,greenBall] (1,0,3) circle (0.05cm); 
\shade[rotated axis,greenBall] (2,0,3) circle (0.05cm); 
\shade[rotated axis,greenBall] (3,0,3) circle (0.05cm); 

\shade[rotated axis,borderBallgreen] (0,0,0) circle (0.1cm); 
\shade[rotated axis,borderBallgreen] (0,0,1) circle (0.1cm); 
\shade[rotated axis,borderBallgreen] (0,0,2) circle (0.1cm); 
\shade[rotated axis,borderBallgreen] (0,0,3) circle (0.1cm); 
\shade[rotated axis,borderBallgreen] (0,1,3) circle (0.1cm); 
\shade[rotated axis,borderBallgreen] (0,2,3) circle (0.1cm); 
\shade[rotated axis,borderBallgreen] (0,3,3) circle (0.1cm); 
\shade[rotated axis,borderBallgreen] (1,0,3) circle (0.1cm); 
\shade[rotated axis,borderBallgreen] (2,0,3) circle (0.1cm); 
\shade[rotated axis,borderBallgreen] (3,0,3) circle (0.1cm);

\shade[rotated axis,redBall] (2,1,2) circle (0.05cm); 
\shade[rotated axis,redBall] (2,3,2) circle (0.05cm); 
\shade[rotated axis,redBall] (1,2,2) circle (0.05cm); 
\shade[rotated axis,redBall] (3,2,2) circle (0.05cm);
\shade[rotated axis,redBall] (2,2,3) circle (0.05cm);
\shade[rotated axis,redBall] (2,2,1) circle (0.05cm);

%\shade[rotated axis,borderBall] (2,1,2) circle (0.1cm);
%\shade[rotated axis,borderBall] (2,3,2) circle (0.1cm);
%\shade[rotated axis,borderBall] (1,2,2) circle (0.1cm);
%\shade[rotated axis,borderBall] (3,2,2) circle (0.1cm);
%\shade[rotated axis,borderBall] (2,2,3) circle (0.1cm);
%\shade[rotated axis,borderBall] (2,2,1) circle (0.1cm); 

\shade[rotated axis,redBall] (2,2,2) circle (0.05cm); 
\shade[rotated axis,borderBallred] (2,2,2) circle (0.1cm);

% Add text in the lattice
\node[text=green!50!black] at (0.25,-0.075,0) {$\Phi_{000}$};
\node[text=green!50!black] at (0.25,-0.2,1) {$\Phi_{001}$};
\node[text=green!50!black] at (0.25,-0.2,2) {$\Phi_{002}$};
\node[text=green!50!black] at (0.25,-0.2,3) {$\Phi_{003}$};

\node[text=green!50!black] at (1.25,-0.2,3) {$\Phi_{013}$};
\node[text=green!50!black] at (2.25,-0.2,3) {$\Phi_{023}$};
\node[text=green!50!black] at (3.25,-0.2,3) {$\Phi_{033}$};

\node[text=green!50!black] at (-0.3,1.1,3) {$\Phi_{103}$};
\node[text=green!50!black] at (-0.3,2.1,3) {$\Phi_{203}$};
\node[text=green!50!black] at (-0.3,3.1,3) {$\Phi_{303}$};

\node[text=red] at (2.45,2,2.275) {$\Phi_{zyx}$};
%\node[text=red] at (2.45,3,2.275) {$\Phi_{z+1,y,x}$};
%\node[text=red] at (2.25,1,2.275) {$\Phi_{z-1,y,x}$};
%\node[text=red] at (3.475,2,2.275) {$\Phi_{z,y+1,x}$};
%\node[text=red] at (1.25,2,2.275) {$\Phi_{z,y-1,x}$};

% Draw the internal lines of the lattice
\foreach \x in {0,...,3}
   \foreach \y in {0,...,3}
      \foreach \z in {0,...,3}{
           \ifthenelse{\x<3 \AND \y<3 \AND \z<3}{
              %\draw[dashededge] (\x,\y,\z) -- (\x+1,\y,\z);
              %\draw[dashededge] (\x,\y,\z) -- (\x,\y+1,\z);
              %\draw[dashededge] (\x,\y,\z) -- (\x,\y,\z+1);
           }{
              \ifthenelse{\x<3 \AND \y<3 \AND \z<3}{
                 %\draw[dashededge] (\x,\y,\z) -- (\x+1,\y,\z);
                 %\draw[dashededge] (\x,\y,\z) -- (\x,\y+1,\z);
                 %\draw[dashededge] (\x,\y,\z) -- (\x,\y,\z+1);
              }{}
           }
      }
      
% Draw the main 12 external edges in solid thick black line
\foreach \x/\y/\z in {0/0/0, 3/0/0, 0/3/0, 0/0/3, 3/3/0, 3/0/3, 0/3/3, 3/3/3} {
    \ifthenelse{\x<3}{
        \draw[edge] (\x,\y,\z) -- ++(3,0,0);
    }{}
    \ifthenelse{\y<3}{
        \draw[edge] (\x,\y,\z) -- ++(0,3,0);
    }{}
    \ifthenelse{\z<3}{
        \draw[edge] (\x,\y,\z) -- ++(0,0,3);
    }{}
}

% Top and bottom horizontal internal lines
\foreach \x in {0} % starting at x = 0
   \foreach \y in {0,3} % floor and ceiling
      \foreach \z in {1,2}{
            \draw[dashededge] (\x,\y,\z) -- (\x+3,\y,\z);
      }  
% Top and bottom vertical internal lines
\foreach \x in {1,2} % starting at x = 0
   \foreach \y in {0,3} % floor and ceiling
      \foreach \z in {0}{ % starting at z = 0
            \draw[dashededge] (\x,\y,\z) -- (\x,\y,\z+3);
      }

% Left and righ walls vertical lines
\foreach \x in {0,3}  % side walls
   \foreach \y in {0} % starting at the floor
      \foreach \z in {1,2}{
            \draw[dashededge] (\x,\y,\z) -- (\x,\y+3,\z);
      }
% Left and righ walls horizontal lines
\foreach \x in {0,3}  % side walls
   \foreach \y in {1,2} % starting at the floor
      \foreach \z in {0}{
            \draw[dashededge] (\x,\y,\z) -- (\x,\y,\z+3);
      }

% Front and back walls vertical lines
\foreach \x in {1,2}  % front walls
   \foreach \y in {0} % starting at the floor
      \foreach \z in {0,3}{
            \draw[dashededge] (\x,\y,\z) -- (\x,\y+3,\z);
      }
% Front and back walls horizontal lines
\foreach \x in {0}  % front walls
   \foreach \y in {1,2} % starting at the floor
      \foreach \z in {0,3}{
            \draw[dashededge] (\x,\y,\z) -- (\x+3,\y,\z);
      }
\end{tikzpicture}
    \caption{Representation of a 4x4x4 lattice.}
    \label{fig:CH3-PI-lattice}
\end{figure}
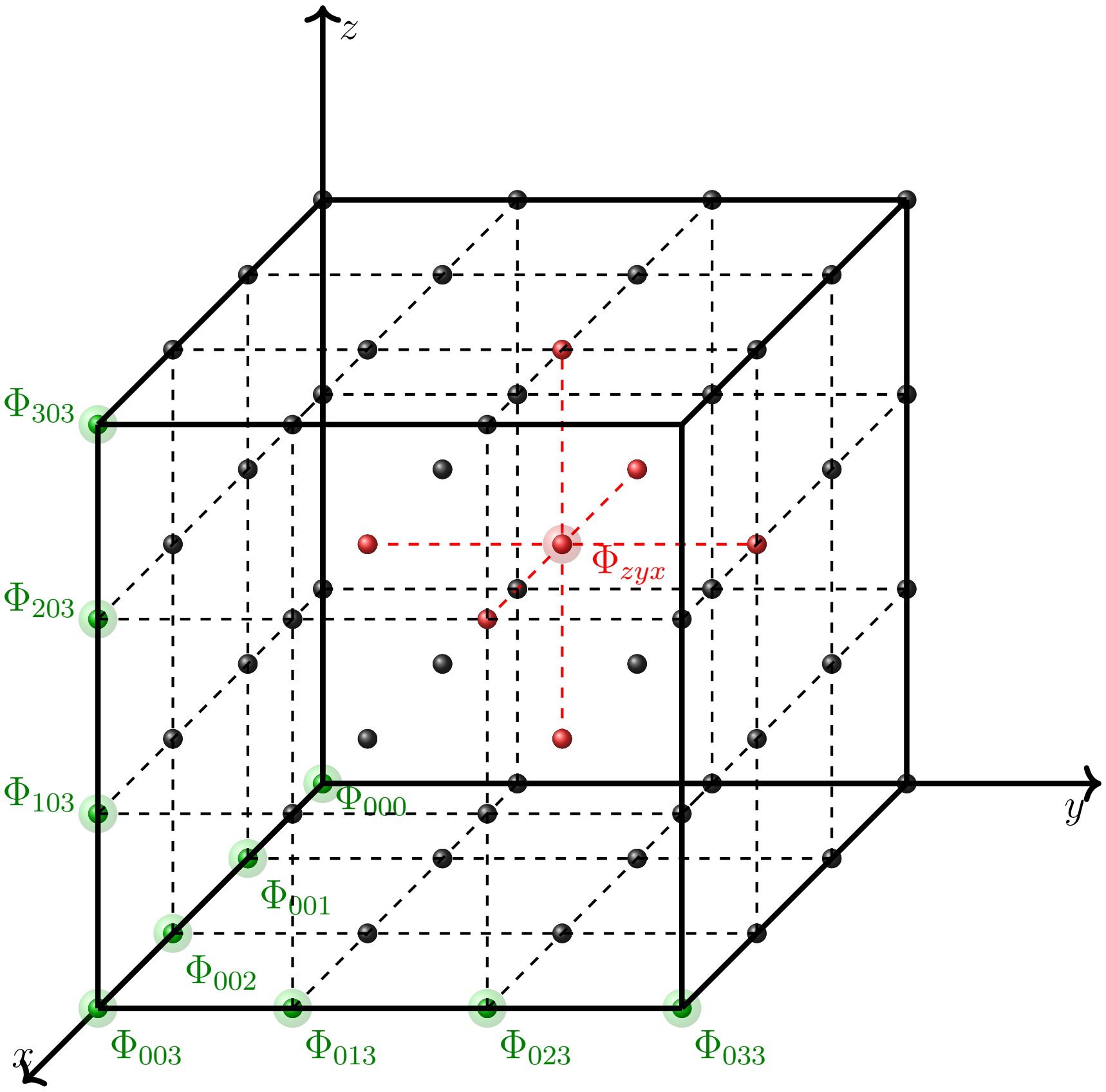

Finally, with \eqref{CH3-PI-hamiltonian-pre-lattice} and $-\frac{i}{a^3}\frac{\partial}{\partial\Phi(\bm{m})}$ as the representation of $\hat{\Pi}(\bm{m})$ on the lattice, we can write the lattice version of the Hamiltonian
\begin{equation}\label{CH3-PI-hamiltonian-lattice}
    \begin{split}
        &\hat{H} = \hat{T}+\hat{U},\\
        &\hat{T} =  a^3\sum_{\bm{n}\in\Lambda} \frac{1}{2}\hat{\Pi}(\bm{n})^2 =  a^3\sum_{\bm{n}\in\Lambda} \frac{1}{2}\left(-\frac{i}{a^3}\frac{\partial}{\partial \Phi(\bm{n})}\right)^2 = -\frac{1}{2a^3}\sum_{\bm{n}\in\Lambda} \frac{\partial^2}{\partial \Phi(\bm{n})^2},\\
        &\hat{U}=a^3\sum_{\bm{n}\in\Lambda} \bigg[\frac{1}{2}\sum_{j=1}^3\left(\frac{\hat{\Phi}(\bm{n}+\hat{j})-\hat{\Phi}(\bm{n}-\hat{j})}{2a}\right)^2+\frac{1}{2}m^2\hat{\Phi}(\bm{n})^2+V(\hat{\Phi}(\bm{n}))\bigg].
    \end{split}
\end{equation}
%In the above set of equations, note that Pi=d/dphi only holds when you sandwitch the abstract operator between bra and kets.
In Figure \ref{fig:CH3-PI-lattice}, a representation of a $N_x=N_y=N_z=4$ lattice is shown, where we have emphasized the dependence of the Hamiltonian on the value of the field in a lattice point as well as on the values in the corresponding nearest neighbours (marked in red).
%---------------------------------------------------------
%---------------------------------------------------------
\section{Ground State of the Free Field System}
In this chapter we are going to work with $\Phi^4$ field theories, which mean that the interaction potential in \eqref{CH3-PI-hamiltonian-density} is
\begin{equation}
    V(\hat{\Phi},\partial\hat{\Phi}) = \lambda \Phi^4.
\end{equation}
In Ref. \cite{Barnes}, the vacuum state of a scalar free field theory, i.e.  $\lambda = 0$, is shown to be
\begin{equation}
    \braket{\Phi|\Psi} = \Psi[\Phi] =\exp \left( -\frac{1}{2}\int d^3x \Phi(\bm{x})(\mu^2-\nabla^2)^{1/2}\Phi(\bm{x})\right),
\end{equation}
up to a constant. The lattice version of this vacuum state is
\begin{equation}\label{CH2-GS-FREE-gs-wf}
    \Psi[\Phi] = \exp \left(-\frac{1}{2}\sum_{i,j}\Phi_i (\mu^2-\nabla^2)^{1/2}_{ij}\Phi_j\right).
\end{equation}
The derivatives of the wave functional with respect to an arbitrary field variable $\Phi_l$ are
\begin{equation}
    \begin{split}
        \frac{\partial\Psi[\Phi]}{\partial\Phi_l} &=\Psi[\Phi]\left(-\frac{1}{2}\sum_{j} (\mu^2-\nabla^2)^{1/2}_{lj}\Phi_j -\frac{1}{2}\sum_{i}\Phi_i (\mu^2-\nabla^2)^{1/2}_{il} \right),\\
        \frac{\partial^2\Psi[\Phi]}{\partial\Phi_l^2} &= \Psi[\Phi]\Bigg[\frac{1}{4}\left(\sum_{j} (\mu^2-\nabla^2)^{1/2}_{lj}\Phi_j\right)^2+\frac{1}{4}\left(\sum_{i}\Phi_i (\mu^2-\nabla^2)^{1/2}_{il} \right)^2\\
        &+\frac{2}{4}\sum_{i,j}\Phi_i (\mu^2-\nabla^2)_{ij}\Phi_j-(\mu^2-\nabla^2)^{1/2}_{ll}\Bigg],
    \end{split}
\end{equation}
computed in \eqref{B2-free-field-der-1} to \eqref{B2-free-field-der-2-eq}.\\

Now, we proceed to compute the energy of this system by using the lattice Hamiltonian \eqref{CH3-PI-hamiltonian-lattice} which, after setting $a=1$, reads
\begin{equation}
    \hat{H} = -\frac{1}{2}\sum_i \frac{\partial^2}{\partial\phi_i^2}+\frac{1}{2}\sum_{i,j}\Phi_i(\mu^2-\nabla^2)_{ij}\Phi_j.
\end{equation}
Therefore, the energy of the system is
\begin{equation}
    \begin{split}
        \hat{H}\Psi[\Phi] = \Bigg[ \sum_l \bigg(&-\frac{1}{8}\sum_{i,j} (\mu^2-\nabla^2)^{1/2}_{li}\Phi_i(\mu^2-\nabla^2)^{1/2}_{lj}\Phi_j-\frac{1}{8}\sum_{i,j}\Phi_i (\mu^2-\nabla^2)^{1/2}_{il}\Phi_j (\mu^2-\nabla^2)^{1/2}_{jl}  \\
        &-\frac{1}{4}\sum_{i,j}\Phi_i (\mu^2-\nabla^2)_{ij}\Phi_j+\frac{1}{2}(\mu^2-\nabla^2)^{1/2}_{ll}+\frac{1}{2}\sum_{i,j}\Phi_i(\mu^2-\nabla^2)_{ij}\Phi_j\bigg) \Bigg]\Psi[\Phi],
    \end{split}
\end{equation}
where the first two terms along with the third cancel the fifth one. Thus, we end up with
\begin{equation}
    \hat{H}\Psi[\Phi] =  \bigg[ \sum_l\frac{1}{2}(\mu^2-\nabla^2)^{1/2}_{ll}\bigg]\Psi[\Phi].
\end{equation}
Consequently, the ground state energy of a free field theory is
\begin{equation}
    E_0 =\sum_l\frac{1}{2} (\mu^2-\nabla^2)^{1/2}_{ll} = \text{Tr}\left(\frac{1}{2} (\mu^2-\nabla^2)^{1/2} \right).
\end{equation}
%-------------------------------
\subsection{The \texorpdfstring{$\frac{1}{2}(\mu^2-\nabla^2)^{1/2}$}{TEXT} matrix}
We want to construct the $\frac{1}{2}(\mu^2-\nabla^2)^{1/2}$ matrix, whose trace gives us the vacuum energy of the system. We are going to work in a lattice where $N_x = N_y = N_z = L$.\\

Recalling the expressions for center differentiation \eqref{CH1-NUM-DER-DEF-sym-def-ex-1} and \eqref{CH1-NUM-DER-DEF-sym-ex-num-2}, we start by defining $\nabla$ and $\nabla^2$ in the lattice in one dimension
\begin{equation}
    \begin{split}
        \nabla f_i &= \left( \frac{\delta_{i+1}-\delta_{i-1}}{2}\right)f_i,\\
        \nabla^2 f_i &=\left(\frac{\delta_{i+2}-2\delta_i+\delta_{i-2}}{4}\right)f_i.
    \end{split}
\end{equation}
Their matrix representation is
\begin{equation}
    \nabla =
    \begin{pmatrix}
    0 & \frac{1}{2} & 0 & \cdots & 0 \\
    -\frac{1}{2} & 0 & \frac{1}{2} & \cdots & 0 \\
    0 & -\frac{1}{2} & 0 & \cdots & 0 \\
    \vdots & \vdots & \vdots & \ddots & \vdots \\
    0 & 0 & 0 & \cdots & 0
    \end{pmatrix}, \hspace{5mm}
    \nabla^2 =
    \begin{pmatrix}
    -\frac{1}{2} & 0 & \frac{1}{4} & 0 & \cdots & 0 \\
    0 & -\frac{1}{2} & 0 & \frac{1}{4} & \cdots & 0 \\
    \frac{1}{4} & 0 & -\frac{1}{2} & 0 & \cdots & 0 \\
    0 & \frac{1}{4} & 0 & -\frac{1}{2} & \cdots & 0 \\
    \vdots & \vdots & \vdots & \vdots & \ddots & \vdots \\
    0 & 0 & 0 & 0 & \cdots & -\frac{1}{2}
    \end{pmatrix}.
\end{equation}
Therefore,
\begin{equation}
    \mu^2-\nabla^2=
    \begin{pmatrix}
    \mu^2+\frac{1}{2} & 0 & -\frac{1}{4} & 0 & \cdots & 0 \\
    0 & \mu^2+\frac{1}{2} & 0 & -\frac{1}{4} & \cdots & 0 \\
    -\frac{1}{4} & 0 & \mu^2+\frac{1}{2} & 0 & \cdots & 0 \\
    0 & -\frac{1}{4} & 0 & \mu^2+\frac{1}{2} & \cdots & 0 \\
    \vdots & \vdots & \vdots & \vdots & \ddots & \vdots \\
    0 & 0 & 0 & 0 & \cdots & \mu^2+\frac{1}{2}
    \end{pmatrix},
\end{equation}
which has dimensions $L$x$L$. Both are defined from the definitions of center derivatives, and if we do the square of $\nabla$ we effectively recover $\nabla^2$.\\

In three dimensions we will have
\begin{equation}
    \vec{\nabla}^2 = \nabla \otimes\mathbb{1}_{\text{LxL}}\otimes\mathbb{1}_{\text{LxL}} + \mathbb{1}_{\text{LxL}}\otimes \nabla \otimes\mathbb{1}_{\text{LxL}} + \mathbb{1}_{\text{LxL}}\otimes\mathbb{1}_{\text{LxL}}\otimes\nabla,
\end{equation}
so that the final matrix is
\begin{equation}
    \frac{1}{2}\left(\mu^2 \otimes\mathbb{1}_{\text{L$^3$xL$^3$}} - \vec{\nabla}^2\right)^{1/2}.
\end{equation}
In Ref. \cite{git} a code is provided which constructs the $\frac{1}{2}(\mu^2-\nabla^2)^{1/2}$ matrix in three dimensions and computes its trace, which is the energy of the vacuum, and gives us the resulting value
\begin{equation}\label{CH3-GS-free-energy}
    a \hspace{0.5mm}E_0 \simeq 49.7552,
\end{equation}
in lattice units.
%---------------------------------------------------------
\section{Ground State of the Interacting Field Theory}
In order to compare our results for $\Phi^4$ theory, it is useful to have an analytic solution to compare to. In this case, we will compute the first-order correction to the ground-state energy using Rayleigh-Schrödinger perturbation theory. 

When we take into account interactions on our system, the Hamiltonian is
\begin{equation}\label{CH3-GS-INTERACTIVE-hamiltonian-perturved}
    \hat{H} = \hat{H}_0 + \lambda\hat{V},
\end{equation}
where $\hat{H}_0$ is the hamiltonian from the free field system \eqref{CH3-PI-hamiltonian-lattice} taking the interaction term $V(\hat{\Phi}(\bm{n}))= \hat{\Phi}^4$ into account.\\

In the previous section we solved the system for a free field:
\begin{equation}
    \begin{split}
        \hat{H}_0 \ket{n} = \varepsilon_0 \ket{n}
    \end{split}
\end{equation}
with $n=0$, being $\ket{n}$ the basis states of the free field system. Therefore the solution of $\hat{H}$ is
\begin{equation}\label{CH3-GS-INTERACTIVE-hamiltonian-perturved-eigenstate-eq}
    \hat{H} \ket{N} = E_N \ket{N},
\end{equation}
where $\ket{N}$ are set of basis states of the system described by the perturbed Hamiltonian \eqref{CH3-GS-INTERACTIVE-hamiltonian-perturved}. Writing $\ket{N}$ and $E_N$ in a power series in $\lambda$,
\begin{equation}
    \begin{split}
        E_N &= E_N^{(0)} + \lambda E_N^{(1)} + \lambda^2 E_N^{(2)} + ... ,\\
        \ket{N} &= \ket{n} + \hat{P}_n \bigg[ \lambda \ket{N}^{(1)} + \lambda^2 \ket{N}^{(2)} + ...\bigg], \hspace{0.5cm} \hat{P}_n = \bigg( 1- \ket{n}\bra{n}\bigg),
    \end{split}
\end{equation}
and replacing them in \eqref{CH3-GS-INTERACTIVE-hamiltonian-perturved-eigenstate-eq} 
\begin{equation}\label{CH3-GS-INTERACTIVE-PT-equation}
    \bigg( \hat{H}_0 + \lambda\hat{V}\bigg) \bigg\{ \ket{n} + \hat{P}_n \bigg[ \lambda \ket{N}^{(1)}  + \dots\bigg] \bigg\} = \bigg(E_N^{(0)} + \lambda E_N^{(1)} + \dots \bigg) \bigg\{ \ket{n} + \hat{P}_n \bigg[ \lambda \ket{N}^{(1)} + \dots\bigg] \bigg\},
\end{equation}
where only the first terms in the series have been considered. Equalling order by order in \eqref{CH3-GS-INTERACTIVE-PT-equation} we obtain
\begin{equation}
    \begin{split}
        \lambda^0:& \hspace{1cm} \hat{H}_0\ket{n} = E_N^{(0)}\ket{n},\\
        \lambda^1:& \hspace{1cm}\hat{H}_0 \hat{P}_n \ket{N}^{(1)} + \hat{V}\ket{n} = E_N^{(0)}\hat{P}_n \ket{N}^{(1)} + E_N^{(1)}\ket{n}.
    \end{split}
\end{equation}
From the order $\lambda^0$ we obtain that $E_N^{(0)} = \varepsilon_0$. From the first order $\lambda^0$, if we apply $\bra{n}$ in the above equation, and take into consideration that $\bra{n}\hat{P}_n = \bra{n} - \braket{n|n}\bra{n} = 0$ (as $\braket{n|m} = \delta_{nm}$), we obtain
\begin{equation}
    E_N^{(1)} = \braket{n|\hat{V}|n}.
\end{equation}
For the ground state $N=0$
\begin{equation}\label{CH3-GS-INTERACTIVE-I-wanted}
    \braket{0|\hat{V}|0} = \sum_k \int D\Phi \braket{0|\Phi} \Phi_k^4 \braket{\Phi|0} = \sum_k \int D\Phi |\Psi_0[\Phi]|^2 \Phi_k^4,
\end{equation}
where $\Psi_0[\Phi]$ is the normalized ground state wavefunction \eqref{CH2-GS-FREE-gs-wf}, so that
\begin{equation}
    |\Psi_0[\Phi]|^2 = \frac{1}{N} \exp \left(-\sum_{i,j}\Phi_i (\mu^2-\nabla^2)^{1/2}_{ij}\Phi_j\right),
\end{equation}
with $N$ being the normalization constant
\begin{equation}
    N = \int D\Phi \exp \left(-\sum_{i,j}\Phi_i (\mu^2-\nabla^2)^{1/2}_{ij}\Phi_j\right).
\end{equation}
In Ref. \cite{wikipedia} the following identities are provided
\begin{equation}\label{CH3-GS-INTERACTIE-identity-2}
    \int D\Phi \exp\left( -\frac{1}{2}\sum_{i,j}\Phi_i A_{ij} \Phi_j  \right) =\sqrt{\det(2\pi A^{-1})} ,
\end{equation}
\begin{equation}\label{CH3-GS-INTERACTIE-identity}
    \int D\Phi \exp\left( -\frac{1}{2}\sum_{i,j}\Phi_i A_{ij} \Phi_j + \sum_{i} b_i \Phi_i \right) = \sqrt{\det(2\pi A^{-1})}\exp\left( \frac{1}{2}\sum_{i,j}b_iA^{-1}_{ij}b_j\right).
\end{equation}
The integral \eqref{CH3-GS-INTERACTIVE-I-wanted} can be rewritten in terms of these integrals as
\begin{equation}\label{CH3-GS-INTERACTIVE-I-trick}
    \begin{split}
        \frac{1}{N}\int D\Phi &\exp \left(-\sum_{i,j}\Phi_i (\mu^2-\nabla^2)^{1/2}_{ij}\Phi_j\right) \Phi_k^4= \\
        & \dfrac{\frac{\partial^4}{\partial b_k^4} \Bigg[\int D\Phi \exp \left(-\sum_{i,j}\Phi_i (\mu^2-\nabla^2)^{1/2}_{ij}\Phi_j+ \sum_{i} b_i \Phi_i \right)\Bigg]_{b = 0}}{\int D\Phi \exp\left( -\frac{1}{2}\sum_{i,j}\Phi_i A_{ij} \Phi_j  \right) }.
    \end{split}
\end{equation}
Therefore, by computing the fourth derivative with respect to $b_k$ in the right hand side of \eqref{CH3-GS-INTERACTIE-identity}, and evaluating at $b=0$, we can know the value of the integral \eqref{CH3-GS-INTERACTIVE-I-trick}. This derivative is developed in \eqref{B2-INTERACTIVE-FIELD-B-4-DER} and, when $b=0$ is set, we obtain
\begin{equation}
    \frac{\partial^4}{\partial b_k^4}\Bigg[\sqrt{\det(2\pi A^{-1})}\exp\left( \frac{1}{2}\sum_{i,j}b_iA^{-1}_{ij}b_j\right)\Bigg]_{b=0} = \sqrt{\det(2\pi A^{-1}})\hspace{1mm}3A^{-2}_{kk}.
\end{equation}
By comparing Eq. \eqref{CH3-GS-INTERACTIVE-I-trick} with Eqs. \eqref{CH3-GS-INTERACTIE-identity} and \eqref{CH3-GS-INTERACTIE-identity-2} we see the analogy $A \longleftrightarrow 2(\mu^2-\nabla^2)^{1/2}$. So, Eq. \eqref{CH3-GS-INTERACTIVE-I-wanted} reads
\begin{equation}
    \begin{split}
        E_0^{(1)} &= \sum_k \int D\Phi |\Psi_0[\Phi]|^2 \Phi_k^4 = 
        \sum_{k}\frac{\sqrt{\det(2\pi A^{-1})}3A^{-2}_{kk}}{\sqrt{\det(2\pi A^{-1})}} =\sum_k 3A^{-2}_{kk}\\
        &= 3\hspace{1mm}  \text{Tr}\left( A^{-2}\right)= \frac{3}{4}\hspace{1mm}\text{Tr}\bigg[ (\mu^2-\nabla^2)^{-1}\bigg].
    \end{split}
\end{equation}
This has been calculated with the same code \cite{git} provided in the previous section. We obtain
\begin{equation}\label{CH3-GS-INTERACTIVE-E1}
    a \hspace{0.5mm}E_0^{(1)} \simeq 21.4939,
\end{equation}
leading to 
\begin{equation}\label{CH3-GS-INTERACTIVE-E1-total}
    E_0 = E_0^{(0)}+ \lambda E_0^{(1)},
\end{equation}
where $E_0^{(0)}$ and $E_0^{(1)}$ are defined in Eqs. \eqref{CH3-GS-free-energy} and \eqref{CH3-GS-INTERACTIVE-E1} respectively.
%---------------------------------------------------------
\section{Variational Monte Carlo in Scalar Field Theory}
\begin{figure}[h!]
    \centering
    \resizebox{0.6\linewidth}{!}{ % Resize to 8
    \begin{tikzpicture}[shorten >=1pt,->,draw=black!50, node distance=2.5cm, scale = 1]
    % Nodes
    \node[draw=bordercolorblue, circle, fill=fillcolorblue, minimum size=1.5cm, xshift=2cm, yshift=5cm] (input1) {$\Phi_1$};
    \node[draw=bordercolorblue, circle, fill=fillcolorblue, minimum size=1.5cm, xshift=2cm, yshift=1.5cm] (input2) {$\Phi_2$};
    \node[draw=none, scale = 2] (dots1) at (2,-0.3cm) {$\vdots$};
    \node[draw=bordercolorblue, circle, fill=fillcolorblue, minimum size=1.5cm, xshift=2cm, yshift=-2.5cm] (inputL3) {$\Phi_{L^3}$};
    
    \node[draw=bordercolorpurple, circle, fill=fillcolorpurple, right of=input1, xshift=2.5cm, yshift=1cm, minimum size=1.5cm] (h1) {$h_1$};
    \node[draw=bordercolorpurple, circle, fill=fillcolorpurple, right of=input2, xshift=2.5cm, yshift=1cm, minimum size=1.5cm] (h2) {$h_2$};
    \node[draw=none, scale = 2] (dots2) at (7,-0.5cm) {$\vdots$};
    \node[draw=bordercolorpurple, circle, fill=fillcolorpurple, right of=inputL3, xshift=2.5cm, yshift=-1cm, minimum size=1.5cm] (hNhid) {$h_{N_{\text{hid}}}$};
    
    \node[draw=bordercolororange, circle, fill=fillcolororange, right of=input1, xshift=7.5cm, minimum size=1.5cm, yshift=-2cm] (output1) {Re$[\Psi_\alpha[\Phi]$};
    \node[draw=bordercolororange, circle, fill=fillcolororange, right of=input1, xshift=7.5cm, minimum size=1.5cm, yshift=-6cm] (output2) {Im$[\Psi_\alpha[\Phi]$};
    
    % Edges
    \draw[->, line width=0.25mm, draw=black, >={Stealth}] (input1) -- (h1);
    \draw[->, line width=0.25mm, draw=black, >={Stealth}] (input1) -- (h2);
    \draw[->, line width=0.25mm, draw=black, >={Stealth}] (input1) -- (hNhid);
    
    \draw[->, line width=0.25mm, draw=black, >={Stealth}] (input2) -- (h1);
    \draw[->, line width=0.25mm, draw=black, >={Stealth}] (input2) -- (h2);
    \draw[->, line width=0.25mm, draw=black, >={Stealth}] (input2) -- (hNhid);
    
    \draw[->, line width=0.25mm, draw=black, >={Stealth}] (inputL3) -- (h1);
    \draw[->, line width=0.25mm, draw=black, >={Stealth}] (inputL3) -- (h2);
    \draw[->, line width=0.25mm, draw=black, >={Stealth}] (inputL3) -- (hNhid);
    
    \draw[->, line width=0.25mm, draw=black, >={Stealth}] (h1) -- (output1);
    \draw[->, line width=0.25mm, draw=black, >={Stealth}] (h2) -- (output1);
    \draw[->, line width=0.25mm, draw=black, >={Stealth}] (hNhid) -- (output1);
    \draw[->, line width=0.25mm, draw=black, >={Stealth}] (h1) -- (output2);
    \draw[->, line width=0.25mm, draw=black, >={Stealth}] (h2) -- (output2);
    \draw[->, line width=0.25mm, draw=black, >={Stealth}] (hNhid) -- (output2);
    
    % Write text
    \draw (4.4,6) node {$\bm{W^{(1)}}$, $\bm{B^{(1)}}$};
    \draw (9.5,6) node {$\bm{W^{(2)}}$};
    \end{tikzpicture}}
    \caption{Neural network architecture serving as the ansatz for a quantum field system, where the wavefunction is complex.}
    \label{fig:CH3-NN-2-outputs-more-inputs}
\end{figure}
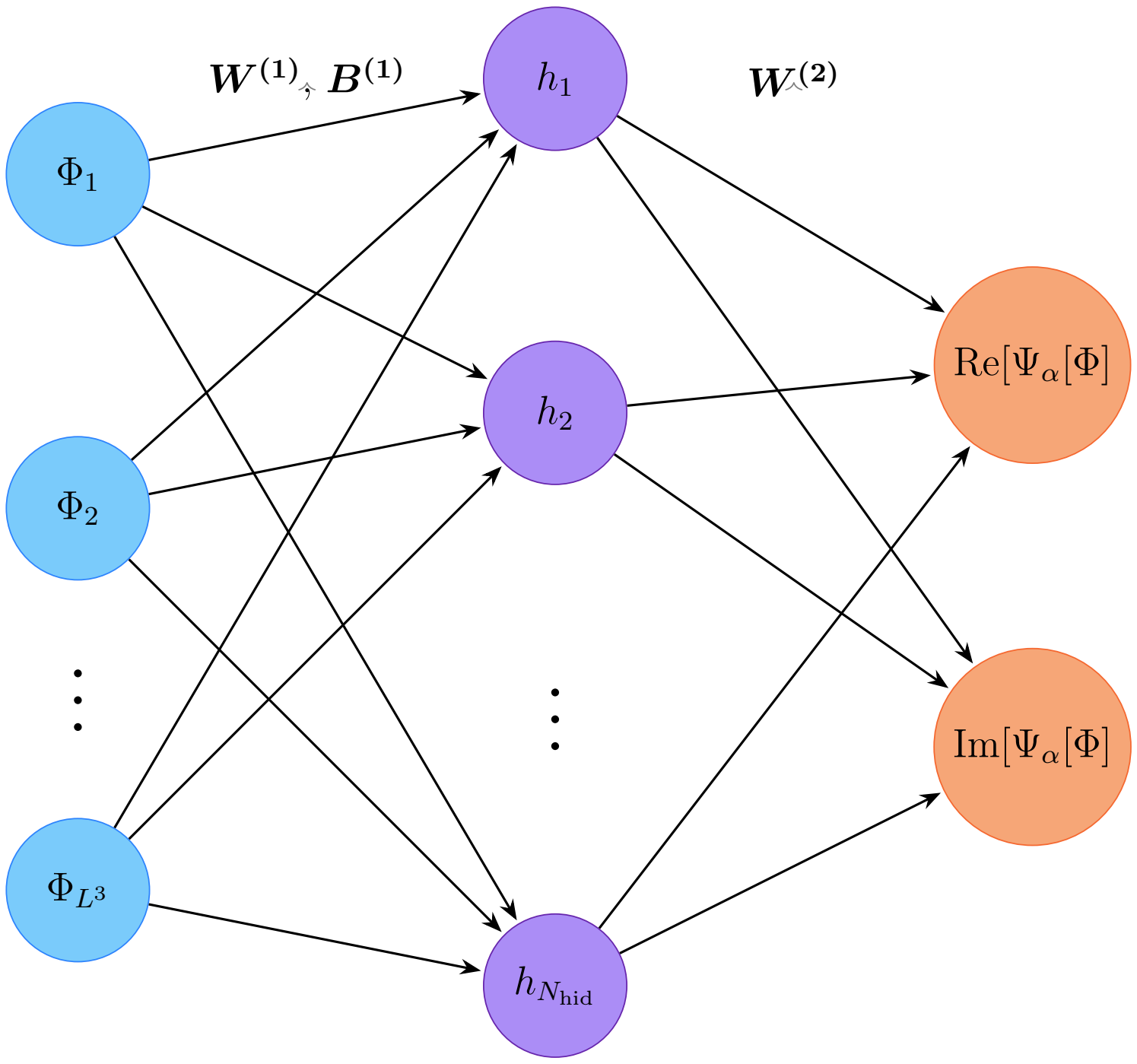

The variational Monte Carlo algorithm in a scalar field theory follows the exact same philosophy as in one-dimensional systems. The flow of the algorithm was pictured in Figure \ref{fig:CH1-SGD-chart}. The main difference is that now, instead of having a trial wavefunction that depends on the position coordinate ($\Psi_\alpha(x)$), we have a trial wavefunctional that depends on the values of the fields at each lattice site ($\Psi[\Phi] = \Psi(\Phi_1,\Phi_2,\dots \Phi_{L^3})$). Therefore, the inputs in the neural network will it will be an array of length $L^3$, being $L$ the number of lattice sites in each direction. This trial wavefunctional is pictured in Figure \ref{fig:CH3-NN-2-outputs-more-inputs} where $L^3$ is the total number of lattice sites (thus, also the total number of field variables) and $\text{N}_{\text{hid}}$ is the total number of nodes in the hidden layer. The output layer remains untouched, giving us the real and imaginary values of the wavefunctional as indicated in \eqref{CH2-NN-2-ansatz-outputs}. However, now we multiply this output by the ground state of the theory: $\exp\left(-\frac{1}{2}\sum_{i,j}\Phi_i (\mu^2-\nabla^2)^{1/2}_{ij}\Phi_j\right)$, instead of $e^{-x^2/2}$.\\ 
%------

Although the set of variational parameters is still $\alpha=\{W^{(1)},B^{(1)},W^{(2)}\}$, now there are many more: 
\begin{equation}\label{CH3-VMC-apha-len}
    \text{dim}(\alpha)=L^3\cdot N_{\text{hid}} + N_{\text{hid}} + 2N_{\text{hid}} = N_{\text{hid}} (L^3+3)
\end{equation}
By setting $L=1$ and $\text{N}_{\text{hid}}=4$ we recover the 16 variational parameters that we had in one dimension.\\

Furthermore, the rest of the changes lay on the coding of the algorithm. First of all, the main increase on computation time, with respect to the one-dimensional case, is in the Metropolis-Hastings algorithm: the Markov chain is now on $\Phi$ instead than $x$, implying that MH generates the chain $\Phi_i^{(0)},\Phi_i^{(1)},..., \Phi_i^{(N_{\text{cf}})}$ with $ i=1,...,L^3$ for each lattice site $i$, which is very time expensive. In one dimension, at each step on the Markov chain, a new value of $x$ was proposed or rejected according to its acceptance probability \eqref{CH2-VMC-MH-ap-sym}. Now, we are dealing with $L^3$ Markov chains. On this basis, the parameter $\text{N}_{\text{up}}$ is introduced, indicating how many $\Phi_i$ are proposed to update at each step. There are two limits:
\begin{enumerate}[label=(\alph*)]
    \item $\text{N}_{\text{up}}=1$ and at each step we propose to update a single $\Phi_i$,
    \item $\text{N}_{\text{up}}=L^3$, equal to the number of lattice sites, meaning that, at each step, all $\Phi_i$ are proposed to update.
\end{enumerate}
None of these limits are desirable, the first would have high acceptance rates but would lead to very autocorrelated samples, requiring more steps in the algorithm; and the second would lead to a high rejection rate, as all field variables are proposed to update, the new configuration will be very different from the previous one, leading to big changes on the wavefunctional and small acceptance probabilities.\\

Finally, once the configurations are generated, they pass through Monte Carlo integration and gradient descent. These two parts of the code do not change significantly: Monte Carlo deals now with the wavefunctional $\Psi[\Phi]$ where the $\Phi$ are generated in MH; and gradient descent deals now with longer gradients, i.e. more derivatives to compute, as the number of variational parameters is larger.
%---------------------------------------------------------
\subsection{Thermalisation}
In this subsection, the burn-in period and autocorrelation studies done in the previous chapter are done analogously with three dimensions. \\

For the thermalisation, we plot now the local energy at each step in the Markov chain. Figures show this local energy for a free field ($\lambda$=0) with $m=1$ in a $4^3$ lattice, for $\text{N}_{\text{cf}}=10^4$ configurations, $\text{N}_{\text{cf}}=8$ and the ansatz being \ref{fig:CH3-NN-2-outputs-more-inputs} with $\text{N}_{\text{hid}}=2L^3=128$ nodes in the hidden layer.\\
\begin{figure}[h!]
    \centering
    \begin{subfigure}[b]{0.45\textwidth}
        \includegraphics[width=\textwidth]{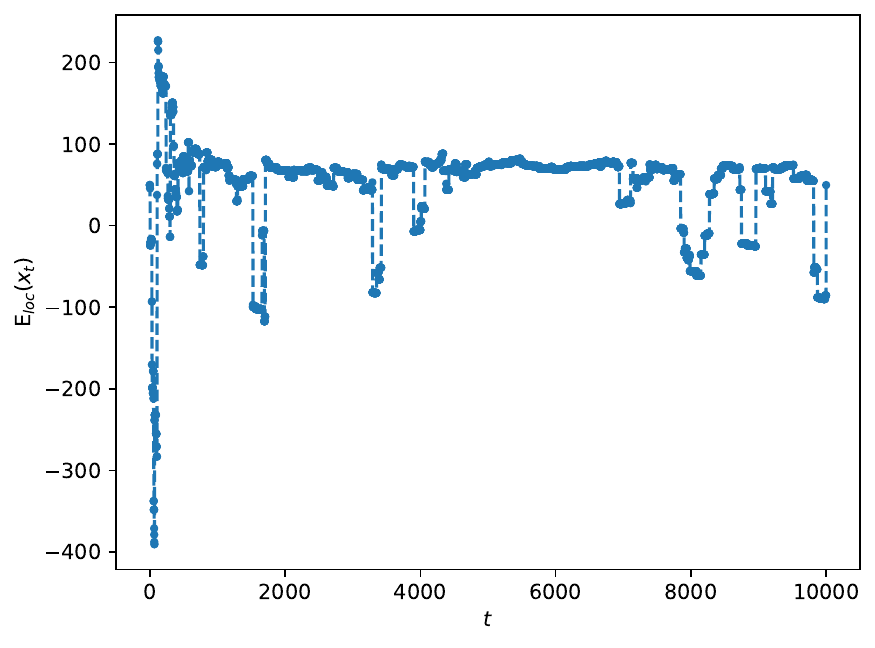}
        \caption{General view.}
        \label{fig:CH3-THERMALISATION-X_0-3-GEN}
    \end{subfigure}
    \hfill
    \begin{subfigure}[b]{0.45\textwidth}
        \includegraphics[width=\textwidth]{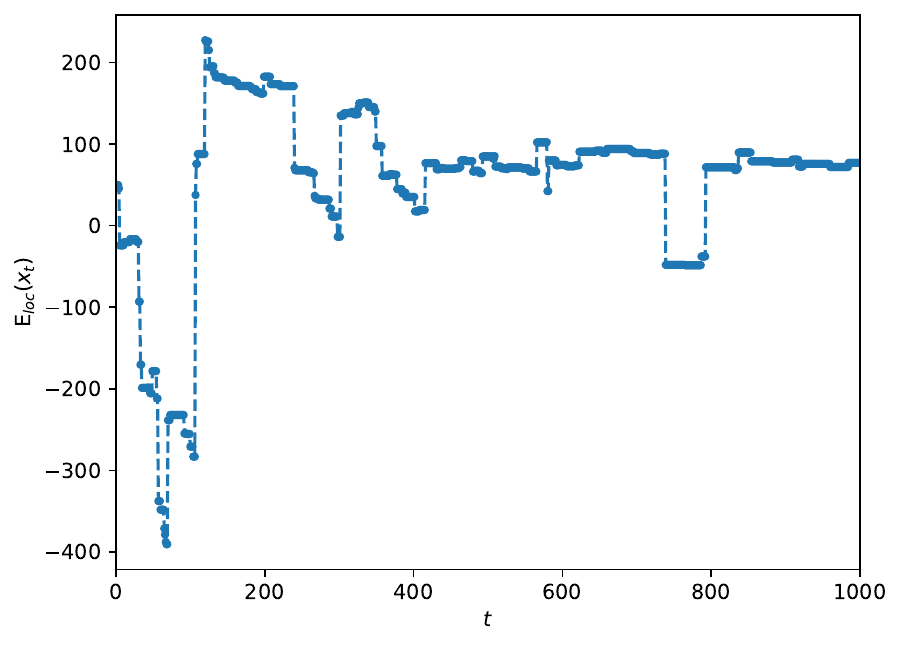}
        \caption{Zoomed view.}
        \label{fig:CH3-THERMALISATION-X_0-3-ZOOM}
    \end{subfigure}
    \caption{Representation of the local energy for the initialization $\Phi_i^{(0)} = 3$ $\forall i$ as function of Monte Carlo time.}
    \label{fig:CH3-THERMALISATION-X_0-3}
\end{figure}

\begin{figure}[h!]
    \centering
    \begin{subfigure}[b]{0.45\textwidth}
        \includegraphics[width=\textwidth]{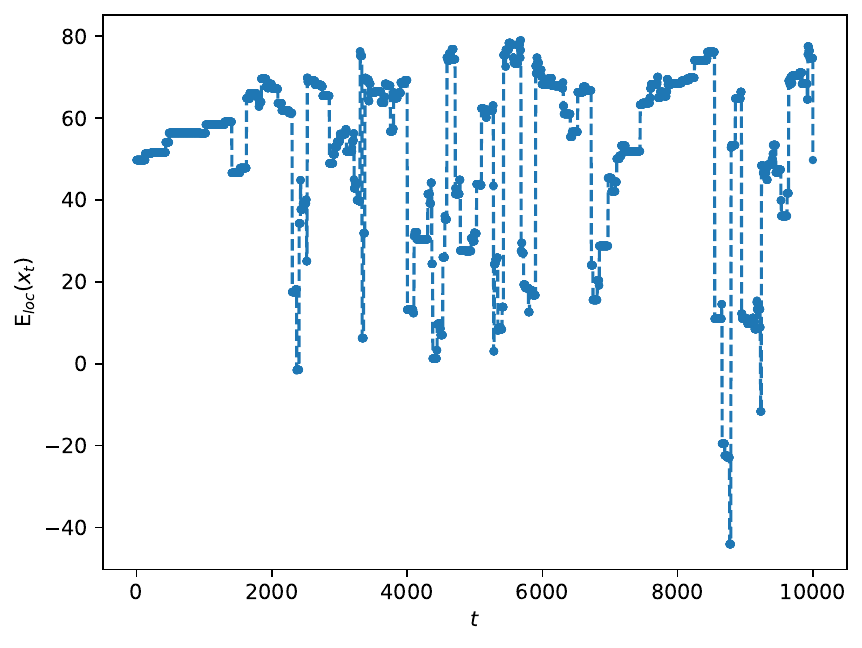}
        \caption{General view.}
        \label{fig:CH3-THERMALISATION-X_0-0-GEN}
    \end{subfigure}
    \hfill
    \begin{subfigure}[b]{0.45\textwidth}
        \includegraphics[width=\textwidth]{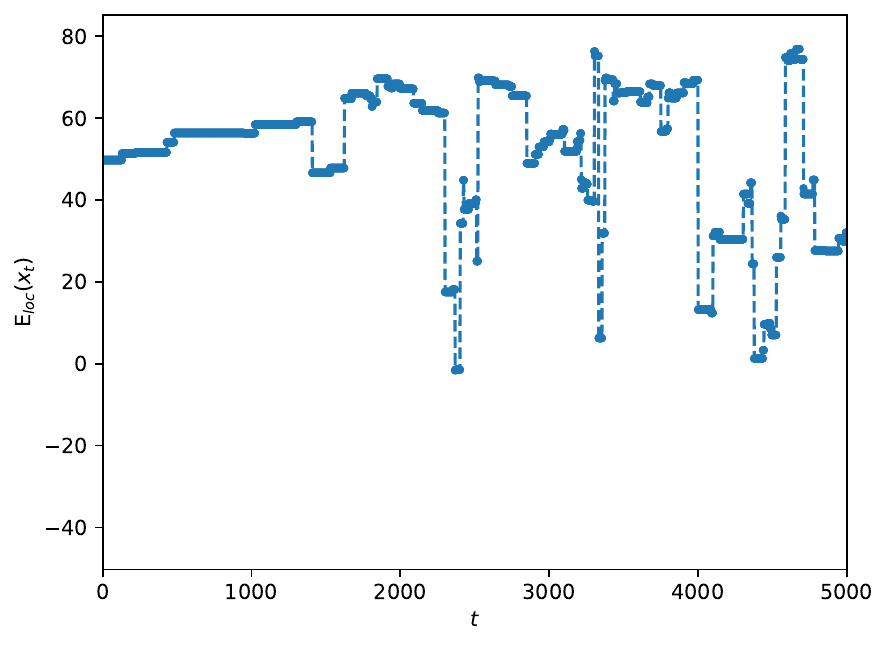}
        \caption{Zoomed view.}
        \label{fig:CH3-THERMALISATION-X_0-0-ZOOM}
    \end{subfigure}
    \caption{Representation of the local energy for the initialization $\Phi_i^{(0)} = 0$ $\forall i$ as function of Monte Carlo time.}
    \label{fig:CH3-THERMALISATION-X_0-0}
\end{figure}

We obtain the following results: for both starts, thermalization is achieved as shown in Figures \ref{fig:CH3-THERMALISATION-X_0-3-GEN} and \ref{fig:CH3-THERMALISATION-X_0-0-GEN}, with all values distributed around the equilibrium. However, Figures \ref{fig:CH3-THERMALISATION-X_0-3-ZOOM} and \ref{fig:CH3-THERMALISATION-X_0-0-ZOOM} show that start $\Phi^{(0)}=0$ basically starts in an equilibrium state while the $\Phi^{(3)}=0$ start takes around 200 steps to reach it. Thus the initial $\text{N}_{\text{th}} = 200$ configurations will be disregarded and will not contribute to the sampled configurations used to obtain a Monte Carlo estimator for the energy.
%---------------------------------------------------------
\newpage
\subsection{Autocorrelation}
\begin{figure}[h!]
    \centering
    \begin{subfigure}[b]{0.45\textwidth}
        \centering
        \includegraphics[width=\textwidth]{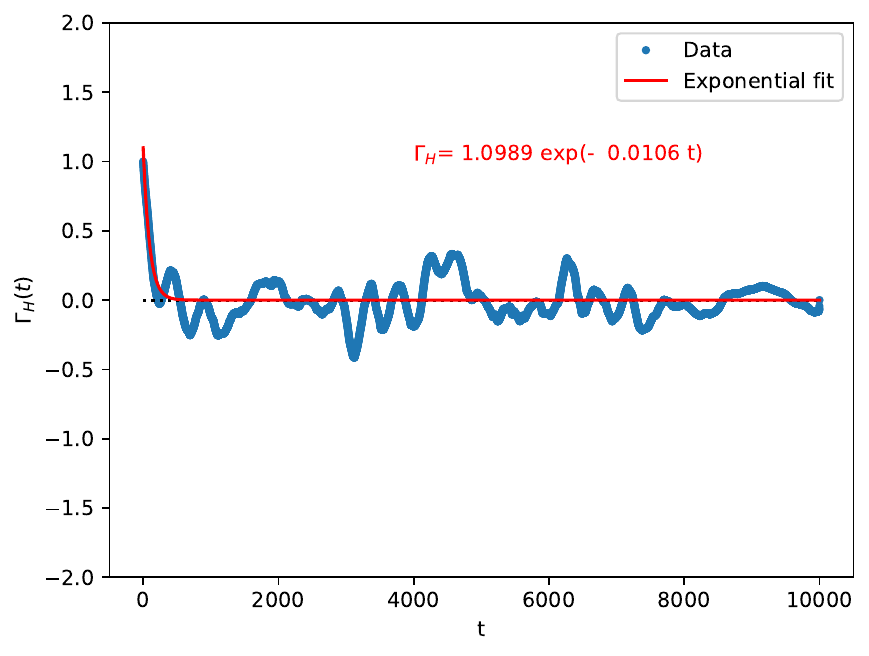}
        \caption{$\Phi_i^{(0)}=0$ $\forall i $}
        \label{fig:CH3-AUTOCORRELATION-hot}
    \end{subfigure}
    \hfill
    \begin{subfigure}[b]{0.45\textwidth}
        \centering
        \includegraphics[width=\textwidth]{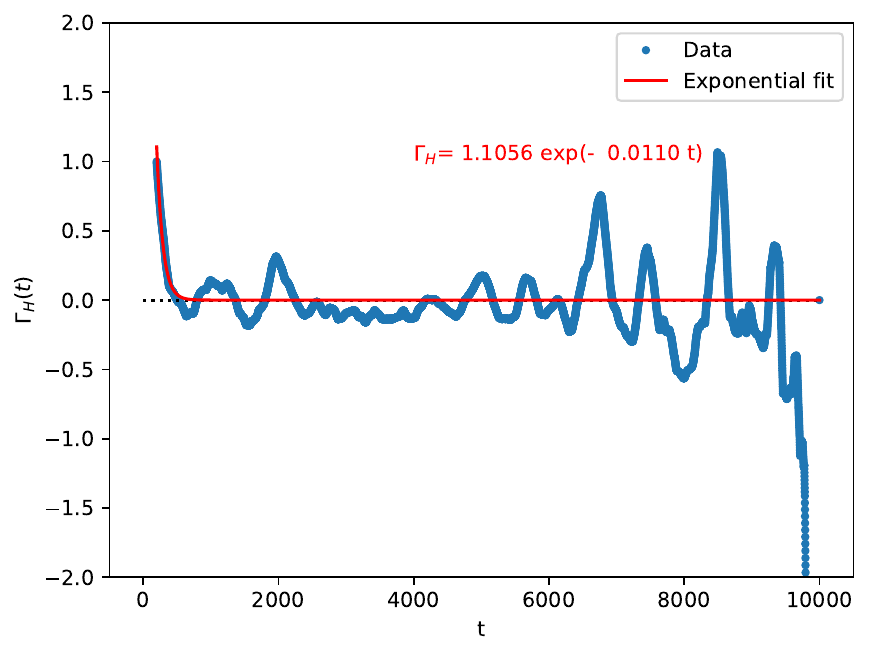}
        \caption{$\Phi_i^{(0)}=3$ $\forall i $}
        \label{fig:CH3-AUTOCORRELATION-cold}
    \end{subfigure}
    \caption{Normalized autocorrelation function as a function of Monte Carlo time for different initializations.}
    \label{fig:CH3-AUTOCORRELATION}
\end{figure}

The normalized autocorrelation function \eqref{CH2-AUTOCORRELATION-normalised-func-def} is shown in Figure \ref{fig:CH3-AUTOCORRELATION} for a Gaussian proposal distribution with $\sigma = 1 $ proposal distribution. All plots correspond to free field systems ($\lambda=0$) with mass $m = 1$ using ansatz \ref{fig:CH3-NN-2-outputs-more-inputs} in a $4^3$ lattice with $\text{N}_{\text{hid}}=2L^3=128$. In all cases, the number of sampled configurations is $\text{N}_{\text{cf}} = 10^4$, $\text{N}_{\text{up}} = 8$, with the initial $\text{N}_{\text{th}} = 200$ configurations disregarded due to the burn-in period, as previously discussed. \\

In the plot we observe an exponential fit characterized by \eqref{CH2-AUTOCORRELATION-normalised-func-exp}, where the argument of the exponential is the inverse of $\tau_H$. The value of $\text{N}_\text{save}$ is set to twice this value $\text{N}_\text{save} = 2\tau_H \simeq 200$ for both $\Phi^{(0)}=0,3$ initializations. This means that we will keep each 200$^\text{th}$ configuration of the Markov chain for Monte Carlo Integration.

%---------------------------------------------------------
\subsection{Bootstrap}
In general, the bootstrap method gives a better estimation of the error rather than the one obtained by applying the central limit theorem, which is what we do in Monte Carlo integration. However, in Figure \ref{fig:CH3-bootstrap}, where we have computed the energy for a single epoch (that is why the value of the energy is not close to the ground sate) we observe that there is practical no difference between both methods. Therefore, we are going to keep the Monte Carlo one.
\begin{figure}[h]
    \centering
    \begin{subfigure}[b]{0.45\textwidth}
        \centering
        \includegraphics[width=\textwidth]{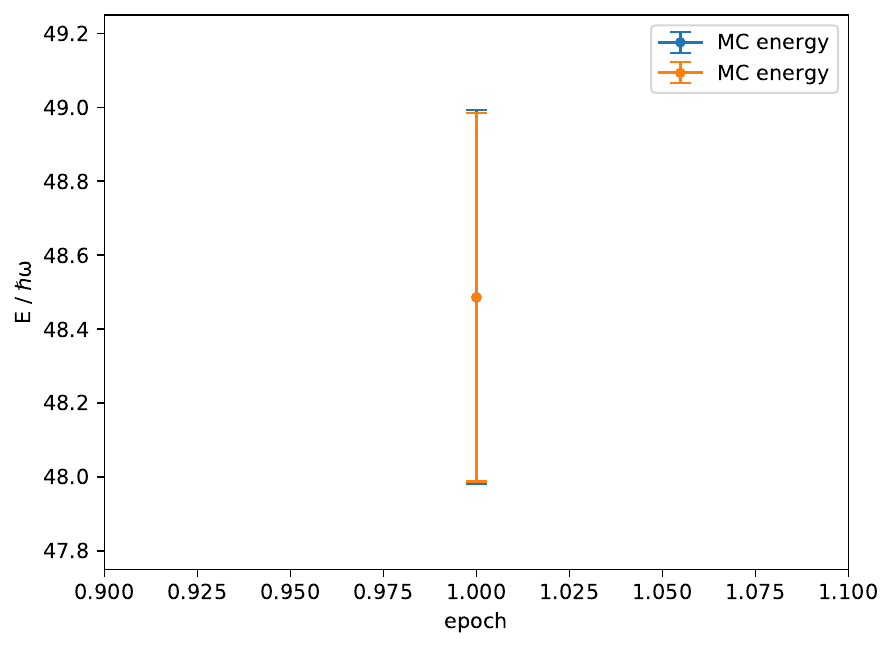}
        \caption{$\text{N}_\text{boot}=100$ }
        \label{fig:CH3-bootstrap-100}
    \end{subfigure}
    \hfill
    \begin{subfigure}[b]{0.45\textwidth}
        \centering
        \includegraphics[width=\textwidth]{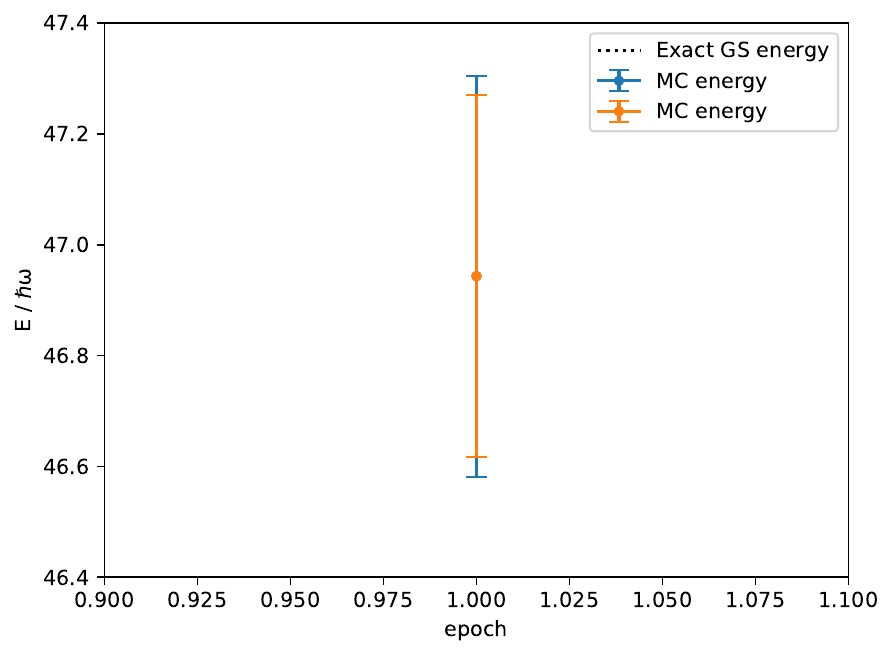}
        \caption{$\text{N}_\text{boot}=500$ }
        \label{fig:CH3-bootstrap-500}
    \end{subfigure}
\end{figure}
\begin{figure}[h]\ContinuedFloat
    \centering
    \begin{subfigure}[b]{0.45\textwidth}
        \centering
        \includegraphics[width=\textwidth]{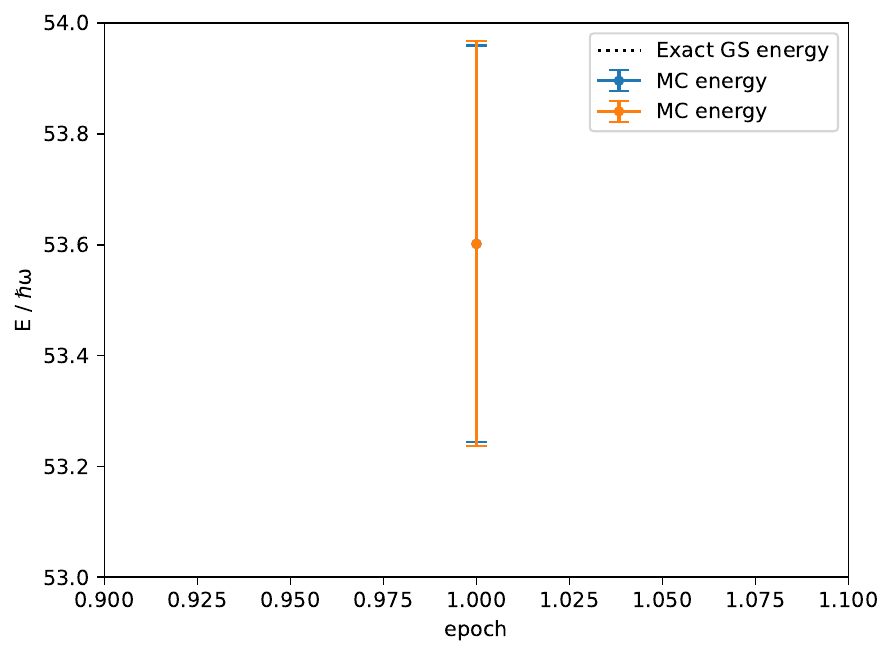}
        \caption{$\text{N}_\text{boot}=1000$ }
        \label{fig:CH3-bootstrap-1000}
    \end{subfigure}
    \caption{Zoomed view of the energy value obtained through  Monte Carlo for different values of $\text{N}_\text{boot}$. In blue it is marked the usual Monte Carlo error while in orange the bootstrap error.}
    \label{fig:CH3-bootstrap}
\end{figure}
%---------------------------------------------------------
\newpage
\section{Results}
\begin{figure}[H]
    \centering
    \begin{subfigure}[b]{0.45\textwidth}
        \centering
        \includegraphics[width=\textwidth]{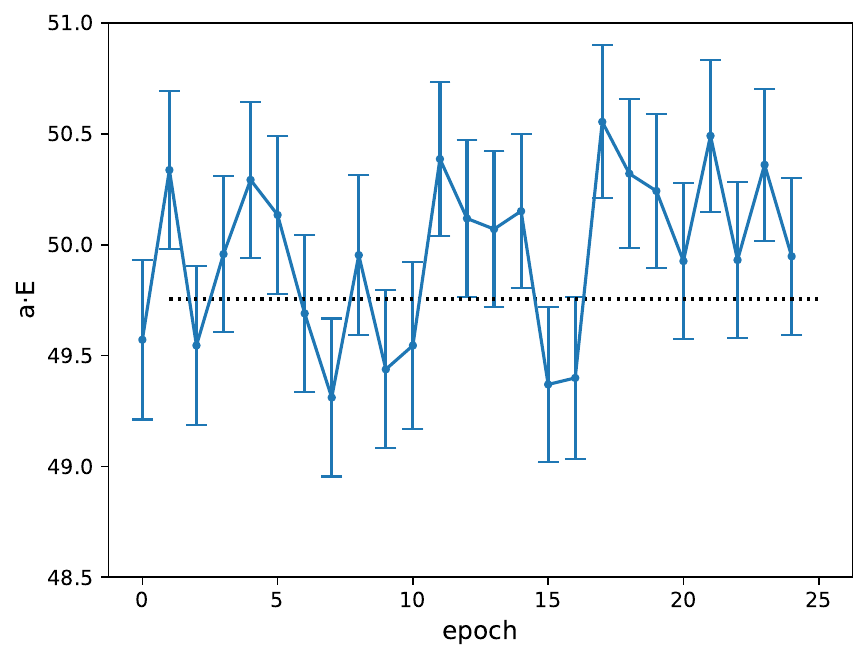}
        \caption{$\lambda = 0 $}
        \label{fig:CH3-RESULTS-lambda-0}
    \end{subfigure}
    \hfill
    \begin{subfigure}[b]{0.45\textwidth}
        \centering
        \includegraphics[width=\textwidth]{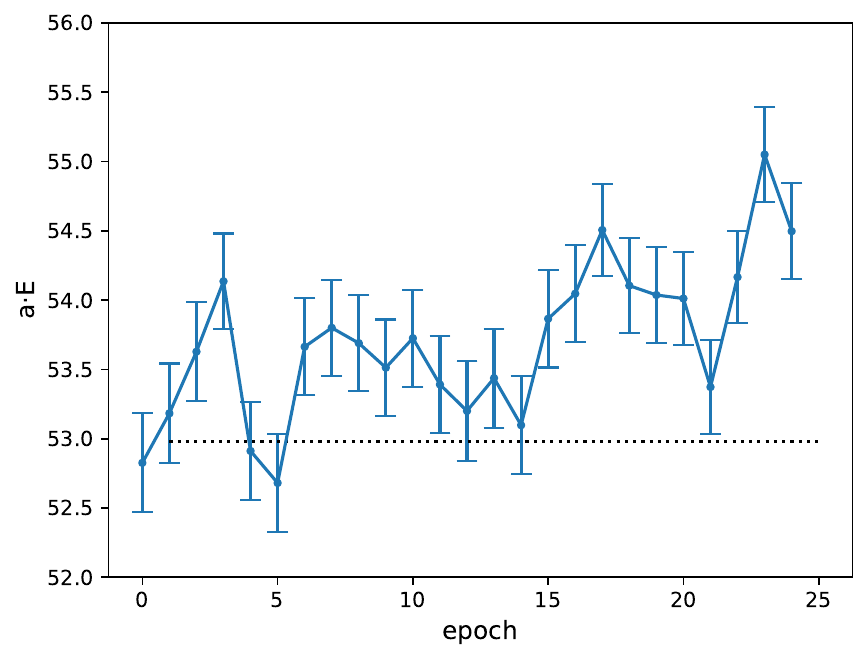}
        \caption{$\lambda = 0.15 $}
        \label{fig:CH3-RESULTS-lambda-0.15}
    \end{subfigure}
    \caption{Evolution of the energy for a harmonic (left) and a anharmonic oscillator (right) for the gradient descent algorithm as a function of the epoch for the ansatz \eqref{fig:CH3-NN-2-outputs-more-inputs}. The exact ground state energy \eqref{CH3-GS-free-energy} and the perturbed energy \eqref{CH3-GS-INTERACTIVE-E1-total} are plotted.}
    \label{fig:CH3-RESULTS-lambda-evolutions}
\end{figure}

Results for the energy evolution of the VMC method for the \ref{fig:CH3-NN-2-outputs-more-inputs} are shown in Figure \ref{fig:CH3-RESULTS-lambda-evolutions} for free field \ref{fig:CH3-RESULTS-lambda-0} and for an interacting field \ref{fig:CH3-RESULTS-lambda-0.15} in a $4^3$ lattice like the one in Figure \ref{fig:CH3-PI-lattice}. Therefore $L^3=64$ and the number of nodes in the hidden layer is chose to be $\text{N}_{\text{hid}} = 2L^3=128$. The mass of the field is in both cases $m=1$, the learning rate is $\gamma = 1$, the MH parameters are set to $\text{N}_{\text{up}} = 8$ (1/4 of the total lattice sites), $\text{N}_{\text{th}} = 300$, $\text{N}_{\text{save}} = 400$, $\text{N}_{\text{cf}} = 10^4$ and a Gaussian proposal distribution with $\sigma = 1$. They are both initialized with $\Phi^{(0)}=3 \forall i$. 
\begin{figure}[h!]
    \centering
    \includegraphics[width=
    \textwidth]{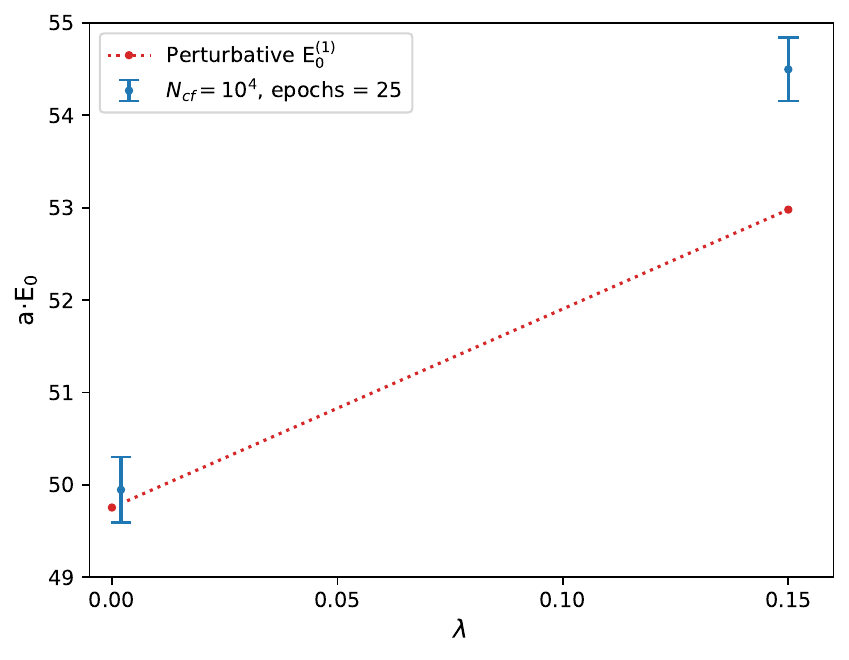}
    \caption{Variational estimate energies shown in Figure \ref{fig:CH3-RESULTS-lambda-evolutions} as function of $\lambda$. The results from perturbation theory \eqref{CH3-GS-INTERACTIVE-E1-total} are also shown. The estimate for $\lambda = 0$ is slightly offset so it can be seen clearly.}
    \label{fig:CH3-RESULTS-lambda}
\end{figure}
Here, the execution time was $\approx$ 1h 20min/epoch for both cases. So it took around 33h to compute each evolution. In comparison with the one-dimensional anharmonic oscillator (42 s/epoch), it takes $\approx$ 115 times more time at each epoch. This execution time escalates with the volume $L^3$. For instance, if we had taken a $2^3$ lattice, the execution time would be $\approx$ 10 min/epoch as the ratio of volumes is
\begin{equation}
    \frac{4\cdot4\cdot4}{2\cdot2\cdot2} = \frac{64}{8} = 8.
\end{equation}
This code also escalates with the number of configurations needed to actually generate, which is $\text{N}_{\text{save}} \cdot \text{N}_{\text{cf}} + \text{N}_{\text{th}}$.\\

For both systems, we can see that is in high agreement with the ones that we computed analytically in previous sections. Actually, already at the first epoch it looks like convergence is already achieved. In addition, for the interacting $\Phi^4$ field theory, slight deviations ($1\sigma-2\sigma$) are observed with the respect to the result from perturbation theory \eqref{CH3-GS-INTERACTIVE-E1-total}, which gives $a \hspace{0.5mm} E_0 \simeq 52.9793$, around $3.22$ units above the free field ground state. Moreover, in Figure \ref{fig:CH3-RESULTS-lambda} we can see that, for $\lambda = 0$, variational and perturbative results agree; and for $\lambda = 0.15$, the variational estimate of the energy is some units above the value from perturbation theory. However, that is agreement with what the variational principles states, that variatonal estimates are upper bounds on the energy.
%-----------------------------------------------------------------------------------------
% CONCLUSIONS
\chapter*{\iflanguage{italian}{Conclusioni}{Summary and Conclusions}}\label{sec:conclusions}
%\chapter*{Introduction}
\phantomsection
\addcontentsline{toc}{chapter}{Summary and Conclusions}
%This section is too short. I think you should summarize more extensively the work you have done or the different methods you have used. 
In the first chapter of this work, fundamental concepts of quantum mechanics are introduced. The one-dimensional harmonic and anharmonic oscillators are solved, the former by using power series and the latter by perturbation theory. Afterwards, the variational method is introduced. Numerical tools such as numerical differentiation and numerical integration are discussed along with the gradient descent algorithm. Results for the variational method
are given for different analytical ansatzes describing an harmonic oscillator, and variational estimates of the energy are provided, which agree with the exact ground state.
%In this work, a toy model of the Yang-Mills theory on the lattice is used, along with the variational method. Monte Carlo integration and gradient descent algorithm are implemented to obtain variational upper bounds of the energy. 
%
%Initially, fundamental concepts of quantum mechanics, along with the variational, are introduced. In addition, numerical tools are discussed, including the gradient descent algorithm. Variational estimates of the energy for an harmonic oscillator are provided using analytical trial wavefunctions, which agree with the true ground state. 
\\

In the second chapter, neural networks are defined, and their use in the context of this work is presented, in particular, in the definition of a variational ansatz. The Metropolis-Hastings algorithm is used in order to do Monte Carlo integration with importance sampling. Thermalization of the Markov chain used in the Monte Carlo integration is studied for initial values of the position, $x$. The autocorrelation of the Markov chain is studied, allowing us to obtain the optimal values $\text{N}_{\text{th}}=10$, $\text{N}_{\text{cf}}=10^4$ and $\sigma=1$ for the Metropolis-Hastings parameters. With these optimal values, variational estimates of the ground state energy of the harmonic and anharmonic oscillator are given for different hyperparameters of the algorithm. In all of them, the ansatz succeeds in reproducing the true ground state. With the optimal settings, it takes around 10-15 iterations to achieve convergence. For the anharmonic oscillator, different values of $\lambda$ are explored and the results are compared with those obtained in perturbation theory \cite{Bender}. An agreement between both is observed, where it should be noted that strictly speaking the variational method produces variational upper bounds on the energy. 
\\

The last chapter describes the application of the variational method to lattice regularized quantum field theories. Ground states for a free field and for an interacting $\Phi^4$ field theory are computed analytically, where, for the latter, we used perturbation theory. The values are $a\hspace{0.5mm}E_0(\lambda=0)=49.75$ and $a\hspace{0.5mm}E_0(\lambda=0.15)=52.98$ ($\lambda = 0.15$) in lattice units, respectively. Thermalisation and autocorrelation are also studied in these systems. $\text{N}_{\text{th}}=200$, $\text{N}_{\text{cf}}=10^4$, $\text{N}_{\text{up}}=8$ and $\sigma=1$ are seen to be the optimal values. The bootstrap technique to obtain the errors is compared with the error computed from $\sigma/\sqrt{\text{N}_{\text{cf}}}$. Both techniques are shown to agree, as they should. Here, the neural network is adjusted so it can describe a $4^3$ lattice field theory. However, the algorithm is much more time consuming, as it takes 80 min/iteration approximately, in comparison with the 43 s/iteration of the one-dimensional version. Despite that, variational results for the free field and for a $\Phi^4$ field theory with $\lambda = 0.15$ are provided. For the first one, we see a good convergence of the energy compared to the calculated analytical value. In contrast, for the interacting system, we see that the variational estimate of the energy that we obtain is around 1.5 units above the result from perturbation theory, which is compatible with being an upper bound.\\

In brief, the algorithm seems to achieve convergence and reproduce arbitrary well the harmonic and anharmonic oscillators in one dimension. As well as to compute the ground state energy of these systems, giving satisfactory upper bounds. That is also the case for the free field and the interacting field in three dimensions.\\

Finally, an interesting direction for future projects would be to focus on the optimization of this algorithm, specially for the field theory, so that it takes less time per iteration. Furthermore, different values of $\lambda$ for the interacting field theory could be explored and compared with perturbation theory, to see whether the results agree or not. Also, future research could focus on going beyond scalar field theory, like QCD. This would require improving the code and changing the $\Phi^4$ Lagrangian for the QCD one. In both, quantum mechanic and quantum field systems, projector operators could be presented, in order to compute excited states.
%-----------------------------------------------------------------------------------------
% APPENDICES
\appendix
\begin{appendices}
%--------------------------------------------------------------------------
\chapter{Quantum Mechanics of One Particle}
\section{Ansatzes Integrals}
%-----------------------------------
\subsubsection{Identities}
\begin{equation}\label{A1-identities-completeness-relation-space}
    \mathbb{1}=\int_{-\infty}^\infty dx\ket{x}\bra{x},
\end{equation}
\begin{equation}\label{A1-identities-gaussian-norm}
    \int_{-\infty}^\infty e^{-a( x+b)^2}dx = \sqrt{\frac{\pi}{a}},
\end{equation}
\begin{equation}\label{A1-identities-gaussian-x-integral}
    \int_0^\infty x^n e^{-ax^b}dx = \frac{\Gamma((n+1)/b)}{ba^{(n+1)/b}}.
\end{equation}
%-----------------------------------
\subsubsection{Anharmonic Oscillator}
\begin{equation*}
    \begin{split}
        \braket{\Psi_\alpha|\hat{H}|\Psi_\alpha}&=\int_{-\infty}^\infty dx \hspace{1mm}\Psi_\alpha(x)^*\hat{H}\Psi_\alpha(x) \\
        &=\int_{-\infty}^\infty dx\left( \frac{\alpha}{\pi}\right)^{1/4}e^{-\alpha x^2/2}
        \left( -\frac{1}{2}\frac{d^2}{dx^2}+\frac{1}{2}\mu^2x^2+\lambda x^4\right)\left( \frac{\alpha}{\pi}\right)^{1/4}e^{-\alpha x^2/2}\\
        &=\left(\frac{\alpha}{\pi}\right)^{1/2}\int_{-\infty}^\infty dx \hspace{1mm} e^{-\alpha x^2/2} 
        \bigg[ -\frac{1}{2}\frac{d^2}{dx^2}\left(e^{-\alpha x^2/2}\right)+\frac{1}{2}\mu^2x^2e^{-\alpha x^2/2}+\lambda x^4e^{-\alpha x^2/2}\bigg]\\
        &=\left(\frac{\alpha}{\pi}\right)^{1/2}\int_{-\infty}^\infty dx \hspace{1mm} e^{-\alpha x^2/2} 
        \bigg[ -\frac{1}{2}\frac{d}{dx}\left(-\alpha x e^{-\alpha x^2/2}\right)+\frac{1}{2}\mu^2x^2e^{-\alpha x^2/2}+\lambda x^4e^{-\alpha x^2/2}\bigg]\\
        &=\left(\frac{\alpha}{\pi}\right)^{1/2}\int_{-\infty}^\infty dx \hspace{1mm} e^{-\alpha x^2/2} 
        \bigg[ -\frac{1}{2}\left(-\alpha e^{-\alpha x^2/2}+\alpha^2 x^2 e^{-\alpha x^2/2}\right)+\frac{1}{2}\mu^2x^2e^{-\alpha x^2/2}+\lambda x^4e^{-\alpha x^2/2}\bigg]\\
        &=\left(\frac{\alpha}{\pi}\right)^{1/2}\Bigg[\frac{\alpha}{2}\int_{-\infty}^\infty dx\hspace{1mm} e^{-\alpha x^2}-\frac{\alpha^2}{2}\int_{-\infty}^\infty dx\hspace{1mm}x^2 e^{-\alpha x^2}+\frac{\mu^2}{2}\int_{-\infty}^\infty dx\hspace{1mm}x^2 e^{-\alpha x^2}+\lambda  \int_{-\infty}^\infty dx\hspace{1mm}x^4 e^{-\alpha x^2}  \Bigg]\\
        &=\left(\frac{\alpha}{\pi}\right)^{1/2}\Bigg[\frac{\alpha}{2}\int_{-\infty}^\infty dx\hspace{1mm} e^{-\alpha x^2}+\frac{\mu^2-\alpha^2}{2}\int_{-\infty}^\infty dx\hspace{1mm}x^2 e^{-\alpha x^2}+\lambda  \int_{-\infty}^\infty dx\hspace{1mm}x^4 e^{-\alpha x^2}  \Bigg]
    \end{split}
\end{equation*}
\begin{equation}\label{A1-aho-braket}
    \begin{split}
        &=\left(\frac{\alpha}{\pi}\right)^{1/2}\Bigg[\frac{\alpha}{2}\int_{-\infty}^\infty dx\hspace{1mm} e^{-\alpha x^2}+(\mu^2-\alpha^2)\int_{0}^\infty dx\hspace{1mm}x^2 e^{-\alpha x^2}+2\lambda  \int_{0}^\infty dx\hspace{1mm}x^4 e^{-\alpha x^2}  \Bigg]\\
        &=\left(\frac{\alpha}{\pi}\right)^{1/2}\Bigg[\frac{\alpha}{2}\left(\frac{\pi}{\alpha}\right)^{1/2}
        +(\mu^2-\alpha^2) \frac{\Gamma(\frac{3}{2})}{2\alpha^{3/2}}
        +2\lambda   \frac{\Gamma(\frac{5}{2})}{2\alpha^{5/2}} \Bigg] \\
        &=\left(\frac{\alpha}{\pi}\right)^{1/2}\Bigg[\frac{\alpha}{2}\left(\frac{\pi}{\alpha}\right)^{1/2}
        + \frac{(\mu^2-\alpha^2)}{2\alpha^{3/2}}\frac{\pi^{1/2}}{2}
        +  \frac{\lambda }{\alpha^{5/2}}\frac{3}{4}\pi^{1/2} \Bigg]\\
        &= \frac{\alpha}{2}+\frac{1}{4}\frac{\mu^2-\alpha^2}{\alpha} +\frac{3}{4}\frac{\lambda }{\alpha^2}=\frac{\alpha}{2}+\frac{1}{4}\frac{\mu^2}{\alpha}-\frac{1}{4}\alpha  +\frac{3}{4}\frac{\lambda }{\alpha^2}= \frac{\alpha}{4}+\frac{1}{4}\frac{\mu^2}{\alpha}+\frac{3}{4}\frac{\lambda }{\alpha^2} \\
        &=\frac{1}{4}\left( \alpha + \frac{\mu^2}{\alpha}\right)+\frac{3}{4}\frac{\lambda }{\alpha^2}.
    \end{split}
\end{equation}
\subsubsection{Proposed Ansatz}
Integrals involving the norm of the ansatz:
\begin{equation}\label{A1-PA-norm}
    \begin{split}
        &\braket{\Psi_{\alpha}|\Psi_{\alpha}}=\int_{-\infty}^\infty dx \Psi_{\alpha}(x)^*\Psi_{\alpha}(x)= N^2\int_{-\infty}^\infty dx e^{-\alpha_0x^2}(1+\alpha_1x+\alpha_2x^2+\alpha_3x^3)^2\\
        &=N^2\int_{-\infty}^\infty dx e^{-\alpha_0x^2}(1+\alpha_1x+\alpha_2x^2+\alpha_3x^3 +\alpha_1x+\alpha_1^2x^2+\alpha_1\alpha_2x^3+\alpha_1\alpha_3x^4 \\ &+\alpha_2x^2+\alpha_1\alpha_2x^3+\alpha_2x^4+\alpha_2\alpha_3x^5 + \alpha_3x^3+\alpha_1\alpha_3x^4+\alpha_2\alpha_3x^5+\alpha_3^2x^6)\\
        &=N^2\int_{-\infty}^\infty dx e^{-\alpha_0x^2} \bigg\{ 1+ 2\alpha_1x+(\alpha_1^2+2\alpha_2)x^2+2(\alpha_1\alpha_2+\alpha_3)x^3+(2\alpha_1\alpha_3+\alpha_2^2)x^4+2\alpha_2\alpha_3x^5+\alpha_3^2x^6\bigg\}\\
        & = N^2 \Bigg\{\int_{-\infty}^\infty dx e^{-\alpha_0x^2} +2\alpha_1\int_{-\infty}^\infty dx xe^{-\alpha_0x^2} +(\alpha_1^2+2\alpha_2)\int_{-\infty}^\infty dx x^2e^{-\alpha_0x^2}+2(\alpha_1\alpha_2+\alpha_3)\int_{-\infty}^\infty dx x^3e^{-\alpha_0x^2}\\
        &+(2\alpha_1\alpha_3+\alpha_2^2)\int_{-\infty}^\infty dxx^4 e^{-\alpha_0x^2} +2\alpha_2\alpha_3\int_{-\infty}^\infty dx x^5e^{-\alpha_0x^2}+\alpha_3^2\int_{-\infty}^\infty dx x^6e^{-\alpha_0x^2}\Bigg\}\\
        & = N^2 \Bigg\{2\int_{0}^\infty dx e^{-\alpha_0x^2}+2(\alpha_1^2+2\alpha_2)\int_{0}^\infty dx x^2e^{-\alpha_0x^2}+2(2\alpha_1\alpha_3+\alpha_2^2)\int_{0}^\infty dxx^4 e^{-\alpha_0x^2}\\
        & +2\alpha_3^2\int_{0}^\infty dx x^6e^{-\alpha_0x^2}\Bigg\} = N^2 \Bigg\{ 2\frac{\Gamma(1/2)}{2\alpha_0^{1/2}}+2(\alpha_1^2+2\alpha_2)\frac{\Gamma(3/2)}{2\alpha_0^{3/2}}+2(2\alpha_1\alpha_3+\alpha_2^2)\frac{\Gamma(5/2)}{2\alpha_0^{5/2}}+2\alpha_3^2 \frac{\Gamma(7/2)}{2\alpha_0^{7/2}}\Bigg\}\\
        &= N^2\Bigg\{ \frac{\pi^{1/2}}{\alpha_0^{1/2}} + (\alpha_1^2+2\alpha_2)\frac{\pi^{1/2}}{2\alpha_0^{3/2}}+(2\alpha_1\alpha_3+\alpha_2^2) \frac{3\pi^{1/2}}{4\alpha_0^{5/2}}+\alpha_3^2\frac{15\pi^{1/2}}{8\alpha_0^{7/2}}\Bigg\}\\
        & = N^2\left( \frac{\pi}{\alpha_0}\right)^{1/2}\Bigg\{ 1+ \frac{1}{2}\frac{\alpha_1^2+2\alpha_2}{\alpha_0}+ \frac{3}{4}\frac{2\alpha_1\alpha_3+\alpha_2^2}{\alpha_0^2}+\frac{15}{8}\frac{\alpha_3^2}{\alpha_0^3}\Bigg\},
    \end{split}
\end{equation}
\begin{equation}\label{A1-PA-int-x2-phi2}
    \begin{split}
         &\int_{-\infty}^{\infty}dx x^2 |\Psi_{\alpha}|^2 =\int_{-\infty}^{\infty}dx x^2 N^2 e^{-\alpha_0x^2}\bigg\{ 1 + 2\alpha_1 x + (2\alpha_2+\alpha_1^2)x^2 + 2(\alpha_3+\alpha_1\alpha_2)x^3 +(\alpha_2^2+2\alpha_1\alpha_3)x^4\\ 
         &+2 \alpha_2\alpha_3x^5 +\alpha_3^2 x^6\bigg\}= N^2 \bigg\{ \int_{-\infty}^{\infty}dx x^2e^{-\alpha_0x^2} +2\alpha_1 \int_{-\infty}^{\infty}dx x^3e^{-\alpha_0x^2} + (2\alpha_2+\alpha_1^2)\int_{-\infty}^{\infty}dx x^4e^{-\alpha_0x^2} \\ 
         &+2(\alpha_3+\alpha_1\alpha_2)\int_{-\infty}^{\infty}dx x^5e^{-\alpha_0x^2} +(\alpha_2^2+2\alpha_1\alpha_3)\int_{-\infty}^{\infty}dx x^6e^{-\alpha_0x^2} +2\alpha_2\alpha_3\int_{-\infty}^{\infty}dx x^7e^{-\alpha_0x^2} \\
         &+\alpha_3^2\int_{-\infty}^{\infty}dx x^8e^{-\alpha_0x^2}\bigg\} = N^2 \bigg\{ \frac{\Gamma(3/2)}{\alpha_0^{3/2}} + 0 + (2\alpha_2+\alpha_1^2)\frac{\Gamma(5/2)}{\alpha_0^{5/2}} +0 +(\alpha_2^2+2\alpha_1\alpha_3)\frac{\Gamma(7/2)}{\alpha_0^{7/2}} +0 \\ 
         &+\alpha_3^2\frac{\Gamma(9/2)}{\alpha_0^{9/2}}\bigg\}=N^2 \left( \frac{\pi_{}}{\alpha_0}\right)^{1/2}\bigg\{\frac{1}{2\alpha_0}+\frac{3}{4}\frac{2\alpha_2+\alpha_1^2}{\alpha_0^2} + \frac{15}{8}\frac{\alpha_2^2+2\alpha_1\alpha_3}{\alpha_0^3} + \frac{105}{16}\frac{\alpha_3^2}{\alpha_0^4}\bigg\},
    \end{split}
\end{equation}
\begin{equation}\label{A1-PA-int-x4-phi2}
    \begin{split}
         &\int_{-\infty}^{\infty}dx x^4 |\Psi_{\alpha}|^2 =\int_{-\infty}^{\infty}dx x^4 N^2 e^{-\alpha_0x^2}\bigg\{ 1 + 2\alpha_1 x + (2\alpha_2+\alpha_1^2)x^2 + 2(\alpha_3+\alpha_1\alpha_2)x^3 +(\alpha_2^2+2\alpha_1\alpha_3)x^4 \\
         &+2 \alpha_2\alpha_3x^5 +\alpha_3^2 x^6\bigg\} = N^2 \bigg\{ \int_{-\infty}^{\infty}dx x^4e^{-\alpha_0x^2} +2\alpha_1 \int_{-\infty}^{\infty}dx x^5e^{-\alpha_0x^2} + (2\alpha_2+\alpha_1^2)\int_{-\infty}^{\infty}dx x^6e^{-\alpha_0x^2} \\ &+2(\alpha_3+\alpha_1\alpha_2)\int_{-\infty}^{\infty}dx x^7e^{-\alpha_0x^2} +(\alpha_2^2+2\alpha_1\alpha_3)\int_{-\infty}^{\infty}dx x^8e^{-\alpha_0x^2} +2\alpha_2\alpha_3\int_{-\infty}^{\infty}dx x^9e^{-\alpha_0x^2} \\
         &+\alpha_3^2\int_{-\infty}^{\infty}dx x^{10}e^{-\alpha_0x^2}\bigg\} = N^2 \bigg\{ \frac{\Gamma(5/2)}{\alpha_0^{5/2}} + 0 + (2\alpha_2+\alpha_1^2)\frac{\Gamma(7/2)}{\alpha_0^{7/2}} +0 +(\alpha_2^2+2\alpha_1\alpha_3)\frac{\Gamma(9/2)}{\alpha_0^{9/2}} +0 \\ &+\alpha_3^2\frac{\Gamma(11/2)}{\alpha_0^{11/2}}\bigg\}
        =N^2 \left( \frac{\pi_{}}{\alpha_0}\right)^{1/2}\bigg\{\frac{3}{4}\frac{1}{\alpha_0^2}+\frac{15}{8}\frac{2\alpha_2+\alpha_1^2}{\alpha_0^3} + \frac{105}{16}\frac{\alpha_2^2+2\alpha_1\alpha_3}{\alpha_0^4} + \frac{945}{32}\frac{\alpha_3^2}{\alpha_0^5}\bigg\},
    \end{split}
\end{equation}
where in \eqref{A1-PA-norm}, \eqref{A1-PA-int-x2-phi2} and \eqref{A1-PA-int-x4-phi2} we have used
\begin{equation}\label{A1-PA-phi2}
    \begin{split}
        |\Psi_{\alpha}(x)|^2 &= N^2 (1+\alpha_1x+\alpha_2x^2+\alpha_3x^3)^2e^{-\alpha_0x^2} =  N^2 e^{-\alpha_0x^2} (1+\alpha_1x+\alpha_2x^2+\alpha_3x^3 +\alpha_1x+\alpha_1^2x^2\\
        &+\alpha_1\alpha_2x^3+\alpha_1\alpha_3x^4 + \alpha_2x^2+\alpha_1\alpha_2x^3+\alpha_2^2x^4+\alpha_2\alpha_3x^5 +\alpha_3x^3+\alpha_1\alpha_3x^4+\alpha_2\alpha_3x^5+\alpha_3^2x^6)\\
        &=N^2 e^{-\alpha_0x^2}\bigg\{ 1 + 2\alpha_1 x + (2\alpha_2+\alpha_1^2)x^2 + 2(\alpha_3+\alpha_1\alpha_2)x^3 +(\alpha_2^2+2\alpha_1\alpha_3)x^4 +2 \alpha_2\alpha_3x^5 +\alpha_3^2 x^6\bigg\},
    \end{split}
\end{equation}
and the fact that the integrals with odd powers of x vanishes as the integrand is an odd function, and the one with even powers of x can be computed with \eqref{A1-identities-gaussian-norm} and \eqref{A1-identities-gaussian-x-integral}.\\

Integral involving derivatives of the ansatz:
\begin{equation*}
    \begin{split}
        &\int_{-\infty}^{\infty}dx \Psi^*_{\alpha}(x)\frac{d^2\Psi_{\alpha}(x)}{dx^2} = \int_{-\infty}^{\infty}dx N (1+\alpha_1x+\alpha_2x^2+\alpha_3x^3)e^{-\alpha_0x^2/2} N\bigg\{(2\alpha_2-\alpha_0) + (6\alpha_3-3\alpha_0\alpha_1)x \\
        &-(5\alpha_0\alpha_2-\alpha_0^2)x^2 -(7\alpha_0\alpha_3-\alpha_0^2\alpha_1)x^3 +\alpha_0^2\alpha_2x^4+\alpha_0^2\alpha_3 x^5\bigg\}e^{-\alpha_0x^2/2} = N^2\int_{-\infty}^\infty dx e^{-\alpha_0x^2}\bigg\{2\alpha_2-\alpha_0\\
        &(6\alpha_3-3\alpha_0\alpha_1)x-(5\alpha_0\alpha_2-\alpha_0^2)x^2-(7\alpha_0\alpha_3-\alpha_0^2\alpha_1)x^3 +\alpha_0^2\alpha_2x^4+\alpha_0^2\alpha_3x^5 +(2\alpha_1\alpha_2-\alpha_0\alpha_1)x \\
        &+(6\alpha_1\alpha_3-3\alpha_0\alpha_1^2)x^2-(5\alpha_0\alpha_1\alpha_2-\alpha_0^2\alpha_1)x^3- (7\alpha_0\alpha_1\alpha_3-\alpha_0^2\alpha_1^2)x^4+\alpha_0^2\alpha_1\alpha_2x^5+\alpha_0^2\alpha_1\alpha_3x^6
    \end{split}
\end{equation*}
\begin{equation}\label{A1-PA-int-d2phi-phi2}
    \begin{split}
        &+\alpha_0^3\alpha_3x^7+(2\alpha_2\alpha_3-\alpha_0\alpha_3)x^3+(6\alpha_3^2-3\alpha_0\alpha_1\alpha_3)x^4-(5\alpha_0\alpha_2\alpha_3-\alpha_0^2\alpha_3)x^5-(7\alpha_0\alpha_3^2-\alpha_0^2\alpha_1\alpha_3)x^6\\
        &+\alpha_0^2\alpha_2\alpha_3x^7+\alpha_0^2\alpha_3^2x^8\bigg\} = N^2 \Bigg\{ (2\alpha_2-\alpha_0)\int_{-\infty}^\infty dx e^{-\alpha_0x^2} + (6\alpha_3-4\alpha_0\alpha_1+2\alpha_1\alpha_2)\int_{-\infty}^\infty dx xe^{-\alpha_0x^2} \\
        &+ (-3\alpha_0\alpha_1^2-6\alpha_0\alpha_2+6\alpha_1\alpha_3+\alpha_0^2+2\alpha_2^2)\int_{-\infty}^\infty dx x^2 e^{-\alpha_0x^2} + (-8\alpha_0\alpha_1\alpha_2 + 2\alpha_0^2\alpha_1 -8\alpha_0\alpha_3 +8\alpha_2\alpha_3)\\
        &\cdot\int_{-\infty}^\infty dx x^3e^{-\alpha_0x^2} + (\alpha_0^2\alpha_1^2-10\alpha_0\alpha_1\alpha_3+2\alpha_0^2\alpha_2-5\alpha_0\alpha_2^2+6\alpha_3^2)\int_{-\infty}^\infty dx x^4e^{-\alpha_0x^2} \\
        &+ (2\alpha_0^2\alpha_1\alpha_2-12\alpha_0\alpha_2\alpha_3+2\alpha_0^2\alpha_3)\int_{-\infty}^\infty dx x^5 e^{-\alpha_0x^2}+ (2\alpha_0^2\alpha_1\alpha_3 +\alpha_0^2\alpha_2^2 -7\alpha_0\alpha_3^2)\int_{-\infty}^\infty dx x^6e^{-\alpha_0x^2} \\
        &+ (\alpha_0^2\alpha_2\alpha_3+\alpha_0^3\alpha_3)\int_{-\infty}^\infty dx x^7 e^{-\alpha_0x^2} + \alpha_0^2\alpha_3^2 \int_{-\infty}^\infty dx x^8e^{-\alpha_0x^2}\Bigg\} = N^2 \Bigg\{ (2\alpha_2-\alpha_0) 2\frac{\Gamma(1/2)}{2\alpha_0^{1/2}} \\
        &+(-3\alpha_0\alpha_1^2-6\alpha_0\alpha_2+6\alpha_1\alpha_3+\alpha_0^2+2\alpha_2^2) 2\frac{\Gamma(3/2)}{2\alpha_0^{3/2}} + (-\alpha_0^2\alpha_1^2-10\alpha_0\alpha_1\alpha_3+2\alpha_0^2\alpha_2-5\alpha_0\alpha_2^2+6\alpha_3^2)2\\
        &\cdot\frac{\Gamma(5/2)}{2\alpha_0^{5/2}} + (2\alpha_0^2\alpha_1\alpha_3 +\alpha_0^2\alpha_2^2 -7\alpha_0\alpha_3^2)2\frac{\Gamma(7/2)}{2\alpha_0^{7/2}} +(\alpha_0^2\alpha_3^2)2\frac{\Gamma(9/2)}{2\alpha_0^{9/2}}\Bigg\} = N^2 \left( \frac{\alpha_0}{\pi_{}}\right)^{1/2} \Bigg\{2\alpha_2-\alpha_0 \\
        &+\frac{1}{2}\frac{-3\alpha_0\alpha_1^2-6\alpha_0\alpha_2+6\alpha_1\alpha_3+\alpha_0^2+2\alpha_2^2}{\alpha_0} +\frac{3}{4}\frac{-\alpha_0^2\alpha_1^2-10\alpha_0\alpha_1\alpha_3+2\alpha_0^2\alpha_2-5\alpha_0\alpha_2^2+6\alpha_3^2}{\alpha_0^2}\\
        &+\frac{15}{8}\frac{2\alpha_0^2\alpha_1\alpha_3 +\alpha_0^2\alpha_2^2 -7\alpha_0\alpha_3^2}{\alpha_0^3}+\frac{105}{16}\frac{\alpha_0^2\alpha_3^2}{\alpha_0^4}\Bigg\},
    \end{split}
\end{equation}
where we have used
\begin{equation}
    \begin{split}
        \frac{d  \Psi_{\alpha}(x)}{d x}&= Ne^{-\alpha_0x^2/2} (-\alpha_0x) P(x) +Ne^{-\alpha_0x^2/2}P'(x) = Ne^{-\alpha_0x^2/2}\bigg\{ P'(x) -\alpha_0 x P(x)\bigg\}\\
        &=Ne^{-\alpha_0x^2/2} \left[ \alpha_1 + (2\alpha_2-\alpha_0)x + (3\alpha_3-\alpha_0\alpha_1)x^2  - \alpha_0\alpha_2x^3 -\alpha_0\alpha_3x^4  \right],
    \end{split}
\end{equation}
\begin{equation}
    \begin{split}
        &\frac{d^2 \Psi_{\alpha}(x)}{d x^2} = Ne^{-\alpha_0x^2/2}(-\alpha_0 x)\bigg\{ P'(x) -\alpha_0 x P(x)\bigg\} + Ne^{-\alpha_0x^2/2}\bigg\{ P''(x) -\alpha_0 P(x)-\alpha_0xP'(x)\bigg\}\\
        &=Ne^{-\alpha_0x^2/2} \bigg\{ P''(x) -2\alpha_0 x P'(x) + (\alpha_0^2x^2-\alpha_0)P(x)\bigg\}\\
        &= Ne^{-\alpha_0x^2/2} \bigg\{(2\alpha_2-\alpha_0) + (6\alpha_3-3\alpha_0\alpha_1)x -(5\alpha_0\alpha_2-\alpha_0^2)x^2 -(7\alpha_0\alpha_3-\alpha_0^2\alpha_1)x^3  +\alpha_0^2\alpha_2x^4+\alpha_0^2\alpha_3 x^5\bigg\},
    \end{split}
\end{equation}
and
\begin{equation}
    \begin{split}
        P(x)&=1+\alpha_1x+\alpha_2x^2+\alpha_3x^3,\\
        P'(x) &= \alpha_1+2\alpha_2x+3\alpha_3x^2,\\
        P''(x) &= 2\alpha_2+6\alpha_3x.
    \end{split}
\end{equation}
%--------------------------------------------------------------------
\newpage
\section{Numerical Derivatives}
\begin{equation}
    f(x) = x^3,
\end{equation}

\begin{equation}\label{A2-DER-x3-num-1-for}
    \begin{split}
        f'_{num}(x)&=\frac{f(x+h)-f(x)}{h}=\frac{(x+h)^3-x^3}{h}
        =\frac{(x+h)(x+h)^2-x^3}{h}\\
        &=\frac{(x+h)(x^2+2xh+h^2)-x^3}{h}\\ &=\frac{(x^3+2x^2h+xh^2+hx^2+2xh^2+h^3)-x^3}{h}
        =\frac{3x^2h+3xh^2+h^3}{h}\\
        &=3x^2+3xh+h^2,
    \end{split}
\end{equation}

\begin{equation}\label{A2-DER-x3-num-2-for}
    \begin{split}
        f''_{num}(x)&=\frac{f(x+2h)-2f(x+h)+f(x)}{h^2}=\frac{(x+2h)^3-2(x+h)^3+x^3}{h^2}\\
        &=\frac{(x+2h)(x+2h)^2-2(x+h)(x+h)^2+x^3}{h^2}\\
        &=\frac{(x+2h)(x^2+4xh+4h^2)-2(x+h)(x^2+2xh+h^2)+x^3}{h^2}\\ &=\frac{1}{h^2}\bigg[x^3+4x^2h+4h^2x+2hx^2+8xh^2+8h^3\\
        &-2(x^3+2x^2h+xh^2+hx^2+2xh^2+h^3)+x^3\bigg]\\
        &=\frac{1}{h^2}\bigg[x^3+6x^2h+12xh^2+8h^3-2(x^3+3x^2h+3xh^3+h^3)+x^3\bigg]\\
        &=\frac{1}{h^2}\bigg[x^3+6x^2h+12xh^2+8h^3-2x^3-6x^2h-6xh^2-2h^3+x^3\bigg]\\
        &=\frac{1}{h^2}\bigg[6xh^2+6h^3\bigg]=6x+6h,
    \end{split}
\end{equation}

\begin{equation}\label{A2-DER-x3-num-1-sym}
    \begin{split}
        f'_{sym,num}(x)&=\frac{f(x+h)-f(x-h)}{2h}=\frac{(x+h)^3-(x-h)^3}{2h}\\
        &=\frac{(x+h)(x+h)^2-(x-h)(x-h)^2}{2h}\\
        &=\frac{(x+h)(x^2+2xh+h^2)-(x-h)(x^2-2xh+h^2)}{2h}\\ 
        &=\frac{1}{2h}\bigg[ (x^3+2x^2h+xh^2+hx^2+2xh^2+h^3)\\
        &-(x^3-2x^2h+xh^2-hx^2+2xh^2-h^3)\bigg]
        =\frac{6x^2h+2h^3}{2h}\\
        &=3x^2+h^2 ,
    \end{split}
\end{equation}

\begin{equation}\label{A2-DER-x3-num-2-sym}
    \begin{split}
        f''_{sym,num}(x)&=\frac{f(x+2h)-2f(x)+f(x-2h)}{4h^2}=\frac{(x+2h)^3-2x^3+(x-2h)^3}{4h^2}\\
        &=\frac{(x+2h)(x+2h)^2-2x^3+(x-2h)(x-2h)^2}{4h^2}\\
        &=\frac{(x+2h)(x^2+4xh+4h^2)-2x^3+(x-2h)(x^2-4xh+4h^2)}{4h^2}\\ &=\frac{1}{4h^2}\bigg[x^3+4x^2h+4h^2x+2hx^2+8xh^2+8h^3\\
        &-2x^3+x^3-4x^2h+4h^2x-2hx^2+8xh^2-8h^3\bigg]\\
        &=\frac{8h^2x+16xh^2}{4h^2}=\frac{24xh^2}{4h^2}=6x.
    \end{split}
\end{equation}
%-----------------------------------
\section{Numerical Integrals}
\subsection{Examples}\label{appendix-vegas-integrals-examples}
Some examples of \texttt{vegas} numerical integration are provided below.
\begin{itemize}
    \item $f_I(x) = x^3$.\\
    If we perform the integration of $f(x)$ in the domain $x\in[-10,10]$, we obtain that the numerical value of the integral is
    \begin{equation}
        I_{num,I} = \int_{-10}^{+10}x^3 =0.01 \pm 0.03,
    \end{equation}
    with its error. And we know that the exact integral is 
    \begin{equation}
        \int_{-10}^{+10}x^3dx = \frac{x^4}{4}\bigg|_{-10}^{+10}=\frac{10^4}{4}-\frac{(-10)^4}{4} = 0,
    \end{equation}
    which is in agreement with what we found.
    
    \item $f_{II}(x) = e^{-x^2/2}$.\\
    We would like to integrate in all the domain $x\in[-\infty,\infty]$. However, as this is not possible as we are performing numerical integration, we make us of the fact that the majority of the area of $f_{II}(x)$ is under the range $x\in[-10,10]$. And we obtain that the numerical value of this integral is
    \begin{equation}
        I_{num,II} = \int_{-10}^{+10}e^{-x^2/2} =2.50664 \pm 0.00002,
    \end{equation}
    with its error. And we know that the exact integral is 
    \begin{equation}
         \int_{-\infty}^{+\infty}e^{-x^2/2}dx = \sqrt{2\pi} \simeq 2.50663,
    \end{equation}
    which is in agreement with what we found.

    \item $f_{III}(x) = (1+x+x^2)e^{-x^2/2}$.\\
    As in the previous example, we approximate the integral of $f_{III}(x)$ in all the domain $x\in[-\infty,\infty]$ for the same one in the $x\in[-10,10]$ domain, as its majority of area is in this range. The numerical value of the integral is
    \begin{equation}
        I_{num,III} = \int_{-10}^{+10}(1+x+x^2)e^{-x^2/2} =5.01325 \pm 0.00001,
    \end{equation}
    with its error. And we know that the exact integral is 
    \begin{equation}
         \int_{-\infty}^{+\infty}(1+x+x^2)e^{-x^2/2}dx = \sqrt{2\pi} + 0 + \sqrt{2\pi} = 2 \sqrt{2\pi} \simeq 5.01326,
    \end{equation}
    which is in the margin of error of our numerical result.
\end{itemize}
The code cells for each example are shown in Figures \ref{fig:A3-num-int-f1}, \ref{fig:A3-num-int-f2} and \ref{fig:A3-num-int-f3}.

\begin{figure}[htbp]
    \centering
    \begin{lstlisting}[style=mystyle, label={lst:code}]
def cube(x):
    return x**3

integ = vegas.Integrator([[-10, 10]])
integral = integ(cube, nitn = 20, neval = 10000)
exact = 0.0

result = integral[0].mean
error = integral[0].sdev
check = result-error <= exact <= result+error

print(f"Vegas result is: {result: .2f} \u00B1 {error: .2f} with Q = {integral.Q: .2f}.")
print(f'The exact result is: {exact: .2f} .')
print('Succesful numerical integration?:',check,'.')
    \end{lstlisting}
    \begin{Verbatim}[frame=single]
Vegas result is:  0.01 ±  0.03 with Q =  0.91.
The exact result is:  0.00 .
Succesful numerical integration?: True .
    \end{Verbatim}
    \caption{Code for the numerical integration of $I_{num,I}(x)$ and its output. A proper value of $Q$ (i.e. the p-value \cite{vegas}) is obtained. The exact result is also shown along with a boolean that indicates if it is inside the errors of the numerical value or not.}
    \label{fig:A3-num-int-f1}
\end{figure}

%\begin{figure}[h!]
%    \centering
%    \includegraphics[width=\textwidth]{1._1d_num_dif_num_int_examples/vegas_cube_int.png}
%    \caption{Code for the numerical integration of $I_{num,I}(x)$ and its output. A proper value of $Q$ (i.e. the p-value \cite{vegas}) is obtained. The exact result is also shown along with a boolean that indicates if it is inside the errors of the numerical value or not.}
%    \label{fig:A3-num-int-f1}
%\end{figure}

\begin{figure}[h!]
    \centering
    \begin{lstlisting}[style=mystyle, label={lst:code}]
def gaussian(x):
    return np.exp(-x**2/2)

integ = vegas.Integrator([[-10, 10]])
integral = integ(gaussian, nitn=20, neval=10000)
exact = np.sqrt(2*np.pi)

result = integral[0].mean
error = integral[0].sdev
check = result-error <= exact <= result+error

print(f"Vegas result is: {result: .5f} \u00B1 {error: .5f} with Q = {integral.Q: .2f}.")
print(f'The exact result is: {exact: .5f} .')
print('Succesful numerical integration?:',check,'.')
    \end{lstlisting}
    \begin{Verbatim}[frame=single]
Vegas result is:  2.50664 ±  0.00002 with Q =  0.79.
The exact result is:  2.50663 .
Succesful numerical integration?: True .
    \end{Verbatim}
    \caption{Code for the numerical integration of $I_{num,II}(x)$ and its output. A proper value of $Q$ (i.e. the p-value \cite{vegas}) is obtained. The exact result is also shown along with a boolean that indicates if it is inside the errors of the numerical value or not.}
    \label{fig:A3-num-int-f2}
\end{figure}

%\begin{figure}[h!]
%    \centering
%    \includegraphics[width=\textwidth]{1._1d_num_dif_num_int_examples/vegas_gaussian_int.png}
%    \caption{Code for the numerical integration of $I_{num,II}(x)$ and its output. A proper value of $Q$ (i.e. the p-value \cite{vegas}) is obtained. The exact result is also shown along with a boolean that indicates if it is inside the errors of the numerical value or not.}
%    \label{fig:A3-num-int-f2}
%\end{figure}

\begin{figure}[h!]
    \centering
    \begin{lstlisting}[style=mystyle, label={lst:code}]
def poly_gaussian(x):
    return (1+x+x**2)*np.exp(-x**2/2)

integ = vegas.Integrator([[-10, 10]])
integral = integ(poly_gaussian, nitn=20, neval=30000)
exact = 2*np.sqrt(2*np.pi)

result = integral[0].mean
error = integral[0].sdev
check = result-error <= exact <= result+error

print(f"Vegas result is: {result: .5f} \u00B1 {error: .5f} with Q = {integral.Q: .2f}.")
print(f'The exact result is: {exact: .5f} .')
print('Succesful numerical integration?:',check,'.')
    \end{lstlisting}
    \begin{Verbatim}[frame=single]
Vegas result is:  5.01326 ±  0.00001 with Q =  0.60.
The exact result is:  5.01326 .
Succesful numerical integration?: True .
    \end{Verbatim}
    \caption{Code for the numerical integration of $I_{num,III}(x)$ and its output. A proper value of $Q$ (i.e. the p-value \cite{vegas}) is obtained. The exact result is also shown along with a boolean that indicates if it is inside the errors of the numerical value or not.}
    \label{fig:A3-num-int-f3}
\end{figure}

%\begin{figure}[h!]
%    \centering
%    \includegraphics[width=\textwidth]{1._1d_num_dif_num_int_examples/vegas_poly_gaussian_int.png}
%    \caption{Code for the numerical integration of $I_{num,III}(x)$ and its output. A proper value of $Q$ (i.e. the p-value \cite{vegas}) is obtained. The exact result is also shown along with a boolean that indicates if it is inside the errors of the numerical value or not.}
%    \label{fig:A3-num-int-f3}
%\end{figure}
%-----------------------------------
\null\newpage
\null\newpage
\null\newpage
\subsection{Polynomial-Gaussian Ansatz}
Recalling the expression of the energy for the proposed ansatz, from Eqs. \eqref{CH1-PA-N} and \eqref{CH1-PA-E}:
\begin{equation}
    \begin{split}
        E(\alpha) &= N^2(\alpha) \left( \frac{\pi_{}}{\alpha_0}\right)^{1/2}\Bigg\{\frac{\alpha_0}{2}-\alpha_2 +\frac{\mu^2+3\alpha_0\alpha_1^2+6\alpha_0\alpha_2-6\alpha_1\alpha_3-\alpha_0^2-2\alpha_2^2}{4\alpha_0} \\
        &+ \frac{3}{8\alpha_0^2}\left[2\lambda_0+\mu^2(2\alpha_2+\alpha_1^2) -\alpha_0^2\alpha_1^2+10\alpha_0\alpha_1\alpha_3-2\alpha_0^2\alpha_2+5\alpha_0\alpha_2^2-6\alpha_3^2\right]\\
        & + \frac{15}{16\alpha_0^3}\left[2\lambda_0(2\alpha_2+\alpha_1^2)+\mu^2(\alpha_2^2+2\alpha_1\alpha_3)- 2\alpha_0^2\alpha_1\alpha_3 -\alpha_0^2\alpha_2^2 +7\alpha_0\alpha_3^2 \right]\\
        &+\frac{105}{32\alpha_0^4}\left[2\lambda_0(\alpha_2^2+2\alpha_1\alpha_3)+\mu^2\alpha_3^2-\alpha_0^2\alpha_3^2 \right]+ \lambda_0\frac{945}{32}\frac{\alpha_3^2}{\alpha_0^5}\Bigg\},\\
        \text{where},\\
         N^2(\alpha) &= \left( \frac{\alpha_0}{\pi_{}}\right)^{1/2} \Bigg\{1+ \frac{1}{2}\frac{\alpha_1^2+2\alpha_2}{\alpha_0}+ \frac{3}{4}\frac{2\alpha_1\alpha_3+\alpha_2^2}{\alpha_0^2}+\frac{15}{8}\frac{\alpha_3^2}{\alpha_0^3} \Bigg\}^{-1}.
    \end{split}
\end{equation}
%--------------
\subsubsection{(i) $\bm{\alpha_0}$ as a variable and the rest $\bm{\alpha_i=0}$.}
\begin{equation}\label{A3-INT-PA-N-E-a0}
    \begin{split}
        N^2(\alpha_0; \alpha_i=0) &=  \left( \frac{\alpha_0}{\pi}\right)^{1/2}\bigg\{ 1+ 0 + 0 + 0\bigg\}^{-1} = \left( \frac{\alpha_0}{\pi}\right)^{1/2},\\
        E(\alpha_0; \alpha_i=0) &= N^2 \left( \frac{\pi_{}}{\alpha_0}\right)^{1/2} \bigg\{ \frac{\alpha_0}{2} - 0 + \frac{1-\alpha_0^2}{4\alpha_0}  + 0 + 0 + 0 +0 \bigg\}\\
            &= \frac{\alpha_0}{2}+\frac{1-\alpha_0^2}{4\alpha_0} = \frac{\alpha_0}{2}-\frac{\alpha_0^2}{4\alpha_0}+\frac{1}{4\alpha_0} = \frac{1}{4}\alpha_0 +\frac{1}{4\alpha_0} =\frac{1}{4}\left(\alpha_0+\frac{1}{\alpha_0}\right).
    \end{split}
\end{equation}
%--------------
\subsubsection{(ii) $\bm{\alpha_0=1}$, $\bm{\alpha_1}$ as a variable and the rest $\bm{\alpha_i=0}$.}
\begin{equation}\label{A3-INT-PA-N-E-a1}
    \begin{split}
        N^2(\alpha_1; \alpha_0 =1, \alpha_i=0) &=  \left( \frac{\alpha_0}{\pi}\right)^{1/2}\bigg\{ 1+ \frac{1}{2}\frac{\alpha_1^2}{\alpha_0} + 0 + 0\bigg\}^{-1} = \left( \frac{1}{\pi}\right)^{1/2}\frac{1}{1+\frac{1}{2}\alpha_1^2},\\
        E(\alpha_1; \alpha_0 =1, \alpha_i=0) &= N^2 \left( \frac{\pi_{}}{1}\right)^{1/2} \bigg\{ \frac{1}{2} - 0 + \frac{3}{4}\alpha_1^2 + \frac{3}{8}(\alpha_1^2-\alpha_1^2) + 0 + 0 +0 \bigg\}\\
        &=\left(\frac{1}{\pi}\right)^{1/2}\frac{1}{1+\frac{1}{2}\alpha_1^2}\pi^{1/2} \bigg\{ \frac{1}{2} + \frac{3}{4}\alpha_1^2\bigg\}=\frac{\frac{1}{2} + \frac{3}{4}\alpha_1^2}{{1+\frac{1}{2}\alpha_1^2}} =\frac{2+3\alpha_1^2}{4+2\alpha_1^2}.
    \end{split}
\end{equation}
%--------------
\subsubsection{(iii) $\bm{\alpha_0=1}$, $\bm{\alpha_2}$ as a variable and the rest $\bm{\alpha_i=0}$.}
\begin{equation}\label{A3-INT-PA-N-E-a2}
    \begin{split}
        N^2(\alpha_2; \alpha_0 =1, \alpha_i=0) &=  \left( \frac{\alpha_0}{\pi}\right)^{1/2}\bigg\{ 1+ \frac{\alpha_2}{\alpha_0} + \frac{3}{4}\frac{\alpha_2^2}{\alpha_0^2} + 0\bigg\}^{-1}
        = \left( \frac{1}{\pi}\right)^{1/2}\frac{1}{1+\alpha_2+\frac{3}{4}\alpha_2^2},\\
        E(\alpha_2; \alpha_0 =1, \alpha_i=0) &= N^2 \left( \frac{\pi_{}}{1}\right)^{1/2} \bigg\{ \frac{1}{2} - \alpha_2 + \frac{6\alpha_2-2\alpha_2^2}{4} +\frac{3}{8}(2\alpha_2-2\alpha_2+5\alpha_2^2)+ \frac{15}{16}(\alpha_2^2-\alpha_2^2)\\
        & + 0 +0 \bigg\}=\left(\frac{1}{\pi}\right)^{1/2}\frac{1}{1+\alpha_2+\frac{3}{4}\alpha_3^2}\pi^{1/2} \bigg\{ \frac{1}{2} + \frac{1}{2}\alpha_2 +\frac{11}{8}\alpha_2^2\bigg\} =\frac{\frac{1}{2} + \frac{1}{2}\alpha_2 +\frac{11}{8}\alpha_2^2}{1+\alpha_2+\frac{3}{4}\alpha_3^2}\\
        &=\frac{4+4\alpha_2+11\alpha_2^2}{8+8\alpha_2+6\alpha_2^2}.
    \end{split}
\end{equation}
%--------------
\subsubsection{(iv) $\bm{\alpha_0=1}$, $\bm{\alpha_3}$ as a variable and the rest $\bm{\alpha_i=0}$.}
\begin{equation}\label{A3-INT-PA-N-E-a3}
    \begin{split}
        N^2(\alpha_3; \alpha_0 =1, \alpha_i=0) &=  \left( \frac{\alpha_0}{\pi}\right)^{1/2}\bigg\{ 1+ 0 + 0 + \frac{15}{8}\frac{\alpha_3^2}{\alpha_0^3}\bigg\}^{-1}= \left( \frac{1}{\pi}\right)^{1/2}\frac{1}{1+\frac{15}{8}\alpha_3^2},\\
        E(\alpha_3; \alpha_0 =1, \alpha_i=0) &= N^2 \left( \frac{\pi_{}}{1}\right)^{1/2} \bigg\{ \frac{1}{2} - 0 + 0 + \frac{3}{8}(-6\alpha_3^2) + \frac{15}{16}(7\alpha_3^2)+ \frac{105}{32}(\alpha_3^2-\alpha_3^2) +0 \bigg\} \\
        & =\left(\frac{1}{\pi}\right)^{1/2}\frac{1}{1+\frac{15}{8}\alpha_3^2}\pi^{1/2} \bigg\{ \frac{1}{2} + \frac{69}{16}\alpha_3^2\bigg\}=\frac{\frac{1}{2} + \frac{69}{16}\alpha_3^2}{1+\frac{15}{8}\alpha_3^2}=\frac{8+69\alpha_3^2}{16+30\alpha_3^2}.
    \end{split}
\end{equation}
%--------------------------------------------------------------------------
\chapter{Neural Networks and Variational Monte Carlo}
\section{One-dimensional Systems}
\subsection{Variational Monte Carlo Plots}
%-----------------------------------
\subsubsection{Energy Gradients}
\begin{equation}\label{B-1D-VMC-GD-smart}
    \begin{split}
         \frac{\partial\braket{\Psi_\alpha|\hat{H}|\Psi_\alpha}}{\partial\alpha} &= \braket{\frac{\partial\Psi_\alpha}{\partial\alpha}|\hat{H}|\Psi_\alpha} + \braket{\Psi_\alpha|\hat{H}|\frac{\partial\Psi_\alpha}{\partial\alpha}}\\
        &=\int dx \Bigg(\left(\frac{\partial\Psi_\alpha(x)}{\partial\alpha}\right)^*H\Psi_\alpha(x)+ \Psi^*_\alpha(x)H\frac{\partial\Psi_\alpha(x)}{\partial\alpha} \Bigg) \\
        &=2 \int dx \text{ Re} \left\{\frac{\partial\Psi^*_\alpha(x)}{\partial\alpha} H\Psi_\alpha(x)\right\}\\
        &=2 \int dx \text{ Re} \left\{\frac{\partial\Psi^*_\alpha(x)}{\partial\alpha}\frac{\Psi^*_\alpha(x)}{\Psi^*_\alpha(x)} H\Psi_\alpha(x)\right\} \\
        &=2 \int dx \text{ Re} \left\{\frac{\partial\log\Psi^*_\alpha(x)}{\partial\alpha}\Psi^*_\alpha(x) H\Psi_\alpha(x)\right\}\\
        &=2 \int dx \text{ Re} \left\{\frac{\Psi_\alpha(x)\Psi^*_\alpha(x)}{\Psi_\alpha(x)\Psi^*_\alpha(x)}\frac{\partial\log\Psi^*_\alpha(x)}{\partial\alpha}\Psi^*_\alpha(x) H\Psi_\alpha(x)\right\}\\
        &=2 \int dx\text{ Re} \left\{|\Psi_\alpha(x)|^2\frac{\partial\log\Psi^*_\alpha(x)}{\partial\alpha} \frac{H\Psi_\alpha(x)}{\Psi_\alpha(x)}\right\},
    \end{split}
\end{equation}
%-----------------------------------
\subsubsection{Metropolis-Hastings Example}
\begin{figure}
    \centering
    % First row
    \begin{subfigure}[c]{0.4\textwidth}
        \centering
        \includegraphics[width=\linewidth]{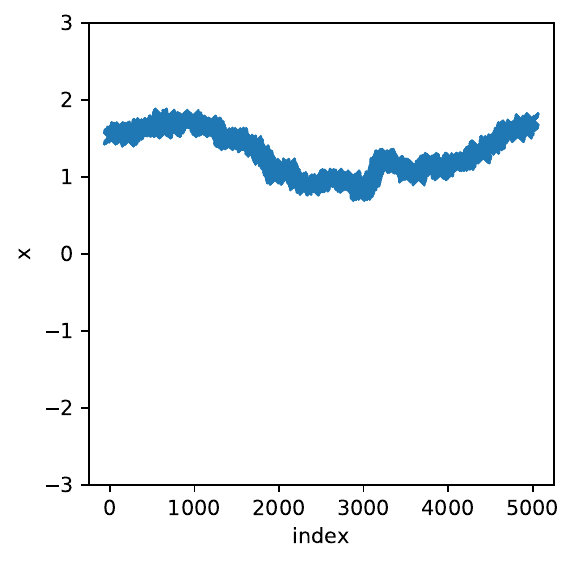} % Specify the correct file name and page number
        \caption{$\sigma = 0.01$}
    \end{subfigure}
    \hfill
    \begin{subfigure}[c]{0.4\textwidth}
        \centering
        \includegraphics[width=\linewidth]{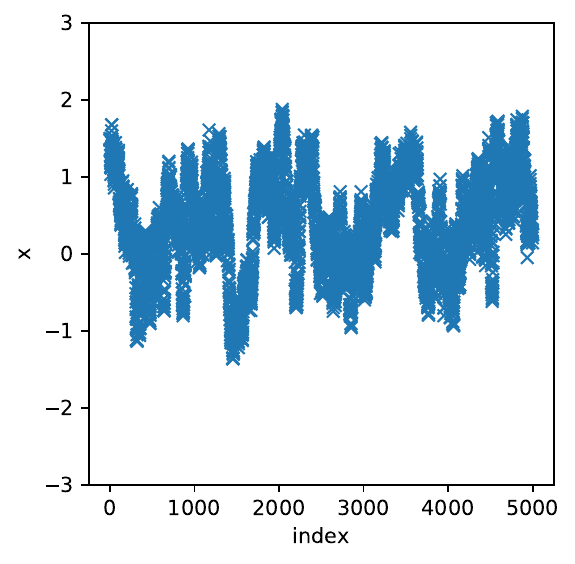} % Specify the correct file name and page number
        \caption{$\sigma = 0.1$}
    \end{subfigure}
    
    % Second row
    \vspace{0.5cm} % Add vertical space between rows
    \begin{subfigure}[c]{0.4\textwidth}
        \centering
        \includegraphics[width=\linewidth]{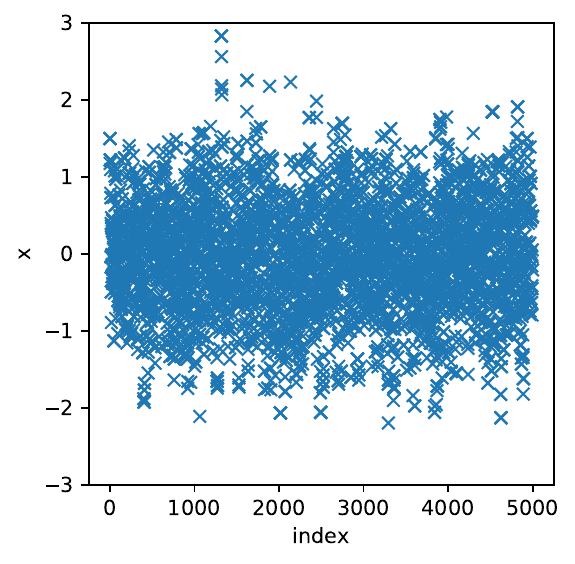} % Specify the correct file name and page number
        \caption{$\sigma = 1$}
    \end{subfigure}
    \hfill
    \begin{subfigure}[c]{0.4\textwidth}
        \centering
        \includegraphics[width=\linewidth]{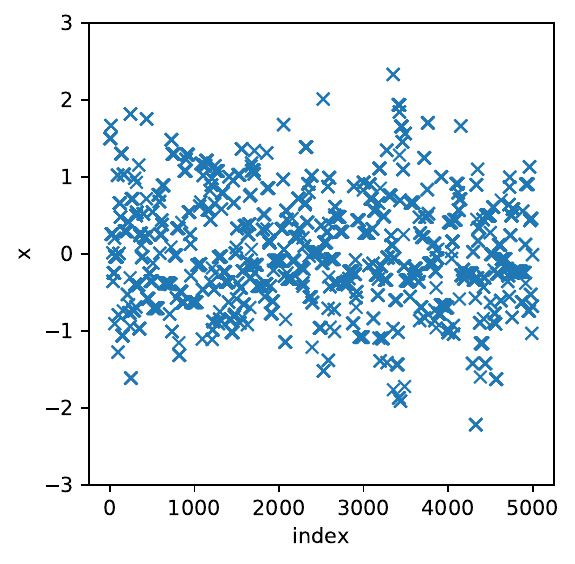} % Specify the correct file name and page number
        \caption{$\sigma = 10$}
    \end{subfigure}
    
    % Third row
    \vspace{0.5cm} % Add vertical space between rows
    \begin{subfigure}[c]{0.4\textwidth}
        \centering
        \includegraphics[width=\linewidth]{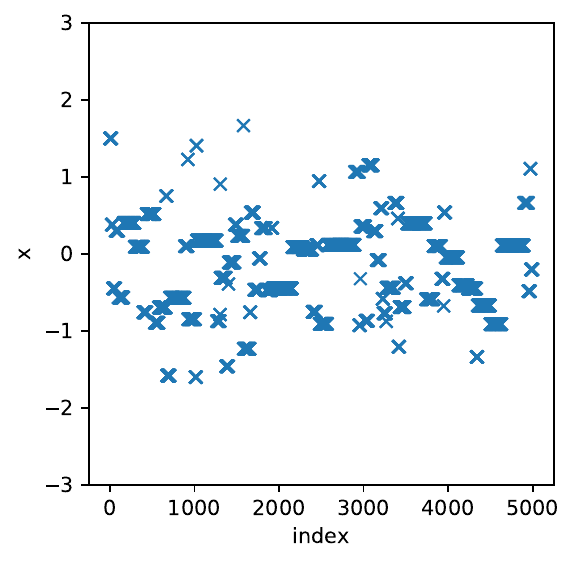} % Specify the correct file name and page number
        \caption{$\sigma = 50$}
    \end{subfigure}
    \hfill
    \begin{subfigure}[c]{0.4\textwidth}
        \centering
        \includegraphics[width=\linewidth]{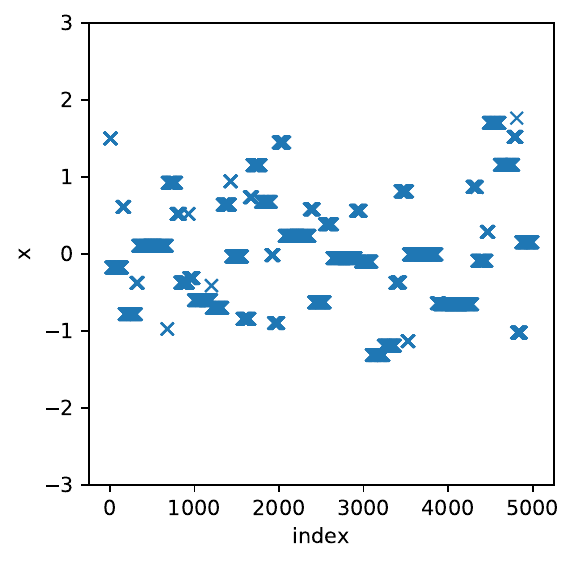} % Specify the correct file name and page number
        \caption{$\sigma = 100$}
    \end{subfigure}
    \caption{Values of $x$ visited by the Metropolis-Hastings algorithm at each iteration for different standard deviations and for $\text{N}_{\text{cf}}=10^4$.}
    \label{fig:B1-VMC-MH-EX-x}
\end{figure}

\begin{figure}
    \centering
    % First row
    \begin{subfigure}[c]{0.475\textwidth}
        \centering
        \includegraphics[width=\linewidth]{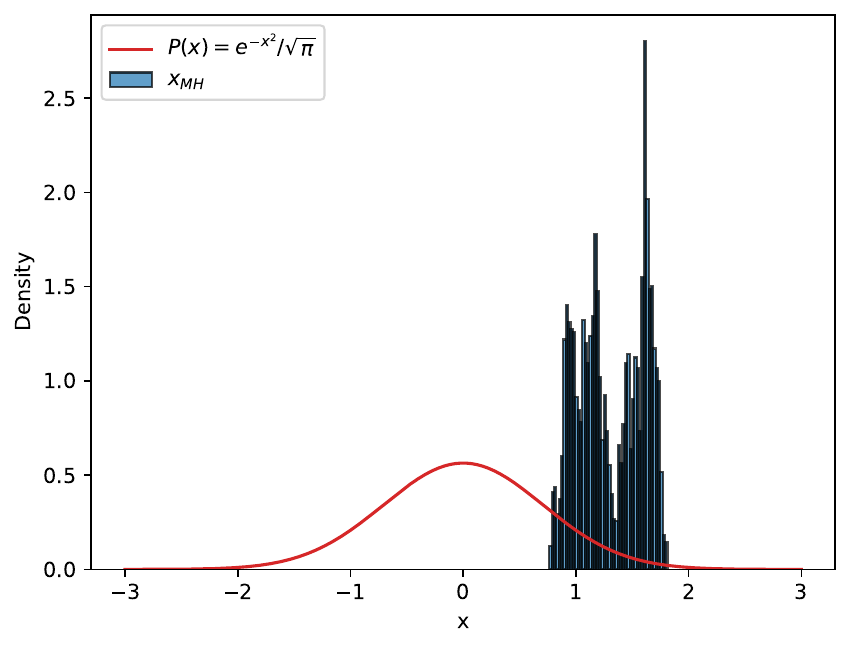} % Specify the correct file name and page number
        \caption{$\sigma = 0.01$}
    \end{subfigure}
    \hfill
    \begin{subfigure}[c]{0.475\textwidth}
        \centering
        \includegraphics[width=\linewidth]{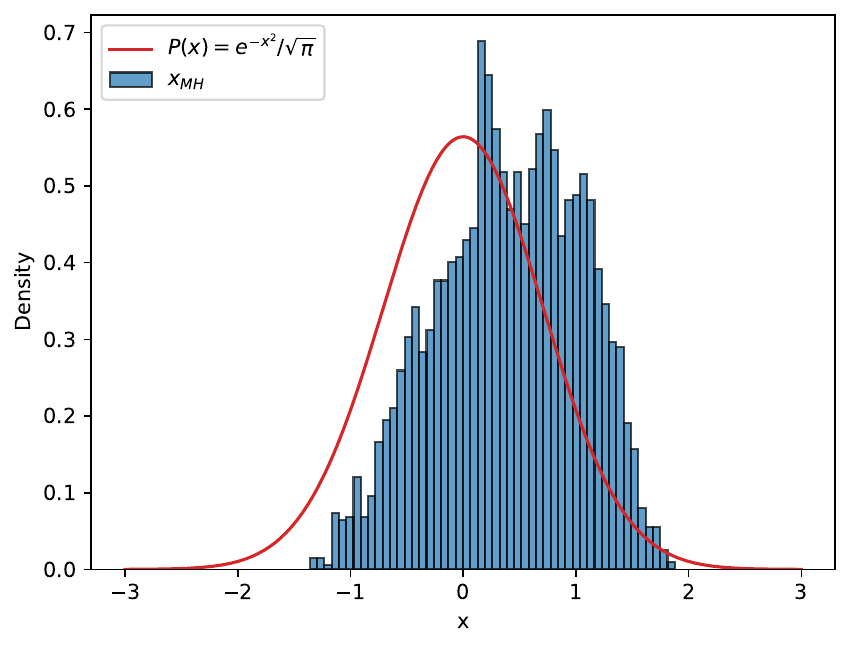} % Specify the correct file name and page number
        \caption{$\sigma = 0.1$}
    \end{subfigure}
    
    % Second row
    \vspace{0.5cm} % Add vertical space between rows
    \begin{subfigure}[c]{0.475\textwidth}
        \centering
        \includegraphics[width=\linewidth]{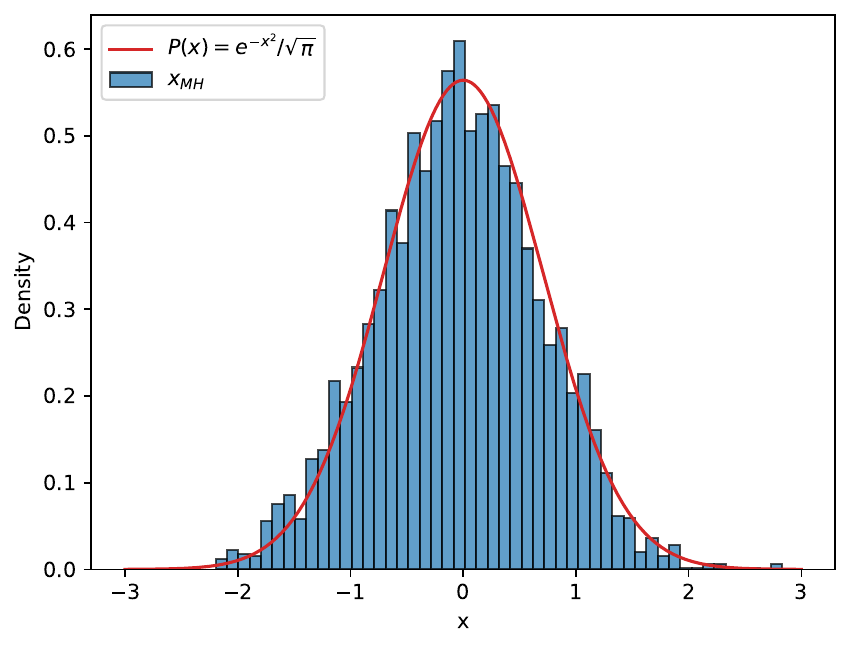} % Specify the correct file name and page number
        \caption{$\sigma = 1$}
    \end{subfigure}
    \hfill
    \begin{subfigure}[c]{0.475\textwidth}
        \centering
        \includegraphics[width=\linewidth]{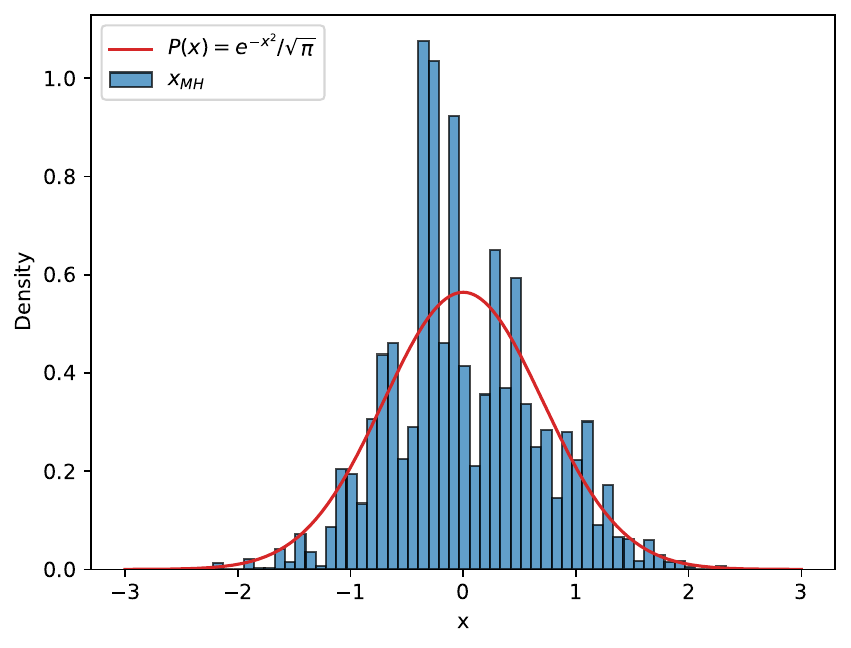} % Specify the correct file name and page number
        \caption{$\sigma = 10$}
    \end{subfigure}
    
    % Third row
    \vspace{0.5cm} % Add vertical space between rows
    \begin{subfigure}[c]{0.475\textwidth}
        \centering
        \includegraphics[width=\linewidth]{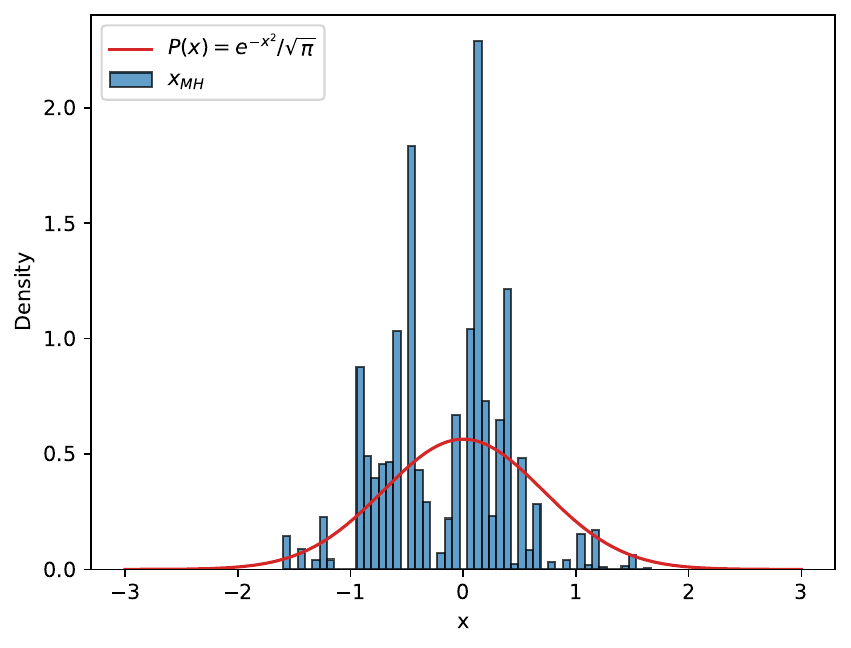}% Specify the correct file name and page number
        \caption{$\sigma = 50$}
    \end{subfigure}
    \hfill
    \begin{subfigure}[c]{0.475\textwidth}
        \centering
        \includegraphics[width=\linewidth]{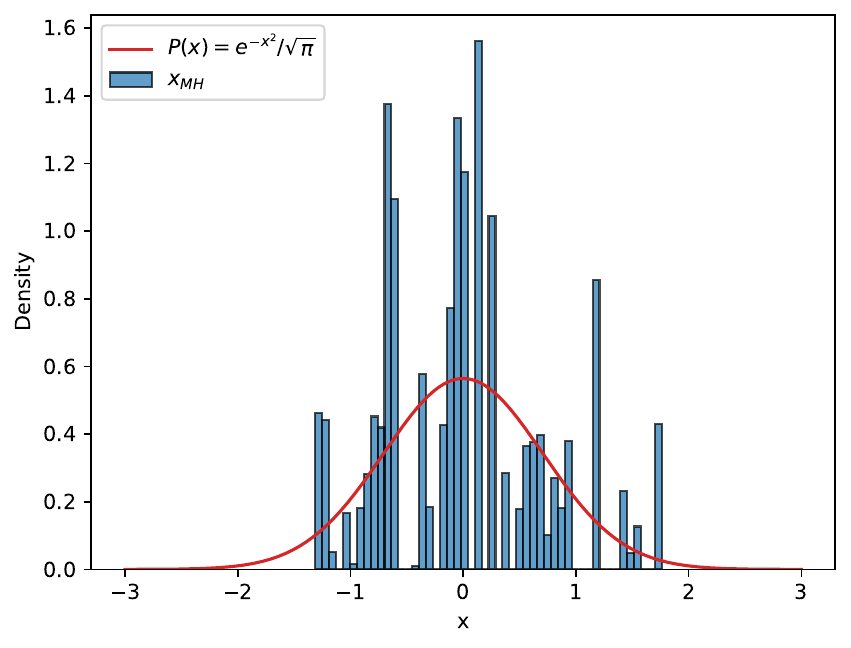} % Specify the correct file name and page number
        \caption{$\sigma = 100$}
    \end{subfigure}
    \caption{Histogram of values of $x$ visited by the Metropolis-Hasting algorithm for different standard deviations and for $\text{N}_{\text{cf}}=10^4$. The exact distribution $P(x)$ is also represented.}
    \label{fig:B1-VMC-MH-EX-x-hist}
\end{figure}
%-----------------------------------
\newpage
\subsubsection{Autocorrelation Figures}
\begin{figure}[h!]
    \centering
    \begin{subfigure}[b]{0.45\textwidth}
        \centering
        \includegraphics[width=\textwidth]{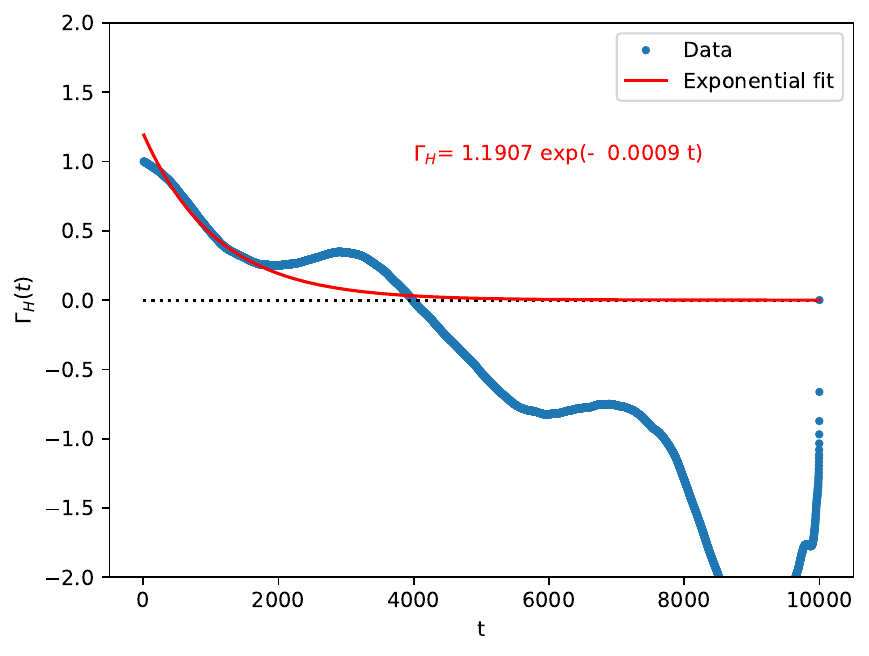}
        \caption{$\sigma = 0.01$}
        \label{fig:B1-AUTOCORRELATION-sigma_001}
    \end{subfigure}
    \hfill
    \begin{subfigure}[b]{0.45\textwidth}
        \centering
        \includegraphics[width=\textwidth]{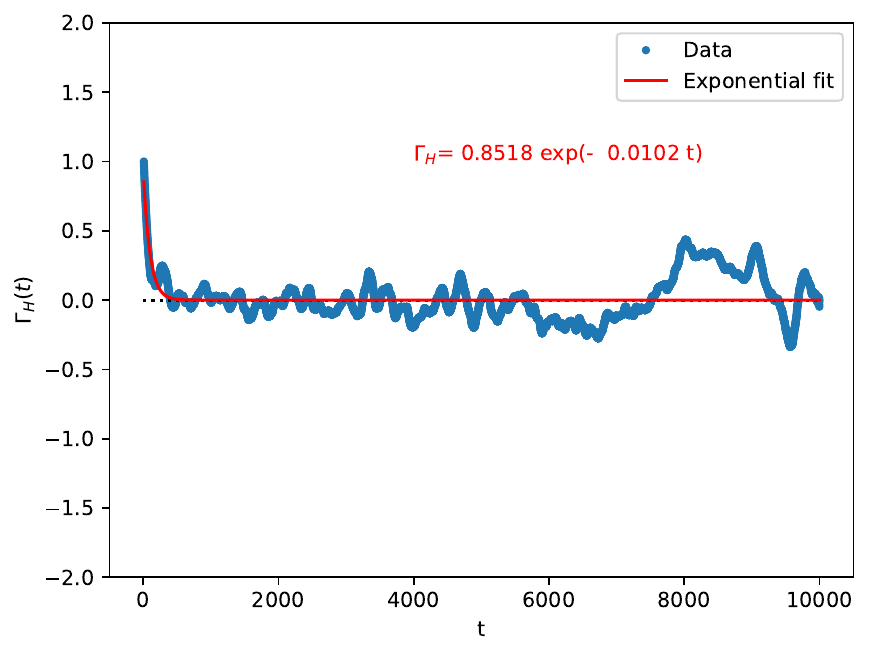}
        \caption{$\sigma = 0.1$}
        \label{fig:B1-AUTOCORRELATION-sigma_01}
    \end{subfigure}
    \\
    \begin{subfigure}[b]{0.45\textwidth}
        \centering
        \includegraphics[width=\textwidth]{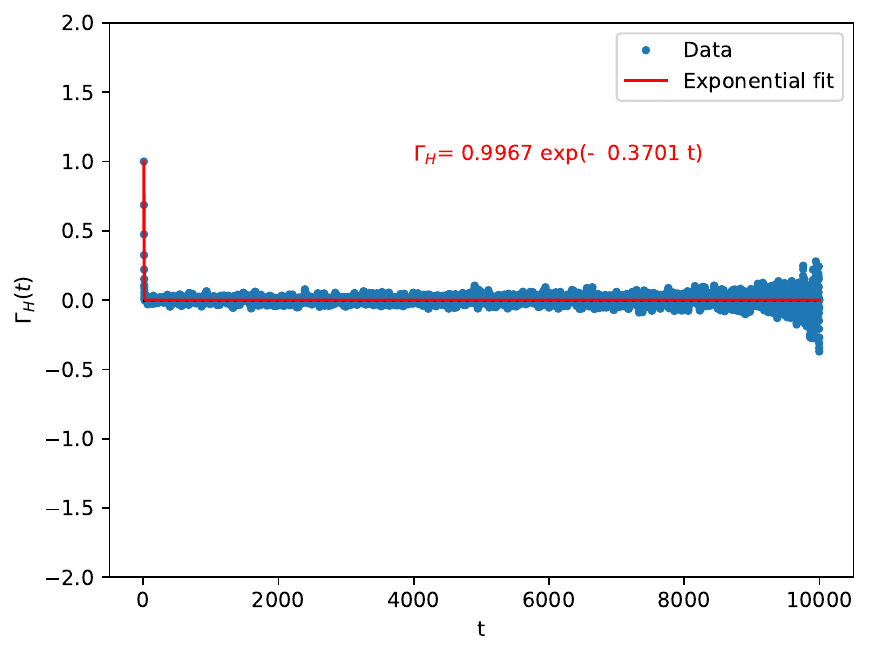}
        \caption{$\sigma = 1$}       \label{fig:B1-AUTOCORRELATION-sigma_1}
    \end{subfigure}
    \hfill
    \begin{subfigure}[b]{0.45\textwidth}
        \centering
        \includegraphics[width=\textwidth]{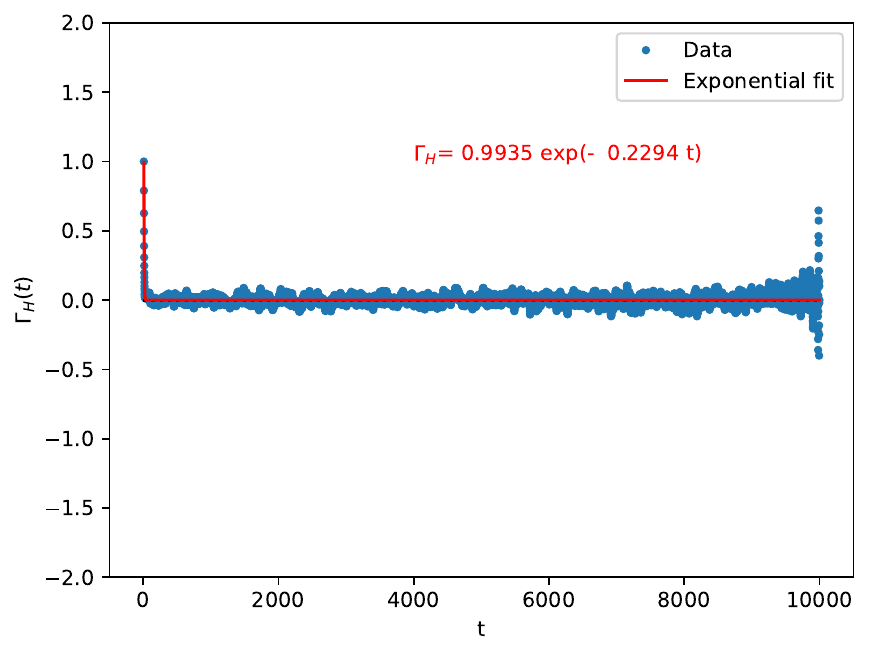}
        \caption{$\sigma = 5$}       \label{fig:B1-AUTOCORRELATION-sigma_5}
    \end{subfigure}
    \\
    \begin{subfigure}[b]{0.45\textwidth}
        \centering
        \includegraphics[width=\textwidth]{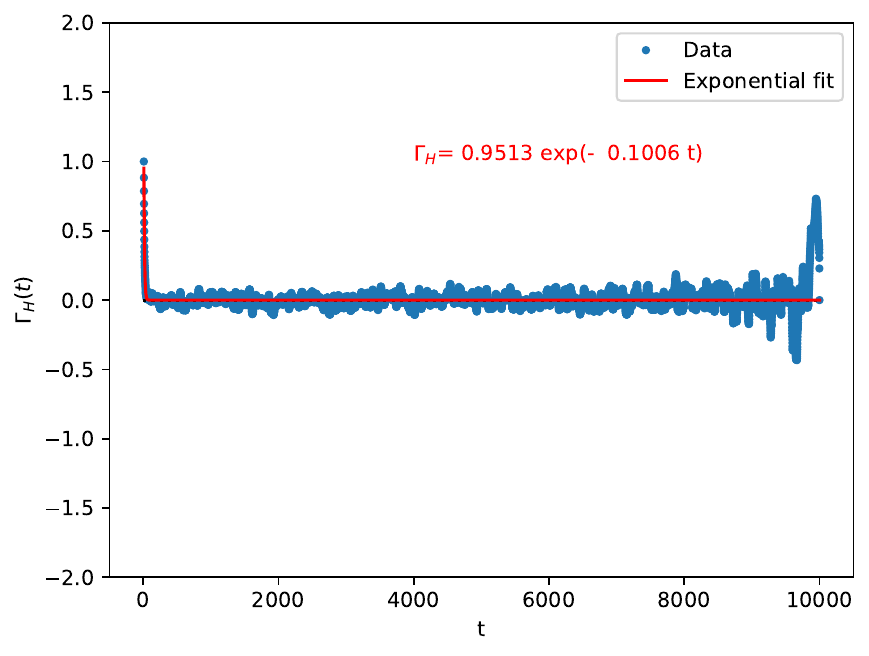}
        \caption{$\sigma = 10$}
        \label{fig:B1-AUTOCORRELATION-sigma_10}
    \end{subfigure}
    \hfill
    \begin{subfigure}[b]{0.45\textwidth}
        \centering
        \includegraphics[width=\textwidth]{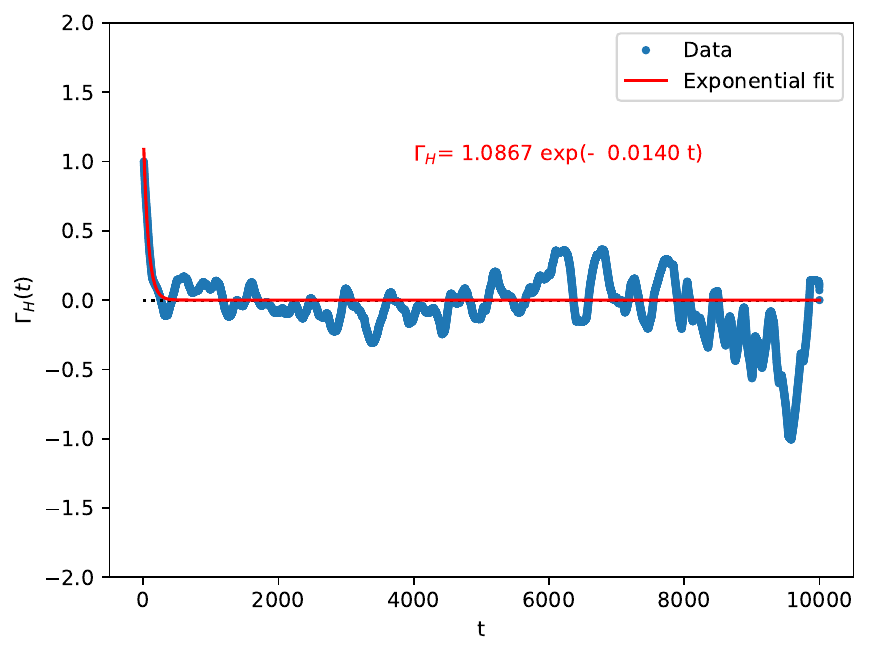}
        \caption{$\sigma = 100$}
        \label{fig:B1-AUTOCORRELATION-sigma_100}
    \end{subfigure}
    \caption{Normalized autocorrelation function as a function of Monte Carlo time for different values of the standard deviation $\sigma$ of the proposal distribution.}
    \label{fig:B1-AUTOCORRELATION}
\end{figure}

\begin{figure}[h!]
    \centering
    \begin{subfigure}[b]{0.45\textwidth}
        \centering
        \includegraphics[width=\textwidth]{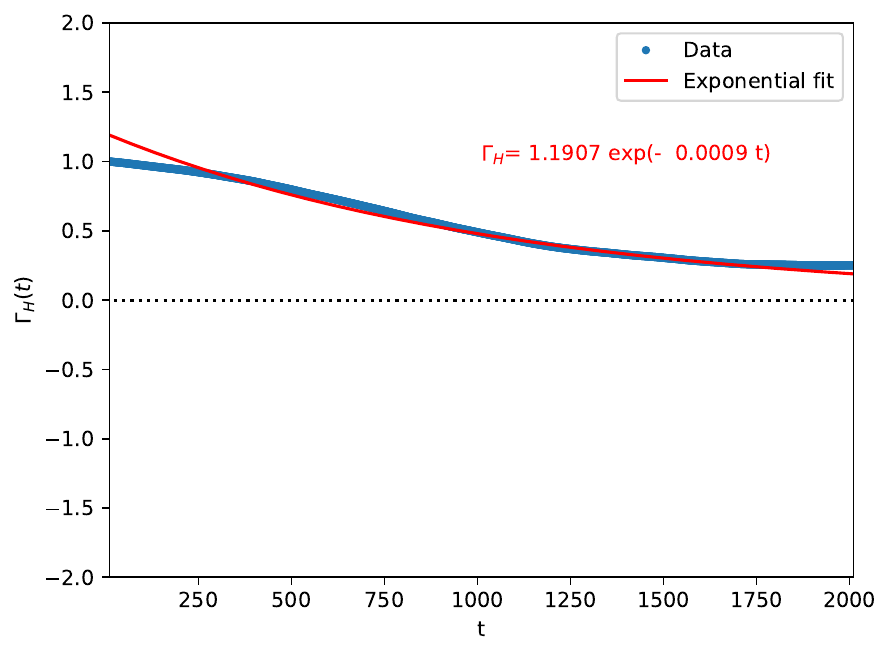}
        \caption{$\sigma = 0.01$}
        \label{fig:B1-AUTOCORRELATION-sigma_001-zoom}
    \end{subfigure}
    \hfill
    \begin{subfigure}[b]{0.45\textwidth}
        \centering
        \includegraphics[width=\textwidth]{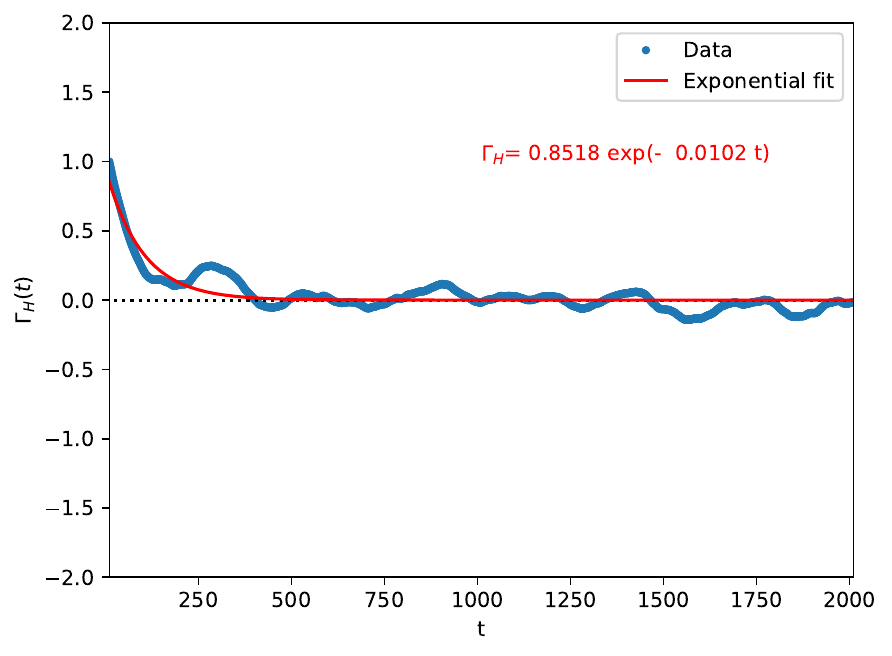}
        \caption{$\sigma = 0.1$}
        \label{fig:B1-AUTOCORRELATION-sigma_01-zoom}
    \end{subfigure}
    \\
    \begin{subfigure}[b]{0.45\textwidth}
        \centering
        \includegraphics[width=\textwidth]{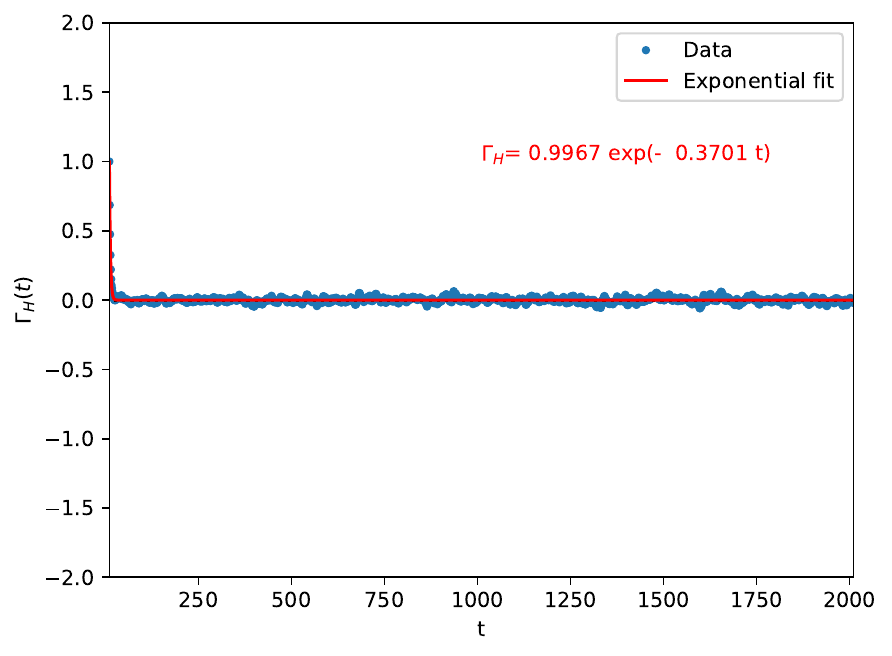}
        \caption{$\sigma = 1$}       
        \label{fig:B1-AUTOCORRELATION-sigma_1-zoom}
    \end{subfigure}
    \hfill
    \begin{subfigure}[b]{0.45\textwidth}
        \centering
        \includegraphics[width=\textwidth]{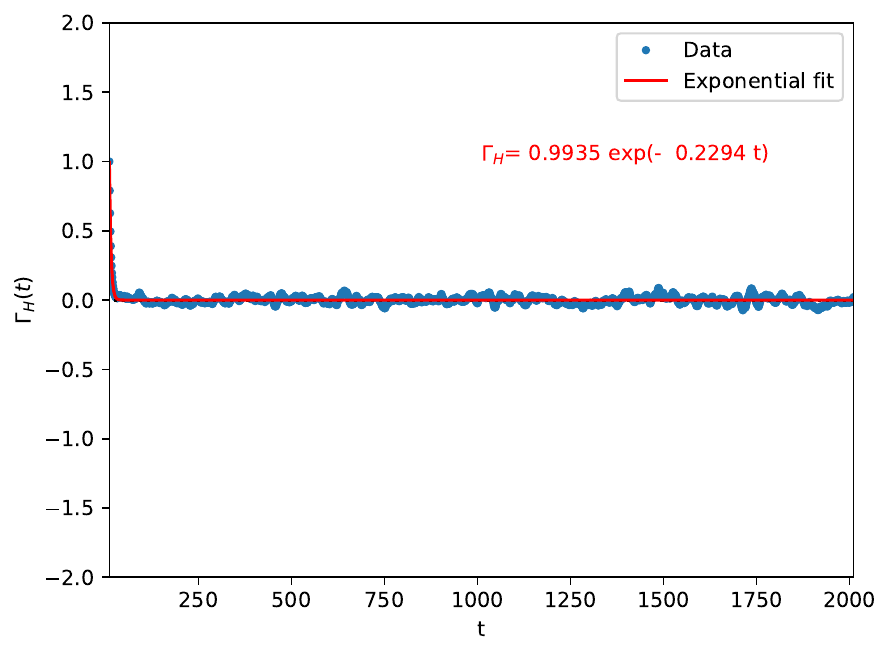}
        \caption{$\sigma = 5$}       
        \label{fig:B1-AUTOCORRELATION-sigma_5-zoom}
    \end{subfigure}
    \\
    \begin{subfigure}[b]{0.45\textwidth}
        \centering
        \includegraphics[width=\textwidth]{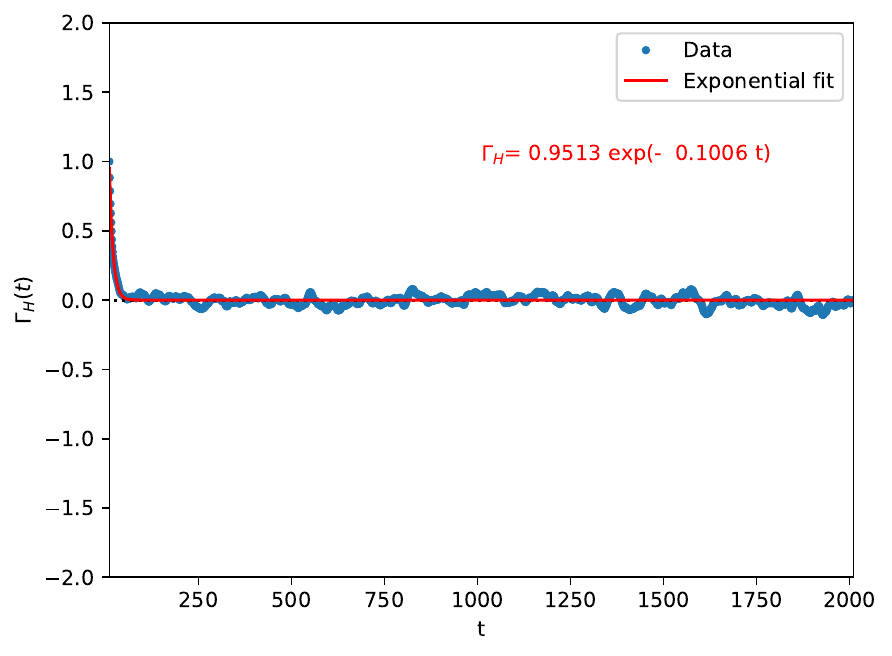}
        \caption{$\sigma = 10$}
        \label{fig:B1-AUTOCORRELATION-sigma_10-zoom}
    \end{subfigure}
    \hfill
    \begin{subfigure}[b]{0.45\textwidth}
        \centering
        \includegraphics[width=\textwidth]{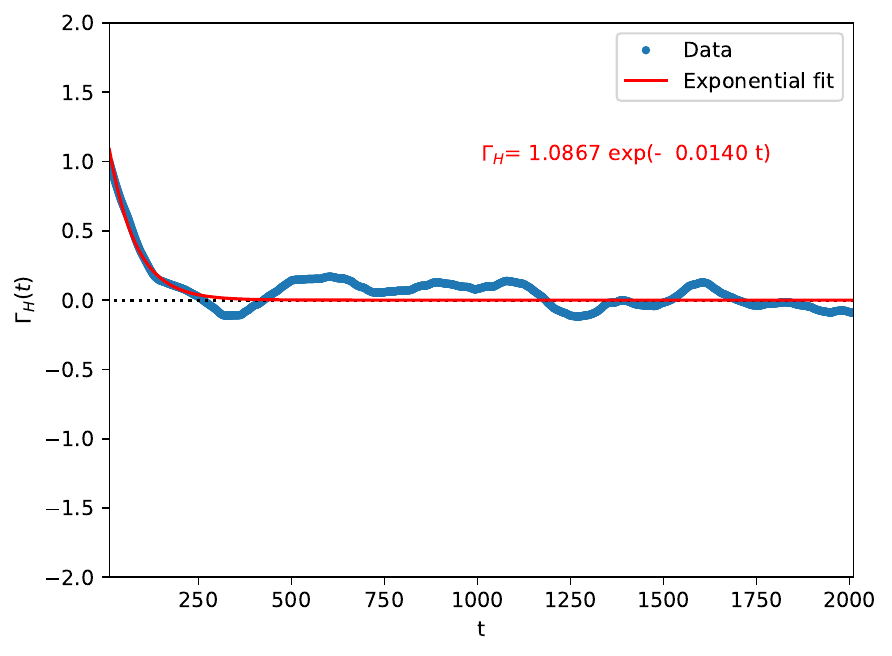}
        \caption{$\sigma = 100$}
        \label{fig:B1-AUTOCORRELATION-sigma_100-zoom}
    \end{subfigure}
    \caption{Zoomed-in view of the normalized autocorrelation function as a function of Monte Carlo time for different values of the standard deviation $\sigma$ of the proposal distribution.}
    \label{fig:B1-AUTOCORRELATION-ZOOM}
\end{figure}

%-----------------------------------
\null
\newpage
\null
\newpage
\subsubsection{Relative Error Table}
\begin{table}[H]
    \centering
    \begin{tabular}{|c|c|c|c|c|c|}\hline
         N$_{\text{save}}$ & E ($\hbar \omega$) & $\sigma_E $($\hbar \omega$) & $\sigma_{\sigma_E} $($\hbar \omega$) & relative error (\%) & error of relative error (\%) \\\hline \hline
         1 & 0.53439 & 0.00732 & 0.00007 & 1.37067 &0.01330\\\hline 
         2 & 0.53826 & 0.00692 &0.00005 &1.28574 &0.00858\\\hline 
         5 & 0.54207 & 0.00659 &0.00003 &1.21689 &0.00529\\\hline 
         10 & 0.54373 & 0.00651 &0.00002 &1.19779 &0.00445\\\hline 
         25 & 0.54472 & 0.00651 &0.00002 &1.19501 &0.00399\\\hline 
         50 & 0.54357 & 0.00652 &0.00002 &1.19894 &0.00414\\\hline 
         75 & 0.54426 & 0.00650 &0.00002 &1.19443 &0.00358\\\hline 
         100 &0.54347& 0.00650 &0.00002 &1.19653 &0.00412\\\hline 
         250 & 0.54434 & 0.00651 &0.00002 &1.19542 &0.00389\\\hline 
         300 & 0.54402 & 0.00650 &0.00002 &1.19506 &0.00434\\\hline 
         350 & 0.54305 & 0.00648 &0.00002 &1.19301 &0.00433\\\hline 
         375 & 0.54380 & 0.00652 &0.00002 &1.19913 &0.00443\\\hline 
         400 & 0.54347 & 0.00652 &0.00002 &1.20043 &0.00423\\\hline 
         500 & 0.54396 & 0.00650 &0.00002 &1.19539 &0.00443\\\hline 
         1000 & 0.54484 & 0.00648 &0.00002 &1.18869 &0.00403\\\hline 
    \end{tabular}
    \caption{Values of the energies, errors, errors of the errors, relative errors and their errors for different values of N$_{\text{save}}$.}
    \label{tab:B1-SATURATION}
\end{table}
%--------------------------------------------------------------------------
\null
\newpage
\subsection{Gradient Descent Plots for the Harmonic Oscillator}
%-----------------------------------
\subsubsection{Energy Evolution for Both Ansatzes}
\begin{figure}[htbp]
    \centering
    \begin{minipage}[b]{0.45\textwidth}
        \centering
        \includegraphics[width=\textwidth]{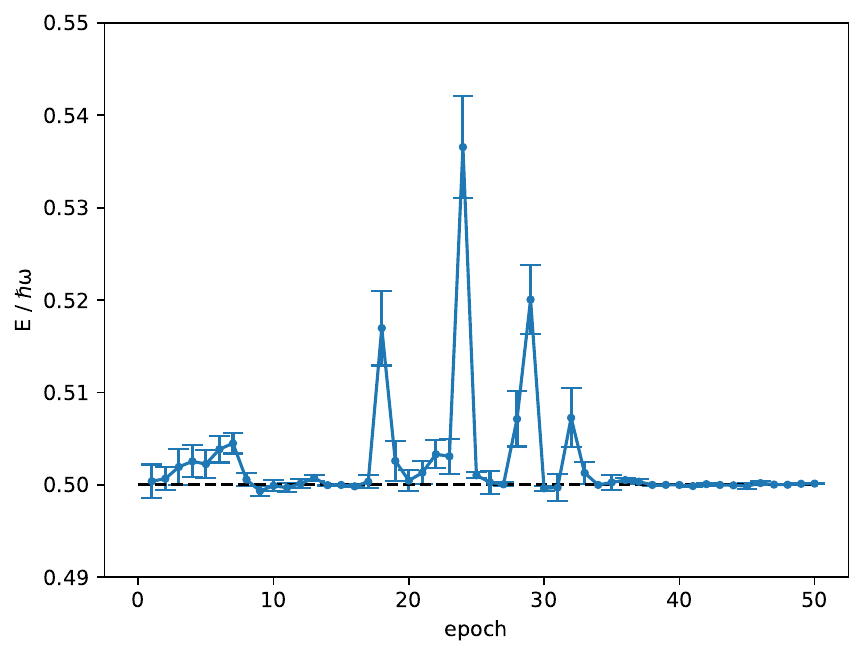}
        \subcaption{$\text{N}_{\text{cf}}=10^3$, epochs = 50}
        \label{fig:B1-GD-R-hot-10-3-50}
    \end{minipage}
    \hfill
    \begin{minipage}[b]{0.45\textwidth}
        \centering
        \includegraphics[width=\textwidth]{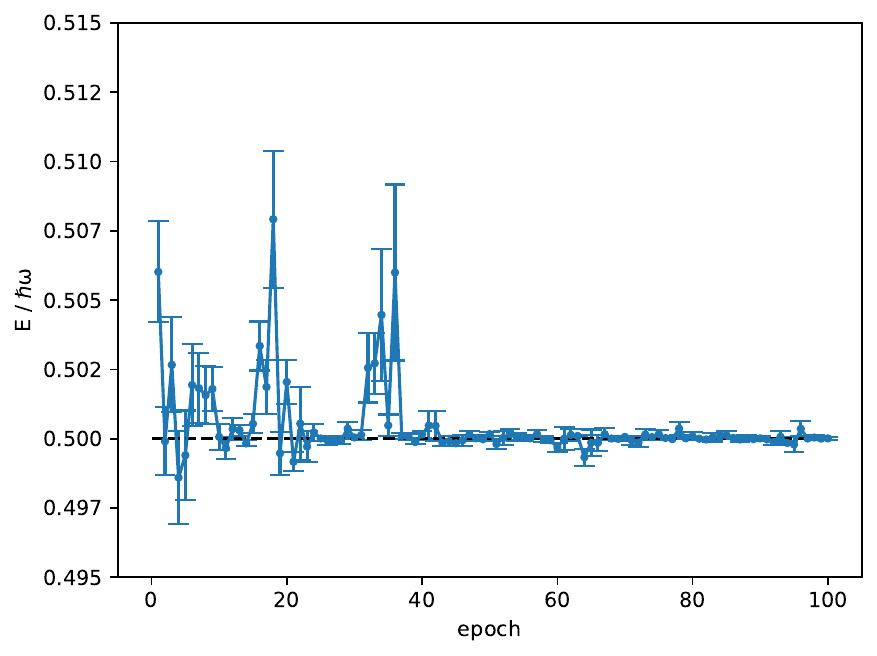}
        \subcaption{$\text{N}_{\text{cf}}=10^3$, epochs = 100}
        \label{fig:B1-GD-R-hot-10-3-100}
    \end{minipage}
    \vfill
    \begin{minipage}[b]{0.45\textwidth}
        \centering
        \includegraphics[width=\textwidth]{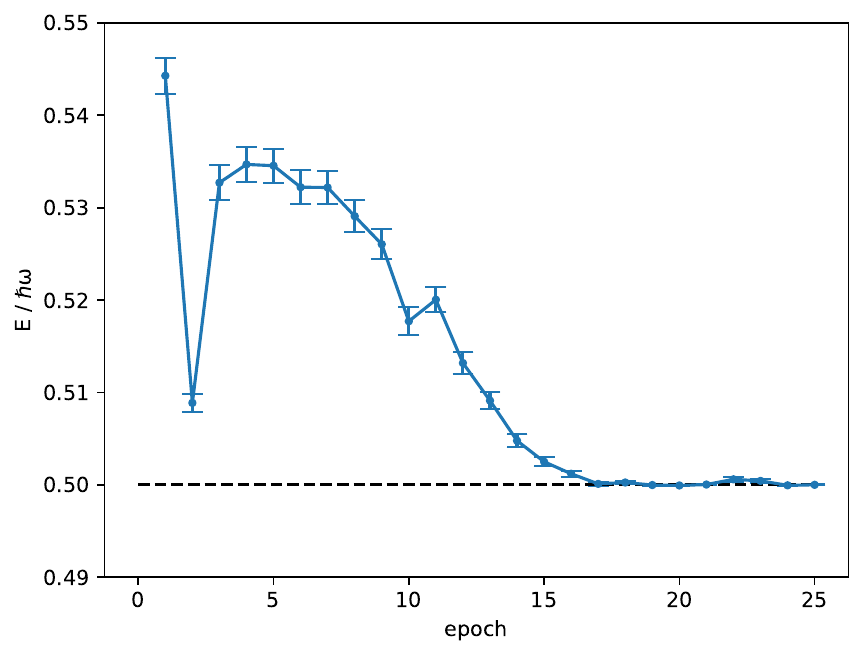}
        \subcaption{$\text{N}_{\text{cf}}=10^4$, epochs = 25}
        \label{fig:B1-GD-R-hot-10-4-25}
    \end{minipage}
    \hfill
    \begin{minipage}[b]{0.45\textwidth}
        \centering
        \includegraphics[width=\textwidth]{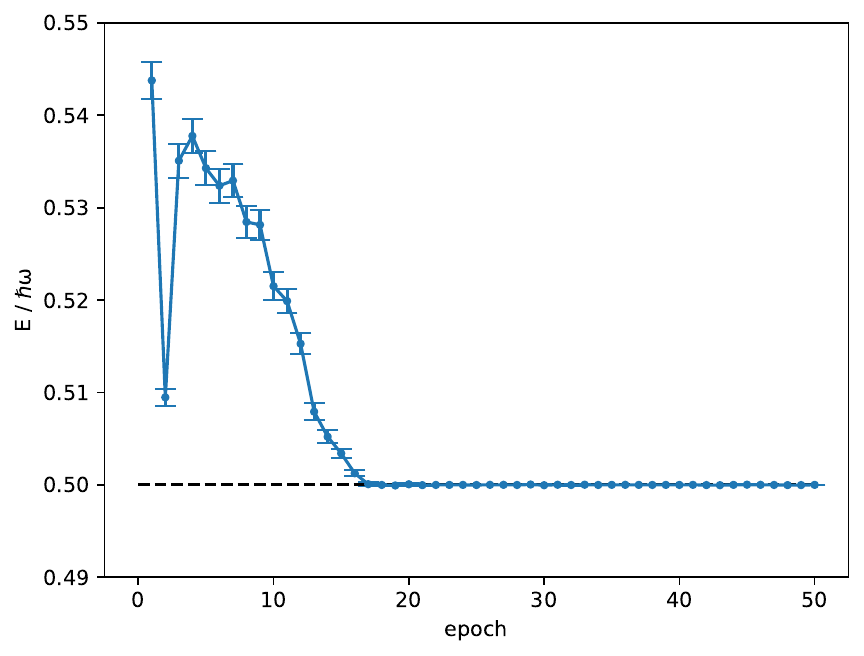}
        \subcaption{$\text{N}_{\text{cf}}=10^4$, epochs = 50}
        \label{fig:B1-GD-R-hot-10-4-50}
    \end{minipage}
    \caption{Evolution of the energy for the gradient descent algorithm as a function of the epoch for the real ansatz (see Figure \ref{fig:CH2-NN-1-output}) with the initialization condition $x^{(0)}=0$. The exact ground state energy $E=\frac{1}{2}\hbar\omega$ is also plotted.}
    \label{fig:B1-GD-R-hot}
\end{figure}
%---
\begin{figure}[htbp]
    \centering
    \begin{minipage}[b]{0.45\textwidth}
        \centering
        \includegraphics[width=\textwidth]{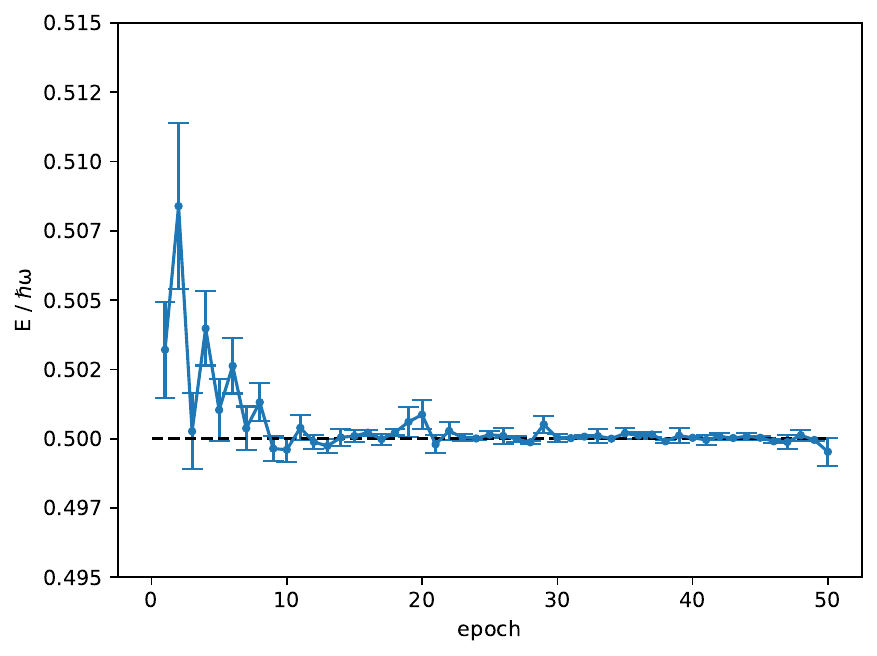}
        \subcaption{$\text{N}_{\text{cf}}=10^3$, epochs = 50}
        \label{fig:B1-GD-R-hot-10-3-50}
    \end{minipage}
    \hfill
    \begin{minipage}[b]{0.45\textwidth}
        \centering
        \includegraphics[width=\textwidth]{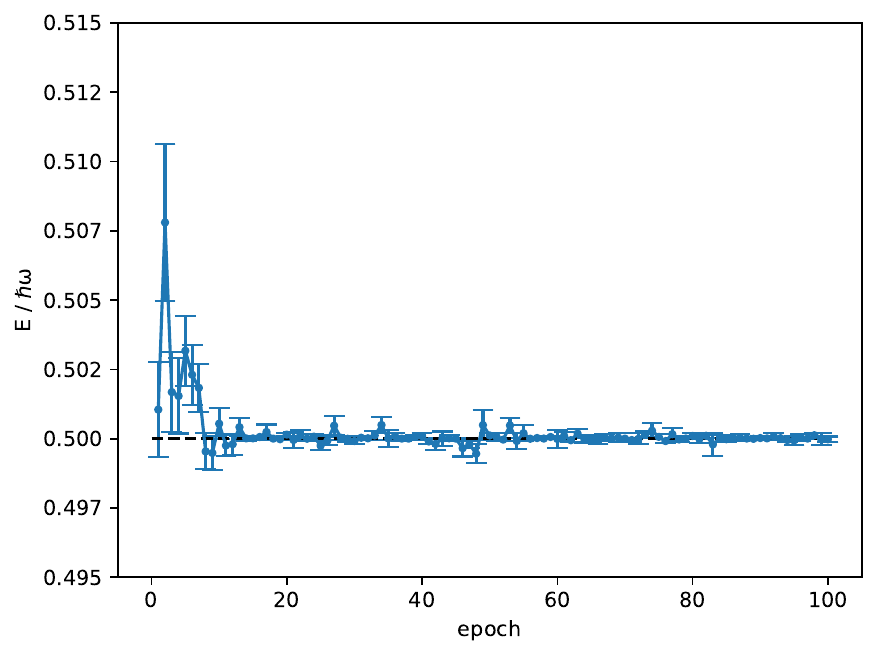}
        \subcaption{$\text{N}_{\text{cf}}=10^3$, epochs = 100}
        \label{fig:B1-GD-R-hot-10-3-100}
    \end{minipage}
    \vfill
    \begin{minipage}[b]{0.45\textwidth}
        \centering
        \includegraphics[width=\textwidth]{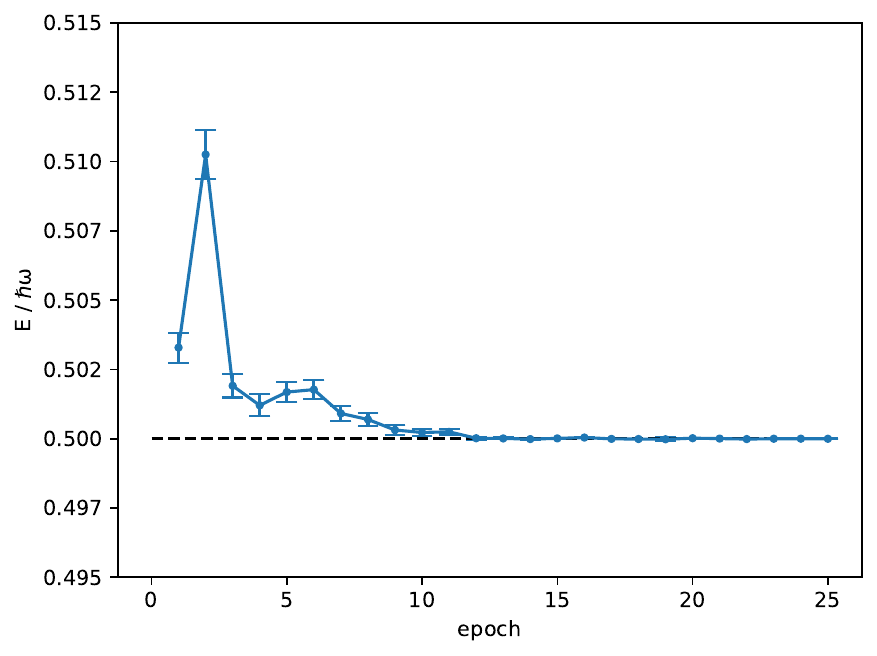}
        \subcaption{$\text{N}_{\text{cf}}=10^4$, epochs = 25}
        \label{fig:B1-GD-R-hot-10-4-25}
    \end{minipage}
    \hfill
    \begin{minipage}[b]{0.45\textwidth}
        \centering
        \includegraphics[width=\textwidth]{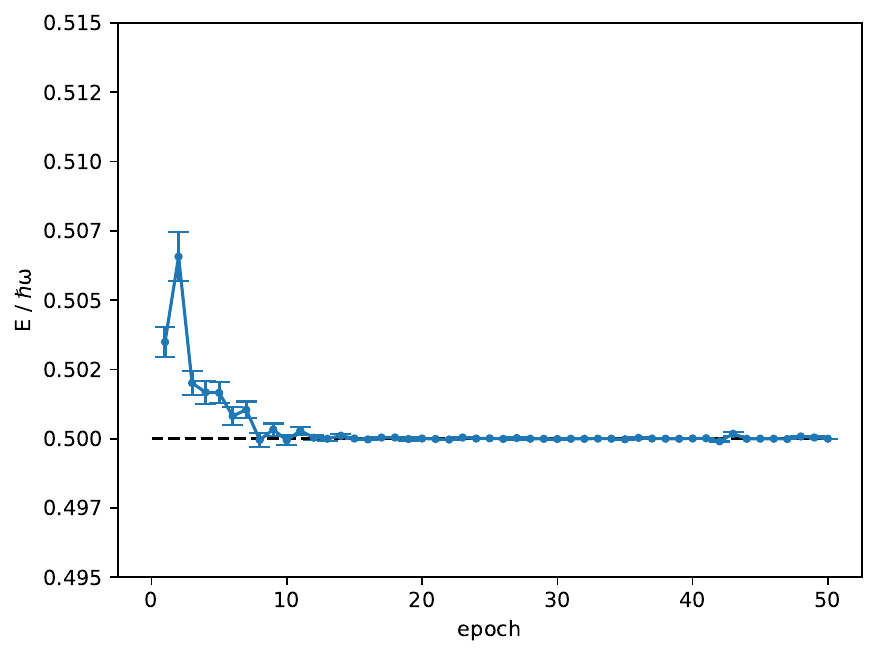}
        \subcaption{$\text{N}_{\text{cf}}=10^4$, epochs = 50}
        \label{fig:B1-GD-R-hot-10-4-50}
    \end{minipage}
    \caption{Evolution of the energy for the gradient descent algorithm as a function of the epoch for the complex ansatz (see Figure \ref{fig:CH2-NN-2-outputs}) with a the initialization condition $x^{(0)}=0$. The exact ground state energy $E=\frac{1}{2}\hbar\omega$ is also plotted.}
    \label{fig:B1-GD-C-hot}
\end{figure}
%-----------------------------------
\null
\newpage
\subsubsection{Evolution of the Energy for Different Architectures}
\begin{figure}[htbp]
    \centering
    \begin{minipage}[b]{0.45\textwidth}
        \centering
        \includegraphics[width=\textwidth]{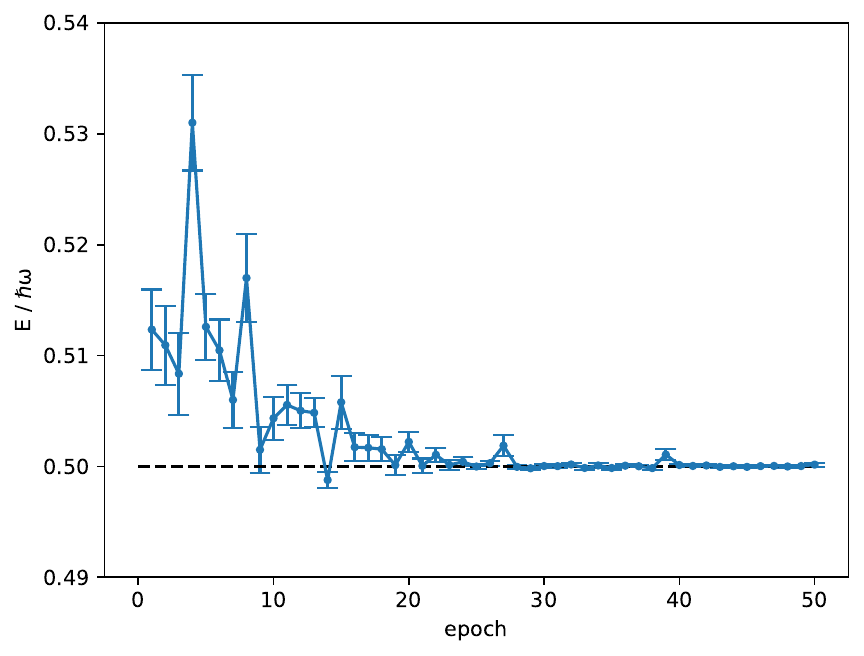}
        \subcaption{$\text{N}_{\text{cf}}=10^3$, epochs = 50}
        \label{fig:B1-GD-R-Nhid-8-10-3-50}
    \end{minipage}
    \hfill
    \begin{minipage}[b]{0.45\textwidth}
        \centering
        \includegraphics[width=\textwidth]{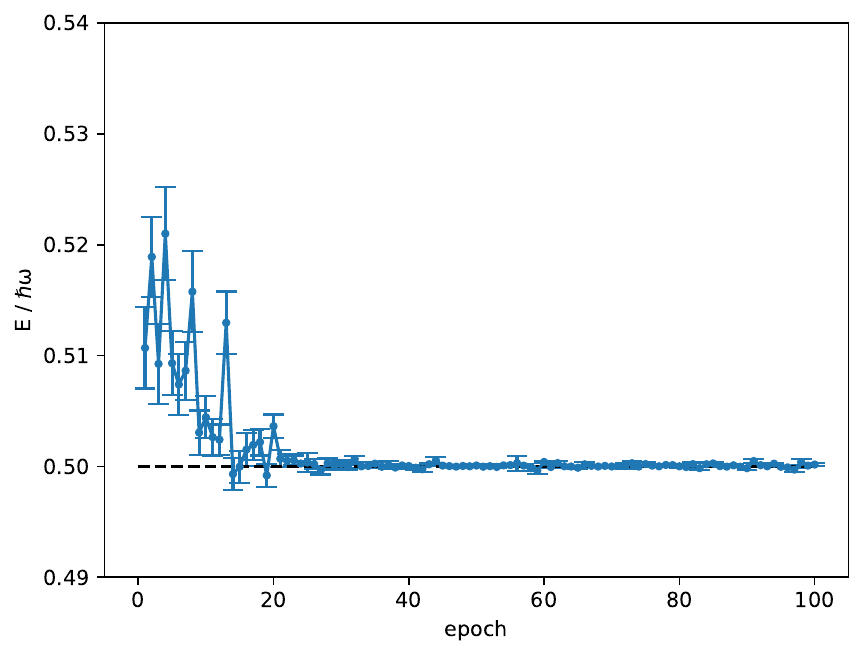}
        \subcaption{$\text{N}_{\text{cf}}=10^3$, epochs = 100}
        \label{fig:B1-GD-R-Nhid-8-10-3-100}
    \end{minipage}
    \vfill
    \begin{minipage}[b]{0.45\textwidth}
        \centering
        \includegraphics[width=\textwidth]{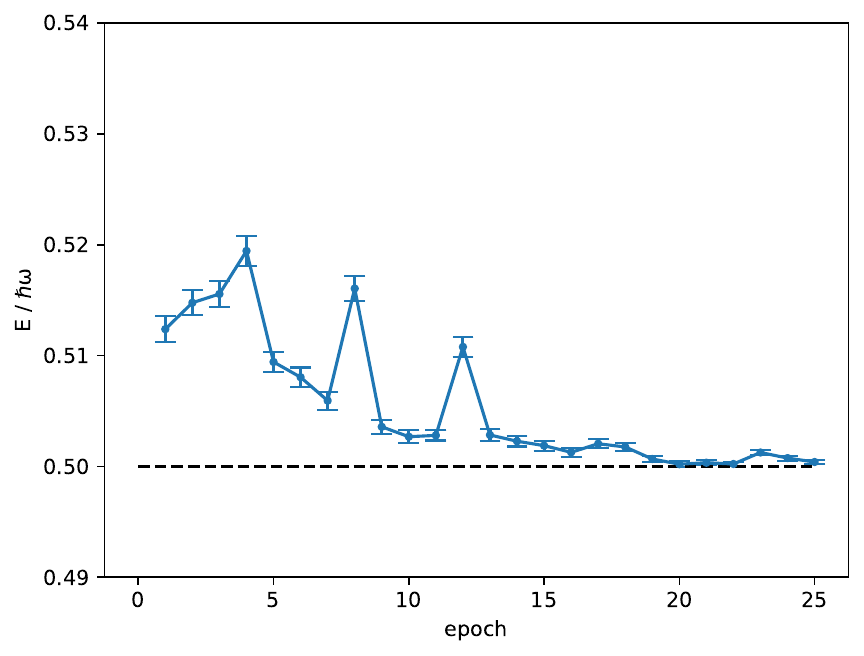}
        \subcaption{$\text{N}_{\text{cf}}=10^4$, epochs = 25}
        \label{fig:B1-GD-R-Nhid-8-10-4-25}
    \end{minipage}
    \hfill
    \begin{minipage}[b]{0.45\textwidth}
        \centering
        \includegraphics[width=\textwidth]{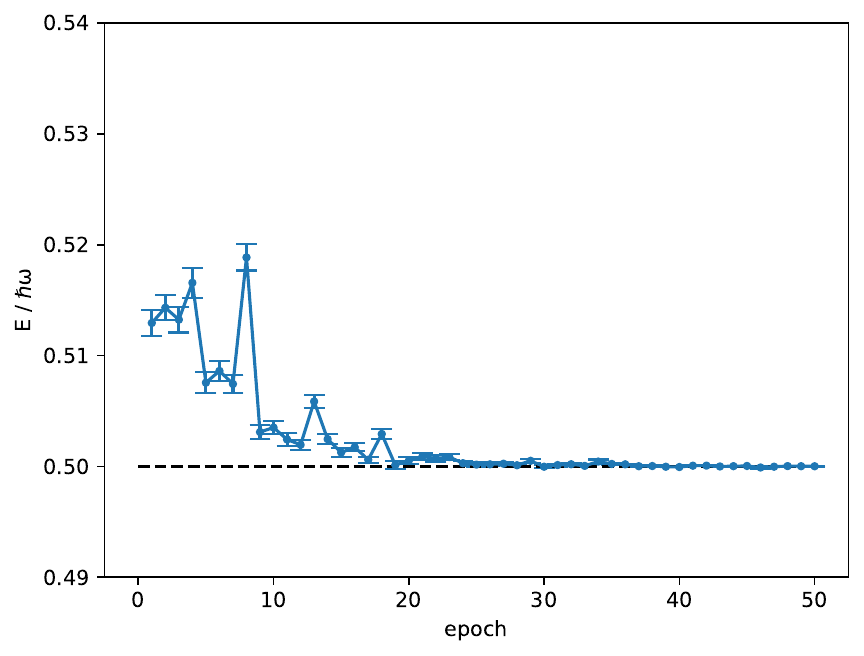}
        \subcaption{$\text{N}_{\text{cf}}=10^4$, epochs = 50}
        \label{fig:B1-GD-R-Nhid-8-10-4-50}
    \end{minipage}
    \caption{Evolution of the energy for the gradient descent algorithm as a function of the epoch for the complex ansatz (see Figure \ref{fig:CH2-NN-2-outputs}). Here, the number of nodes in the hidden layer is modified to N$_{\text{hid}} = 8$ with a hot start initialization condition $x^{(0)}=0$.The exact ground state energy $E=\frac{1}{2}\hbar\omega$ is also plotted.}
    \label{fig:B1-GD-C-Nhid-8}
\end{figure}
\begin{figure}[htbp]
    \centering
    \begin{minipage}[b]{0.45\textwidth}
        \centering
        \includegraphics[width=\textwidth]{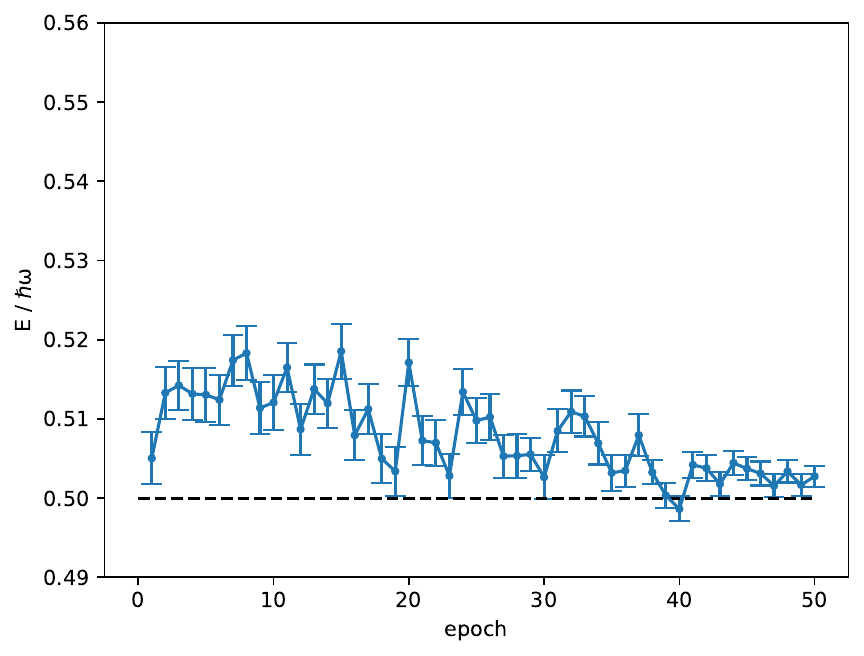}
        \subcaption{$\text{N}_{\text{cf}}=10^3$, epochs = 50}
        \label{fig:B1-GD-R-Nhid-16-10-3-50}
    \end{minipage}
    \hfill
    \begin{minipage}[b]{0.45\textwidth}
        \centering
        \includegraphics[width=\textwidth]{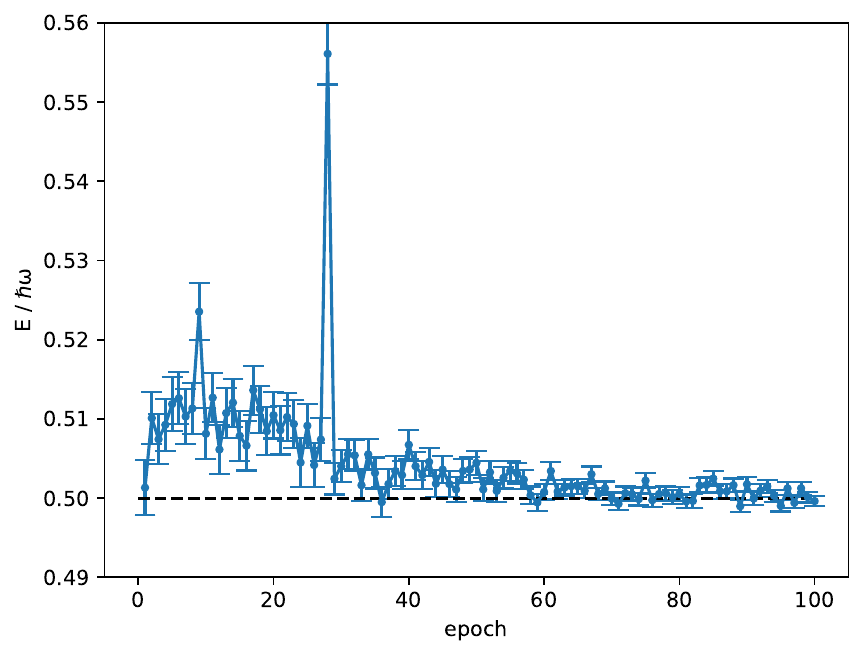}
        \subcaption{$\text{N}_{\text{cf}}=10^3$, epochs = 100}
        \label{fig:B1-GD-R-Nhid-16-10-3-100}
    \end{minipage}
    \vfill
    \begin{minipage}[b]{0.45\textwidth}
        \centering
        \includegraphics[width=\textwidth]{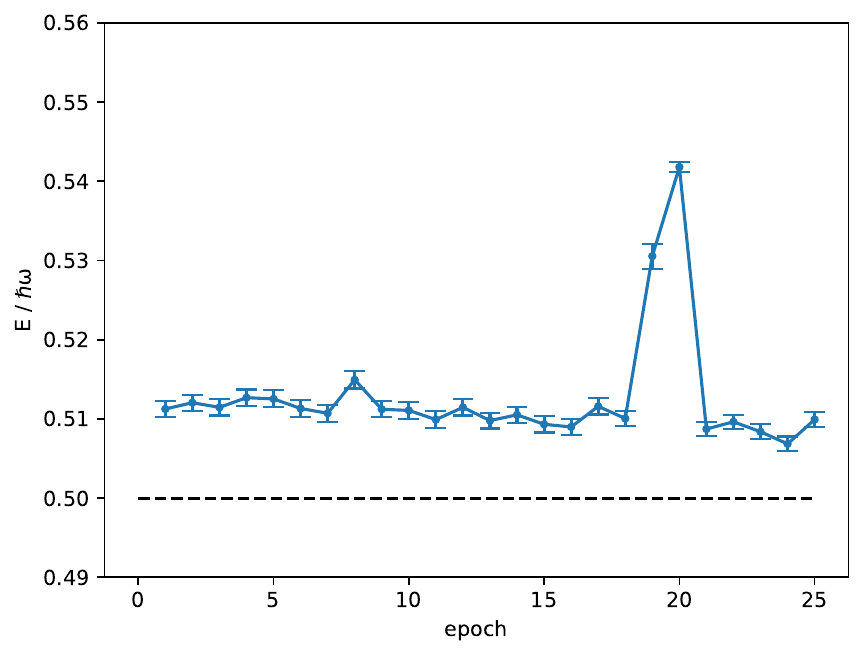}
        \subcaption{$\text{N}_{\text{cf}}=10^4$, epochs = 25}
        \label{fig:B1-GD-R-Nhid-16-10-4-25}
    \end{minipage}
    \hfill
    \begin{minipage}[b]{0.45\textwidth}
        \centering
        \includegraphics[width=\textwidth]{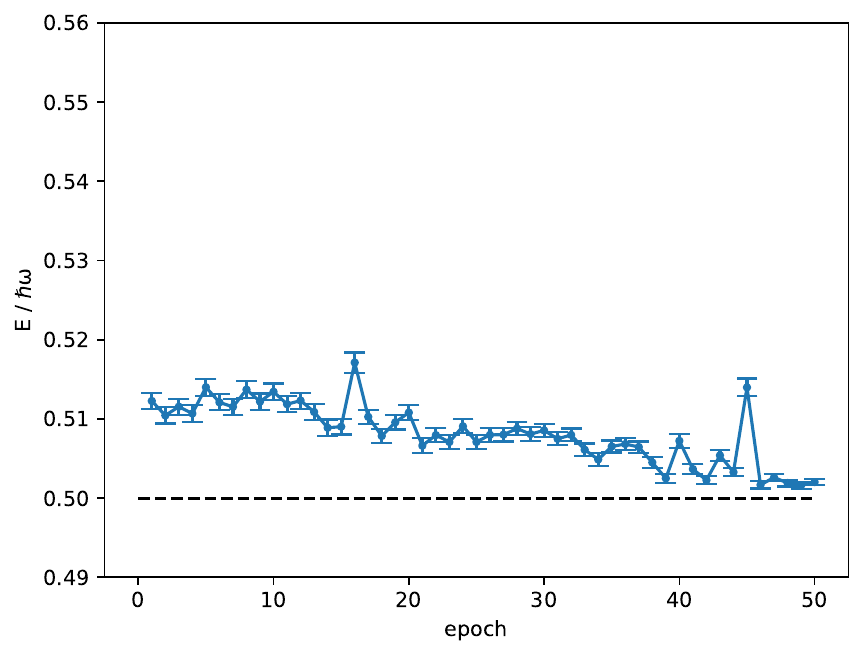}
        \subcaption{$\text{N}_{\text{cf}}=10^4$, epochs = 50}
        \label{fig:B1-GD-R-Nhid-16-10-4-50}
    \end{minipage}
    \caption{Evolution of the energy for the gradient descent algorithm as a function of the epoch for the complex ansatz (see Figure \ref{fig:CH2-NN-2-outputs}). Here, the number of nodes in the hidden layer is modified to N$_{\text{hid}} = 16$ with a hot start initialization condition $x^{(0)}=0$. The exact ground state energy $E=\frac{1}{2}\hbar\omega$ is also plotted.}
    \label{fig:B1-GD-C-Nhid-16}
\end{figure}
%--------------------------------------------------------------------------
\null
\newpage
\subsection{Gradient Descent Plots for the Anharmonic Oscillator}
%with a hot start initialization condition $x^{(0)}=0$.}
\begin{figure}[htbp]
    \centering
    \begin{minipage}[b]{0.45\textwidth}
        \centering
        \includegraphics[width=\textwidth]{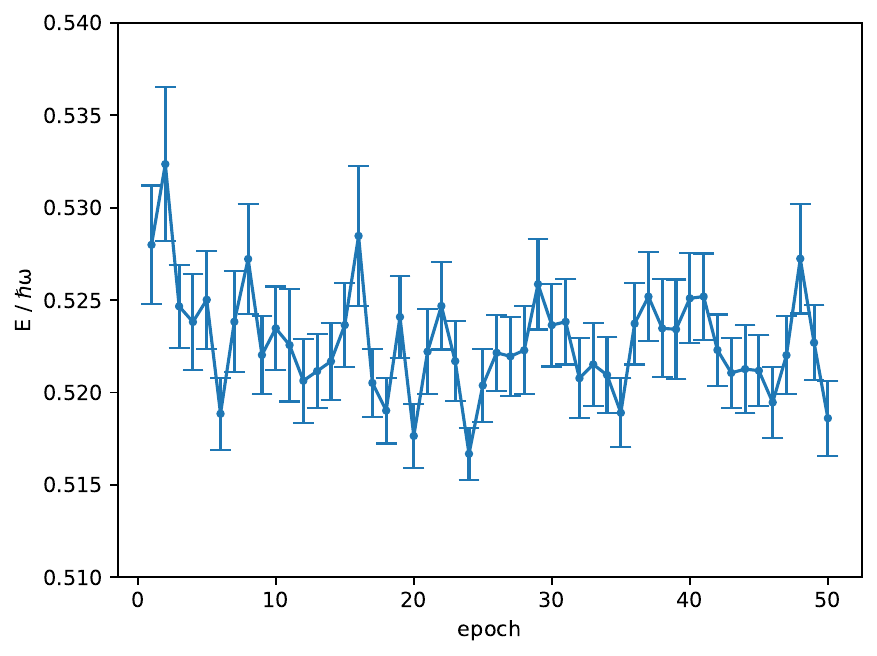}
        \subcaption{$\text{N}_{\text{cf}}=10^3$, epochs = 50}
        \label{fig:B1-GD-AHO-lambda-0.03-10-3-50}
    \end{minipage}
    \hfill
    \begin{minipage}[b]{0.45\textwidth}
        \centering
        \includegraphics[width=\textwidth]{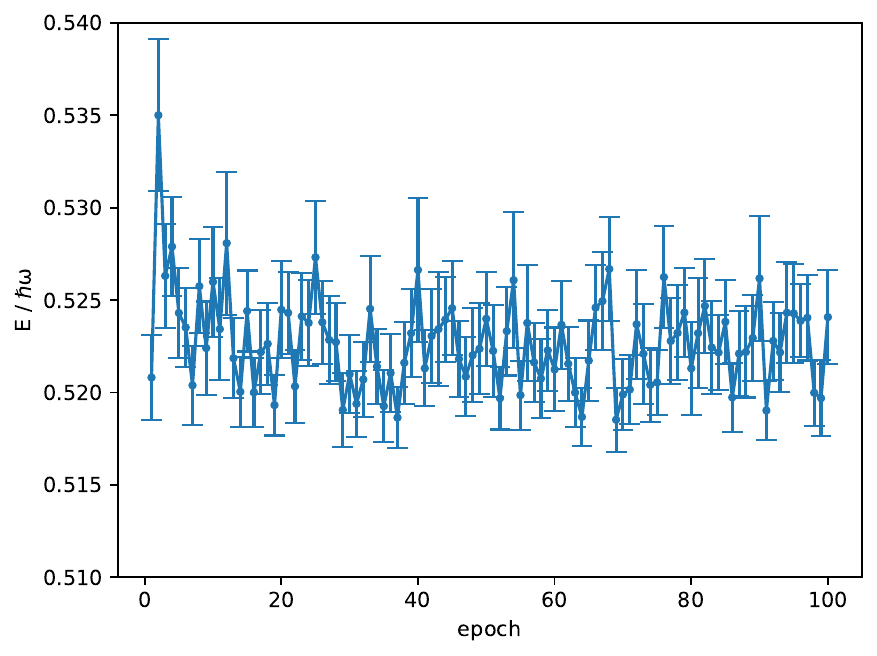}
        \subcaption{$\text{N}_{\text{cf}}=10^3$, epochs = 100}
        \label{fig:B1-GD-AHO-lambda-0.03-10-3-100}
    \end{minipage}
    \vfill
    \begin{minipage}[b]{0.45\textwidth}
        \centering
        \includegraphics[width=\textwidth]{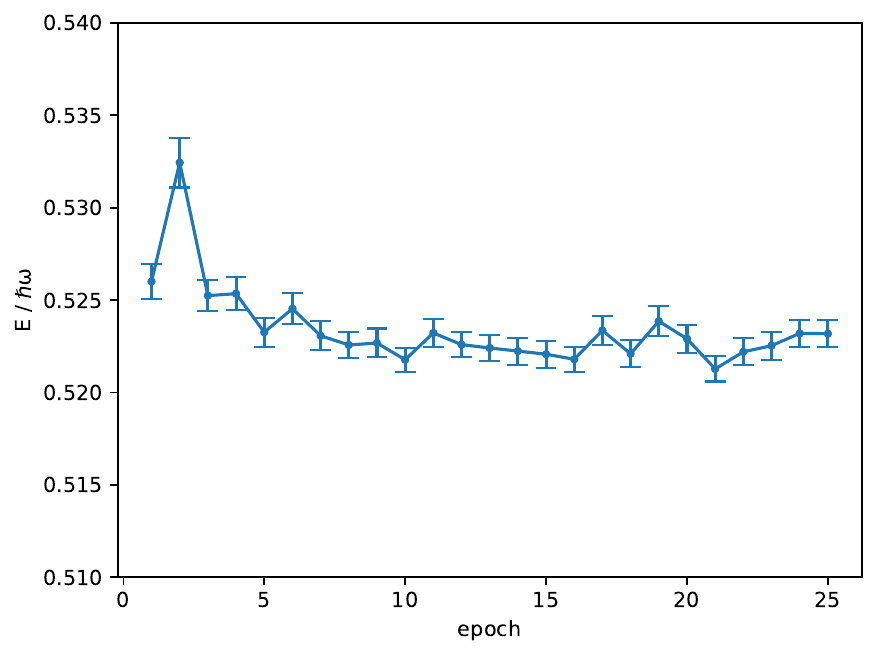}
        \subcaption{$\text{N}_{\text{cf}}=10^4$, epochs = 25}
        \label{fig:B1-GD-AHO-lambda-0.03-10-4-25}
    \end{minipage}
    \hfill
    \begin{minipage}[b]{0.45\textwidth}
        \centering
        \includegraphics[width=\textwidth]{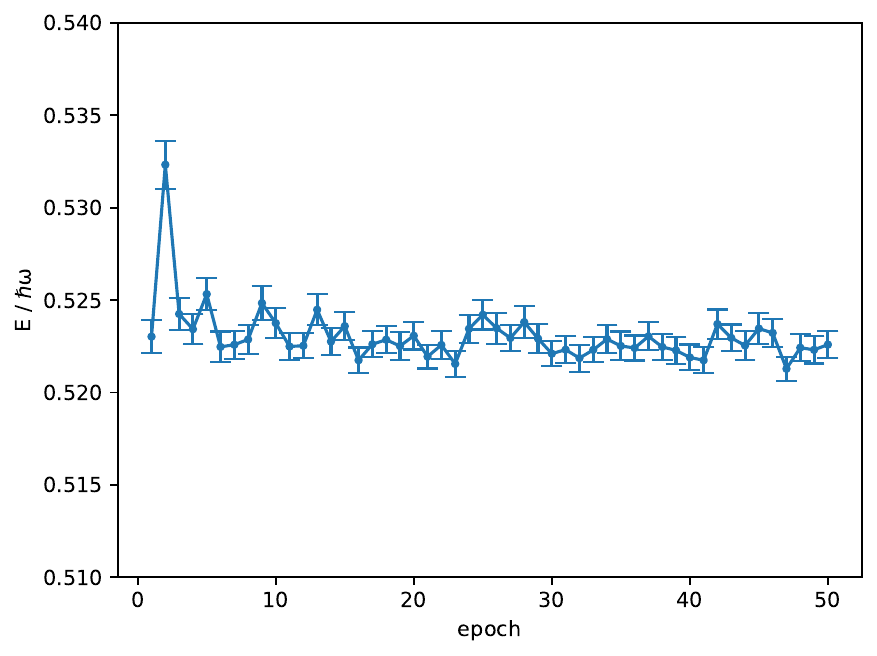}
        \subcaption{$\text{N}_{\text{cf}}=10^4$, epochs = 50}
        \label{fig:B1-GD-AHO-lambda-0.03-10-4-50}
    \end{minipage}
    \caption{Evolution of the energy during the gradient descent algorithm as a function of the epoch for the complex ansatz (see Figure \ref{fig:CH2-NN-2-outputs}) with $\lambda = 0.03$.}
    \label{fig:B1-GD-AHO-lambda-0.03}
\end{figure}

\begin{figure}[htbp]
    \centering
    \begin{minipage}[b]{0.45\textwidth}
        \centering
        \includegraphics[width=\textwidth]{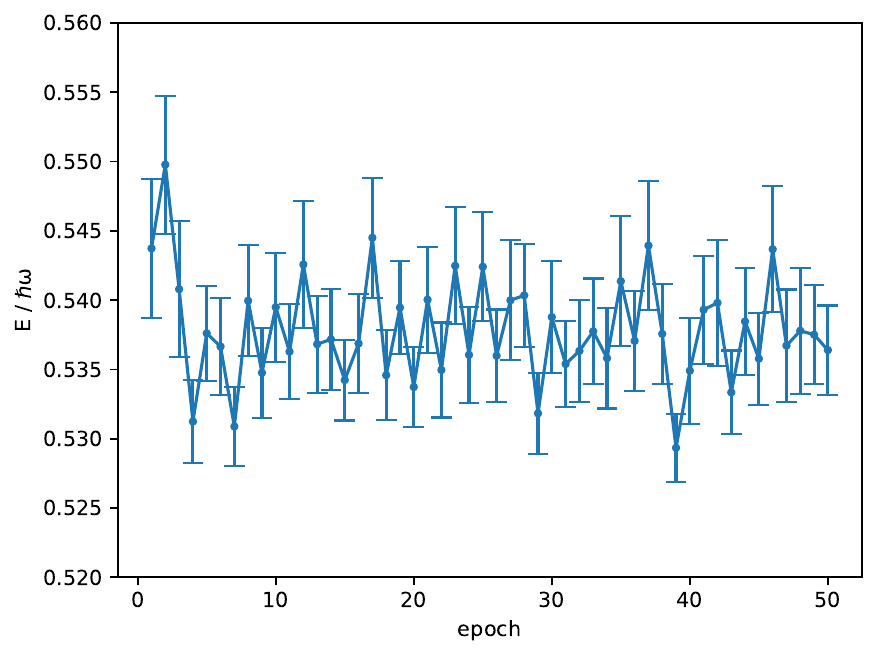}
        \subcaption{$\text{N}_{\text{cf}}=10^3$, epochs = 50}
        \label{fig:B1-GD-AHO-lambda-0.05-10-3-50}
    \end{minipage}
    \hfill
    \begin{minipage}[b]{0.45\textwidth}
        \centering
        \includegraphics[width=\textwidth]{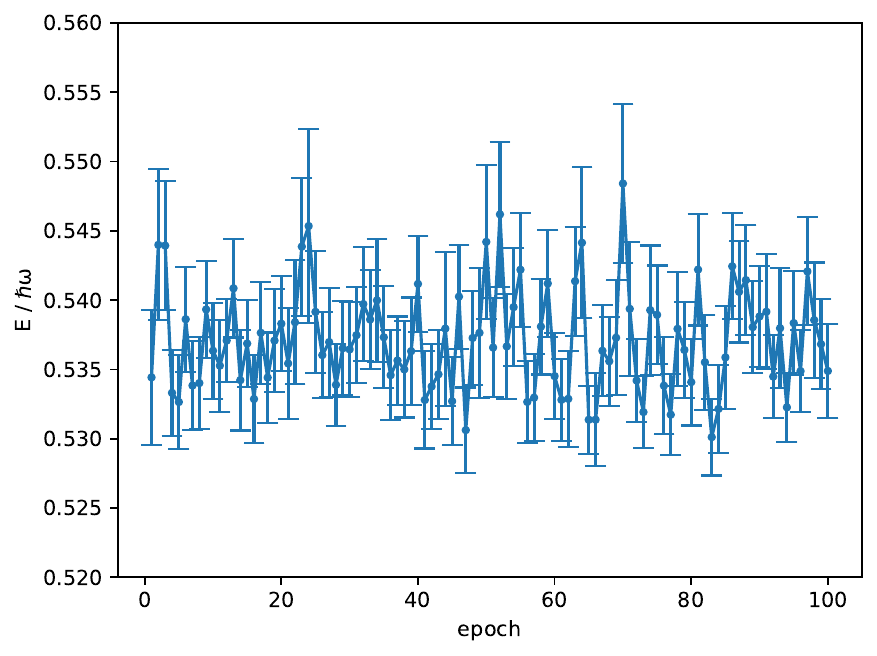}
        \subcaption{$\text{N}_{\text{cf}}=10^3$, epochs = 100}
        \label{fig:B1-GD-AHO-lambda-0.05-10-3-100}
    \end{minipage}
    \vfill
    \begin{minipage}[b]{0.45\textwidth}
        \centering
        \includegraphics[width=\textwidth]{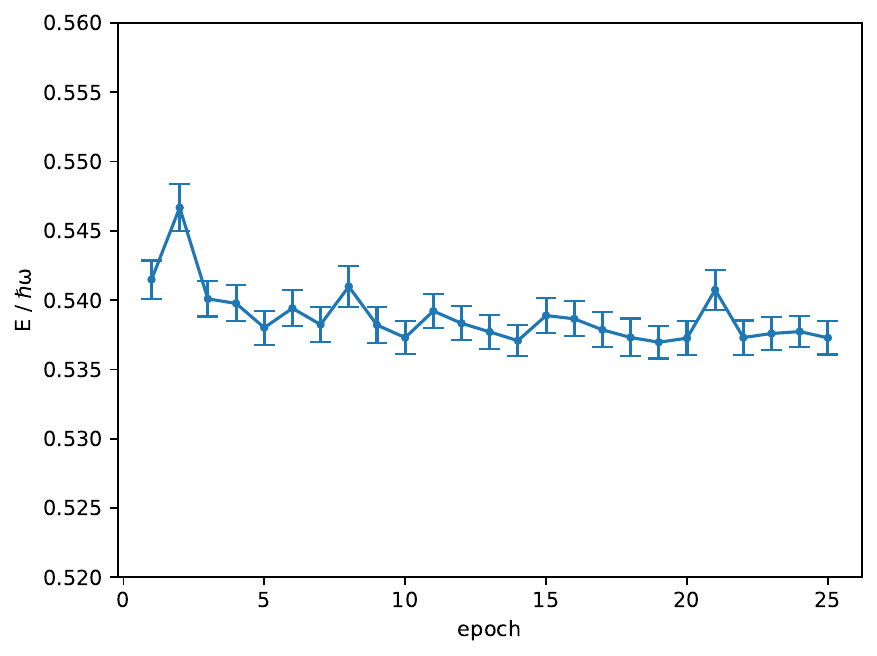}
        \subcaption{$\text{N}_{\text{cf}}=10^4$, epochs = 25}
        \label{fig:B1-GD-AHO-lambda-0.05-10-4-25}
    \end{minipage}
    \hfill
    \begin{minipage}[b]{0.45\textwidth}
        \centering
        \includegraphics[width=\textwidth]{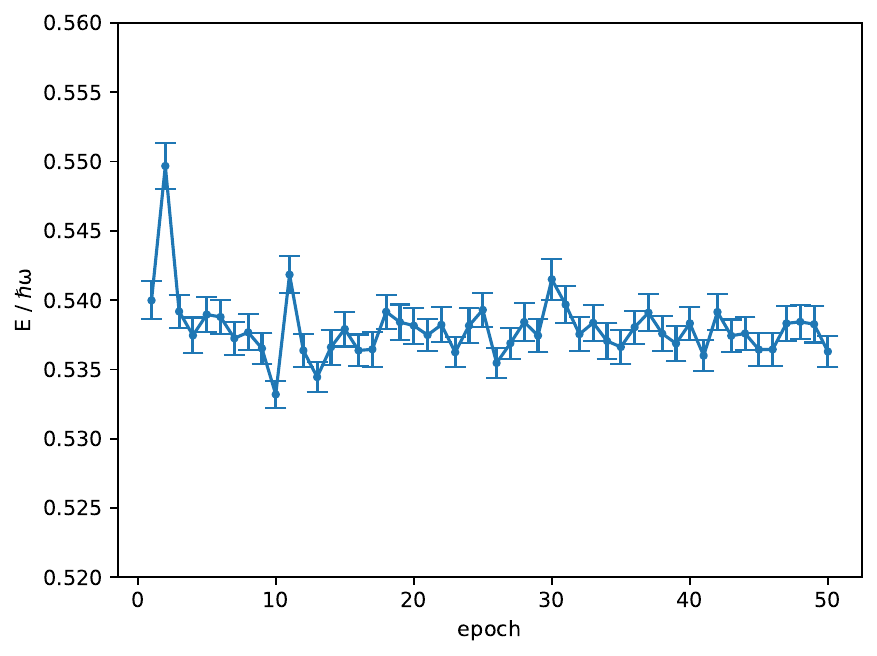}
        \subcaption{$\text{N}_{\text{cf}}=10^4$, epochs = 50}
        \label{fig:B1-GD-AHO-lambda-0.05-10-4-50}
    \end{minipage}
    \caption{Evolution of the energy during the gradient descent algorithm as a function of the epoch for the complex ansatz (see Figure \ref{fig:CH2-NN-2-outputs}) with $\lambda = 0.05$.}
    \label{fig:B1-GD-AHO-lambda-0.05}
\end{figure}
\begin{figure}[htbp]
    \centering
    \begin{minipage}[b]{0.45\textwidth}
        \centering
        \includegraphics[width=\textwidth]{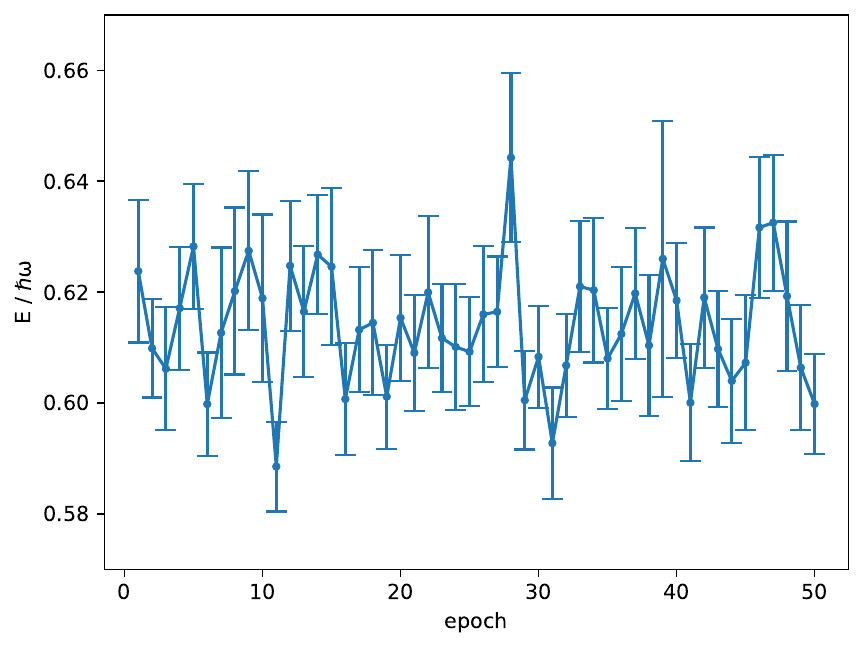}
        \subcaption{$\text{N}_{\text{cf}}=10^3$, epochs = 50}
        \label{fig:B1-GD-AHO-lambda-0.15-10-3-50}
    \end{minipage}
    \hfill
    \begin{minipage}[b]{0.45\textwidth}
        \centering
        \includegraphics[width=\textwidth]{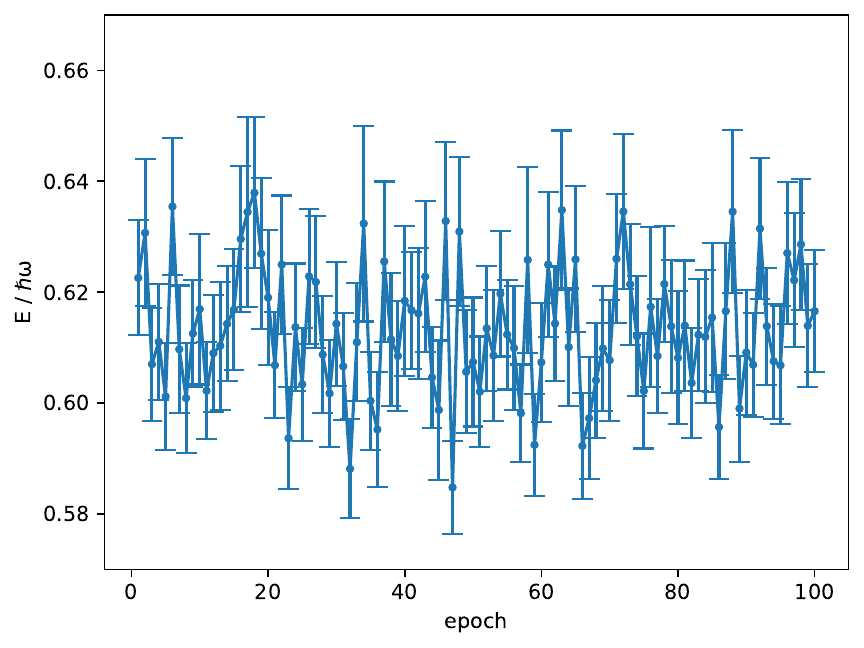}
        \subcaption{$\text{N}_{\text{cf}}=10^3$, epochs = 100}
        \label{fig:B1-GD-AHO-lambda-0.15-10-3-100}
    \end{minipage}
    \vfill
    \begin{minipage}[b]{0.45\textwidth}
        \centering
        \includegraphics[width=\textwidth]{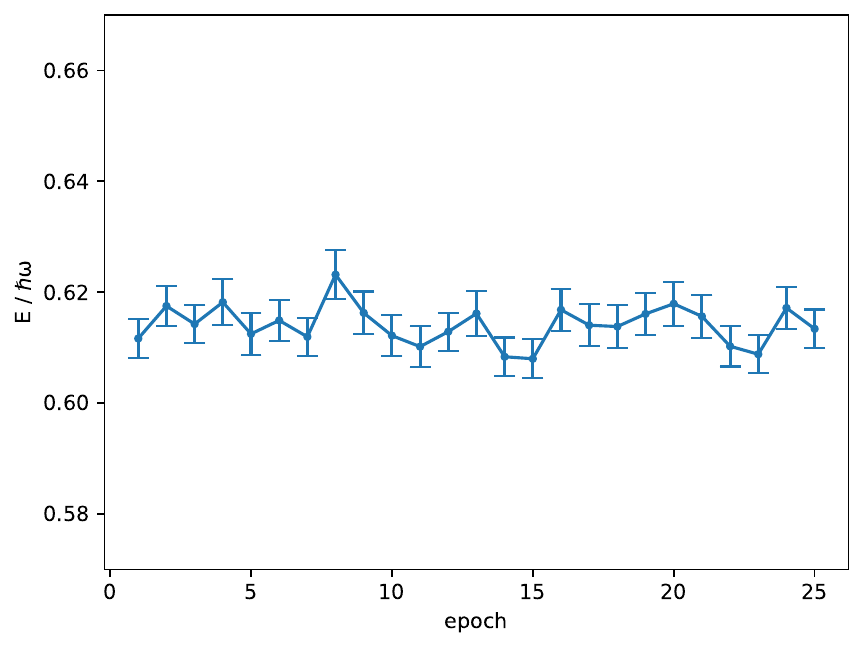}
        \subcaption{$\text{N}_{\text{cf}}=10^4$, epochs = 25}
        \label{fig:B1-GD-AHO-lambda-0.15-10-4-25}
    \end{minipage}
    \hfill
    \begin{minipage}[b]{0.45\textwidth}
        \centering
        \includegraphics[width=\textwidth]{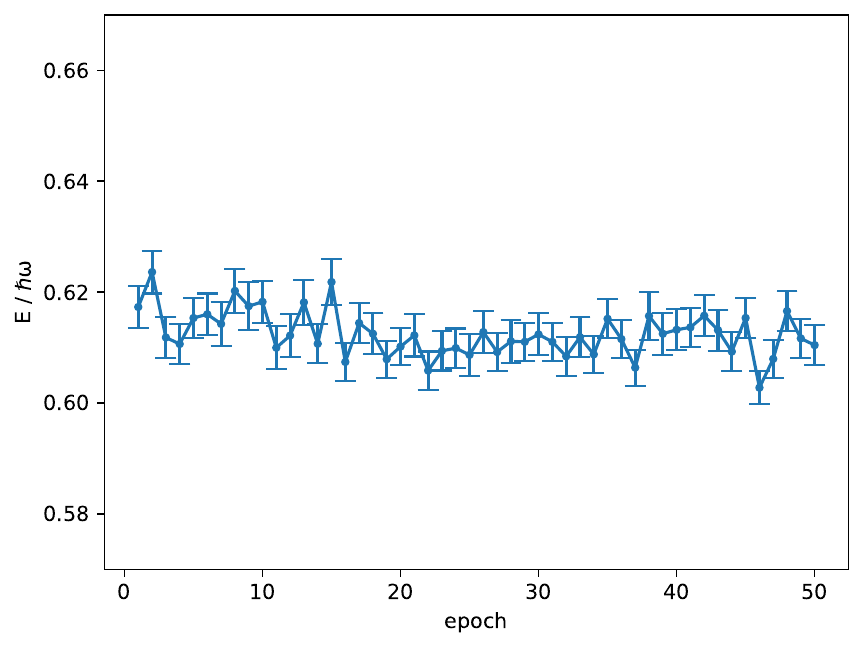}
        \subcaption{$\text{N}_{\text{cf}}=10^4$, epochs = 50}
        \label{fig:B1-GD-AHO-lambda-0.15-10-4-50}
    \end{minipage}
    \caption{Evolution of the energy during the gradient descent algorithm as a function of the epoch for the complex ansatz (see Figure \ref{fig:CH2-NN-2-outputs}) with $\lambda = 0.15$.}
    \label{fig:B1-GD-AHO-lambda-0.15}
\end{figure}
\begin{figure}[htbp]
    \centering
    \begin{minipage}[b]{0.45\textwidth}
        \centering
        \includegraphics[width=\textwidth]{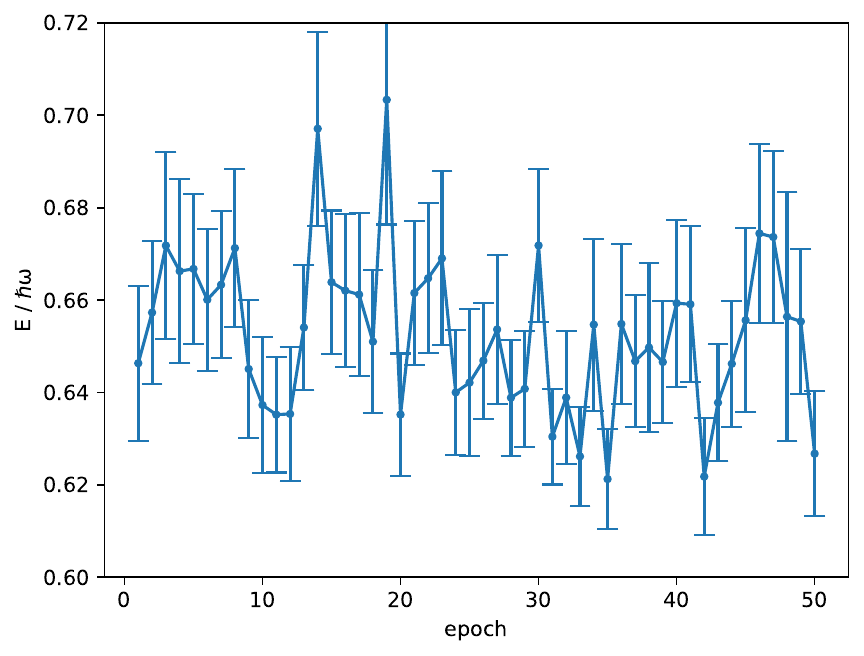}
        \subcaption{$\text{N}_{\text{cf}}=10^3$, epochs = 50}
        \label{fig:B1-GD-AHO-lambda-0.20-10-3-50}
    \end{minipage}
    \hfill
    \begin{minipage}[b]{0.45\textwidth}
        \centering
        \includegraphics[width=\textwidth]{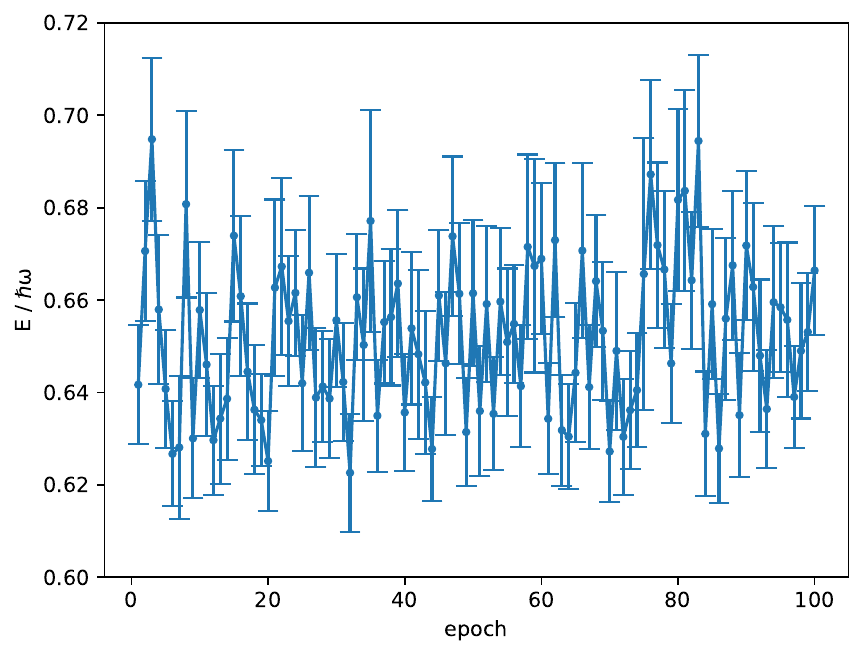}
        \subcaption{$\text{N}_{\text{cf}}=10^3$, epochs = 100}
        \label{fig:B1-GD-AHO-lambda-0.20-10-3-100}
    \end{minipage}
    \vfill
    \begin{minipage}[b]{0.45\textwidth}
        \centering
        \includegraphics[width=\textwidth]{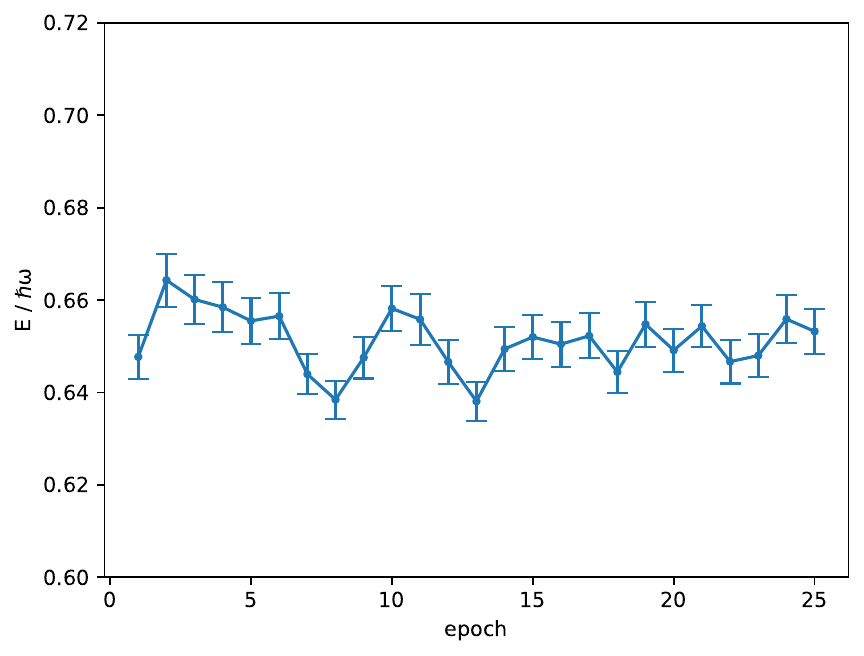}
        \subcaption{$\text{N}_{\text{cf}}=10^4$, epochs = 25}
        \label{fig:B1-GD-AHO-lambda-0.20-10-4-25}
    \end{minipage}
    \hfill
    \begin{minipage}[b]{0.45\textwidth}
        \centering
        \includegraphics[width=\textwidth]{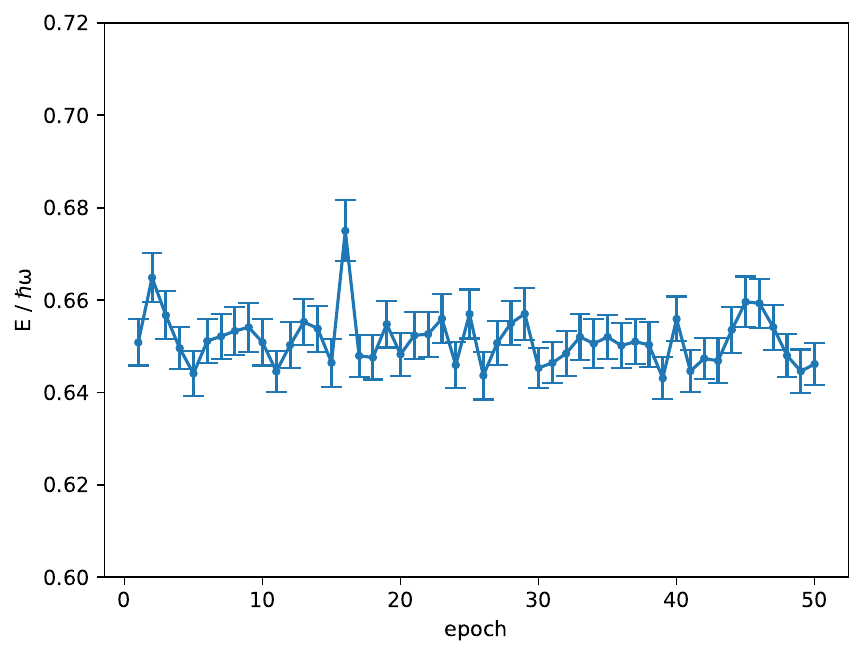}
        \subcaption{$\text{N}_{\text{cf}}=10^4$, epochs = 50}
        \label{fig:B1-GD-AHO-lambda-0.20-10-4-50}
    \end{minipage}
    \caption{Evolution of the energy during the gradient descent algorithm as a function of the epoch for the complex ansatz (see Figure \ref{fig:CH2-NN-2-outputs}) with $\lambda = 0.20$.}
    \label{fig:B1-GD-AHO-lambda-0.20}
\end{figure}
\begin{figure}[htbp]
    \centering
    \begin{minipage}[b]{0.45\textwidth}
        \centering
        \includegraphics[width=\textwidth]{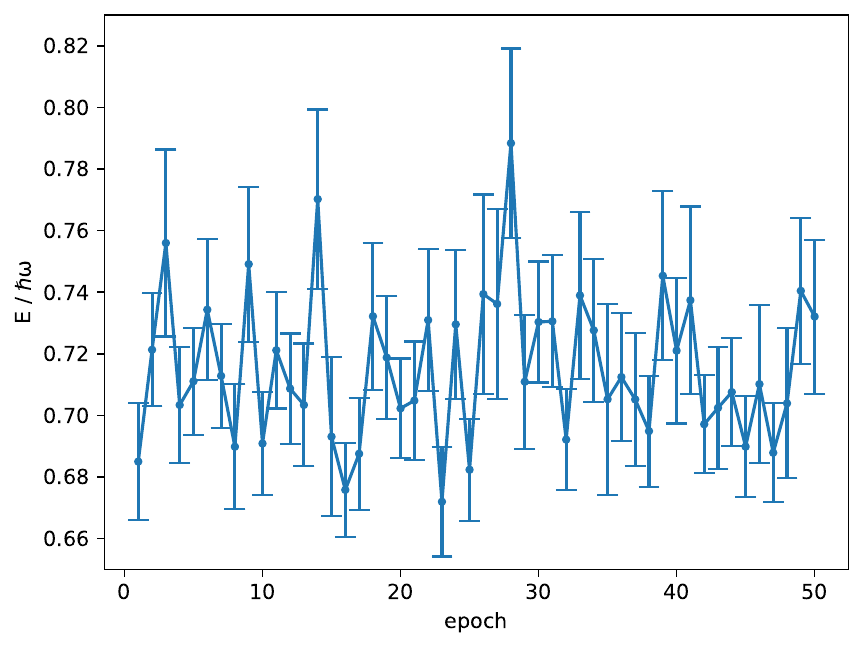}
        \subcaption{$\text{N}_{\text{cf}}=10^3$, epochs = 50}
        \label{fig:B1-GD-AHO-lambda-0.28-10-3-50}
    \end{minipage}
    \hfill
    \begin{minipage}[b]{0.45\textwidth}
        \centering
        \includegraphics[width=\textwidth]{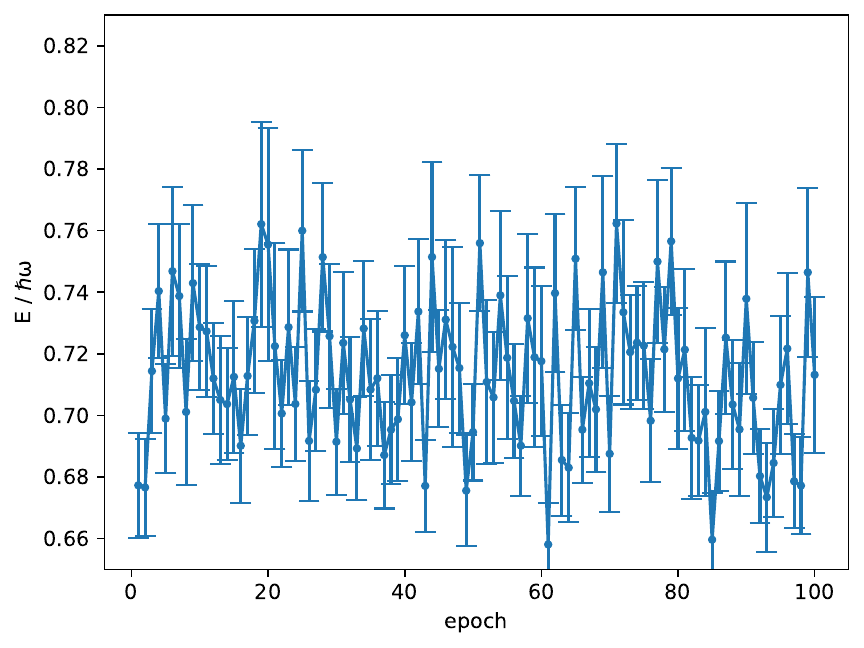}
        \subcaption{$\text{N}_{\text{cf}}=10^3$, epochs = 100}
        \label{fig:B1-GD-AHO-lambda-0.28-10-3-100}
    \end{minipage}
    \vfill
    \begin{minipage}[b]{0.45\textwidth}
        \centering
        \includegraphics[width=\textwidth]{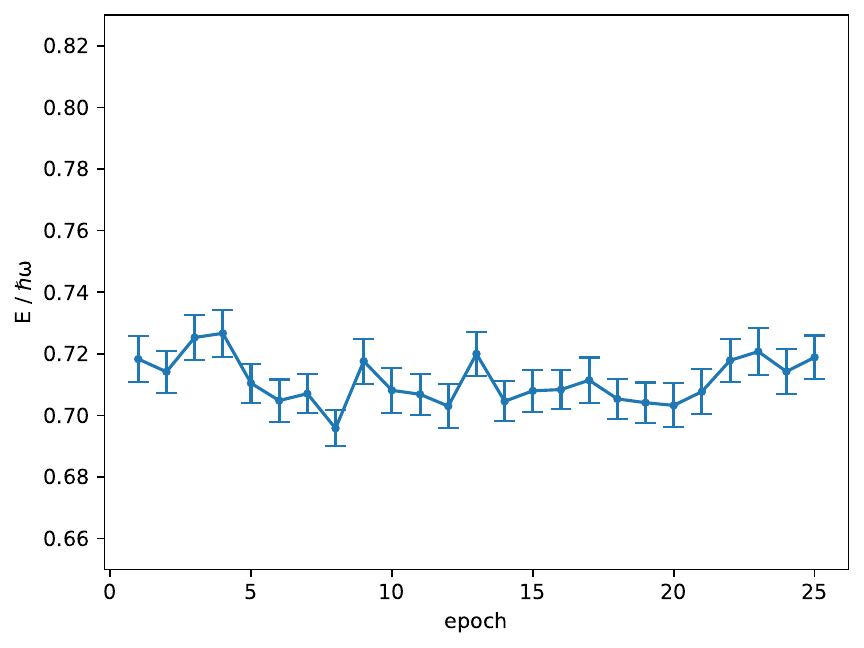}
        \subcaption{$\text{N}_{\text{cf}}=10^4$, epochs = 25}
        \label{fig:B1-GD-AHO-lambda-0.28-10-4-25}
    \end{minipage}
    \hfill
    \begin{minipage}[b]{0.45\textwidth}
        \centering
        \includegraphics[width=\textwidth]{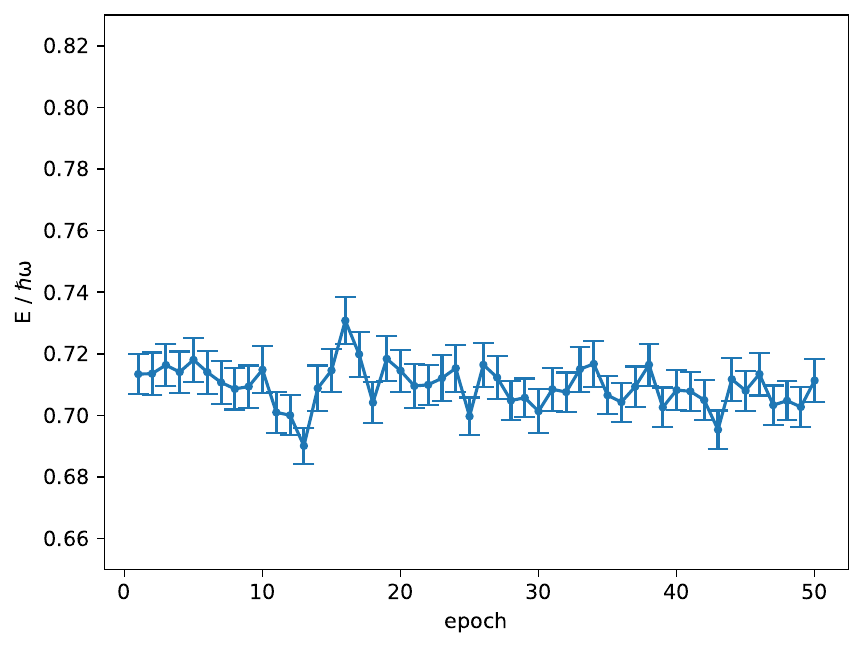}
        \subcaption{$\text{N}_{\text{cf}}=10^4$, epochs = 50}
        \label{fig:B1-GD-AHO-lambda-0.28-10-4-50}
    \end{minipage}
    \caption{Evolution of the energy during the gradient descent algorithm as a function of the epoch for the complex ansatz (see Figure \ref{fig:CH2-NN-2-outputs}) with $\lambda = 0.28$.}
    \label{fig:B1-GD-AHO-lambda-0.28}
\end{figure}
%--------------------------------------------------------------------------
\null
\newpage
\subsection{Variational Estimates of the Energy for the Anharmonic Oscillator}

\begin{figure}[h!]
    \centering
    
    \begin{subfigure}[b]{0.4\textwidth}
        \centering
        \includegraphics[width=\textwidth]{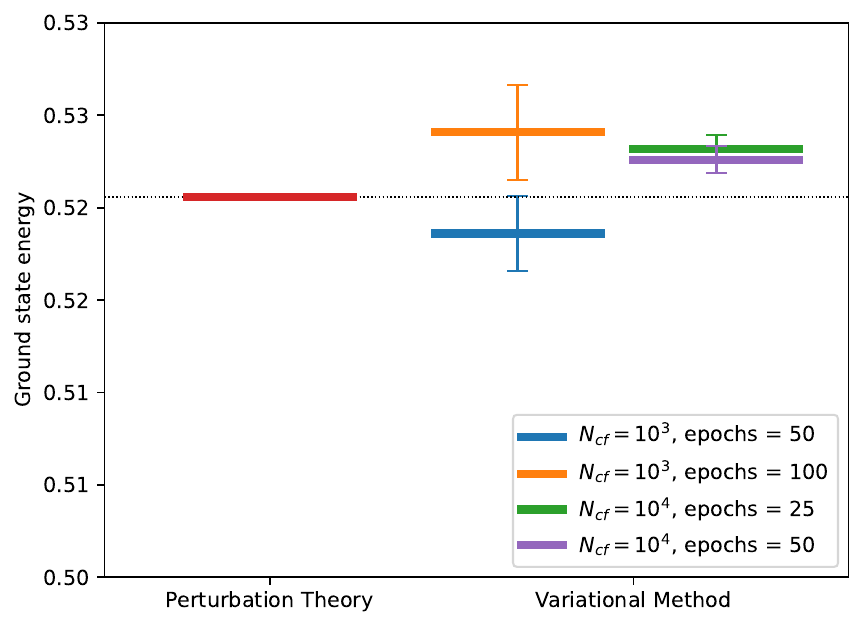}
        \caption{$\lambda = 0.03$}
        \label{fig:B1-GD-RESULTS-AHO-lambda-0.03}
    \end{subfigure}
    \hfill
    \begin{subfigure}[b]{0.4\textwidth}
        \centering
        \includegraphics[width=\textwidth]{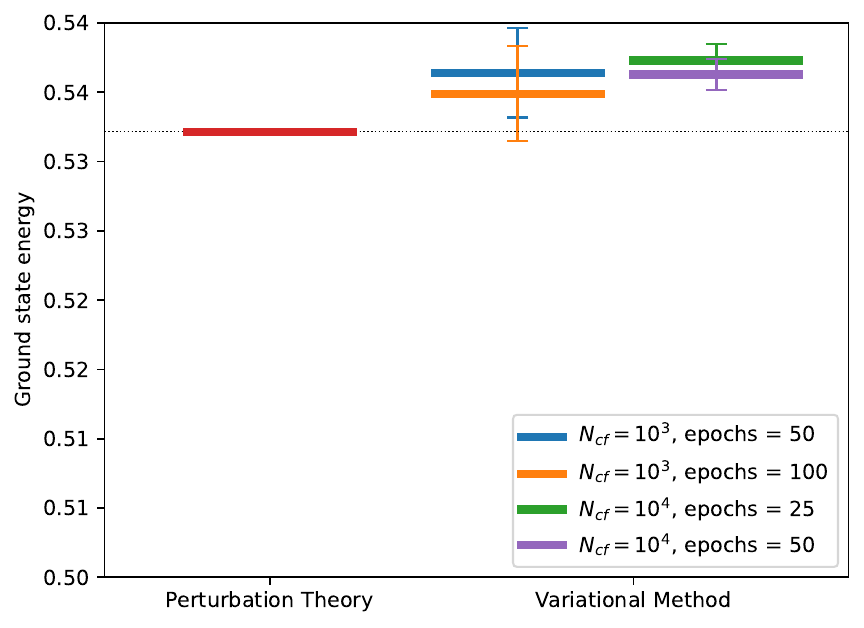}
        \caption{$\lambda = 0.05$}
        \label{fig:B1-GD-RESULTS-AHO-lambda-0.05}
    \end{subfigure}
    
    \vspace{1em}
    
    \begin{subfigure}[b]{0.4\textwidth}
        \centering
        \includegraphics[width=\textwidth]{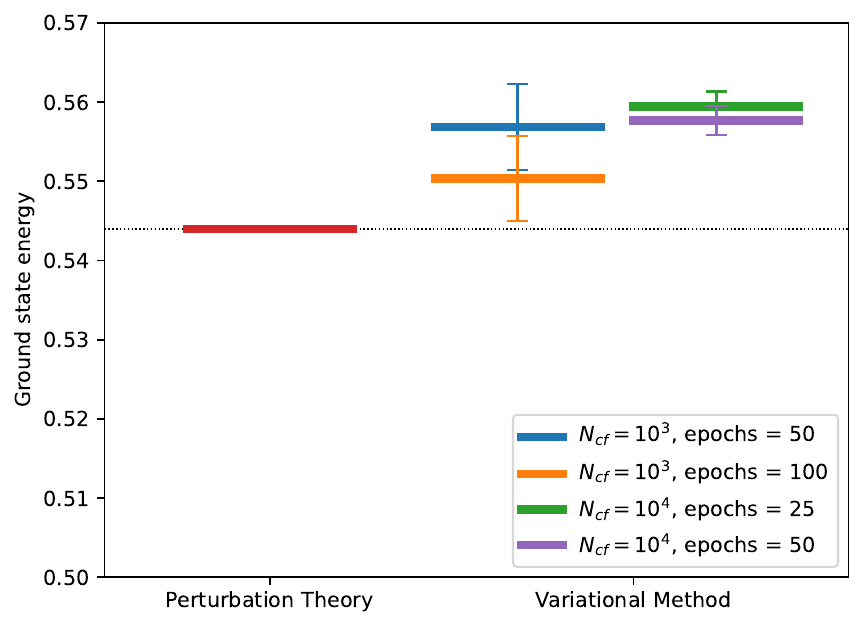}
        \caption{$\lambda = 0.08$}
        \label{fig:B1-GD-RESULTS-AHO-lambda-0.08}
    \end{subfigure}
    \hfill
    \begin{subfigure}[b]{0.4\textwidth}
        \centering
        \includegraphics[width=\textwidth]{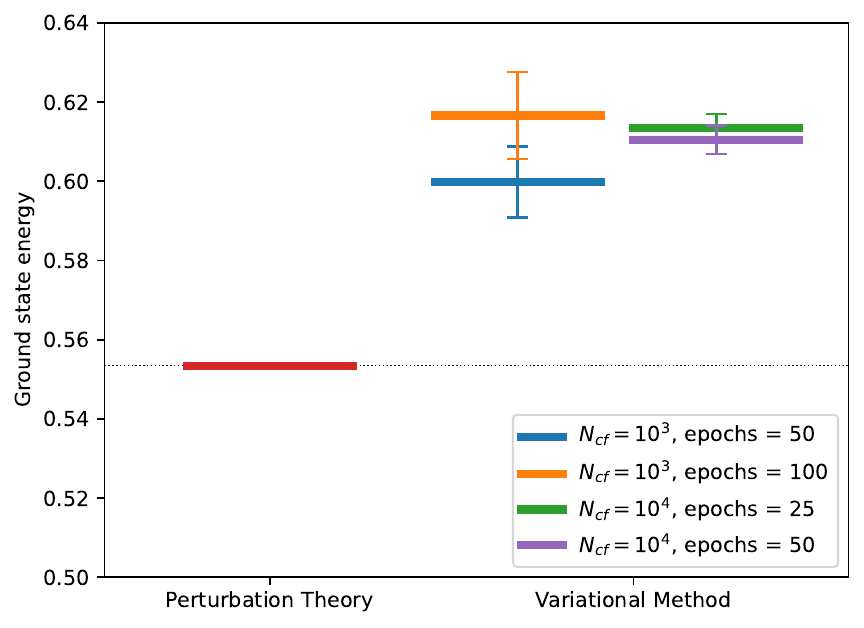}
        \caption{$\lambda = 0.15$}
        \label{fig:B1-GD-RESULTS-AHO-lambda-0.15}
    \end{subfigure}
    
    \vspace{1em}
    
    \begin{subfigure}[b]{0.4\textwidth}
        \centering
        \includegraphics[width=\textwidth]{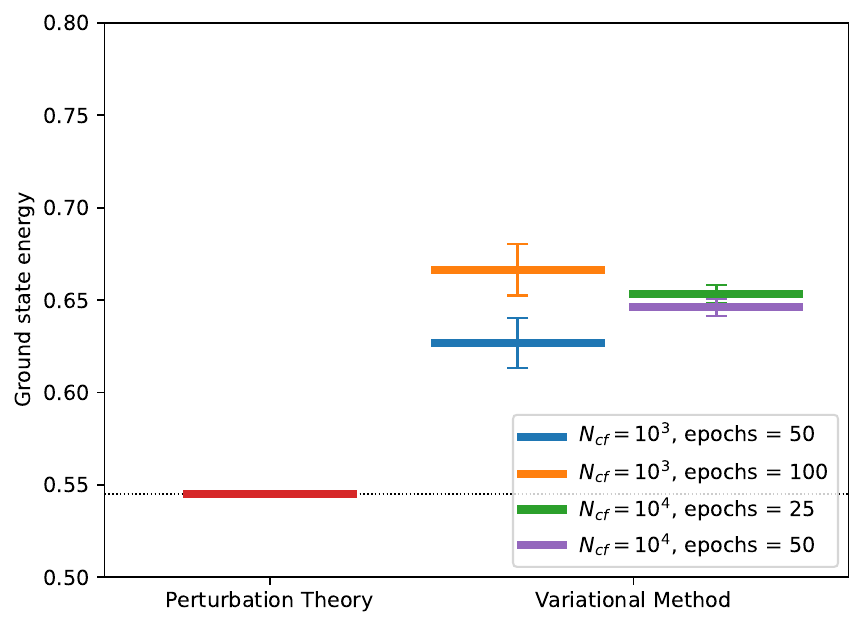}
        \caption{$\lambda = 0.20$}
        \label{fig:B1-GD-RESULTS-AHO-lambda-0.20}
    \end{subfigure}
    \hfill
    \begin{subfigure}[b]{0.4\textwidth}
        \centering
        \includegraphics[width=\textwidth]{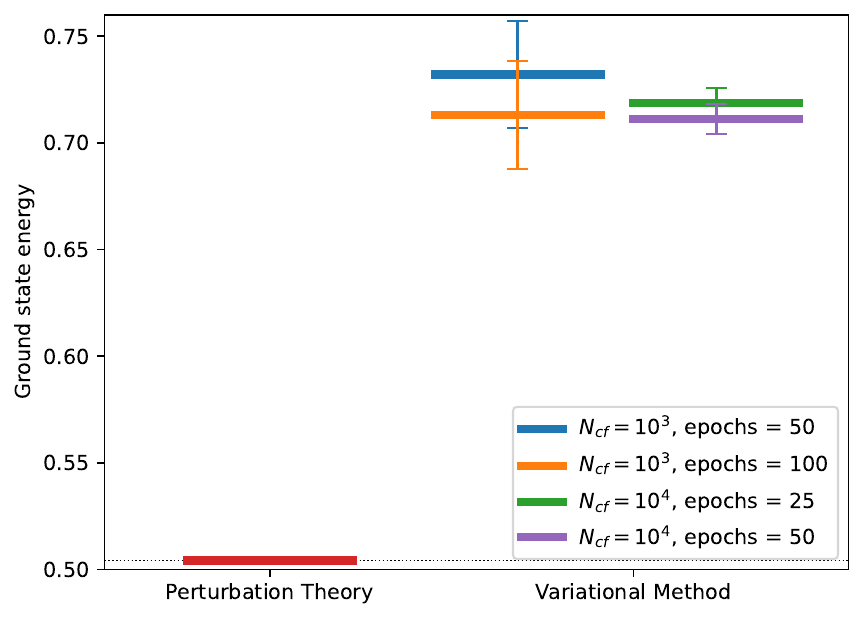}
        \caption{$\lambda = 0.28$}
        \label{fig:B1-GD-RESULTS-AHO-lambda-0.28}
    \end{subfigure}
    \caption{Variational estimates of the energy for different values of $\lambda$. Each subplot displays four variational estimates corresponding to different hyperparameters of the gradient descent algorithm. The exact result from perturbation theory for each $\lambda$ is also shown.}
    \label{fig:B1-GD-RESULTS-AHO}
\end{figure}
%-----------------------------------
\section{Quantum Field Systems}
\subsection{Commutation Relations}

\begin{equation}\label{B-3D-comm-rel-continuum}
    \begin{split}
        \braket{\Phi| [\hat{\Phi}(\bm{x}),\hat{\Pi}(\bm{y})]|\Psi}&=\braket{\Phi|(\hat{\Phi}(\bm{x})\hat{\Pi}(\bm{y})-\hat{\Pi}(\bm{y})\hat{\Phi}(\bm{x}))|\Psi}\\
        &= \Phi(\bm{x})\braket{\Phi|\hat{\Pi}(\bm{y})|\Psi}-\braket{\Phi|\hat{\Pi}(\bm{y})\hat{\Phi}(\bm{x})|\Psi} \\
        &= -i\Phi(\bm{x})\braket{\Phi|\frac{\partial}{\partial\Phi(\bm{y})}|\Psi}+i\braket{\Phi|\frac{\partial}{\partial\Phi(\bm{y})}\hat{\Phi}(\bm{x})|\Psi}\\
        &= -i\Phi(\bm{x})\frac{\partial}{\partial\Phi(\bm{y})}\braket{\Phi|\Psi} +i\frac{\partial}{\partial\Phi(\bm{y})}\braket{\Phi|\Phi(\bm{x})|\Psi}\\
        &= -i\Phi(\bm{x})\frac{\partial\Psi[\Phi]}{\partial\Phi(\bm{y})}+i\frac{\partial(\Phi(\bm{x})\Psi[\Phi])}{\partial\Phi(\bm{y})}\\
        &= -i\Phi(\bm{x})\frac{\partial\Psi[\Phi]}{\partial\Phi(\bm{y})} +i\Psi[\Phi]\frac{\partial\Phi(\bm{x})}{\partial\Phi(\bm{y})} +i\Phi(\bm{x})\frac{\partial\Psi[\Phi]}{\partial\Phi(\bm{y})} \\
        &=i\Psi[\Phi]\frac{\partial\Phi(\bm{x})}{\partial\Phi(\bm{y})} \\&= i\Psi[\Phi]\delta^{(3)}(\bm{x}-\bm{y})\\&=i\delta^{(3)}(\bm{x}-\bm{y})\braket{\Phi|\Psi} \\
        &=\braket{\Phi|i\delta^{(3)}(\bm{x}-\bm{y})|\Psi}.
    \end{split}
\end{equation}

\begin{equation}\label{B-3D-comm-rel-lattice}
    \begin{split}
        \braket{\Phi| [\hat{\Phi}(\bm{n}),\hat{\Pi}(\bm{m})]|\Psi}&=\braket{\Phi|(\hat{\Phi}(\bm{n})\hat{\Pi}(\bm{m})-\hat{\Pi}(\bm{m})\hat{\Phi}(\bm{n}))|\Psi}\\
        &= \Phi(\bm{n})\braket{\Phi|\hat{\Pi}(\bm{m})|\Psi}-\braket{\Phi|\hat{\Pi}(\bm{m})\hat{\Phi}(\bm{n})|\Psi} \\
        &= -ia^{-3}\Phi(\bm{n})\braket{\Phi|\frac{\partial}{\partial\Phi(\bm{m})}|\Psi}+ia^{-3}\braket{\Phi|\frac{\partial}{\partial\Phi(\bm{m})}\hat{\Phi}(\bm{n})|\Psi}\\
        &= -ia^{-3}\Phi(\bm{n})\frac{\partial}{\partial\Phi(\bm{m})}\braket{\Phi|\Psi} +ia^{-3}\frac{\partial}{\partial\Phi(\bm{m})}\braket{\Phi|\Phi(\bm{n})|\Psi}\\
        &= -ia^{-3}\Phi(\bm{n})\frac{\partial\Psi[\Phi]}{\partial\Phi(\bm{m})}+ia^{-3}\frac{\partial(\Phi(\bm{n})\Psi[\Phi])}{\partial\Phi(\bm{m})}\\
        &= -ia^{-3}\Phi(\bm{n})\frac{\partial\Psi[\Phi]}{\partial\Phi(\bm{m})} +ia^{-3}\Psi[\Phi]\frac{\partial\Phi(\bm{n})}{\partial\Phi(\bm{m})} +ia^{-3}\Phi(\bm{n})\frac{\partial\Psi[\Phi]}{\partial\Phi(\bm{m})} \\
        &=ia^{-3}\Psi[\Phi]\frac{\partial\Phi(\bm{n})}{\partial\Phi(\bm{m})} \\&= ia^{-3}\Psi[\Phi]\delta_{\bm{n}\bm{m}}\\&=ia^{-3}\delta_{\bm{n}\bm{m}}\braket{\Phi|\Psi} \\
        &=\braket{\Phi|ia^{-3}\delta_{\bm{n}\bm{m}}|\Psi}.
    \end{split}
\end{equation}
%-------------------------------
\subsection{Dimensional Analysis}
As we are working in natural units,
\begin{equation}
    [\hbar] = 1 \longrightarrow [E][t]=1,
\end{equation}
therefore
\begin{equation}
    [E] = [m][l]^2[t]^{-2} \longrightarrow [m][l]^2[t]^{-1} = 1 \longrightarrow [t]= [m][l]^2.
\end{equation}
Taking into account that $[L]=[E]$, the action
\begin{equation}
    [S] = [L][t] = [E][t] = 1.
\end{equation}
From the expression of the Hamiltonian and the fact that $[H]=[E]$ we can write
\begin{equation}
    \begin{split}
        [H]&=[a]^3[\Pi]^2 \longrightarrow [\Pi]^2 = [a]^{-3}[E] =  [a]^{-3}[m][l]^2[t]^{-2} = [a]^{-3}[m]^{-1}[l]^{-2},\\
        [H] &= [a]^3[m]^2[\Phi]^2 \longrightarrow [\Phi]^2 = [a]^{-3}[m]^{-2}[E] = [a]^{-3}[m]^{-1}[l]^2[t]^{-2} = [a]^{-3}[m]^{-3}[l]^{-2}.
    \end{split}
\end{equation}
As commented, $a$ is the lattice spacing, therefore it has units of length $[a]=[l]$. Consequently,
\begin{equation}\label{CH3-PI-dimensional-analysis-fields-2}
    \begin{split}
        [\Pi]^2 &= [m]^{-1}[l]^{-5},\\
        [\Phi]^2 &= [m]^{-3}[l]^{-5}.
    \end{split}
\end{equation}
By looking at the gradient term in \eqref{CH3-PI-lagrangian}, we know that $=[\mathscr{L}]=[\nabla]^{2}[\Phi]^2$, therefore
\begin{equation}\label{CH3-PI-dimensional-analysis-field-2}
    [\Phi]^2 = [\mathscr{L}][\nabla]^{-2}=[E][l]^{-3}[l]^2=[E][l]^{-1} = [m][l]^2[t]^{-2}[l]^{-1}=[m][l][t]^{-2}=[m]^{-1}[l]^{-3},
\end{equation}
where we have used the fact that $[\mathscr{L}]=[L][l]^{-3}$ and $[\nabla]=[l]^{-1}$.\\

Combining \eqref{CH3-PI-dimensional-analysis-fields-2} and \eqref{CH3-PI-dimensional-analysis-field-2} we can determine the units of the mass
\begin{equation}
    [m]^{-3}[l]^{-5} = [m]^{-1}[l]^{-3} \rightarrow [m]^2 = [l]^{-2} \rightarrow  [m]=[l]^{-1}. 
\end{equation}
And, using them back in \eqref{CH3-PI-dimensional-analysis-fields-2}, we obtain the units of the fields
\begin{equation}
    \begin{split}
        [\Pi]^2 &= [m]^{-1}[l]^{-5} = [l]^{-4} \longrightarrow [\Pi]=[l]^{-2},\\
        [\phi]^2 &= [m]^{-3}[l]^{-5} = [l]^{-2} \longrightarrow [\phi]=[l]^{-1}.
    \end{split}
\end{equation}
Finally, the dimensions of the Hamiltonian and the Lagrangian will be
\begin{equation}
    [H]=[L]=[E]=[m][l]^2[t]^{-2}=[m]^{-1}[l]^{-2}=[l]^{-1},
\end{equation}
and those of the corresponding densities
\begin{equation}
    [\mathscr{H}]=[\mathscr{L}]=[E][l]^{-3}=[l]^{-4}.
\end{equation}
This is in agreement with the fact that 
\begin{equation}
    [l]^{-3}[t]^{-1}=[l]^{-3}[m]^{-1}[l]^{-2}=[m]^{-1}[l]^{-5}=[l]^{-4},
\end{equation}
indicating that working in a lattice with 3 spatial dimensions and 1 temporal is analog as working in a 4D lattice.\\

When working with the lattice, the field and its conjugate depend on the lattice site positions $\bm{n}$ and $\bm{m}$ rather than on the general spatial coordinates $\bm{x}$ and $\bm{y}$. That is why the Dirac's delta in \eqref{CH3-PI-commutation-relations} becomes a Kronecker's delta in \eqref{CH3-PI-commutation-relations-lattice}, since the former is the extension of the latter in the continuum. As a consequence, the term $a^{-3}$ comes out naturally from the derivation, in order to satisfy the dimensions of both sides in this equality.\\

Another way of understanding this term is from the delta property
\begin{equation}
    \delta^{(n)}(\alpha\bm{v})=|\alpha|^{-n}\delta^{(n)}(\bm{v}).
\end{equation}
%------------------
\subsection{Free Field Ground State}
\begin{equation}
    \Psi[\Phi] = N\exp \left(-\frac{1}{2}\sum_{i,j}\Phi_i (\mu^2-\nabla^2)^{1/2}_{ij}\Phi_j\right),
\end{equation}
\begin{equation}\label{B2-free-field-der-1}
    \begin{split}
        \frac{\partial\Psi[\Phi]}{\partial\Phi_l} &= N\exp \left(-\frac{1}{2}\sum_{i,j}\Phi_i (\mu^2-\nabla^2)^{1/2}_{ij}\Phi_j\right)\left(-\frac{1}{2}\sum_{i,j}\frac{\partial \Phi_i}{\partial \Phi_l} (\mu^2-\nabla^2)^{1/2}_{ij}\Phi_j -\frac{1}{2}\sum_{i,j}\Phi_i (\mu^2-\nabla^2)^{1/2}_{ij}\frac{\partial \Phi_j}{\partial \Phi_l} \right)\\
        &=N\exp \left(-\frac{1}{2}\sum_{i,j}\Phi_i (\mu^2-\nabla^2)^{1/2}_{ij}\Phi_j\right)\left(-\frac{1}{2}\sum_{i,j}\delta_{il} (\mu^2-\nabla^2)^{1/2}_{ij}\Phi_j -\frac{1}{2}\sum_{i,j}\Phi_i (\mu^2-\nabla^2)^{1/2}_{ij}\delta_{jl} \right)\\
        &=\Psi[\Phi]\left(-\frac{1}{2}\sum_{j} (\mu^2-\nabla^2)^{1/2}_{lj}\Phi_j -\frac{1}{2}\sum_{i}\Phi_i (\mu^2-\nabla^2)^{1/2}_{il} \right),
    \end{split}
\end{equation}
\begin{equation*}
    \begin{split}
        &\frac{\partial^2\Psi[\Phi]}{\partial\Phi_k\partial\Phi_l}=\frac{\partial\Psi[\Phi]}{\partial\Phi_k}\left(-\frac{1}{2}\sum_{i,j}\delta_{il} (\mu^2-\nabla^2)^{1/2}_{ij}\Phi_j -\frac{1}{2}\sum_{i,j}\Phi_i (\mu^2-\nabla^2)^{1/2}_{ij}\delta_{jl} \right)\\
        & + \Psi[\Phi]\left(-\frac{1}{2}\sum_{i,j}\delta_{il} (\mu^2-\nabla^2)^{1/2}_{ij}\frac{\partial \Phi_j}{\partial \Phi_k} -\frac{1}{2}\sum_{i,j}\frac{\partial \Phi_i}{\partial \Phi_k} (\mu^2-\nabla^2)^{1/2}_{ij}\delta_{jl} \right)\\
        &=\Psi[\Phi]\Bigg[\left(-\frac{1}{2}\sum_{i,j}\delta_{ik} (\mu^2-\nabla^2)^{1/2}_{ij}\Phi_j -\frac{1}{2}\sum_{i,j}\Phi_i (\mu^2-\nabla^2)^{1/2}_{ij}\delta_{jk} \right) \\
        &\cdot\left(-\frac{1}{2}\sum_{i,j}\delta_{il} (\mu^2-\nabla^2)^{1/2}_{ij}\Phi_j -\frac{1}{2}\sum_{i,j}\Phi_i (\mu^2-\nabla^2)^{1/2}_{ij}\delta_{jl} \right) -\frac{1}{2}\sum_{i,j}\delta_{il} (\mu^2-\nabla^2)^{1/2}_{ij}\delta_{jk} \\
        &-\frac{1}{2}\sum_{i,j}\delta_{ik} (\mu^2-\nabla^2)^{1/2}_{ij}\delta_{jl}\Bigg]        
    \end{split}
\end{equation*}
\begin{equation}\label{B2-free-field-der-2}
    \begin{split}
        &=\Psi[\Phi]\Bigg[-\frac{1}{2} (\mu^2-\nabla^2)^{1/2}_{lk} -\frac{1}{2} (\mu^2-\nabla^2)^{1/2}_{kl}+\\ 
        & \left( -\frac{1}{2}\sum_{j} (\mu^2-\nabla^2)^{1/2}_{kj}\Phi_j -\frac{1}{2}\sum_{i}\Phi_i (\mu^2-\nabla^2)^{1/2}_{ik}\right)\left(-\frac{1}{2}\sum_{j}(\mu^2-\nabla^2)^{1/2}_{lj}\Phi_j -\frac{1}{2}\sum_{i}\Phi_i (\mu^2-\nabla^2)^{1/2}_{il}\right)\Bigg],
    \end{split}
\end{equation}
\begin{equation}\label{B2-free-field-der-2-eq}
    \begin{split}
        \frac{1}{\Psi[\Phi]}\frac{\partial^2\Psi[\Phi]}{\partial\Phi_l^2}&=  \left(-\frac{1}{2}\sum_{j} (\mu^2-\nabla^2)^{1/2}_{lj}\Phi_j -\frac{1}{2}\sum_{i}\Phi_i (\mu^2-\nabla^2)^{1/2}_{il} \right)^2-(\mu^2-\nabla^2)^{1/2}_{ll}\\
        &=\frac{1}{4}\left(\sum_{j} (\mu^2-\nabla^2)^{1/2}_{lj}\Phi_j\right)^2+\frac{1}{4}\left(\sum_{i}\Phi_i (\mu^2-\nabla^2)^{1/2}_{il} \right)^2\\
        &+\frac{2}{4}\sum_{ij}\Phi_i (\mu^2-\nabla^2)^{1/2}_{il}(\mu^2-\nabla^2)^{1/2}_{lj}\Phi_j-(\mu^2-\nabla^2)^{1/2}_{ll}\\
        &=\frac{1}{4}\left(\sum_{j} (\mu^2-\nabla^2)^{1/2}_{lj}\Phi_j\right)^2+\frac{1}{4}\left(\sum_{i}\Phi_i (\mu^2-\nabla^2)^{1/2}_{il} \right)^2\\
        &+\frac{2}{4}\sum_{i,j}\Phi_i (\mu^2-\nabla^2)_{ij}\Phi_j-(\mu^2-\nabla^2)^{1/2}_{ll}.
    \end{split}
\end{equation}
%------------------
\subsection{Perturbation Theory on the Free Field Ground State}
\begin{equation}
    f(b)=\exp\left( \frac{1}{2}\sum_{i,j}b_iA^{-1}_{ij}b_j\right),
\end{equation}
\begin{equation}
    \frac{\partial}{\partial b_k} f(b)  = \exp\left( \frac{1}{2}\sum_{i,j}b_iA^{-1}_{ij}b_j\right) \left( \frac{1}{2}\sum_{j}A^{-1}_{kj}b_j +\frac{1}{2}\sum_{i}b_iA^{-1}_{ik} \right),
\end{equation}
\begin{equation}
    \begin{split}
        \frac{\partial^2}{\partial b_k^2} f(b)&  = \exp\left( \frac{1}{2}\sum_{i,j}b_iA^{-1}_{ij}b_j\right) \Bigg\{ \left( \frac{1}{2}\sum_{j}A^{-1}_{kj}b_j +\frac{1}{2}\sum_{i}b_iA^{-1}_{ik}\right)^2+\left( \frac{1}{2}A^{-1}_{kk} +\frac{1}{2}A^{-1}_{kk} \right)\Bigg\}\\
        &= \exp\left( \frac{1}{2}\sum_{i,j}b_iA^{-1}_{ij}b_j\right) \Bigg\{ \left( \frac{1}{2}\sum_{j}A^{-1}_{kj}b_j +\frac{1}{2}\sum_{i}b_iA^{-1}_{ik}\right)^2+A^{-1}_{kk} \Bigg\},
    \end{split}
\end{equation}
\begin{equation}
    \begin{split}
         \frac{\partial^3}{\partial b_k^3} f(b)&  = \exp\left( \frac{1}{2}\sum_{i,j}b_iA^{-1}_{ij}b_j\right) \Bigg\{ \left( \frac{1}{2}\sum_{j}A^{-1}_{kj}b_j +\frac{1}{2}\sum_{i}b_iA^{-1}_{ik}\right)^3+A^{-1}_{kk}\left( \frac{1}{2}\sum_{j}A^{-1}_{kj}b_j +\frac{1}{2}\sum_{i}b_iA^{-1}_{ik}\right)\\
        & +2\left( \frac{1}{2}\sum_{j}A^{-1}_{kj}b_j +\frac{1}{2}\sum_{i}b_iA^{-1}_{ik}\right)\left( \frac{1}{2}A^{-1}_{kk} +\frac{1}{2}A^{-1}_{kk}\right)\Bigg\}\\
        &=\exp\left( \frac{1}{2}\sum_{i,j}b_iA^{-1}_{ij}b_j\right) \Bigg\{ \left( \frac{1}{2}\sum_{j}A^{-1}_{kj}b_j +\frac{1}{2}\sum_{i}b_iA^{-1}_{ik}\right)^3+3A^{-1}_{kk}\left( \frac{1}{2}\sum_{j}A^{-1}_{kj}b_j +\frac{1}{2}\sum_{i}b_iA^{-1}_{ik}\right),
    \end{split}
\end{equation}
\begin{equation}\label{B2-INTERACTIVE-FIELD-B-4-DER}
    \begin{split}
        \frac{\partial^4}{\partial b_k^4} f(b)& =\exp\left( \frac{1}{2}\sum_{i,j}b_iA^{-1}_{ij}b_j\right) \Bigg\{ \left( \frac{1}{2}\sum_{j}A^{-1}_{kj}b_j +\frac{1}{2}\sum_{i}b_iA^{-1}_{ik}\right)^4\\
        &+3A^{-1}_{kk}\left( \frac{1}{2}\sum_{j}A^{-1}_{kj}b_j +\frac{1}{2}\sum_{i}b_iA^{-1}_{ik}\right)^2 + 3 \left( \frac{1}{2}\sum_{j}A^{-1}_{kj}b_j +\frac{1}{2}\sum_{i}b_iA^{-1}_{ik}\right)^2 \left( \frac{1}{2}A^{-1}_{kk} +\frac{1}{2}A^{-1}_{kk}\right)\\
        &+3A^{-1}_{kk} \left( \frac{1}{2}A^{-1}_{kk} +\frac{1}{2}A^{-1}_{kk}\right)\Bigg\}\\
        &= \exp\left( \frac{1}{2}\sum_{i,j}b_iA^{-1}_{ij}b_j\right) \Bigg\{\left( \frac{1}{2}\sum_{j}A^{-1}_{kj}b_j +\frac{1}{2}\sum_{i}b_iA^{-1}_{ik}\right)^4+6A^{-1}_{kk}\left( \frac{1}{2}\sum_{j}A^{-1}_{kj}b_j +\frac{1}{2}\sum_{i}b_iA^{-1}_{ik}\right)^2\\
        &+3A^{-2}_{kk}\Bigg\},
    \end{split}
\end{equation}
where $\frac{\partial b_i}{\partial b_k} = \delta_{ik}$ is used.
%-----------------------------------------------------------------------------------------
% REFERENCES
%\addcontentsline{toc}{chapter}{\iflanguage{italian}{Bibliografia}{Bibliography}}

\renewcommand{\bibname}{References} % Change the title to "References"
\bibliographystyle{plain}
\phantomsection
\bibliography{biblio}

%-----------------------------------------------------------------------------------------
% ACKNOWLEDGEMENTS
\chapter*{\iflanguage{italian}{Ringraziamenti}{Acknowledgements}}\label{sec:Acknowledgements}
%\chapter*{Introduction}
\phantomsection
\addcontentsline{toc}{chapter}{Acknowledgements}
First, I am grateful to Robert Perry and Assumpta Parreño for welcoming me into their group and giving me the opportunity to develop my thesis under their invaluable guidance. Secondly, I express my gratitude to Vincenzo Greco for his supervision of this thesis and his precious insights. Additionally, I would like to acknowledge Javier Rozalén for his priceless assistance in the early stages of the project.\\

Finalment, dedico aquest treball als meus amics i familiars. Concretament als amics amb qui he compartit el dia a dia durant aquests dos últims anys de màster, els quals trobo a faltar. Especialment, al Sebas per fer-me sentir benvingut a Catania sempre que hi he anat i per fer-me gaudir de la ciutat. A la meva mare, per estar sempre allà per ajudar-me i ser un pilar fonamental en la meva vida, gràcies. I, per últim, a en Carles, per entendre'm i estimar-me en tot moment.
%--------------------------------------------------------------------------
\end{appendices}
%-----------------------------------------------------------------------------------------
\end{document}